\documentclass[a4paper,12pt]{article}
\usepackage{jheppub}
\usepackage{tikz}
\usetikzlibrary{decorations.pathreplacing, shapes.geometric, positioning, arrows.meta, shadows, calc}
\usepackage{amsmath,epsfig}
\usepackage{amssymb,amsfonts}
\usepackage{latexsym}
\usepackage[latin1]{inputenc}
\usepackage{slashed}
\usepackage{empheq}
\numberwithin{equation}{section}
\usepackage{dsfont}
\usepackage{cancel}
\usepackage{overpic}
\usepackage{subcaption}
\usepackage{subeqnarray}
\usepackage{xcolor}
\usepackage{longtable}
\usepackage{color}
\usepackage{bbm}
\usepackage{multirow}
\usepackage{booktabs}
\usepackage{graphicx}
\usepackage{epstopdf}
\usepackage{hyperref}
\usepackage{bookmark}

\usepackage{caption,graphicx,color}
\usepackage{amsmath,epsfig}
\usepackage{amssymb,amsfonts}
\usepackage{latexsym}
\usepackage[latin1]{inputenc}
\usepackage{float}
\usepackage{overpic}
\usepackage{slashed}
\usepackage{caption}
\usepackage{subcaption}
\usepackage{xcolor}

\usepackage{graphicx}
\usepackage{longtable}

\relax
\renewcommand{\theequation}{\arabic{section}.\arabic{equation}}

\def\be{\begin{equation}}
\def\ee{\end{equation}}

\newcommand{\bear}{\begin{eqnarray}}
\newcommand{\bea}{\begin{eqnarray}}
\newcommand{\eear}{\end{eqnarray}}
\newcommand{\eea}{\end{eqnarray}}

\def\bsq{\begin{subequations}}
\def\esq{\end{subequations}}
\def\hri#1#2{\href{http://arxiv.org/abs/#1}{[ArXiv:#1]#2}}
\def\hre#1#2{\href{http://arxiv.org/abs/#1/#2}{[ArXiv:#1/#2]}}

\def\hrj#1#2{\href{https://doi.org/#1}{#2}}
\newbox\pippobox

\def\II{\relax{\rm I\kern-.18em I}}

\def\e{\epsilon}
\def\l{\lambda}
\def\m{\mu}
\def\n{\nu}

\def\g{\gamma}

\def\pa{\partial}
\def\t{\theta}
\def\sp{\;\;\;,\;\;\;}

\def\p{\partial}

\def\f{\varphi}
\def\z{\zeta}
\def\a{\alpha}
\def\b{\beta}
\def\i{\infty}

\def\t{\tau}

\def\o{\omega}

\def\k{\kappa}

\def\nn{\nonumber}

\newcommand{\red}[1]{{\color{red} #1 \color{black}}}
\newcommand{\blue}[1]{{\color{blue} #1 \color{black}}}
\newcommand{\green}[1]{{\color{green} #1 \color{black}}}

\title{The phase diagram of the Witten black-D$_4$ holographic confining gauge theory, at finite constant curvature}

\author[a]{Ahmad Ghodsi}
\author[b,c]{, Elias Kiritsis}
\author[b]{and Francesco Nitti}
\affiliation[a]{
	Department of Physics, Faculty of Science,	Ferdowsi University of Mashhad,  Mashhad, Iran.}
\affiliation[b]{	\href{http://www.apc.univ-paris7.fr}{Universit\'e Paris Cit\' e, CNRS, Astroparticule et Cosmologie}, F-75013 Paris, France.}
\affiliation[c]{\href{http://hep.physics.uoc.gr}{Crete Center for Theoretical Physics},\\ Institute for Theoretical and Computational Physics,
	Department of Physics, \\
	University of Crete, Heraklion, Greece.}

\abstract{The holographic confining gauge theory in Witten's black D$_4$-brane model forms the stepping stone for the most successful top-down holographic proxy for QCD, the WSS model. The phase diagram of this theory, when the four-dimensional manifold on which it lives is a positive or negative constant-curvature manifold, is analyzed in detail. All relevant solutions are found in a conifold ansatz, and their free energies are compared. The phase diagram is then constructed. There are several first-order phase transitions in the case of positive curvature, but none when the curvature is negative. Exotic solutions are found whose boundary is
$AdS_3\times AdS_4$. The results are compared to similar results from bottom-up models of Einstein-dilaton gravity in five dimensions. }

\preprint{CCTP-2026-20\\
\phantom{.}\hfill ITCP-2026/20}

\begin{document}

\maketitle 

\section{Introduction}

The closest holographic theory to four-dimensional non-supersymmetric YM$_4$ is arguably the compactification of the maximally supersymmetric CFT in six dimensions \cite{Malda} on $S^1\times S^1$ with supersymmetry-breaking boundary conditions \cite{Witten-1}. This is obtained from the decoupling limit of a black D$_4$-brane in flat ten-dimensional space \cite{book}.

In the regime where gravity effects are weak and one can decouple the string modes, one obtains YM$_4$, tainted with Kaluza-Klein (KK) modes associated with the extra $S^1$.
However, if one could solve the full string theory in this background, one could take parameters so that the extra circle becomes very small, and the KK modes would become very heavy.

Even if the gravitational approximation is not exactly YM$_4$, the theory provides the first holographic model where non-perturbative phenomena associated with strong gauge dynamics have been studied and understood \cite{Witten-1,Witten-2,Oz,Cobi,Aharony,Biga1,Biga2}. It forms the glue on which the most successful top-down model for QCD is based, namely the Witten-Sakai-Sugimoto model \cite{SS,SS2}.

On the other hand, many bottom-up models for holographic YM$_4$ and QCD have been proposed in the past with various aspirations. The most successful and, at the same time, most encompassing line of such models
has used the realization of glue dynamics in terms of Einstein-dilaton gravity in five dimensions \cite{iQCD,GN,thermo,VQCD,VQCD2,VQCD3}, motivated by non-critical string theory \cite{dissect}. Although bottom-up, they abided rather closely by string theory rules and the types of defects/branes known from string theory.

Although phenomenologically successful, bottom-up models in certain cases suffer from ambiguities that need to be resolved using top-down experience.
An illustrative example concerns IR boundary conditions for bulk axions that are dual to boundary instanton densities. They are relevant, for example, for QCD at non-zero $\theta$-angle, \cite{iQCD,VQCD2}. Top-down holographic theories, like the Witten black D$_4$-brane model \cite{Witten-1}, provide the proper information that fixes such boundary conditions \cite{iQCD,VQCD2,axion}.

There may be, however, also other contexts where such comparisons may be important. Typically, upon dimensional reduction, top-down models give, in lower dimensions, scalar modes $\phi$ whose solutions run to the boundary of the scalar space at $\phi\to\pm \infty$. Such solutions are singular in lower dimensions, but they may still be acceptable holographically \cite{Gubser}. In most cases, the reason they are acceptable is that by restoring the higher-dimensional dependence, such solutions are geometrically regular, and the lower-dimensional singularity is an artifact of removing the KK modes.
Although this phenomenon is well known \cite{GK,GK2}, it has not been systematically studied in holography beyond a few simple examples.

Although holographic RG flows have been studied far and wide since the beginning of the AdS/CFT correspondence, their study has been sporadic and mostly focused on known holographic theories.
There has been an effort in recent years, with \cite{exotic,T,Mateos}, to make this study systematic and derive general rules. An important ingredient of such efforts was the study of the dynamics and phase diagram of holographic QFTs on constant-curvature manifolds, both with positive curvature \cite{C}-\cite{Raymond} and with negative curvature \cite{Ahmad-S}-\cite{Ahmad-theta}.
Some of these works focused on confining theories, and for such theories, Einstein-dilaton theories were used \cite{iQCD,GN,thermo,exotic, Kasti,Raymond,Ahmad-conf}. For confinement, the scalar must run to the boundary of field space, and the solutions are singular, although acceptable \`a la Gubser.

Although the results found make sense, a study of turning on a $\theta$-angle at finite curvature \cite{Ahmad-theta} revealed ``gaps" in the phase diagram. It was found that, sometimes, the free energy was discontinuous between phases in some parts of the phase diagram, indicating that some phases were missing.
This indicates that a return ``back to roots" (i.e., top-down) is warranted in order to assess what is going on.

In this paper, we return to the Witten theory \cite{Witten-1} and study its compactification on positive and negative constant-curvature manifolds. We then compare with our findings in bottom-up theories.
Various compactifications related to those we study have been considered before. Such compactifications can be neatly described as compactifications of M-theory on $S^4$ \cite{Witten-M}. The topic of compactifications of M-theory on $S^4$ is a well-studied topic \cite{MN}-\cite{Bah}, although most works focused on supersymmetric compactifications.
They can be also described in terms of the associated seven-dimensional maximal gauged supergravity \cite{7d}.

\subsection{A review of results}

Our ansatz of study involves a compactification on the internal $S^4$ with flux, two circles, and a four-dimensional manifold $M_4$ that can have constant positive, negative or zero curvature.
In total, our metric has as parameters four scale factors parametrizing the volumes of $S^1\times S^1\times S^4\times M_4$, as well as the flux threading $S^4$.

From the point of view of M-theory, these solutions can be thought of as a stack of M5-branes whose world-volume geometry is $M_4\times S^1\times S^1$. Some have asymptotically flat geometries in eleven dimensions, while others have asymptotically AdS geometries, amenable to a holographic interpretation.

The clearest description of solutions and their holographic interpretation is given upon compactification of the theory to 7 dimensions on a fluxed $S^4$. In our ansatz, the remaining seven-dimensional fields are the metric and a single scalar, with a potential. This scalar is related to the volume of the internal $S^4$. Its potential has a single minimum, corresponding to the famous Freud-Rubin AdS$_7\times S^4$ compactification \cite{FR}.
On one side, the scalar potential approaches zero. A flow in that direction connects the M5 near-horizon region to the asymptotically flat region. On the other side, the potential goes up to $+\infty$. A flow in that direction ends up at a bad curvature singularity.

The theory at the minimum of the scalar potential is the famous, maximally supersymmetric, CFT$_6$ dual to the conformal theory of $N$ M5-branes \cite{Malda}.
The scalar is dual to an irrelevant scalar operator of the CFT$_6$ of dimension 12. It is the operator that controls the flow from the asymptotically flat boundary to the AdS$_7$ solution.
Although, sometimes, irrelevant operators can be at the origin of a renormalization group flow\footnote{This happens when they are moduli.
	Famous examples are the flows triggered by baryon operators in $\mathcal{N}=1$ SQCD \cite{baryon}, or giving rise to Coleman-de Lucia instantons \cite{CdL}. In this case, one can start a flow (AdS boundary) at the minimum of the scalar potential \cite{exotic} and end up at another place.}, such flows are rare, as one needs sufficient tuning of parameters for this to happen. We have checked that this cannot happen here.

We conclude that if we are interested only in asymptotically AdS solutions, we can fix this seven-dimensional scalar to the minimum of the potential. The only remaining equation to solve is equivalent to a seven-dimensional equation with a cosmological constant. In that language, our task is to find seven-dimensional constant negative curvature solutions that are conifolds over $M_4\times S^1\times S^1$.

In this work, we shall find all such solutions, when $M_4$ is a positive, negative or zero constant-curvature manifold. The solutions where $M_4$ is Minkowski space are well known \cite{Witten-2}. The others, to our knowledge, are not known, except for some points in the manifold of solutions\footnote{This set does not contain all interesting solutions for the Minkowski case, as argued in \cite{MM}.}.

Our strategy is as follows:

1. We first find all end-points where one of the various compactification manifolds shrinks to zero. We call these points shrinking points, and we find analytically the asymptotic solutions near such points, so that the solution is regular in eleven dimensions. We then find all possible arbitrary parameters of such asymptotics compatible with regularity. We find five distinct shrinking points:

1a. W$^{IR}$, where the five-dimensional circle $S^1_{\theta}$ shrinks to zero size.

1b. MD$_2^{IR}$, where the eleventh-dimensional circle $S^{1}_{11}$ shrinks to zero size.

1c. D$_5^{IR}$, where $M_4$ shrinks to zero size when it is an $S^4$.

1d. AdS$_{3,4}^{IR}$ when $M_4=$AdS$_4$. This is the asymptotic geometry at the center of $H_3$ times AdS$_4$.

1e. AdS$_7$ when $M_4$ is flat. This is the asymptotic geometry at the center of AdS$_7$.

2. We then find all endpoints that correspond to boundaries, where at least one of the compactification manifolds grows to infinite size. We find analytically the asymptotic solutions near such points, so that the solution is regular in eleven dimensions. We then find all possible arbitrary parameters of such asymptotics compatible with regularity. In the case of asymptotically AdS boundaries, such parameters are classified into sources and vevs according to the standard holographic dictionary.

The possible boundaries that we find come in four groups:

2a. AdS$_7$ boundary.

2b. AdS$_{3,4}$ boundary when $M_4=$AdS$_4$.

2c. Asymptotically flat boundary with geometry that of eleven-dimensional flat space when $M_4$ is flat.

2d. A variant of the asymptotically flat geometry when $M_4=S^4$.

All solutions to the equations in our ansatz interpolate between these two classes of solutions. A few such solutions can be found analytically. The rest are found numerically. Because shrinking-point asymptotics contain fewer integration constants, they are the natural starting point of the numerics. The respective integration constants label the different solutions.
In this way, we make detailed maps of which boundaries can be connected to which shrinking-point asymptotics by regular flows. Such maps appear in figures \ref{k1flows}, \ref{km1flows}, and \ref{k0flows} for positive, negative and zero curvature of $M_4$, respectively.

Once the numerical solutions are found, we connect the sources and vevs at the asymptotically AdS boundaries to the IR parameters of the solutions. This is an important step towards recognizing which geometries compete (those that have the same sources but different vevs). To decide the result of the competition and therefore the phase diagram, we must compute and renormalize the on-shell action. We have done this for all our solutions and used them to derive the associated phase diagrams. The results are as follows:

\begin{itemize}
	
	\item $M_4$ is flat. This theory is the original Witten theory on Minkowski space times the five-dimensional circle and its phase diagram is known (in the present ansatz). It has two dimensionful parameters, the radius of the five-dimensional circle $S_{\theta}^{1}$ and the radius of the eleventh-dimensional circle $S^1_{11}$. Therefore, the dual theory depends on a single dimensionless parameter, the ratio of the two radii.
	When $R_{\theta}/R_{11}< 1$, the dominant geometry is the one where the $S_{\theta}^{1}$ shrinks to zero first. In the opposite case, $R_{\theta}/R_{11}> 1$, the dominant geometry is the one where the $S_{11}^{1}$ shrinks to zero first.

	\item $M_4$ has positive curvature with curvature radius $R_4$. In this case, the dual theory has three length scales, $R_{\theta}$, $R_{11}$, and $R_4$, and two dimensionless parameters,
	\be
	{\cal L}_1\equiv \frac{R_{\theta}}{R_4}\sp {\cal L}_2\equiv \frac{R_{11}}{R_4}\,.
	\label{le}\ee
	The phase diagram in this case is shown in figure \ref{cls}. There are three IR geometries that compete, W$^{IR}$, MD$_2^{IR}$ and D$_5^{IR}$, and one of them dominates in a corner of the phase diagram. All three lines separating the phases are first-order phase transitions.
	
	\item $M_4$ has negative curvature with curvature radius $R_4$. The dual boundary theory has three length scales and two dimensionless parameters, like in (\ref{le}).
	We only find one-boundary regular geometries. No regular, two-boundary solutions exist. In this case, there are two possible boundaries:
	
	{\bf A.} Solutions with an asymptotically AdS$_7$
	boundary. In this case there are three classes of solutions that compete: Those that have W$^{IR}$ asymptotics, those with MD$^{IR}_2$ asymptotics, and those with AdS$_{3,4}^{IR}$ asymptotics. The last asymptotics always dominate the first two for all values of the parameters ${\cal L}_{1,2}$. No phase transitions here.
	The interpretation of the IR theory is also interesting. The dual theory is a CFT$_6$ on AdS$_4\times S^1_{\theta}\times S^1_{11}$. In the IR, the dynamics of the two circles decouples from the dynamics of AdS$_4$ giving rise to an H$_3$. The generic symmetry of this theory is $O(2,3)\times U(1)_{\theta}\times U(1)_{11}$ which is the Killing symmetry of AdS$_4\times S^1_{\theta}\times S^1_{11}$. However, this symmetry
	is enhanced in the IR to $O(2,3)\times O(1,3)$.
	
	{\bf B.} Solutions with an asymptotically H$_3\times$AdS$_4$
	boundary. Here there are three competing groups of solutions: those with IR geometry W$^{IR}$, those with IR geometry MD$_{2}^{IR}$ and those with IR geometry AdS$^{IR}_{3,4}$.
	In this last case, there is a single solution, namely exact H$_3\times $AdS$_4$.
	The dual interpretation of such solutions is as a product of a CFT$_2$ (living on the boundary of H$_3$), times a CFT$_3$ (living on the boundary of the AdS$_4$).
	The W$^{IR}$ solutions exist for all values of the UV parameters ${\cal L}_{1,2}$ and their free energy is proportional to ${\cal L}_{1}{\cal L}_{2}$.
	The structure of the generic solution is factorized: EBTZ$_\theta\times $AdS$_4$, where EBTZ$_\theta$ is the Euclidean BTZ solution with shrinking cycle $S^1_\theta$.
	
	The MD$^{IR}_2$ class of solutions is related to the previous case by the interchange of the $\theta$ and the $x$ cycles, and is related by the interchange of the parameters ${\cal L}_{1}\leftrightarrow {\cal L}_{2}$. Given that the free energy is symmetric under such an interchange, they have the same free energy. In fact, we can claim that this interchange is a parity transformation, and therefore these two branches are physically equivalent.
	
	The H$_3\times $AdS$_4$ solution has vanishing free energy and is always subdominant. There is no phase transition here.
	
	It is not clear what the two CFTs dual to this class of solutions are.
\end{itemize}

Although the seven-dimensional picture is very appropriate in order to discuss the holographic properties of (some of) the solutions of the ansatz, other dimensional views are interesting in their own right.

\begin{itemize}
	
	\item The ten-dimensional picture: This is in direct correspondence with string theory and identifies the backgrounds in terms of D-branes. It is described in section \ref{STM}.
	
	\item The eleven-dimensional picture: It is important in order to determine the ultimate regularity of solutions. It is described in section \ref{RG11}.
	
	\item The seven-dimensional picture: This is important as it has the clearest holographic interpretation. It is described in section \ref{7D}.
	
	\item The five-dimensional picture: This is interesting for comparison with bottom-up models. It is described in appendix \ref{reduc}.
\end{itemize}

We would like to finally comment on the comparison between bottom-up and top-down confining theories. Clearly, such comments strictly apply to this theory versus five-dimensional Einstein-dilaton confining theories with confining potential asymptotics \cite{Kasti,Raymond,Ahmad-conf}.

In appendix \ref{reduc} we give a detailed analysis of the solutions we examine in this paper from the 5-dimensional point of view.
The direct dimensional reduction from eleven dimensions on $S^4\times S^1\times S^1$ to five dimensions produces a five-dimensional theory with three scalars. In all asymptotically AdS solutions, the volume of the internal $S^4$ is fixed. Therefore, the five-dimensional theory contains two active scalars. However, only one of them appears in the scalar potential, which is a single, pure exponential, as can be observed in equation (\ref{V5omega}).

In appendix \ref{reduc} it is shown that for each solution of the two-scalar, five-dimensional theory equations in (\ref{eom1})-(\ref{eom4}), there is a solution of the single-scalar, Einstein-dilaton five-dimensional theory
equations in (\ref{EOM1})-(\ref{EOM3}) up to a trivial constant shift of the dilaton scalar $\f$. The precise map is given in equation (\ref{new}). The five-dimensional potential $V(\f)$, though, does depend non-trivially on the seven-dimensional solution, i.e., the seven-dimensional boundary conditions.

Despite this precise correspondence, there is a distinction between the top-down solutions obtained in this paper and solutions of the five-dimensional Einstein-dilaton theory obtained in previous works \cite{iQCD}-\cite{thermo}, \cite{exotic}-\cite{Tsouros}, \cite{Litos}-\cite{Ahmad-conf}.
The potentials used in all previous works in five dimensions allowed for asymptotically AdS$_5$ boundaries that provided an end-point to the holographic solutions with a UV CFT interpretation.
On the other hand, all solutions of the five-dimensional version of the top-down theory in this paper do not allow for an AdS$_5$ boundary. Instead, the ``UV" asymptotics in five dimensions are reviewed in table
\ref{f5D} and are conformal to AdS$_5$. If extended upwards to seven dimensions, they become, however, asymptotically AdS$_7$ or H$_3\times$AdS$_4$.

Because of the absence of an asymptotically AdS$_5$ boundary in five dimensions, the physics of the solutions is not determined uniquely by the (one-sided) large-field asymptotics of the single scalar potential $V(\f)$.
In particular, we find that although the large-field asymptotics belong to the ``non-confining" class, the theory can have confinement and a discrete mass spectrum \cite{Witten-1,Oz}.

Despite these differences, we compare below, qualitatively, our results here with previous bottom-up results in Einstein-dilaton theory.

\begin{itemize}
	
	\item $M_4$ is flat. In this case there are no clear qualitative discrepancies. The structure of the phase diagram and the phase transition are similar.
	
	\item $M_4$ has positive constant curvature. In this case, the present top-down theory has three phases associated with the W$^{IR}$, MD$_2^{IR}$ and D$_5^{IR}$ asymptotics
	and three lines of first-order phase transitions.
	
	In confining Einstein-dilaton theories, we find again three phases, associated with type I, II and III solutions \cite{Kasti,Raymond,Ahmad-theta}, but the topology of the phase diagram is somewhat different. Phase I is the limiting boundary between phases II and III. Because the Einstein-dilaton theory has an extra free parameter $a$ that controls the leading exponential divergence of the potential as $\f\to \infty$, the nature of the phase transitions is varied. For larger values of $a$, the transition is first order, but as $a$ approaches the confinement bound, the transition becomes softer (second or higher order) \cite{Kasti,Raymond}.
	
	\item $M_4$ has constant negative curvature. In this case, we observe several differences. Generically, in Einstein-dilaton theory, there are two-boundary asymptotically AdS solutions, with a holographic interpretation as conformal interfaces \cite{Ahmad-S}-\cite{Ahmad-conf}. Even with confining asymptotics, such classes of solutions exist. This is not the case here. As explained in section \ref{defect}, no such regular solutions exist in the theory analyzed in this paper. This is similar to what was found in \cite{Ahmad-defect}.
	
	On the other hand, there are single-boundary solutions, both in the top-down theory here and in Einstein-dilaton theory \cite{Ahmad-conf}. In both cases there is no phase transition if one changes the curvature of the constant negative curvature manifold. There is, however, a difference in the detailed structure of the solutions. In Einstein-dilaton theory, there is an infinite number of competing solutions per theory, although as mentioned, there is never a phase transition.
	
\end{itemize}
\section{The string theory compactification}\label{STM}

We start from the low-energy effective action of type II string theory in the ten-dimensional Einstein frame,
\be \label{st1}
S_{10}=\int d^{10} x \sqrt{-G}\Big(R^{(G)}-\frac12(\nabla\phi)^2-\frac{1}{2 \,n!}e^{-\frac{n-5}{2}\phi}F_{n}^2\Big)\,.
\ee
Here $G_{\mu\nu}$ denotes the ten-dimensional Einstein-frame metric, $\phi$ is the dilaton field, and $F_n$ is an $n$-form field strength. Throughout this work we consider $F_n$ to be a magnetic form, satisfying the Bianchi identity $dF_n=0$. There are several such RR forms in type II string theory and we shall later on specify which one it is.

Varying the action with respect to the metric, dilaton, and form field yields the following equations of motion:
\begin{gather}\label{seom1}
	R_{\m\n}-\frac12 \p_\m\phi \p_\n\phi-\frac{1}{2\,n!}e^{-\frac{n-5}{2}\phi}\Big(n {F_{\m}}^{\z_2\cdots\z_n}F_{\n\z_2\cdots\z_n}-\frac{n-1}{8}G_{\m\n}F_n^2\Big)=0\,,
	\\
	\nabla^2\phi+\frac{n-5}{4\, n!}e^{-\frac{n-5}{2}\phi}F_{n}^2=0\,, \label{seom2}
	\\
	\p_\m\Big(\sqrt{-G}e^{-\frac{n-5}{2}\phi}F^{\m\z_2\cdots\z_n}\Big)=0\,. \label{seom3}
\end{gather}
In the following, we fix $n=4$ and adopt the ansatz
\begin{gather}\label{stanz1}
	ds^2= e^{2f(r)} dr^2 + e^{2h(r)} ds^2_{4}+ e^{2\phi_1(r)}  \tilde r_4^2d\tilde \Omega_4^2+ e^{2\phi_2(r)} r_{\theta}^2d\theta^2\,,
	\\
	F_{\a_1\a_2\a_3\a_4}=\sqrt{\gamma_4}\epsilon_{\a_1\a_2\a_3\a_4} Q\,, \label{F4}
	\\
	\phi=\phi(r)\,,\label{phi}
\end{gather}
where $Q$ is a constant magnetic charge, $\epsilon_{\a_1\a_2\a_3\a_4}$ is the Levi-Civita symbol on the unit internal four-sphere, and $\gamma_4$ denotes the determinant of the $S^4$ metric with coordinates $\{\alpha_1,\alpha_2,\alpha_3,\alpha_4\}$.
Also
\be
ds_4^2\equiv \left\{ \begin{array}{lll}
	\displaystyle r_4^2\; d\Omega_4^2,&\phantom{aa} &\\ \\
	\displaystyle r_4^2\; dR_4^2 ,&\phantom{aa}&\\ \\
	\displaystyle r_4^2\; dH_4^2 ,&\phantom{aa}&
\end{array}\right.
\label{1}
\ee
where $d\Omega_4^2$ is the metric of the unit $S^4$, $dR_4^2$ is the metric of flat Euclidean $R^4$ space and  $dH_4^2$ is the metric of the unit radius hyperbolic space\footnote{Although we are choosing the four-dimensional manifold to be a maximally symmetric constant curvature manifold, what we find in this paper is valid for any constant curvature manifold irrespective of the detailed geometry.}.
$r_4,\tilde r_4,r_{\theta}$ are fiducial radii with dimensions of length.
In this context, this is an ansatz that contains the famous $AdS_7\times S^4$ solution of M-theory \cite{FR}, and several other well known solutions.

The four-dimensional metric $ds^2_4$ is taken to be maximally symmetric, satisfying
\be \label{stanz2}
R^{(4)}_{\m\n}=\frac{3\k}{r_4^2} \;\zeta_{\m\n}\,, \qquad
R^{(4)}=\frac{12\k}{r_4^2}\,, \qquad
\k=\pm 1, 0\,.
\ee

\subsection*{Quantization of charge}\label{QCh}

The magnetic charge $Q$ is strictly constrained to be a constant as a direct consequence of the Bianchi identity $dF_4 = 0$. By expressing the ansatz for the four-form field strength in coordinate-free differential form notation, we have
\begin{equation}\label{ch1}
	F_4 = Q \, \text{vol}(S^4) \,,
\end{equation}
where $\text{vol}(S^4) = \sqrt{\gamma_4} \, d\alpha_1 \wedge d\alpha_2 \wedge d\alpha_3 \wedge d\alpha_4$ denotes the volume element of the internal four-sphere. Taking the exterior derivative of this expression yields
\begin{equation}\label{ch2}
	dF_4 = dQ \wedge \text{vol}(S^4) + Q \, d(\text{vol}(S^4)) \,.
\end{equation}
Since the internal space $S^4$ is a compact four-dimensional manifold without boundary, its volume form is closed:  $d(\text{vol}(S^4)) = 0$. The Bianchi identity, therefore, demands that
\begin{equation}\label{ch3}
	dQ \wedge \text{vol}(S^4) = 0 \,.
\end{equation}
Expanding $dQ = \partial_\mu Q \, dx^\mu$ over the coordinates transverse to the sphere, this wedge product can only vanish if $\partial_\mu Q = 0$ for all transverse coordinates. Consequently, the field equations completely fix $Q$ to be a global constant independent of any space-time coordinate.

The  constant $Q$ cannot take arbitrary continuous values; it is topologically quantized, reflecting the fact that the Ramond-Ramond (RR) flux is sourced by a discrete number of D-branes. According to the Dirac quantization condition in type IIA string theory \cite{Polchinski:1995mt, Polchinski:1998rr}, the integral of the magnetic RR four-form over a compact four-cycle computes the net D$_4$-brane charge $N \in \mathbb{Z}$. Integrating the field strength over the unit $S^4$ yields
\begin{equation}\label{ch4}
	\int_{S^4} F_4 = Q \int_{S^4} \text{vol}(S^4) = \frac{8\pi^2}{3} Q \,,
\end{equation}
Equating this geometric integral to the physical RR charge quantization condition yields
\begin{equation}\label{ch5}
	\int_{S^4} F_4 = 2 \kappa_{10}^2 T_4 N \,,
\end{equation}
where
\be
2\kappa_{10}^2 = (2\pi)^7 \ell_s^8 g_s^2\,,
\ee
 is the ten-dimensional gravitational coupling and
\be
T_4 = \frac{2\pi} {(2\pi \ell_s)^5 g_s}\,,
\ee
 is the D$_4$-brane tension. Combining these standard string theory coefficients, gives
\be
2 \kappa_{10}^2 T_4 = 8\pi^3 \ell_s^3 g_s\,.
\ee
 Substituting this into equation \eqref{ch5}, gives  the magnetic charge as
\begin{equation}\label{ch6}
	Q = 3\pi \ell_s^3 g_s N \,,
\end{equation}
shows that $Q$ is quantized, \cite{book, Polchinski:1998rr}. A comprehensive review of the D$_{p}$-brane backgrounds sourcing such charges, as well as their finite-temperature non-extremal generalizations, is provided in Appendix \ref{Exact}. The explicit metric and corresponding flux components for generic D$_{p}$-branes are shown in equations \eqref{Dp} and \eqref{Dpef}.

Although the flux is an arbitrary integer parameter of the solutions, its variation does not add anything new. This is well known, and is associated to the fact that $Q$ fixes the AdS$_7$ curvature scale in (\ref{l77}), which appears only in the combination $(M_7 \ell)^5\sim N^3$, \cite{Klebanov:1996un, Malda}. From now on, we shall fix Q, as it is not a true parameter in the solutions, but controls the number of M$_5$-branes or the number colors in the dual QFT.

\subsection*{Equations of motion} \label{EOMsec}

Substituting the ansatz \eqref{stanz1}--\eqref{stanz2} into the equations of motion \eqref{seom1}--\eqref{seom3}, we obtain the following coupled system of radial equations:
\be\label{steq1}
	\Big(e^{4h-f+4\phi_1+\phi_2} h' \Big)'=\frac{3}{16}e^{2h+f-4\phi_1+\phi_2}\Big(\frac{Q^2}{\tilde{r}_4^8} e^{2h+\frac12\phi}+ \frac{16}{r_4^2}\kappa \, e^{8\phi_1}\Big)\,,
\ee
\be
	\Big(e^{4h-f+4\phi_1+\phi_2} \phi'_1 \Big)'=\frac{1}{16}e^{4h+f-4\phi_1+\phi_2}\Big(-5\frac{Q^2}{\tilde{r}_4^8} e^{\frac12\phi}+\frac{48}{\tilde{r}_4^2} e^{6\phi_1}\Big)\,,\label{steq2}
\ee
\be
	\Big(e^{4h-f+4\phi_1+\phi_2} \phi'_2 \Big)'=\frac{3}{16} \frac{Q^2}{\tilde{r}_4^8} e^{4h+f-4\phi_1+\phi_2+\frac12\phi}\,,\label{steq3}
\ee
\be
	\Big(e^{4h-f+4\phi_1+\phi_2} \phi' \Big)'=\frac14 \frac{Q^2}{\tilde{r}_4^8} e^{4h+f-4\phi_1+\phi_2+\frac12\phi}\,,\label{steq4}
\ee
\begin{gather}
	e^{-4h+f-4\phi_1-\phi_2}\Big(e^{4h-f+4\phi_1+\phi_2} (4h'+4\phi'_1+\phi'_2) \Big)' \label{steq5}\\
	=\frac{3}{16} \frac{Q^2}{\tilde{r}_4^8} e^{2 f+\frac{\phi}{2}-8 \phi_1}+4 \left(2 \phi'_2 \left(h'+\phi'_1\right)+8 h' \phi'_1+3 {h'}^2+3 {\phi'_1}^2\right)-\frac{1}{2} {\phi'}^2\,.\nn
\end{gather}
The first three equations and the last one arise from the $tt$, $\alpha_i\alpha_i$, $\theta\theta$, and $rr$ components of the Einstein equations \eqref{seom1}, while \eqref{steq4} follows from the dilaton equation \eqref{seom2}.

A first-order constraint can be obtained by combining \eqref{steq1}--\eqref{steq3} with \eqref{steq5}, leading to
\be \label{steq6}
8 h' \phi'_1+2 h' \phi'_2+2 \phi'_1\phi'_2+3 {h'}^2-\frac{1}{8} {\phi '}^2+3 {\phi'_1}^2
=e^{2 f}\left(\frac{3}{\tilde{r}_4^2} e^{-2 \phi_1}+\frac{3\k}{r_4^2}  e^{-2 h}-\frac{1}{8} \frac{Q^2}{\tilde{r}_4^8} e^{\frac{\phi}{2}-8 \phi_1}\right).
\ee
Moreover, combining \eqref{steq3} and \eqref{steq4} yields
\be \label{extm}
e^{4h-f+4\phi_1+\phi_2}\left(\phi'_2-\frac34\phi'\right)=C_0\,,
\ee
where $C_0$ is an integration constant. These radial equations of motion play a crucial role in dynamically simplifying the analytical expressions for the curvature invariants, as explicitly demonstrated in Appendix \ref{CUV} where they are used to obtain the simplified forms of the Ricci and Kretschmann scalars in equations \eqref{Rstr} and \eqref{Kstr}.

\subsection*{Uplift to eleven dimensions}\label{uplift}

The radius of the compact M-theory circle is intrinsically determined by the ten-dimensional dilaton.
Consequently, the full eleven-dimensional line element can be constructed as follows, \cite{Witten-M}
\be\label{ds11}
ds_{11}^2=\ell_s^2 e^{\frac{4\phi}{3}}\left(dx_{11}\right)^2+e^{-\frac{\phi}{6}}g_{\m\n}dx^{\m}dx^{\nu}\,,
\ee
where the periodic coordinate $x_{11}\sim x_{11}+2\pi$ wraps the M-theory circle, and $g_{\m\n}$ represents the 10D space-time metric in the Einstein frame.

By inserting our specific ten-dimensional ansatz \eqref{stanz1} into this relation, the uplifted geometry takes the form
\be \label{ds11a}
ds_{11}^2=\ell_s^2 e^{\frac{4\phi}{3}}\left(dx_{11}\right)^2+ e^{2f-\frac{\phi}{6}} dr^2+e^{2h-\frac{\phi}{6}}ds^2_{4}
+e^{2\phi_1-\frac{\phi}{6}} \tilde r_4^2d\tilde \Omega_4^2 +e^{2\phi_2-\frac{\phi}{6}} r_\theta^2 d\theta^2\,.
\ee

Appendix \ref{Exact} details two exact analytical solutions to the ten-dimensional field equations alongside their respective M-theory uplifts. The first is the familiar black D$_4$-brane background, \cite{Witten-1}. When elevated to eleven dimensions, its metric is expressed as
\begin{gather}
	ds_{11}^2 =  \left(1+\frac{a^3}{r^3}\right)^{-\frac13}
	\left[  r_{\theta}^2\! \left(1-\frac{r_h^3}{r^3}\right) d\theta^2  +  r_4^2 dR_4^2 +  \ell_s^2 dx_{11}^2\right]
	\nn \\
	+ \left(1+\frac{a^3}{r^3}\right)^{\!\!\frac23} \!
	\left[\left(1-\frac{r_h^3}{r^3}\right)^{\!\!-1} \! \!\! dr^2 \!+\! r^2 d\tilde\Omega_4^2\right]\!\!\,, \label{M5}
\end{gather}
where the parameter $a$ is tied to the magnetic charge, while $r_h$ denotes the location of the event horizon.

The second exact background corresponds to the H$_3\times$AdS$_4\times $S$^4$ space-time\footnote{There are also exact solutions of the form AdS$_2\times$AdS$_5\times $S$^4$, \cite{Gaunt}, AdS$_2\times$AdS$_2\times$AdS$_3 \times $S$^4$ with appropriate AdS radii, as they all solve the same seven-dimensional constant negative curvature equation.}  and   which reads
\begin{equation}
	ds_{11}^2 = \frac{2 a_0}{3} \frac{L^2 }{u^2}du^2 + \frac{u^2}{L^2} \left[ \ell_s^2 \left(\frac{r_4}{L}\right)^{16} dx_{11}^2 + c_0 r_\theta^2 \left(\frac{L}{r_4}\right)^{2} d\theta^2 \right] + L^2 \left( dH_4^2 + \frac{1}{2} d\tilde\Omega_4^2 \right)\,,\label{AAS11}
\end{equation}
where the coordinate $u$ is defined in \eqref{uL}. In this expression, $a_0$ and $c_0$ serve as integration constants. The parameter $L$ acts as the defining length scale for both the Anti-de Sitter and spherical factors, and its value is entirely dictated by the charge $Q$.
We refer the reader to Appendices \ref{D4br} and \ref{AASS} for a more comprehensive analysis of these specific geometric configurations.

In the following sections, we aim to identify all possible classes of solutions by combining numerical analysis with the appropriate analytical expansions. To this end, we first derive the asymptotic expansions of the solutions, near the end-points of the solutions. The end-points involve boundaries, both AdS-like or asymptotical boundaries, as well as endpoints where the geometry ends, regularly. These expansions provide the necessary boundary conditions for the numerical integration, and allow us to characterize the regularity and physical properties of the solutions at both ends of the geometry. By matching the end-point  behaviors through numerical integration, we can systematically determine the allowed solutions and explore their dependence on the relevant parameters.

\section{The shrinking end-points}\label{IRUVE}

In general, regular solutions to our equations end in two distinct limits. The first is a boundary, where one of more of the compact manifolds that make up the metric ansatz, asymptotes to infinite size.
The second type of end-point,  we shall call a ``shrinking" end-point, because one of the   compact manifolds that make up our conifold metric ansatz in (\ref{stanz1}), shrinks to zero  size regularly.

In this section, we perform a systematic classification of the possible shrinking end-points of warped solutions with flux. This is based on a detailed asymptotic analysis of the equations of motion. All details are presented in appendix \ref{Exps}.

Our approach proceeds in three main steps: a leading--order, power--law\footnote{We have also investigated the existence of exponential regular shrinking asymptotics and found none, see appendix \ref{expl}.}  expansion near the shrinking end-point, a consistency analysis of the algebraic constraints arising from the equations of motion and curvature invariants, and a perturbative study of the next-to-leading and linearized deformations around the resulting backgrounds.
We introduce a perturbative expansion around the leading-order background by using the following ansatz
\begin{gather}
	e^{2h}=a_0^2\, (r-r_0)^{p_1}\left(1 + \epsilon H(r) \right)\,, \nn \\
	e^{2\phi_1}=s_0^2\, (r-r_0)^{p_2}\left(1 + \epsilon \Phi_1(r) \right)\,, \nn \\
	e^{2\phi_2}=c_0^2\, (r-r_0)^{p_3}\left(1 + \epsilon \Phi_2(r) \right)\,, \nn \\
	e^{2\phi}=f_0^2\, (r-r_0)^{p_4}\left(1 + \epsilon F(r) \right)\,,
	\label{per0}
\end{gather}
where $\epsilon$ is a small, dimensionless parameter that controls the perturbative expansion. The functions $H(r)$, $\Phi_1(r)$, $\Phi_2(r)$, and $F(r)$ encode the sub-leading fluctuations around the background solution and capture the next-to-leading corrections to the metric and scalar fields.

\subsection*{Regular shrinking end-points}\label{IREP}

Near the shrinking end-point, at leading order, we adopted a general power--law ansatz for the metric scale factors and the dilaton, as given in \eqref{per0}. This assumption reduces the equations of motion \eqref{steq1}--\eqref{extm} to a system of algebraic constraints among the exponents $(p_1,p_2,p_3,p_4)$, summarized in equations \eqref{eps2}--\eqref{cxp}.

A detailed analysis of these algebraic relations reveals eight distinct candidate branches. Further details are provided in appendix \ref{Elt}.
The overall structure of the solution space is displayed in table \ref{soltab} and figure \ref{str1}:

Table \ref{soltab} systematically classifies the eight candidate branches arising from the leading-order analysis. The branches are categorized based on the dominant terms in the equations of motion: the sign of the combination $\frac{p_4}{4}-4p_2+2$ dictates whether the flux contributions are leading or sub-leading, while the conditions $p_1 < 2$ or $p_2 < 2$ track the dominance of the curvature terms. The table further indicates which of these sets survive the full system of algebraic constraints.

Figure \ref{str1} maps the allowed continuous parameter space in the $(p_1, p_2)$ plane. This domain is constrained by reality conditions for the exponents and is divided into colored sub-regions based on the signs of $p_3$ and $p_4$. The distinct physical properties of each subregion, specifically, whether the submanifolds ($S^4$, $\tilde{S}^4$, $S^1$) shrink to zero size or not, and whether the dilaton diverges or vanishes, are explicitly listed in table \ref{sumtab}.

Among these asymptotic branches, only five isolated configurations correspond to regular shrinking end-points. These solutions exhaust all possibilities consistent with the leading--order analysis. Three of them are already regular in ten dimensions, whereas the remaining two are singular in $d=10$, but become regular upon uplift to eleven dimensions.

We extended the analysis beyond leading order by computing the next-to-leading corrections to each regular shrinking background, see appendix \ref{PIR}. This allowed us to explicitly verify regularity at the level of curvature invariants and to identify the allowed sub-leading deformations and therefore, the parameters of the solutions.
To do this, we performed a linear perturbative analysis around each IR asymptotic solution. By expanding the equations of motion to first order in the perturbations, we showed that the system consistently reduces to a single higher--order differential equation for the dilaton perturbation. Imposing regularity and sub-leading behavior at the shrinking end-point, fixes some of the integration constants, allowing us to determine the precise number of admissible deformations for each background.

The shrinking end-point expansions for the regular asymptotic solutions are summarized below (for simplicity we set the position of the shrinking end-point at $r=0$):
\begin{itemize}
	\item {\bf W$^{IR}$ asymptotic solution\footnote{For all shrinking end-point asymptotics, we shall use the index $IR$, because when the solution has a holographic interpretation, it corresponds to an IR limit in the dual QFT.}}
\end{itemize}
The first asymptotic solution, is regular in both ten and eleven dimensions.
In ten dimensions, the corresponding metric and dilaton fields are given by
\begin{gather}
ds_{10}^2 = dr^2 +a_0^2 \left(1 +\frac{3}{32} \left(\frac{16\k}{a_0^2 r_4^2} + \frac{ f_0^{\frac12}  Q^2}{ s_0^8 \tilde r_4^8}\right)r^2 + \cdots\right) ds_4^2
\nn \\
+ s_0^2 \tilde r_4^2\left(1 + \frac{3}{2s_0^2 \tilde r_4^2} \left(1 - \frac{5 f_0^{\frac12} Q^2}{48 s_0^6 \tilde r_4^6}\right)r^2 + \cdots\right)   d \tilde\Omega_4^2\nn
\\
+ c_0^2 r_\theta^2 r^2 \left(1 - \left(\frac{2 \k}{a_0^2 r_4^2}  + \frac{2}{s_0^2 \tilde r_4^2} - \frac{7 f_0^{\frac12} Q^2}{48 s_0^8 \tilde r_4^8}\right) r^2
+ \cdots \right)d\theta^2\,,\label{SRMS}
\end{gather}
and
\begin{gather}
e^{2\phi} = f_0^2 \left(1 + \frac{f_0^{\frac12} Q^2}{8 s_0^8 \tilde r_4^8}r^2 + \cdots\right)\,,
\label{SRMSD}
\end{gather}
where $ds_4^2$ is defined in \eqref{1}.
Here as $r\rightarrow 0$, i.e. at the shrinking end-point, to avoid the conical singularity, we should fix
\be \label{cx1}
c_0^2 r_\theta^2=1\,.
\ee
The expansion above is characterized by three free parameters
$\{a_0, s_0, f_0 \}$. As $r \to 0$, only the radius of $S_{\theta}^1$ shrinks to zero size in the metric, while the dilaton approaches a constant value.

Upon uplifting to eleven dimensions, the geometry takes the following form at leading order
\begin{gather}
ds_{11}^2 = f_0^{\frac43}\ell_s^2 d x_{11}^2
+a_0^2 {f_0^{-\frac{1}{6}}} ds_4^2
+s_0^2 f_0^{-\frac{1}{6}} \tilde r_4^2 d\tilde \Omega_4^2
+ d\rho^2 + \rho^2  d\theta^2 +\cdots \,,
\label{Hsol1}
\end{gather}
where we have changed the variable $r = f_0^{\frac{1}{12}} \rho $ to make the $g_{\rho\rho}=1$. In eleven dimensions, $\rho\rightarrow 0$ corresponds to approaching the origin of the two--dimensional disk spanned by $(\rho,\theta)$ in \eqref{Hsol1}. The geometry takes the form $B_2\times S^1\times S^4 \times M_4$ where $B_2$ is a two dimensional ball (disk) and $M_4$ is a 4-dimensional maximally symmetric space.
This is the IR end-point of the black-D$_4$ solution of Witten, \cite{Witten-1}.

\begin{itemize}
	\item {\bf MD$_2^{IR}$ asymptotic solution}
\end{itemize}

The second asymptotic solution is not regular in $d=10$, but it is in eleven dimensions.
In ten dimensions, however, the geometry differs substantially from \eqref{SRMS} and is described by
\begin{gather}
	ds_{10}^2 = dr^2 + r^{\frac29}\bigg\{ a_0^2 \left(1 + a_1 r^{\frac{16}{9}}+\cdots\right) ds_4^2
	\nn \\
	+s_0^2 \tilde r_4^2 \left(1 + s_1 r^{\frac{16}{9}}+\cdots\right) d\tilde\Omega_4^2
	+ c_0^2 r_\theta^2 \left(1 + c_1 r^{\frac{16}{9}}+\cdots\right) d\theta^2\bigg\}\,,	\label{RSMS}
\end{gather}
and
\begin{gather}
	e^{2\phi} = r^{\frac83} f_0^2 \left( 1 + f_1 r^{\frac{16}{9}}+\cdots\right)\,,
	\label{RSMSD}
\end{gather}
with the sub-leading coefficients given by
\begin{gather}
	a_1 = \frac{81 }{3200} \left( \frac{5 f_0^{\frac12} Q^2 - 12 \tilde{r}_4^6 s_0^6}{\tilde{r}_4^8 s_0^8} + \frac{63 \kappa}{a_0^2 r_4^2} \right),
	s_1 = -\frac{81 }{6400} \left( \frac{15 f_0^{\frac12} Q^2 - 126 \tilde{r}_4^6 s_0^6}{\tilde{r}_4^8 s_0^8} + \frac{24 \kappa}{a_0^2 r_4^2} \right),
	\nn \\
	c_1 = \frac{81 }{3200} \left( \frac{5 f_0^{\frac12} Q^2 - 12 \tilde{r}_4^6 s_0^6}{\tilde{r}_4^8 s_0^8} - \frac{12 \kappa}{a_0^2 r_4^2} \right),
	f_1 = \frac{81 }{1600} \left( \frac{5 f_0^{\frac12} Q^2 - 72 \tilde{r}_4^6 s_0^6}{\tilde{r}_4^8 s_0^8} - \frac{72 \kappa}{a_0^2 r_4^2} \right). \label{4cs}
\end{gather}
In 10 dimension, at the shrinking end-point as $r \to 0$, all three internal sub-spaces shrink to zero size and  the dilaton vanishes.

The corresponding eleven--dimensional geometry is closely related to the previous case W$^{IR}$, and is obtained by interchanging the roles of $x_{11}$ and $\theta$. By uplifting to eleven dimension, and using the change of variable as $r = 2^{\frac{27}{8}}  3^{-\frac94} f_0^{\frac{3}{32}}\rho^{\frac98}$,  we find the metric at leading order, as
\begin{gather}
ds_{11}^2 = c_0^2 f_0^{-\frac{1}{6}} r_\theta^2  d \theta^2
+ a_0^2 f_0^{-\frac{1}{6}}  ds_4^2
+ s_0^2 f_0^{-\frac{1}{6}} \tilde r_4^2 d\Omega_4^2
+ d\rho^2 + \frac{64}{81} f_0^\frac32 \ell_s^2 \rho^2 dx_{11}^2+\cdots\,.
\label{Hsol2}
\end{gather}
In eleven dimensions, moving towards the shrinking end-point corresponds to approaching the origin of a disk with coordinates $(r,x_{11})$ in \eqref{Hsol2}.
To have a regular asymptotic solution at this origin, we should fix the constant $f_0$ as
 \be\label{fxMD}
\frac{64}{81} f_0^\frac32 \ell_s^2=1\,.
 \ee
The asymptotic solution above is parameterized by three constants,
$\{a_0, s_0, c_0 \}$.

\begin{itemize}
	\item {\bf D$_5^{IR}$ asymptotic solution}
\end{itemize}

The third asymptotic solution is regular in both ten and eleven dimensions and exists only for $\k=1$.
In ten dimensions, the geometry and dilaton take the form
\begin{gather}
	ds_{10}^2 = dr^2 + r^2 \left(1 + \frac{ f_0^{\frac12} Q^2 - 6  s_0^6\tilde{r}_4^6}{30  s_0^8\tilde{r}_4^8}r^2 + \cdots\right) d\Omega_4^2
	\nn \\
	+ s_0^2 \tilde r_4^2 \left(1 - \frac{5 f_0^{\frac12} Q^2 - 48 s_0^6 \tilde{r}_4^6 }{80 s_0^8 \tilde{r}_4^8 } r^2 + \cdots \right) d\tilde\Omega_4^2
	+ c_0^2 r_\theta^2 \left(1 + \frac{3 f_0^{\frac12} Q^2}{80 s_0^8 \tilde{r}_4^8 }r^2 + \cdots\right) d\theta^2\,,	\label{SSRS}
\end{gather}
\begin{gather}
	e^{2\phi} = f_0^2 + \frac{Q^2}{20 s_0^8\tilde{r}_4^8 }f_0^{\frac52} r^2 + \cdots\,,
	\label{SSRSD}
\end{gather}
As $r \to 0$, only the four-sphere not threaded by flux shrinks to zero size, while the dilaton remains finite.

By uplifting the metric in \eqref{SSRS} and defining $r = f_0^{\frac{1}{12}}  \rho $, the geometry in $d=11$ is
given by the following metric
\begin{gather}
ds_{11}^2 = f_0^\frac43 \ell_s^2 d x_{11}^2 + s_0^2 f_0^{-\frac{1}{6}} \tilde r_4^2 d\tilde \Omega_4^2
+ c_0^2 f_0^{-\frac{1}{6}} r_\theta^2 d\theta^2
+ d\rho^2 + \rho^2  d\Omega_4^2 + \cdots\,.
\label{Hsol3}
\end{gather}
This asymptotic solution depends on three parameters,
$\{s_0, c_0, f_0 \}$. The geometry asymptotically takes the form $B_5\times S^1\times S^1\times S^4$. Here, $B_5$ is a 5 dimensional ball.

\begin{itemize}
	\item {\bf AdS$_{3,4}^{IR}$ asymptotic solution}
\end{itemize}

The fourth asymptotic solution is regular only in eleven dimensions. It is valid only for $\k=-1$. In ten dimensions, the geometry and dilaton are given by
\begin{gather}
	ds_{10}^2 = dr^2 + \frac{3r^2}{128}  \left(1 - \frac{s_1}{32}(9 \delta_1 + 248) r^{ \delta_1} - \frac{16 s_2}{17}r^{32} + \cdots \right) dH_4^2
	\nn \\
	+ \frac{3r^2}{256}  \left(1 + s_1 r^{ \delta_1} + s_2 r^{32} + \cdots \right) d\tilde\Omega_4^2	
	+c_0^2 r_\theta^2\, r^{18} \left(1+ 9 s_1 r^{ \delta_1}  - \frac{12 s_2}{17} r^{32} + \cdots \right) d\theta^2\,,	\label{AAS}
\end{gather}
and
\begin{gather}
	e^{2\phi} = f_0^2 r^{24} \left(1 + 12 s_1r^{ \delta_1}  - \frac{16 s_2}{17} r^{32}+ \cdots \right)\,,
	\label{AASD}
\end{gather}
where  we have
\be
 \delta_1 = 8(\sqrt{5} - 1) \sp f_0^2 = \Big(\frac{9\sqrt{3}}{4096 Q}\Big)^8 \,.
\label{Delta1}
\ee

This asymptotic solution is characterized again by three parameters,
$\{c_0, s_1, s_2 \}$. As $r \to 0$, all scale factors and the dilaton vanish. By setting $s_1 = s_2 = 0$ in \eqref{Hsol4} one reproduces the exact solution obtained in \eqref{exsm} and \eqref{exs0}.

 By uplifting the metric in \eqref{AAS},  after a change of variable $r = f_0^{-\frac{1}{6}} \left(\frac{\rho}{8}\right)^\frac18 $,
the metric in eleven dimensions becomes
\begin{gather}
ds_{11}^2 =
\frac{f_0^{-\frac{1}{6}}}{64 } \frac{d\rho^2}{\rho^2}
+ \frac{f_0^{\frac{1}{6}} }{64}\rho^2 \left(\ell_s^2 dx_{11}^2+ c_0^2 f_0^{-\frac32} r_\theta^2 d\theta^2\right)
+\frac{3}{128}f_0^{-\frac{1}{6}} \left(dH_4^2
+\frac12 d\tilde\Omega_4^2\right)+\cdots\,.
\label{Hsol4}
\end{gather}
This geometry describes $H_3\times AdS_4 \times S^4$ space in Poincar\'e coordinate as $\rho \rightarrow 0$.

\begin{itemize}
	\item {\bf AdS$^{IR}_7$ asymptotic solution}
\end{itemize}

The final asymptotic solution exists only for a flat four-dimensional slice, $\k=0$.
In ten dimensions, the near shrinking end-point expansion of the metric and dilaton reads
\begin{gather}
	ds_{10}^2 = dr^2 + r^{18} \left(1 - \frac{4 s_1}{5}r^{48} + \cdots\right) (a_0^2 r_4^2  dR_4^2 + c_0^2 r_\theta^2 d\theta^2)
	\nn \\
	+ \frac{1}{256} r^2 \left(1 + s_1 r^{48} + \cdots\right) d\tilde\Omega_4^2\,,	\label{AS}
\end{gather}
and
\begin{gather}
	e^{2\phi} = f_0^2 r^{24} \left(1 - \frac{16 s_1}{15} r^{48} + \cdots\right)\,,
	\label{ASD}
\end{gather}
where we have defined
\be\label{f02}
f_0^2 \equiv  \left(\frac{3}{4096 Q}\right)^8\,.
\ee
This asymptotic solution corresponds to the near--horizon expansion of the extremal black D$_4$-brane, obtained by setting $r_h=0$ and taking $r \to 0$ in \eqref{D4Ef}. It is parameterized by three constants,
$\{a_0, c_0, s_1 \}$. As $r \to 0$, all scale factors and the dilaton shrink zero.

Uplifting to $d=11$ we find
\begin{gather}
ds_{11}^2 =  \frac{f_0^{-\frac{1}{6}}}{64}\frac{d\rho^2}{\rho^2}
+\frac{f_0^{\frac{1}{6}}}{64} \rho^2  \bigg( \ell_s^2 dx_{11}^2+  c_0^2 f_0^{-\frac32} r_\theta^2   d\theta^2  + a_0^2 f_0^{-\frac32} r_4^2 dR_4^2 \bigg)
+\frac{f_0^{-\frac{1}{6}}}{256}  d\tilde\Omega_4^2+\cdots,
\label{Hsol5}
\end{gather}
where we have used $r = f_0^{-\frac{1}{6}} \left(\frac{\rho}{8}\right)^\frac18 $ as a change of variable.
This asymptotic solution is the well--known $AdS_7 \times S^4$ geometry,
and the IR end-point corresponds to approaching the center of the $AdS_7$ factor in \eqref{Hsol5}.

\subsubsection*{Summary}
Table \ref{IRsum10} lists the admissible shrinking end-points of our ten-dimensional solutions as the radial coordinate approaches the origin ($r \to 0$).  For each of the five classes of solutions, the table explicitly provides the power-law scaling of the four-dimensional maximally symmetric space-time, the internal $S^4$, the $S^1$ circle, and the dilaton $e^{2\phi}$. Additionally, it specifies the independent free integration parameters that dictate the leading and sub-leading behaviors of the expansions near the shrinking end-point. These parameters serve as the essential initial boundary conditions for our numerical integrations.

\begin{table}[ht]
	\centering
	\setlength{\tabcolsep}{2pt}
	\small
	\renewcommand{\arraystretch}{1.3}
	\begin{tabular}{|c|c|c|c|c|c|c|c|}
		\hline
		\textbf{$d=10$}
		& $\k$
		& \(\boldsymbol{ds_4^2}\)
		& \(\boldsymbol{S^4}\)
		& \(\boldsymbol{S^1}\)
		& \(\boldsymbol{e^{2\phi}}\)
		& Free parameters
		& Eq.
		\\ \hline\hline
		
		\multicolumn{8}{|c|}{\(\boldsymbol{r \to 0}\) (shrinking end-point)} \\ \hline
		
		W$^{IR}$
		& $\pm 1,0$
		& finite
		& finite
		& $\sim r^2$
		& finite
		& $a_0,s_0,f_0$
		& \eqref{SRMS}
		\\ \hline
		
		MD$_2^{IR}$
		& $\pm 1,0$
		& $\sim r^{\frac29}$
		& $\sim r^{\frac29}$
		& $\sim r^{\frac29}$
		& $\sim r^{\frac83}$
		& $a_0,s_0,c_0$
		& \eqref{RSMS}
		\\ \hline
		
		D$_5^{IR}$
		& $+1$
		& $\sim r^2$
		& finite
		& finite
		& finite
		& $s_0,c_0,f_0$
		& \eqref{SSRS}
		\\ \hline
		
		AdS$_{3,4}^{IR}$
		& $-1$
		& $\sim r^2$
		& $\sim r^2$
		& $\sim r^{18}$
		& $\sim r^{24}$
		& $c_0, s_1, s_2$
		& \eqref{AAS}
		\\ \hline
		
		AdS$_7^{IR}$
		& 0
		& $\sim r^{18}$
		& $\sim r^2$
		& $\sim r^{18}$
		& $\sim r^{24}$
		& $a_0, c_0, s_1$
		& \eqref{AS}
		\\ \hline
		
	\end{tabular}
	\caption{\footnotesize{Asymptotic behavior of the solutions near the shrinking end-point in $d=10$.
			The second column gives the possible values of curvature of the four-dimensional slices.
			The table summarizes the scaling of the four-dimensional metric, internal $S^4$, circle $S^1$, and dilaton in this limit. The final columns list the possible free parameters determining the solution and address the corresponding equations.}}
	\label{IRsum10}
\end{table}
\vspace{-1cm}
\section{Boundary asymptotics}\label{UVBs}

In addition to the  analysis of shrinking end-points, we have carried out a systematic study of the near-boundary asymptotics of the system. In this regime, like near the shrinking end-points, the expansions generically allow for a number of free parameters. These parameters encode the independent data required to specify a global solution and, when the boundary is a conformal boundary, they are  naturally interpreted as sources and expectation values of operators in the dual field theory.

Our analysis is performed by assuming asymptotic power  expansions for the metric functions and the dilaton. Substituting these expansions into the equations of motion, leads to a nested system of differential equations, which can be solved order by order in inverse powers of the radial coordinate. The leading-order terms, fix the asymptotic geometry (see appendix \ref{BEUV}). At next-to-leading order, one encounters a set of independent integration constants that are not determined by regularity considerations alone. These are found in detail in appendix \ref{PUV}.

Our analysis reveals four distinct asymptotic solutions, all regular in both ten and eleven dimensions. The asymptotic solutions are as follows:

\begin{itemize}
	\item {\bf{{AdS$^{UV}_7$} asymptotic solution}\footnote{For all asymptotics solutions we use an index $UV$, because  when the solution has a holographic interpretation, it corresponds to a UV  limit in the dual QFT.}}
\end{itemize}
The metric of the first asymptotic solution in ten dimension is given by \eqref{stanz1} where the scale factors are given by
\begin{gather}
	e^{2h(r)} = a^2_\i \,  r^{18} \bigg[ 1 + a_1  r^{-16} + a_2 r^{-32} + ( {\bf{S_1}} + \tilde{a}_3 \log r)  r^{-48} + (a_4 + \tilde{a}_4 \log r)  r^{-64} \notag \\
	+ (a_5 + \tilde{a}_5 \log r)  r^{-80} + ( {\bf{S_3}} + \tilde{a}_6 \log r + \hat{a}_6 \log^2 r)  r^{-96} +\cdots\bigg], \label{huv2x}
\end{gather}
\begin{gather}
	e^{2\phi_1(r)} = \frac{1}{256 \tilde r_4^2} \,  r^{2} \bigg[ 1 + b_1  r^{-16} + b_2 r^{-32} + ({\bf{S_2}} + \tilde{b}_3 \log r)  r^{-48} + (b_4 + \tilde{b}_4 \log r)  r^{-64} \notag \\
	+ (b_5 + \tilde{b}_5 \log r)  r^{-80} + (b_6 + \tilde{b}_6 \log r + \hat{b}_6 \log^2 r)  r^{-96} +\cdots\bigg], \label{f1uv2x}
\end{gather}		
\begin{gather}
e^{2\phi_2(r)} = c^2_\i \,  r^{18} \bigg[ 1 + c_1  r^{-16} + c_2  r^{-32} + (c_3 + \tilde{c}_3 \log r)  r^{-48} + (c_4 + \tilde{c}_4 \log r)  r^{-64} \notag \\
	+ (c_5 + \tilde{c}_5 \log r)  r^{-80} + (c_6 + \tilde{c}_6 \log r + \hat{c}_6 \log^2 r)  r^{-96} +\cdots \bigg], \label{f2uv2x}
\end{gather}
\begin{gather}
	e^{2\phi(r)} = f^2_\infty \,  r^{24} \bigg[ 1 + f_1  r^{-16} + f_2  r^{-32} + (f_3 + \tilde{f}_3 \log r)  r^{-48} + (f_4 + \tilde{f}_4 \log r)  r^{-64} \notag \\
	+ (f_5 + \tilde{f}_5 \log r)  r^{-80} + (f_6 + \tilde{f}_6 \log r + \hat{f}_6 \log^2 r)  r^{-96} +\cdots \bigg],\label{fuv2x}
\end{gather}
and
\be
f^2_\i=\left(\frac{3}{4096Q}\right)^8\,.
\ee
In the expansions above, $\{ a_\i, c_\i, {\bf{S_1}}, {\bf{S_2}},{\bf{S_3}} \}$ are five independent free parameters, and the rest of the coefficients are given in appendix \ref{PUV} in equations \eqref{huv2c}--\eqref{fuv2c}. They  all depend on the free parameters above and $\k$.

Uplifting to $d=11$ and using $r = (f_\i^{-\frac{7}{12}}\rho)^\frac18$,  the metric at leading order is
\be
	ds_{11}^2 = \frac{f_\i^{-\frac{1}{6}}}{64}\frac{d\rho^2}{\rho^2}
	+ f_\i^\frac{1}{6} \rho^2 \left(\ell_s^2 dx_{11}^2+f_\i^{-\frac32} a^2_\i ds_4^2
	+ f_\i^{-\frac32} c^2_\i r_\theta^2 d\theta^2 \right) +\frac{1}{256}f_\i^{-\frac{1}{6}}  d\tilde\Omega_4^2 + \cdots\,.\label{EUV2}
\ee
The geometry above, takes the form of the $AdS_7 \times S^4$, where the $AdS_7$ part is sliced as $S^1\times S^1\times M_4$ and again $M_4$ is a four-dimensional maximally symmetric space.

\begin{itemize}
	\item {\bf{{AdS$_{3,4}^{UV}$} asymptotic solution}}
\end{itemize}

The leading terms of the second asymptotic solution in ten dimensions, exists just when $\k=-1$, and  has the following expansions for the metric and dilaton
\begin{gather}
	ds^2 = d r^2
	+\frac{3 r^2 }{128} \left(1 + \frac{{S_1}}{ r^{16}}
	+ \frac{(9 \delta_2-248)\, {S_2}}{32\,  r^{ \delta_2}}
	-\frac{56 S_1^2}{31  r^{32}}	+ \frac{S_3}{ r^{48}}
	+ \cdots \right) dH_4^2
	\nn\\
	+ \frac{3  r^2}{256}  \left(1+ \frac{S_1}{ r^{16}}
	+ \frac{S_2}{ r^{ \delta_2}}	-\frac{56 S_1^2}{31  r^{32}}
	+ \left(\frac{595 S_1^3}{62}-\frac{23 S_3}{24}\right)\frac{1}{ r^{48}}
	+ \cdots \right) d\tilde\Omega_4^2
	\nn\\
	+ c^2_\i  r^{18} \left(1 - \frac{6 S_1}{ r^{16}}
	+ \frac{9 S_2}{ r^{ \delta_2}}+ \frac{147 S_1^2}{31  r^{32}}
	+\left(\frac{602 S_1^3}{31}+\frac{7 S_3}{6}\right) \frac{1}{ r^{48}}
	+ \cdots \right) r_\theta^2 d\theta^2\,,\label{UVS3}
\end{gather}
and
\begin{gather}
	e^{2\phi}	=f^2_\infty r^{24}\left(1+ \frac{12 S_1}{ r^{16}}+ \frac{12 S_2}{ r^{ \delta_2}}+ \frac{1374 S_1^2}{31  r^{32}}+ \left(\frac{3044 S_1^3}{93}+\frac{14 S_3}{9}\right)\frac{1}{ r^{48}}+ \cdots \right)\,,\label{UVS3D}
\end{gather}
where
\begin{equation}\label{del2}
	 \delta_2 = 8(1+\sqrt{5}) \sp
	f^2_\i=\left(\frac{9\sqrt{3}}{4096 Q}\right)^8\,.
\end{equation}
The four free parameters $\{c_\i, S_1, S_2, S_3 \}$ are characterizing the AdS$_{3,4}^{UV}$ asymptotic solution.
This solution admits an eleven--dimensional uplift whose leading geometry after changing variable $r = (f_\i^{-\frac{7}{12}}\rho)^\frac18$ is
\be
ds_{11}^2 =  \frac{f_\i^{-\frac{1}{6}}}{64}\frac{d\rho^2}{\rho^2}
+ f_\i^\frac43 \rho^2 \left(\ell_s^2 dx_{11}^2
+ f_\i^{-\frac32} c_\i^2 r_\theta^2 d\theta^2 \right)+\frac{3}{128}f_\i^{-\frac{1}{6}} dH_4^2 +\frac{3}{256}f_\i^{-\frac{1}{6}}  d\tilde\Omega_4^2 + \cdots\,.\label{EUV3}
\ee
The leading geometry describes a space with topology $H_3\times AdS_4\times S^4$, where the radial direction $\rho$ belongs to the $H_3$ part.

\begin{itemize}
	\item {\bf{{MF$^{UV}$} asymptotic solution}}
\end{itemize}

For the third asymptotic solution, as $r\to\infty$, the expansions of the metric and dilaton are given by
\begin{gather}
	ds^2  = dr^2
	+\frac{3}{7} r^2 \bigg(1	+\frac{2401 f_\i^{\frac12} Q^2}{1080 r^6}
	+\frac{3706767043 f_\i Q^4 }{1553644800 r^{12}}+\cdots
	\nn \\
	+S_1 r^{-\frac{19}{2}-\frac{i \sqrt{7}}{2}}
	+	a_1 r^{-\frac{19}{2}-\frac{i \sqrt{7}}{2}} \log r
	+\cdots\bigg) d{\Omega}_4^2\nn \\
	+\frac{3}{7} r^2 \bigg(1-\frac{2401 f_\i^{\frac12} Q^2}{1620 r^6}
	-\frac{1735205101 f_\i Q^4 }{4660934400 r^{12}}+\cdots\nn\\
		+S_2 r^{-\frac{19}{2}-\frac{i \sqrt{7}}{2}}
	+	b_1 r^{-\frac{19}{2}-\frac{i \sqrt{7}}{2}} \log r
	+\cdots\bigg) d\tilde\Omega_4^2\nn 
\end{gather}
\begin{gather}
	+c^2_\i \bigg(1-\frac{2401 f_\i^{\frac12} Q^2}{1296 r^6}
	+\frac{167179229 f_\i Q^4 }{50388480 r^{12}}+\cdots
	\nn \\
	+c_1 r^{-\frac{19}{2}-\frac{i \sqrt{7}}{2}}+ c_2 r^{-\frac{19}{2}-\frac{i \sqrt{7}}{2}} \log r
	+\cdots\bigg) r_\theta^2 d\theta^2\,,\label{UVS1}
\end{gather}
and
\begin{gather}
	e^{2\phi}
	= f^2_\i \bigg(1-\frac{2401 f_\i^{\frac12} Q^2}{972 r^6}
	+\frac{98001617 f_\i Q^4 }{18895680 r^{12}}+\cdots
	\nn \\
	+f_1 r^{-\frac{19}{2}-\frac{i \sqrt{7}}{2}}+ f_2 r^{-\frac{19}{2}-\frac{i \sqrt{7}}{2}} \log r
	+\cdots\bigg)\,. \label{UVS1D}
\end{gather}
This boundary solution is characterized by
$\{ c_\i, f_\i, S_1, S_2 \}$ parameters. The rest of coefficients are not independent and given in \eqref{UV1c}.

Upon uplifting to eleven dimensions, ($r = f_\i^{\frac{1}{12}} \rho$),  the geometry to leading order is
\begin{gather}
	ds_{11}^2 =f_\i^{\frac43} \left(\ell_s^2 dx_{11}^2  + c_\i^2 f_\i^{-\frac{3}{2}} r_\theta^2 d\theta^2\right)
	+ d\rho^2 +\frac{3}{7}\rho^2 \left( d\Omega_4^2 + d\tilde\Omega_4^2 \right) +\cdots\,. \label{EUV1}
\end{gather}
As $\rho\rightarrow +\infty$ this geometry looks like a modified $\tilde{\mathbb{R}}^9 \times S^1 \times S^1$ where $\tilde{\mathbb{R}}^9$ is foliated by two spheres $S^4\times S^4$.
We expect this solution to describe the geometry far away for an M$_5$ brane with a world-volume geometry $S^4\times S^1\times S^1$.

\begin{itemize}
	\item {\bf{{F$^{UV}$} asymptotic solution}}
\end{itemize}

The last asymptotic solution exists when the 4-dimensional space-time is flat, $\k=0$. The leading expansions of the metric and dilation in ten dimensions are given by the following expressions
\begin{gather}
	ds_{10}^2 = dr^2
	+ a^2_\i \left(1+\frac{S_1}{r^3}
	+\frac{f_\i^\frac12 Q^2+ 24 S_1 \left(S_1-S_2\right)}{48 r^6}+\cdots\right) r_4^2 dR_4^2
	\nn \\
	+ r^2 \left(1+\frac{S_2}{r^3}
	-\frac{16 f_\i^\frac12 Q^2+72 (5 S_1^2 + 4 S_1 S_2 + S_2^2) + 9 S_3^2}{480 r^6}+\cdots\right) d\tilde\Omega_4^2
	\nn \\
	+ c^2_\i \left(1-\frac{2 (2 S_1 + S_2)}{r^3}
	+\frac{ f_\i^\frac12 Q^2+48 (2 S_1 + S_2) (4 S_1 + 3 S_2)}{48 r^6}+\cdots\right) r_\theta^2 d\theta^2\,,\label{UVS4}
\end{gather}
and
\begin{gather}
	e^{2\phi} = {f^2_\i}\left(1+\frac{S_3}{r^3}
	+\frac{f_\i^\frac12 Q^2-18 S_3 (S_2 - S_3)}{36 r^6}+\cdots\right)\,.\label{UVS4D}
\end{gather}
In this near-boundary solution, $\{a_\i, c_\i, f_\i, S_1, S_2, S_3\}$ appear as independent integration constants, entering both the leading and sub-leading terms of the expansion.

By uplifting to 11 dimension the leading geometry would be ($r=\rho$)
\be \label{EUV4}
ds_{11}^2 = d\rho^2 + \rho^2 d\tilde\Omega_4^2 + f_\i^{-\frac{1}{6}} \left(a^2_\i r_4^2 dR_4^2
+ c^2_\i r_\theta^2 d\theta^2 + f_\i^\frac32 \ell_s^2 dx_{11}^2\right)+\cdots\,.
\ee
As $\rho\rightarrow +\infty$, the geometry above would be $\mathbb{R}^9\times S^1 \times S^1$, and corresponds to a flat M$_5$ brane, embedded in eleven-dimensional flat space.

\subsubsection*{Summary}
Table \ref{UVsum10} summarizes the possible asymptotic solutions that are boundaries, as the radial coordinate extends to infinity ($r \to \infty$). As in the shrinking case, the table dictates the allowed values of the slice curvature, $\k$, for each asymptotic family, and indicates whether the characteristic scale factors and the dilaton diverge or remain finite. The final columns enumerate the free parameters available at the asymptotic solutions,  and address the corresponding asymptotic expansions.

\begin{table}[ht]
	\centering
	\setlength{\tabcolsep}{2pt}
	\small
	\renewcommand{\arraystretch}{1.3}
	\begin{tabular}{|c|c|c|c|c|c|c|c|}
		\hline
		\textbf{$d=10$}
		& $\k$
		& \(\boldsymbol{ds_4^2}\)
		& \(\boldsymbol{S^4}\)
		& \(\boldsymbol{S^1}\)
		& \(\boldsymbol{e^{2\phi}}\)
		& Free parameters
		& Eq.
		\\ \hline\hline
		
		\multicolumn{8}{|c|}{\(\boldsymbol{r \to \infty}\) (asymptotic boundary)} \\ \hline
		
		AdS$_7^{UV}$
		& $\pm 1,0$
		& $\sim r^{18}$
		& $\sim r^2$
		& $\sim r^{18}$
		& $\sim r^{24}$
		& $a_\i, c_\i, S_1, S_2, S_3$
		& \eqref{huv2x}
		\\ \hline
		
		AdS$_{3,4}^{UV}$
		& $-1$
		& $\sim r^2$
		& $\sim r^2$
		& $\sim r^{18}$
		& $\sim r^{24}$
		& $ c_\i, S_1, S_2, S_3$
		& \eqref{UVS3}
		\\ \hline
		
		MF$^{UV}$
		&  $+1$
		& $\sim r^2$
		& $\sim r^2$
		& finite
		& finite
		& $c_\i, f_\i, S_1, S_2$
		& \eqref{UVS1}
		\\ \hline
		
		F$^{UV}$
		& 0
		& finite
		& $\sim r^2$
		& finite
		& finite
		& $a_\i, c_\i, f_\i, S_1, S_2, S_3$
		& \eqref{UVS4}
		\\ \hline
		
	\end{tabular}
	\caption{\footnotesize{Asymptotic behavior of the solutions in $d=10$.
			The second column gives the allowed values of curvature of the four-dimensional slices.
			The table summarizes the scaling of the four-dimensional metric, internal $S^4$, circle $S^1$, and dilaton. The final columns list the possible free parameters available at the boundary and address the corresponding equations.}}
	\label{UVsum10}
\end{table}

\vspace{-1cm}
\section{Complete regular solutions in $d=11$}\label{RG11}

In this section, we put together  the shrinking end-point asymptotics  with the boundary  asymptotic regimes in order to produce complete solutions.
 The central physical question is how these local limits are dynamically connected across the radial direction. We construct the global solutions that interpolate between these shrinking end-points and asymptotic boundaries. Because certain ten-dimensional configurations exhibit singular behavior that is geometrically resolved
 upon uplifting to M-theory, our global analysis and numerical integrations are performed in the $d=11$ interpretation.

Before mapping the global flows, we first list the local asymptotic data from the analysis of sections \ref{IRUVE} and \ref{UVBs}.
Table \ref{IRUVsumq} provides a comprehensive summary of the shrinking and asymptotic boundary limits respectively of the uplifted solutions in eleven dimensions.
Besides the scaling of the internal directions and the M-theory circle $x^{11}$, this table includes the behavior of the radial component $d\rho^{2}$ and specifies the resulting asymptotic geometry, highlighting whether the four-dimensional manifold approaches a space of positive, negative, or vanishing curvature.
\begin{table}[t]
	\centering
	\setlength{\tabcolsep}{2pt}
	\small
	\renewcommand{\arraystretch}{1.3}
	\begin{tabular}{|c|c|c|c|c|c|c|c|c|c|}
		\hline
		\textbf{$d=11$}
		& $\k$
		& \(\boldsymbol{ds_4^2}\)
		& \(\boldsymbol{S^4}\)
		& \(\boldsymbol{S^1}\)
		& \(\boldsymbol{x^{11}}\)
		& \(\boldsymbol{d\rho^2}\)
		& Asymptotic geometry
		& Eq.
		\\ \hline\hline
		
		\multicolumn{9}{|c|}{\(\boldsymbol{\rho \to 0}\) } \\ \hline
		
		W$^{IR}$
		& $\pm 1,0$
		& finite
		& finite
		& $\sim \rho^2$
		& finite
		& 1
		& $S^1\times B_2 \times M_4\times S^4$
		& \eqref{Hsol1}
		\\ \hline
		
		MD$_2^{IR}$
		& $\pm 1,0$
		& finite
		& finite
		&finite
		& $\sim \rho^2$
		& 1
		& $ B_2 \times S^1 \times M_4\times S^4$
		& \eqref{Hsol2}
		\\ \hline
		
		D$_5^{IR}$
		& $+1$
		& $\sim \rho^2$
		& finite
		& finite
		& finite
		& 1
		& $S^1 \times S^1 \times B_5\times S^4$
		& \eqref{Hsol3}
		\\ \hline
		
		AdS$_{3,4}^{IR}$
		& $-1$
		& finite
		& finite
		& $\sim \rho^2$
		& $\sim \rho^2$
		& $\sim \rho^{-2}$
		& $H_3\times AdS_4\times S^4$
		& \eqref{Hsol4}
		\\ \hline
		
		AdS$_7^{IR}$
		& 0
		& $\sim \rho^2$
		& finite
		& $\sim \rho^2$
		& $\sim \rho^2$
		& $\sim \rho^{-2}$
		& $AdS_7\times S^4$
		& \eqref{Hsol5}
		\\ \hline\hline
		
		\multicolumn{9}{|c|}{\(\boldsymbol{\rho \to \infty}\)\, } \\ \hline
		
		AdS$_7^{UV}$
		& $\pm 1,0$
		& $\sim \rho^2$
		& finite
		& $\sim \rho^2$
		& $\sim \rho^2$
		& $\sim \rho^{-2}$
		& $AdS_7 \times S^4$
		& \eqref{EUV2}
		\\ \hline
		
		AdS$_{3,4}^{UV}$
		& $-1$
		& finite
		& finite
		& $\sim \rho^2$
		& $\sim \rho^2$
		& $\sim \rho^{-2}$
		& $H_3 \times AdS_4 \times S^4 $
		& \eqref{EUV3}
		\\ \hline
		
		MF$^{UV}$
		& $+1$
		& $\sim \rho^2$
		& $\sim \rho^2$
		& finite
		& finite
		& 1
		& $S^1 \times S^1 \times \mathbb{R}^9$
		& \eqref{EUV1}
		\\ \hline
		
		F$^{UV}$
		& 0
		& finite
		& $\sim \rho^2$
		& finite
		& finite
		& 1
		& $S^1 \times S^1 \times \mathbb{R}^9$
		& \eqref{EUV4}
		\\ \hline	
	\end{tabular}
	\caption{\footnotesize{Shrinking and asymptotic behavior of the $d=11$ solutions.
			In the last column the asymptotic geometry is presented and $M_4$ indicates that the four dimensional manifold can have positive, negative or zero curvature. $B_2$ stands for the topology of a two-dimensional ball, which is also a disk. $B_5$ is the topology of the 5-dimensional ball. Notice that $x^{11}$ is a compact direction.}}
	\label{IRUVsumq}
\end{table}

To determine which of the shrinking and asymptotic branches are dynamically connected, we systematically scan the space of free parameters at shrinking end-points and integrate the equations of motion outward toward the asymptotic region. A comprehensive account of this numerical procedure, including the profiles of the scale factors, and evaluations of the Kretschmann scalar to diagnose singularities, is presented in Appendix \ref{flows}.

As indicated in the appendix, achieving a smooth transition to a specific asymptotic solution, requires precise tuning of certain parameters.
Deviating from these critical values, typically diverts the solution to alternate asymptotics (boundaries) or results in a singular collapse
 of the size of sub-manifolds before the asymptotics are  reached. Depending on the curvature parameter $\k$, the numerical computations map out three distinct classes:
\begin{itemize}
	\item \textbf{Positive curvature slices ($\k=1$):} Depicted in figures \ref{flow1} and \ref{flow2}, these solutions map geometries from asymptotically flat MF$^{UV}$ or AdS$_7^{UV}$ boundary down to W$^{IR}$, MD$_2^{IR}$ and D$_5^{IR}$ end-points. As detailed in appendices \ref{flowsWp} and \ref{flowsD5}, a critical value of the shrinking parameter cleanly separates the asymptotically flat MF$^{UV}$ asymptotic from the AdS$_7^{UV}$ upon fixing the other parameters.
	
	\begin{figure}[t]
		\centering
		\begin{subfigure}{0.48\textwidth}
			\centering
			\resizebox{\linewidth}{!}{%
				\begin{tikzpicture}[
					uvnode/.style={rectangle, rounded corners=3mm, draw=black!80, fill=blue!33, thick, minimum width=3cm, minimum height=1.5cm, align=center},
					irnode/.style={rectangle, rounded corners=3mm, draw=black!80, fill=red!33, thick, minimum width=3cm, minimum height=1.5cm, align=center},
					flow/.style={->, >=stealth, thick}
					]
					\node[uvnode] (UV) at (0,0) {MF$^{UV}(\kappa = 1)$};
					\node[irnode] (IR1) at (-3, -3) {W$^{IR}$, MD$_2^{IR}$};
					\node[irnode] (IR2) at (3, -3) {D$_5^{IR}$};
					\draw[flow] (UV) to[out=240, in=90] (IR1);
					\draw[flow] (UV) to[out=300, in=90] (IR2);
				\end{tikzpicture}
			}
			\caption{\footnotesize{}}\label{flow1}
		\end{subfigure}\hfill
		\begin{subfigure}{0.48\textwidth}
			\centering
			\resizebox{\linewidth}{!}{%
				\begin{tikzpicture}[
					uvnode/.style={rectangle, rounded corners=3mm, draw=black!80, fill=blue!33, thick, minimum width=3cm, minimum height=1.5cm, align=center},
					irnode/.style={rectangle, rounded corners=3mm, draw=black!80, fill=red!33, thick, minimum width=3cm, minimum height=1.5cm, align=center},
					flow/.style={->, >=stealth, thick}
					]
					\node[uvnode] (UV) at (0,0) {AdS$_7^{UV}$ \\ $(\kappa = 1)$};
					\node[irnode] (IR1) at (-3, -3) {W$^{IR}$, MD$_2^{IR}$};
					\node[irnode] (IR2) at (3, -3) {D$_5^{IR}$};
					\draw[flow] (UV) to[out=240, in=90] (IR1);
					\draw[flow] (UV) to[out=300, in=90] (IR2);
				\end{tikzpicture}
			}
			\caption{\footnotesize{}}\label{flow2}
		\end{subfigure}
		\caption{\footnotesize{Interpolating geometries for $\kappa=1$. (a): MF$^{UV} \rightarrow$ W$^{IR}$:\eqref{fwp1};\,\,\,\, MF$^{UV} \rightarrow$ D$_5^{IR}$:\eqref{fd51}. (b): AdS$_{7}^{UV} \rightarrow$ W$^{IR}$:\eqref{fwp2};\,\,\,\, AdS$_{7}^{UV}\rightarrow$ D$_5^{IR}$:\eqref{fd52}.}}
		\label{k1flows}
	\end{figure}
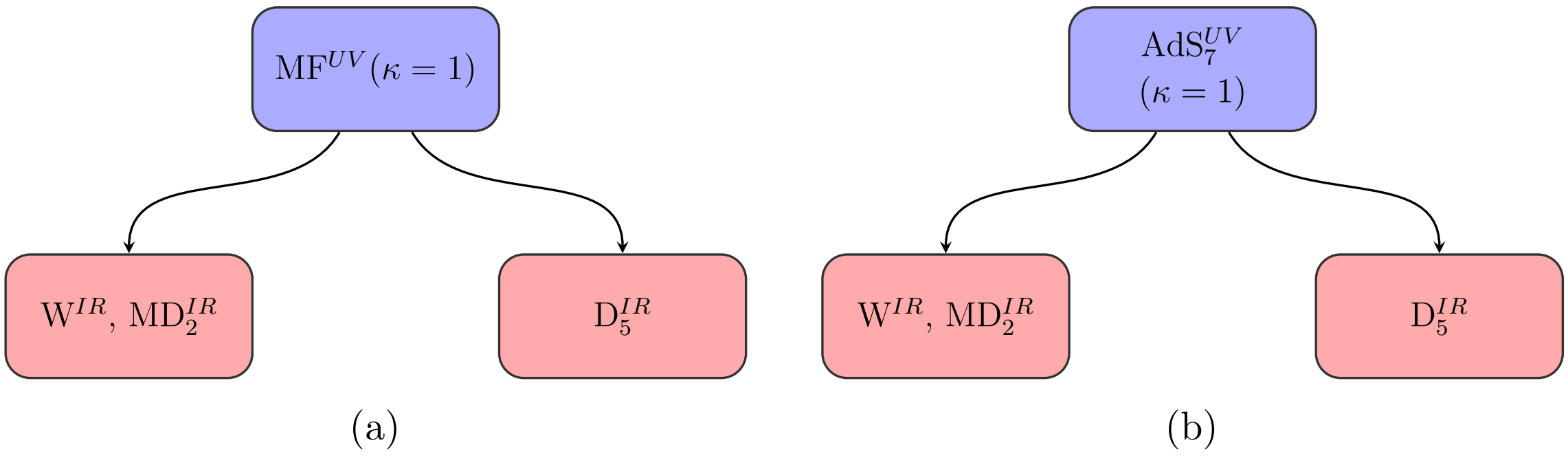
	
	\item \textbf{Negative curvature slices ($\k=-1$):} Illustrated in figures \ref{flow3} and \ref{flow4}, the analysis yields solutions that start from an AdS$_{3,4}^{UV}$ or an AdS$_7^{UV}$ boundary and smoothly cap off at W$^{IR}$, MD$_2^{IR}$ or AdS$_{3,4}^{IR}$ regions. Appendices \ref{flowsWn} and \ref{flows34} demonstrate that transitioning between these asymptotic limits relies heavily on tuning the initial structural constants (e.g., $a_0$) or tracking the expansion parameter $s_1$.

	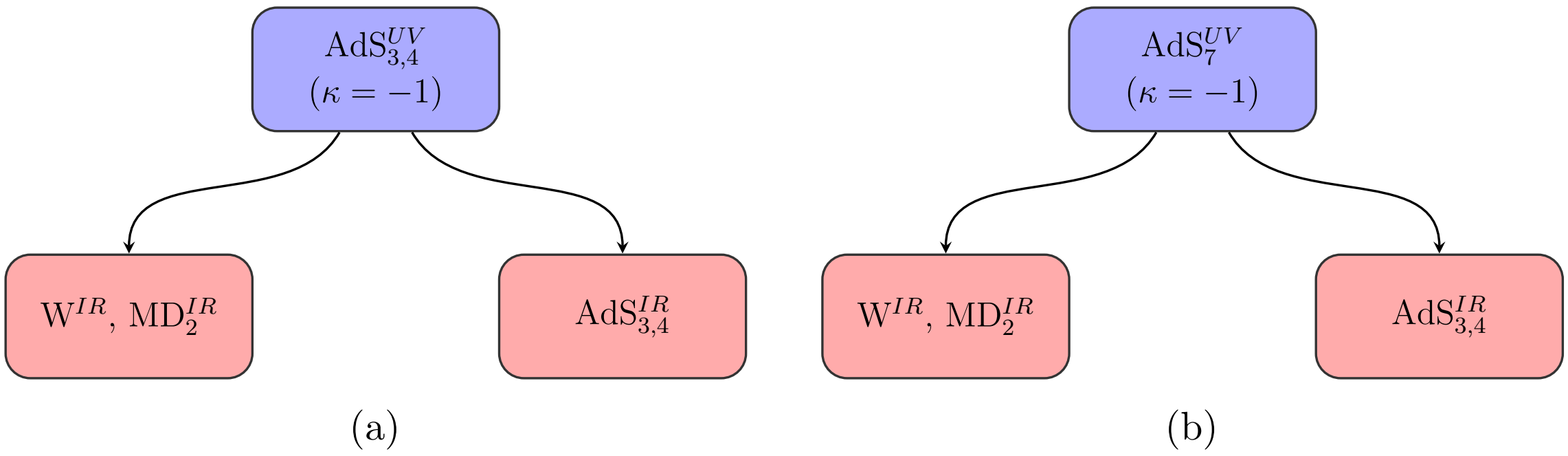
\begin{figure}[ht]
		\centering
		\begin{subfigure}{0.48\textwidth}
			\centering
			\resizebox{\linewidth}{!}{%
				\begin{tikzpicture}[
					uvnode/.style={rectangle, rounded corners=3mm, draw=black!80, fill=blue!33, thick, minimum width=3cm, minimum height=1.5cm, align=center},
					irnode/.style={rectangle, rounded corners=3mm, draw=black!80, fill=red!33, thick, minimum width=3cm, minimum height=1.5cm, align=center},
					flow/.style={->, >=stealth, thick}
					]
					\node[uvnode] (UV) at (0,0) {AdS$_{3,4}^{UV}$ \\ $(\kappa = -1)$};
					\node[irnode] (IR1) at (-3, -3) {W$^{IR}$, MD$_2^{IR}$};
					\node[irnode] (IR2) at (3, -3) {AdS$_{3,4}^{IR}$};
					\draw[flow] (UV) to[out=240, in=90] (IR1);
					\draw[flow] (UV) to[out=300, in=90] (IR2);
				\end{tikzpicture}
			}
			\caption{\footnotesize{}}\label{flow3}
		\end{subfigure}\hfill
		\begin{subfigure}{0.48\textwidth}
			\centering
			\resizebox{\linewidth}{!}{%
				\begin{tikzpicture}[
					uvnode/.style={rectangle, rounded corners=3mm, draw=black!80, fill=blue!33, thick, minimum width=3cm, minimum height=1.5cm, align=center},
					irnode/.style={rectangle, rounded corners=3mm, draw=black!80, fill=red!33, thick, minimum width=3cm, minimum height=1.5cm, align=center},
					flow/.style={->, >=stealth, thick}
					]
					\node[uvnode] (UV) at (0,0) {AdS$_7^{UV}$ \\ $(\kappa = -1)$};
					\node[irnode] (IR1) at (-3, -3) {W$^{IR}$, MD$_2^{IR}$};
					\node[irnode] (IR2) at (3, -3) {AdS$_{3,4}^{IR}$};
					\draw[flow] (UV) to[out=240, in=90] (IR1);
					\draw[flow] (UV) to[out=300, in=90] (IR2);
				\end{tikzpicture}
			}
			\caption{\footnotesize{}}\label{flow4}
		\end{subfigure}
		\caption{\footnotesize{Interpolating geometries for $\kappa=-1$. (a): AdS$_{3,4}^{UV}\to$  AdS$_{3,4}^{IR}$: \eqref{fad2}; \,\,\,\, AdS$_{3,4}^{UV}\to$  W$^{IR}$: \eqref{fwn2}. (b): AdS$_{7}^{UV} \rightarrow$ W$^{IR}$:\eqref{fwn2z};\,\,\,\, AdS$_{7}^{UV}\rightarrow$ AdS$_{3,4}^{IR}$:\eqref{fad1}.}}
		\label{km1flows}
	\end{figure}
	
	\item \textbf{Flat slices ($\k=0$):} Summarized in figures \ref{flow5} and \ref{flow6}, the flat asymptotic solution F$^{UV}$ and flat-sliced AdS$_7^{UV}$  are found to flow regularly into W$^{IR}$ or MD$_2^{IR}$ geometries and also the standard AdS$_7^{IR}$ asymptotic. As confirmed by the Kretschmann scalars in appendices \ref{flowsWp} and \ref{flows7}, exceeding critical parameter thresholds, inevitably drives these configurations toward singular geometries.

\begin{figure}[ht]
	\centering
	\begin{subfigure}{0.48\textwidth}
		\centering
		\resizebox{\linewidth}{!}{%
			\begin{tikzpicture}[
				uvnode/.style={rectangle, rounded corners=3mm, draw=black!80, fill=blue!33, thick, minimum width=3cm, minimum height=1.5cm, align=center},
				irnode/.style={rectangle, rounded corners=3mm, draw=black!80, fill=red!33, thick, minimum width=3cm, minimum height=1.5cm, align=center},
				flow/.style={->, >=stealth, thick}
				]
				\node[uvnode] (UV) at (0,0) {F$^{UV}$ \\ $(\kappa = 0)$};
				\node[irnode] (IR1) at (-3, -3) {W$^{IR}$, MD$_2^{IR}$};
				\node[irnode] (IR2) at (3, -3) {AdS$_7^{IR}$};
				\draw[flow] (UV) to[out=240, in=90] (IR1);
				\draw[flow] (UV) to[out=300, in=90] (IR2);
			\end{tikzpicture}
		}
		\caption{\footnotesize{}}\label{flow5}
	\end{subfigure}\hfill
	\begin{subfigure}{0.48\textwidth}
		\centering
		\resizebox{\linewidth}{!}{%
			\begin{tikzpicture}[
				uvnode/.style={rectangle, rounded corners=3mm, draw=black!80, fill=blue!33, thick, minimum width=3cm, minimum height=1.5cm, align=center},
				irnode/.style={rectangle, rounded corners=3mm, draw=black!80, fill=red!33, thick, minimum width=3cm, minimum height=1.5cm, align=center},
				flow/.style={->, >=stealth, thick}
				]
				\node[uvnode] (UV) at (0,0) {AdS$_7^{UV}$ \\ $(\kappa = 0)$};
				\node[irnode] (IR1) at (-3, -3) {W$^{IR}$, MD$_2^{IR}$};
				\node[irnode] (IR2) at (3, -3) {AdS$_7^{IR}$};
				\draw[flow] (UV) to[out=240, in=90] (IR1);
				\draw[flow] (UV) to[out=300, in=90] (IR2);
			\end{tikzpicture}
		}
		\caption{\footnotesize{}}\label{flow6}
	\end{subfigure}
	\caption{\footnotesize{Interpolating geometries for $\kappa=0$. (a):  $\k=0$.\,\, F$^{UV} \rightarrow$ W$^{IR}$:\eqref{ax1};\,\,\,\, F$^{UV}\rightarrow$ AdS$_{7}^{IR}$:\eqref{ax9}. (b): $\k=0$.\,\, AdS$_{7}^{UV} \rightarrow$ W$^{IR}$:\eqref{fwp2};\,\,\,\, AdS$_{7}^{UV}\rightarrow$ AdS$_{7}^{IR}$:\eqref{ax8}.}}
	\label{k0flows}
\end{figure}

\end{itemize}

\section{The view from seven dimensions} \label{7D}

It is well-known that the compactification of M-theory to 7 dimensions with flux on the internal $S^4$ is related to the M$_5$-brane solution and the celebrated AdS$_7$/CFT$_6$, \cite{Malda}.
Therefore, the seven dimensional point of view, is the closest to the holographic interpretation of the solutions.

In this section, we derive an effective seven-dimensional theory by dimensionally reducing eleven-dimensional supergravity on the internal manifold $S^4$. This is a sub-sector of the seven-dimensional gauge supergravity.  The bosonic action for the eleven-dimensional supergravity is given by
\be \label{st11}
S_{11}=\int d^{11} x \sqrt{-G}\Big(R^{(11)}-\frac{1}{2 \times 4!}F_{4}^2\Big)\,.
\ee
For simplicity, we set $f(r)=0$ in eleven-dimensional metric \eqref{ds11a}  and decompose this metric using the following reduction ansatz
\be
ds_{11}^2 = e^{-\frac{2}{5} B(r)} d\bar{s}_7^2
+ e^{2\phi_1(r)-\frac{1}{6}\phi(r)} \tilde r_4^2 d\tilde\Omega_4^2 \sp
B(r) = 4\phi_1(r) - \frac{1}{3}\phi(r)\,,
\label{red71}
\ee
where $d\bar{s}_7^2$ denotes the corresponding seven-dimensional metric.
Explicitly, in our original ansatz, this seven-dimensional line element takes the form
\be
d\bar{s}_7^2 = e^{\frac{2}{5} B(r)}\left(e^{-\frac{1}{6}\phi(r)} dr^2
+ e^{- \frac{1}{6}\phi(r) + 2h(r)} ds_4^2
+ e^{- \frac{1}{6}\phi(r) + 2\phi_2(r)} r_\theta^2 d\theta^2
+ e^{\frac{4}{3}\phi(r)}  \ell_s^2 dx_{11}^2 \right)\,.
\label{red72}
\ee
To express the metric in a more transparent holographic form, it is convenient to introduce a new radial coordinate $y$, defined via the differential relation
\be
dy = e^{\frac{1}{5} B(r) - \frac{1}{12}\phi(r)} dr\,,\label{red73}
\ee
which allows us to rewrite the seven-dimensional metric as
\begin{gather}
	d\bar{s}_7^2 \equiv dy^2 + e^{2A(y)} ds_6^2
	\nn \\
	= dy^2 + e^{\frac{8}{5} \phi_1(y)-\frac{3}{10} \phi(y)+2h(y)}\left( ds_4^2
	+ e^{2\phi_2(y)-2h(y)} r_\theta^2 d\theta^2
	+ e^{\frac{3}{2} \phi(y)-2h(y)} \ell_s^2 dx_{11}^2 \right)\,.
	\label{red74}
\end{gather}

By substituting the reduction ansatz \eqref{red71}--\eqref{red72} into the eleven-dimensional action \eqref{st11} and integrating over the internal $S^4$, we obtain the effective seven-dimensional Lagrangian density
\begin{gather}
	\mathcal{L}^{(7)}_{\text{red}} = \sqrt{-\bar{g}} \bigg(
	\bar{R}
	- \frac{36}{5} \Big(\partial\big( \phi_1 - \frac{1}{12}\phi \big)\Big)^2
	+ \frac{12}{\tilde r_4^2} e^{-\frac{18}{5}(\phi_1 - \frac{1}{12}\phi)}
	- \frac{1}{2} \frac{Q^2}{\tilde r_4^8} \, e^{-\frac{48}{5}(\phi_1 - \frac{1}{12}\phi)}
	\bigg)\,,
	\label{red75}
\end{gather}
where $\bar{R}$ is the Ricci scalar associated with the seven-dimensional metric $d\bar{s}_7^2$.
At this stage, the kinetic term for the scalar field, which parameterizes the volume of the internal $S^4$, is not canonically normalized. To bring it into canonical form, we introduce a redefined scalar field $\o_1$ via the linear transformation
\be
\phi_1 - \frac{1}{12}\phi = \frac{\sqrt{10}}{12} {\o _1} \,,
\label{red76}
\ee
In terms of this new field, the Lagrangian assumes the canonical Einstein-scalar form
\be
\mathcal{L}^{(7)}_{\text{red}}
= \sqrt{-\bar{g}} \left(
\bar{R}
- \frac{1}{2} (\partial \o_1)^2
- V(\o_1)
\right)\,,
\label{red77}
\ee
where the corresponding scalar potential is given by
\be
V(\o_1)
= -\frac{12}{\tilde r_4^2} \, e^{- \frac{3}{\sqrt{10}} {\o_1} }
+ \frac{Q^2}{2\tilde r_4^8} \, e^{-\frac{8}{\sqrt{10}} {\o_1}}
\,.
\label{red78}
\ee
The extrema of the effective scalar potential \eqref{red78} can be found by requiring
\be
\frac{dV}{d\o_1}  = 0 \rightarrow \o_{1}^* =\sqrt{\frac25} \ln  \frac{Q^2}{9\tilde r_4^6} \,.
\label{red79}
\ee
To determine the nature of this critical point, we evaluate the second derivative of the potential at the extremum
\be\label{vz}
\left. \frac{d^2V}{d\o_1^2} \right|_{\o_{1}^*}= 18\left( \frac{Q^2}{9\tilde r_4^\frac83}\right)^{-\frac35} =\frac{18}{\tilde r_4^2}  e^{- \frac{3}{\sqrt{10}} {\o_{1}^*} } > 0\,,
\ee
The positive sign indicates that this extremum is a global minimum, corresponding to a stable $\text{AdS}_7$ vacuum. Expanding the potential around this minimum to quadratic order, and comparing it with the standard parameterization for a $(d+1)$-dimensional space-time (with $d=6$ in our case),
\be\label{vm}
V= -\frac{d(d-1)}{\ell^2}-\frac12 m^2 \o_1^2+\cdots\,,
\ee
we can identify the AdS radius $\ell$ and the scalar mass squared $m^2$ as
\be\label{lm2}
\ell = 2 \tilde r_4 e^{\frac{3}{2 \sqrt{10}} \o_{1}^*}
= 2 \left(\frac{Q^3}{27 \tilde r_4^4}\right)^\frac15
\sp m^2=-\frac{72}{\ell^2}\,.
\ee
Using the standard AdS/CFT dictionary, the conformal dimensions $\Delta_{\pm}$ of the dual boundary operators are determined by the relation
\be\label{Dpm}
\Delta_{\pm} = \frac{d}{2}\pm \sqrt{\frac{d^2}{4}-m^2\ell^2} \,\,\rightarrow\,\, \Delta_+ = 12 \sp \Delta_- = -6\,.
\ee
Therefore this scalar corresponds to an irrelevant operator of the six-dimensional CFT, which is known to drive a flow from the asymptotically flat boundary to AdS$_7$ throat.
Furthermore, by substituting the vacuum expectation value \eqref{red79} back into \eqref{red78}, we can explicitly evaluate the depth of the potential at this minimum
\be
V_{\text{min}} \equiv V(\o_{1}^*) = -\frac{15}{2} \left( \frac{Q^2}{9\tilde r_4^\frac83} \right)^{-\frac{3}{5}}\,.\label{vmin}
\ee
Additionally, the potential vanishes at two specific values of the scalar field
\be\label{Vz}
V = 0 \quad \rightarrow \quad \o_1 = \sqrt{\frac25}\log\frac{Q^2}{24\tilde r_4^6} \sp \o_1 = +\infty\,.
\ee
\begin{figure}[t]
	\centering
	\includegraphics[width=0.7\textwidth]{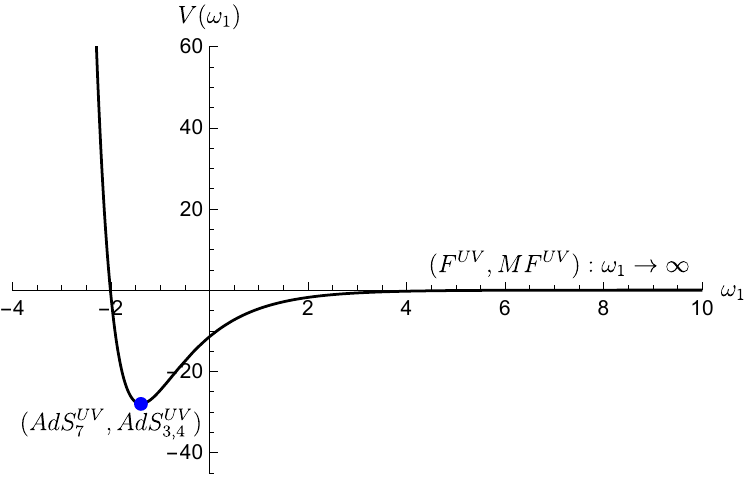}
	\caption{\footnotesize{The effective seven-dimensional scalar potential \eqref{red78} evaluated at a fixed $Q$ and $\tilde r_4$. Four distinct regular UV solutions are highlighted in this plot: two correspond to the stable vacuum at the minimum of the potential, whereas the other two emerge in the asymptotic regime where $\o_1 \to +\infty$.}}\label{pot7}
\end{figure}
For a fixed value of charge this potential is illustrated in figure \ref{pot7}.

\subsection{7D Equations of motion} \label{eom7d}

To derive the equations of motion for the seven-dimensional effective theory, we start from the action corresponding to the Lagrangian density \eqref{red77},
\be \label{S7}
S_7 = M_p^5\,\int d^7x \sqrt{-\bar{g}} \left( \bar{R} - \frac{1}{2} (\partial \o_1)^2 - V(\o_1) \right) \,,
\ee
with the scalar potential given by \eqref{red78}.
We assume that all fields depend only on the radial coordinate $y$, and adopt the 7D metric ansatz,
\be \label{ansatz7D}
d\bar{s}_7^2 = dy^2 + e^{2A(y)} ds_4^2 + e^{2p(y)} r_\theta^2 d\theta^2 + e^{2q(y)} \ell_s^2 dx_{11}^2\,,
\ee
where $ds_4^2$ is the line element defined in \eqref{1}. Comparing \eqref{ansatz7D} to \eqref{red74}, the metric functions are identified as
\be
A(y) = \frac{4}{5}\phi_1 - \frac{3}{20}\phi + h \sp
p(y) = \frac{4}{5}\phi_1 - \frac{3}{20}\phi + \phi_2 \sp
q(y) = {\frac{4}{5}\phi_1 + \frac{3}{5}\phi}\,.\label{defApq}
\ee
We now introduce the following function
\be\label{defY}
Y(y) \equiv 4A(y) + p(y) + q(y)\,.
\ee
The variation of the action \eqref{S7} with respect to the scalar field yields
\be \label{eqsc7}
\o_1'' + Y' \o_1' = \frac{\partial V}{\partial \o_1} = \frac{36}{\sqrt{10}\tilde r_4^2} e^{- \frac{3}{\sqrt{10}} \o_1} - \frac{4 Q^2}{\sqrt{10}\tilde r_4^8} e^{-\frac{8}{\sqrt{10}} \o_1} \,,
\ee
where primes denote derivatives with respect to $y$.
Next, we derive the Einstein equations which are given by
\begin{gather}
	\left( e^{Y} A' \right)' = e^{Y} \left( \frac{3\kappa}{r_4^2} e^{-2A} - \frac{1}{5} V(\o_1) \right) \,, \label{eqA}\\
	\left( e^{Y} p' \right)' = - \frac{1}{5} e^{Y} V(\o_1) \,, \label{eqp}\\
	\left( e^{Y} q' \right)' = - \frac{1}{5} e^{Y} V(\o_1) \,. \label{eqq}
\end{gather}
The $yy$-component of the Einstein equations gives the Hamiltonian constraint
\be \label{eqyy}
-Y'' - \left( 4A'^2 + p'^2 + q'^2 \right) = \frac{1}{2}\o_1'^2 + \frac{1}{5} V(\o_1)\,.
\ee
While \eqref{eqyy} is a valid second-order equation, it is standard to combine it with the trace of the transverse equations to obtain the first-order constraint. Using \eqref{eqA}--\eqref{eqq}, we find
the first-order constraint as
\begin{gather}
	Y'^2 - \left( 4A'^2 + p'^2 + q'^2 \right) - \frac{12\kappa}{r_4^2} e^{-2A} = \frac{1}{2}\o_1'^2 - V(\o_1) \rightarrow \nn \\
	12A'^2 + 8A'p' + 8A'q' + 2p'q' - \frac{12\kappa}{r_4^2} e^{-2A} = \frac{1}{2}\o_1'^2 + \frac{12}{\tilde r_4^2} \, e^{- \frac{3}{\sqrt{10}} {\o_1} } - \frac{Q^2}{2\tilde r_4^8} \, e^{-\frac{8}{\sqrt{10}} {\o_1}} \,.  \label{const7}
\end{gather}
The set of equations \eqref{eqsc7}, \eqref{eqA}--\eqref{eqq}, along with the constraint \eqref{const7}, completely governs the dynamics of the 7D effective theory. These equations can also be found directly from the 10 dimensional equations of motion \eqref{steq1}--\eqref{steq5}.
The Ricci and Kretschmann tensors are given in \eqref{R7} and \eqref{K7}.

Based on the structure of the effective potential \eqref{red78}, there are three distinct dynamical scenarios for the scalar field. First, the field can smoothly run from infinity down to the global minimum; this trajectory has a clear physical interpretation. It corresponds to the flow from the asymptotically flat boundary to the AdS$_7$ region.

 Second, if the field evolves in the opposite direction, it induces the shrinking of the fluxed internal $S^4$, which inevitably drives the geometry into a naked singularity. A third possibility is that the field leaves the minimum via a vacuum expectation value flow, \cite{exotic}. It is known that such regular flows do not generically exist, but in only in very special potentials.
  Our eleven-dimensional analysis confirms, that such vev flows, are generically singular as well in the present case.
 To avoid singular  geometries and focus on holographically interpretable flows , in the subsequent analysis, we shall restrict the scalar field to its stable vacuum value, setting $\o_1 = \o_1^*$.

\subsection{7D exact solutions}
Once the scalar is fixed a minimum, the action in (\ref{S7}) contains the Einstein term and a negative cosmological constant. The remaining equations, therefore demand that the solutions are seven-dimensional constant negative curvature manifolds.

The detailed computations and derivations of the exact solutions to the equations of motion \eqref{eqsc7}--\eqref{eqyy} are provided in appendices \ref{Ans} and \ref{7Duvir}. Here, we present a brief review of these main results, which encompass a rich spectrum of analytical backgrounds and black hole geometries.

As shown in appendix \ref{Ans}, imposing a constant scalar field $\o_1 = \phi_0$ and internal isotropy $q(y) = p(y)$ yields analytical vacuum solutions. For a fully isotropic warp factor $A(y) = p(y)$, the metric reduces to an exact AdS$_7$ geometry with different possible slicings ($\kappa=0,\pm 1$), which is given by combining \eqref{Ans8} and \eqref{Ans9}
\be
ds_7^2 = dy^2 + e^{2A(y)}\left(ds_4^2 +r_\theta^2 d\theta^2 +  \ell_s^2 dx_{11}^2\right)\,.
\ee
Relaxing full isotropy by fixing an unwarped 4D space-time ($A(y) = \text{const}$) mandates a hyperbolic spatial slice ($\kappa = -1$). This leads to the exact $H_3 \times AdS_4$ space-time derived in \eqref{Ans13}
\be
ds_7^2 = dy^2 +e^{\pm 2\frac{y-y_0}{\ell}}\left(r_\theta^2 d\theta^2 + \ell_s^2 d x_{11}^2 \right)+  \frac{3\ell^2}{2} dH_4^2\,.
\ee
To find black hole configurations, appendix \ref{7Duvir} introduces a generalized ansatz \eqref{gan} utilizing a new radial coordinate $r$ via a lapse function $dy = e^{Z(r)} dr$. Once the solutions are constructed in the $r$-coordinate, they are analytically inverted back to the proper holographic distance $y$, allowing for a direct comparison with our original 7D framework \eqref{ansatz7D}.

For a constant scalar field (as detailed in appendix \ref{BHs}), the system admits two prominent black hole backgrounds. For spatially flat 4D slices ($\kappa=0$), we obtain a Schwarzschild-AdS$_7$ black-brane. As derived in \eqref{mB1}, the metric in terms of the proper distance $y$ reads
\be
ds_7^2 = dy^2 + r_h^2 \frac{\sinh^2\left(\frac{3y}{\ell}\right)}{\cosh^{\frac{4}{3}}\left(\frac{3y}{\ell}\right)} \frac{r_\theta^2}{p_0^2} d\theta^2 + r_h^2 \cosh^{\frac{2}{3}}\left(\frac{3y}{\ell}\right) \left[ \frac{r_4^2}{a_0^2} dR_4^2 + \frac{\ell_s^2}{q_0^2} dx_{11}^2 \right]\,.
\ee
This geometry smoothly interpolates between a locally AdS$_7$ boundary in the UV ($y \to \infty$) and a flat Rindler origin at the horizon ($y \to 0$). Alternatively, choosing hyperbolic slices ($\kappa=-1$) yields the EBTZ$\times AdS_4$ black hole geometry explicitly given in \eqref{BTZy}
\be
ds_7^2 = dy^2 + \ell^2 \sinh^2\left(\frac{y}{\ell}\right) d\theta^2 + \frac{r_h^2 \ell_s^2}{q_0^2} \cosh^2\left(\frac{y}{\ell}\right) dx_{11}^2 + \frac{3\ell^2}{2} dH_4^2\,.
\ee

Finally, allowing the scalar field to vary dynamically ($\kappa=0$) reproduces the dimensional reduction of the 11-dimensional Witten solution \cite{Witten-1}. By taking the holographic decoupling limit and converting the radial coordinate back to the physical proper distance $y$ (via \eqref{7DWDL}), we can clearly trace the corresponding RG flow. In the far UV ($y \to \infty$), thermal effects vanish, leaving the pure Poincaré AdS$_7$ background given in \eqref{7DWUV}
\be
ds_{UV}^2 = dy^2 + e^{\frac{2(y-y_0)}{\ell}} \Big[ r_4^2 dR_4^2+ r_{\theta}^2 d\theta^2   +  \ell_s^2 dx_{11}^2 \Big]\,.
\ee
Conversely, diving into the deep IR near the non-extremal horizon ($y \to 0$), the spatial cycles stabilize and the geometry terminates in a regular two-dimensional disk, as shown in \eqref{7DWIR}
\be
ds_{IR}^2 = dy^2 + y^2 d\theta^2 +\frac{4\tilde r_4^{-\frac85}}{9 r_\theta^2}  \left(\frac{Q^2}{9}\right)^\frac35  \Big[ r_4^2 dR_4^2 + \ell_s^2 dx_{11}^2 \Big]\,.
\ee
This setup inherently captures the full gravitational dual of the confinement/thermal phase transition.

\subsection{7D asymptotic expansions}
\label{7Ex}

In appendices \ref{7DIR} and \ref{7DUV}, we systematically derived the local asymptotic expansions of the seven-dimensional background fields near the various end-points and asymptotic geometries.
The results reveal a rich phase structure characterized by fundamentally different geometric behaviors.

Near the shrinking end-points, the background can smoothly cap off at a finite proper distance ($y \to 0$). In these gapped backgrounds (W$^{IR}$, MD$_2^{IR}$, and D$_5^{IR}$), a specific internal cycle shrinks to zero size, while the scalar field and scalar potential stabilize at finite values ($\phi_{ir}$ and $V_{ir}$), see equations \eqref{Exp71f}--\eqref{Exp71V} and \eqref{Exp73f}-\eqref{Exp73V}. Alternatively, the IR geometry can flow to an infinite proper distance ($y \to -\infty$), evolving into an exact Anti-de Sitter conformal fixed point (AdS$_{3,4}^{IR}$ and AdS$_7^{IR}$), see equations \eqref{Exp74f}--\eqref{Exp74V} and \eqref{Exp75f}--\eqref{Exp75V}. In these cases, the potential is minimized at its global extremum $V_{min}$.

Conversely, the asymptotic completions at large proper distance ($y \to \infty$) exhibit two distinct classes of behaviors. The fields either asymptotically approach exact conformal boundaries (AdS$_7^{UV}$ and AdS$_{3,4}^{UV}$) driven by a stable potential and finite dilaton (see equations \eqref{Exp77f}--\eqref{Exp77g} and \eqref{Exp76f}--\eqref{Exp76g}), or they demonstrate non-conformal power-law scaling geometries (MF$^{UV}$ and F$^{UV}$) . In these non-conformal limits, the scalar field diverges logarithmically ($\o_1 \sim \ln y$) and the scalar potential vanishes asymptotically ($V(y) \sim y^{-2}$), see equations \eqref{Exp76a}--\eqref{Exp76c} for MF$^{UV}$ and \eqref{Exp77a}--\eqref{Exp77c}  for F$^{UV}$ asymptotics.

We summarize the leading-order asymptotic behaviors of the 7D metric components, the scalar field $\o_1(y)$, and the scalar potential $V(y)$ for all solutions in table \ref{IRUVsum7D}. As demonstrated in the table, the proper radial distance $y$ places the end-points and asymptotic solutions at different coordinate locations depending on the specific geometry, which stands in contrast to the single radial coordinate $\rho$ used in the 11D uplift.

\begin{table}[t]
	\centering
	\setlength{\tabcolsep}{2pt}
	\small
	\renewcommand{\arraystretch}{1.3}
	\begin{tabular}{|c|c|c|c|c|c|c|c|c|c|}
		\hline
		$d=7$
		& Location
		& $\k$
		& \(\boldsymbol{ds_4^2}\)
		& \(\boldsymbol{d\theta^2}\)
		& \(\boldsymbol{dx_{11}^2}\)
		& \(\boldsymbol{\o_1}\)
		& \(\boldsymbol{V}\)
		& free parameters
		& Eq.
		\\ \hline\hline
		
		\multicolumn{10}{|c|}{\textbf{end-point expansions}} \\ \hline
		
		W$^{IR}$
		& $y \to 0$
		& $\pm 1,0$
		& finite
		& $\sim y^2$
		& finite
		& finite
		& $V_{ir}$
		& $w_1, w_3, \phi_{ir}$
		& \eqref{Exp71g}
		\\ \hline
		
		MD$_2^{IR}$
		& $y \to 0$
		& $\pm 1,0$
		& finite
		& finite
		& $\sim y^2$
		& finite
		& $V_{ir}$
		& $w_2, w_3, \phi_{ir}$
		& \eqref{Exp71g}
		\\ \hline
		
		D$_5^{IR}$
		& $y \to 0$
		& $+1$
		& $\sim y^2$
		& finite
		& finite
		& finite
		& $V_{ir}$
		& $w_2, w_3, \phi_{ir}$
		& \eqref{Exp73g}
		\\ \hline
		
		AdS$_{3,4}^{IR}$
		& $y \to -\infty$
		& $-1$
		& finite
		& $\sim e^{\frac{2y}{\ell}}$
		& $\sim e^{\frac{2y}{\ell}}$
		& finite
		& $V_{min}$
		& $w_2, w_3, S_1, S_2$
		& \eqref{Exp74g}
		\\ \hline
		
		AdS$_7^{IR}$
		& $y \to -\infty$
		& 0
		& $\sim e^{\frac{2y}{\ell}}$
		& $\sim e^{\frac{2y}{\ell}}$
		& $\sim e^{\frac{2y}{\ell}}$
		& finite
		& $V_{min}$
		& $w_1, w_2, w_3, S_1$
		& \eqref{Exp75g}
		\\ \hline\hline
		
		\multicolumn{10}{|c|}{\textbf{asymptotic expansions}} \\ \hline
		
		AdS$_7^{UV}$
		& $y \to \infty$
		& $\pm 1,0$
		& $\sim e^{\frac{2y}{\ell}}$
		& $\sim e^{\frac{2y}{\ell}}$
		& $\sim e^{\frac{2y}{\ell}}$
		& finite
		& $V_{min}$
		& $u_1, u_2, u_3, C_1, C_2, C_3$
		& \eqref{Exp77g}
		\\ \hline
		
		AdS$_{3,4}^{UV}$
		& $y \to \infty$
		& $-1$
		& finite
		& $\sim e^{\frac{2y}{\ell}}$
		& $\sim e^{\frac{2y}{\ell}}$
		& finite
		& $V_{min}$
		& $u_2, u_3, C_1, C_2, C_3$
		& \eqref{Exp76g}
		\\ \hline
		
		MF$^{UV}$
		& $y \to \infty$
		& $+1$
		& $\sim y^2$
		& $\sim y^{8/9}$
		& $\sim y^{8/9}$
		& $\sim \ln y$
		& $\sim y^{-2}$
		& $u_2, u_3$
		& \eqref{Exp76b}
		\\ \hline
		
		F$^{UV}$
		& $y \to \infty$
		& 0
		& $\sim y^{8/9}$
		& $\sim y^{8/9}$
		& $\sim y^{8/9}$
		& $\sim \ln y$
		& $\sim y^{-2}$
		& $u_1, u_2, u_3$
		& \eqref{Exp77b}
		\\ \hline	
	\end{tabular}
	\caption{\footnotesize{Summary of the asymptotic infrared and ultraviolet behaviors of the local 7D solutions parameterized by proper distance $y$. The table highlights the divergent and finite metric elements alongside the scalar field $\o_1$ and the corresponding scale of the potential $V(y)$.}}
	\label{IRUVsum7D}
\end{table}
In table \ref{IRUVsum7D}, the free parameters and integration constants characterizing the asymptotic solutions are classified as follows:

\begin{itemize}
	\item \textbf{end-point (IR) parameters:} The constants $w_1$, $w_2$, and $w_3$ determine the characteristic scales (radii) of the metric components $ds_4^2$, $d\theta^2$, and $dx_{11}^2$ in the end-points, respectively. The parameter $\phi_{ir}$ defines the finite, constant value of the scalar field $\o_1$ at the origin for geometries that smoothly cap off. Furthermore, $S_1$ and $S_2$ appear as coefficients in the sub-leading exponential terms of the metric and scalar field expansions near the exact AdS fixed points; holographically, they correspond to perturbations driven by irrelevant operators that trigger the RG flow away from the IR vacuum.
	
	\item \textbf{asymptotic (UV) parameters:} The constants $u_1$, $u_2$, and $u_3$ dictate the asymptotic radii of $ds_4^2$, $d\theta^2$, and $dx_{11}^2$ at the large $y$. The parameters $C_1$ and $C_2$ emerge in the sub-leading terms of the metric expansions and are holographically identified with the normalizable modes, which map to the vacuum expectation values of the boundary stress-energy tensor. Similarly, $C_3$ parameterizes the sub-leading fall-off of the scalar field and corresponds to the vev of the dual scalar operator.
\end{itemize}

\section{The 7-dimensional free energy of solutions and boundary energy-momentum tensor}\label{7DFE}

In this section, we compute the on-shell action and the corresponding free energy for regular solutions of the effective seven-dimensional theory.
We focus on solutions that asymptote to conformal boundaries. On the end-point side, however, the solutions may be either asymptotically flat or asymptotically curved (AdS$_{3,4}^{IR}$, AdS$_7^{IR}$), depending on the types of interpolating solutions we identified in section \ref{RG11}, see figures \ref{flow2}, \ref{flow3}, \ref{flow4} and \ref{flow6}.

We begin with the 7D action in the presence of Gibbons-Hawking-York boundary action,
\begin{equation}
	S_7 = M_p^5\,\int d^7x \sqrt{-\bar{g}} \left( \bar{R} - \frac{1}{2} (\partial \o_1)^2 - V(\o_1) \right) + S_{\text{GHY}} \,.
	\label{S7GH}
\end{equation}

To evaluate the on-shell action analytically, we first find an expression for the on-shell Ricci scalar $\bar{R}$. By utilizing the Einstein equation the Ricci scalar for our metric ansatz can be shown to simplify exactly to
\begin{equation}\label{Rbar7}
	\bar{R} = \frac{1}{2} \o_1'^2 + \frac{7}{5} V(\o_1) \,.
\end{equation}
Substituting this back into the action \eqref{S7GH}, we observe that the kinetic term for the scalar field precisely cancels out, leaving the bulk on-shell action proportional to the potential
\begin{equation}
	S_{\text{on-shell}} =M_p^5\,r_\theta \ell_s r_4^4 V_6  \int_{y_{\text{IR}}}^{y_{\text{UV}}} dy \,  \frac{2}{5} e^{Y(y)}V(\o_1) + S_{\text{GHY}} \,,
	\label{Son1}
\end{equation}
where  $Y(y)$ is defined in \eqref{defY} is the volume function.
Depending on the geometry of the maximally symmetric four-dimensional space (governed by the curvature parameter $\k$), the coordinate volume of the transverse slices, $V_6$, takes different forms
\be \label{V61}
V_6\equiv \int_{0}^{2\pi}d\theta\int_0^{2\pi} dx^{11}\; V_4=(2\pi)^2\; V_4\,,
\ee
while $V_4$ is the dimensionless volume of the four-dimensional manifold that becomes in the three cases
\be \label{V62}
V_4\equiv  \left\{ \begin{array}{lll}
\displaystyle \int  d\Omega_4^2=\frac{8\pi^2}{3},&\phantom{aa} &\kappa=+1\,,\\[5mm]
\displaystyle \int d^4x\,,&\phantom{aa}&\kappa=0\,,\\ [5mm]
\displaystyle \; \int dH_4^2\equiv \int_0^{\infty}\frac{d\xi}{\xi^4}d^3x ,&\phantom{aa}&\kappa=-1\,.
\end{array}\right.
\ee

Next, we express the scalar potential $V(\o_1)$ entirely in terms of the metric scale factors by combining the Einstein equations. Taking the trace over the transverse equations, $4 \times \eqref{eqA} + \eqref{eqp} + \eqref{eqq}$, yields
\begin{equation}
	\left( e^Y Y' \right)' = e^Y \left( \frac{12\kappa}{r_4^2} e^{-2A} - \frac{6}{5} V(\o_1) \right) \,.\label{Vf}
\end{equation}
Inserting the potential from \eqref{Vf} into \eqref{Son1}, the on-shell action becomes a sum of a bulk integral over the curvature and a total derivative boundary term
\begin{equation}
	S_{\text{on-shell}} = \frac{1}{3} M_p^5\, r_\theta \ell_s r_4^4 V_6 \left( \int_{y_{\text{IR}}}^{y_{\text{UV}}} dy \, e^Y \left(  \frac{12\kappa}{r_4^2} e^{-2A} \right) - \left[ e^Y Y' \right]_{y_{\text{IR}}}^{y_{\text{UV}}}\right) + S_{\text{GHY}} \,. \label{Son2}
\end{equation}

The Gibbons-Hawking-York (GHY) term at the UV boundary, is given by the trace of the extrinsic curvature $K = Y'$
\begin{equation}
	S_{\text{GHY}} = 2 M_p^5\,\int d^6x \sqrt{-\gamma} \, K = 2 M_p^5\, r_\theta \ell_s r_4^4 V_6 \left[ e^Y Y' \right]^{y_{\text{UV}}} \,. \label{GHY1}
\end{equation}
We add $S_{\text{GHY}}$ to the bulk action to obtain
\begin{equation}
	S_{\text{on-shell}} = M_p^5\,r_\theta \ell_s r_4^4 V_6 \left( \frac{1}{3} \int_{y_{\text{IR}}}^{y_{\text{UV}}} dy \, e^{Y-2A} \left( \frac{12\kappa}{r_4^2}\right) + \frac{5}{3} \left[ e^Y Y' \right]^{y_{\text{UV}}}-\frac13 \left[e^Y Y'\right]_{y_{\text{IR}}} \right) \,.
	\label{Son3}
\end{equation}

To evaluate the remaining curvature integral analytically, we introduce an auxiliary potential function $U(y)$ governed by the following first-order differential equation
\begin{equation}
	\left( 2A' + p' + q' \right) U + U' = -1 \,.
	\label{Ueq}
\end{equation}
Notice that the coefficient of $U$ is identically $Y' - 2A'$.
This allows us to evaluate the integral in \eqref{Son3} directly as a pure boundary term
\begin{equation}\label{inty}
	\int_{y_{\text{IR}}}^{y_{\text{UV}}} dy \, e^{Y-2A} \left( \frac{12\kappa}{r_4^2}\right) = - \left[  \frac{12\kappa}{r_4^2} e^{Y-2A} U \right]_{y_{\text{IR}}}^{y_{\text{UV}}} \,.
\end{equation}

The free energy of the theory is defined as $F = -S_{\text{on-shell}}$. Substituting our evaluated integral into \eqref{Son3}, we obtain the exact unregularized free energy expressed purely in terms of the boundary values of the metric and the potential $U$
\begin{equation}
	F = M_p^5\, r_\theta \ell_s r_4^4 V_6 \left( \frac{4\kappa}{r_4^2} e^{Y-2A} U\Big|_{y_{\text{IR}}}^{y_{\text{UV}}}  - \frac{5}{3}  e^Y Y' \Big|^{y_{\text{UV}}}+\frac13 e^Y Y'\Big|_{y_{\text{IR}}} \right) \,.
	\label{FE1}
\end{equation}

For a generalization of the discussion above to geometries with any number of maximally symmetric sub-geometries see appendix \ref{onshG}.

\subsection{IR and UV contributions to free energy}\label{UVFE}

As discussed above, the total unregularized free energy \eqref{FE1} is determined entirely by boundary terms. This expression naturally splits into distinct contributions evaluated at the IR end-points and UV boundaries,
\begin{equation}\label{Fsumn}
	F = F_{\text{IR}} + F_{\text{UV}} \,.
\end{equation}
In this section, we present the story of the IR part by analyzing $F_{\text{IR}}$ across various possible IR geometry end-points. Following this, we  proceed to evaluate the UV part, $F_{\text{UV}}$, at the asymptotic AdS$_7^{\text{UV}}$ boundary, where we employ holographic renormalization to systematically cancel divergences and obtain the physical free energy.

\subsubsection{IR contribution to the free energy}

As established in \eqref{Fsumn}, the total free energy contains a contribution evaluated at the lower boundary $y = y_{\text{IR}}$, which by equation \eqref{FE1} takes the exact form
\begin{equation}
	F_{\text{IR}} = M_p^5\, r_\theta \ell_s r_4^4 V_6 \left( - \frac{4\kappa}{r_4^2} e^{Y-2A} U - \frac{1}{3} e^Y Y' \right)_{y = y_{\text{IR}}} \,.\label{FIR1N}
\end{equation}
The precise value of $F_{\text{IR}}$ depends on the choice of IR boundary conditions and the local behavior of the metric and auxiliary function $U(y)$. A comprehensive analysis of these boundary limits is performed in Appendix \ref{IRFE}. Here, we briefly summarize the main results for the distinct classes of IR geometries:

\begin{itemize}
	\item \textbf{AdS$_{3,4}^{IR}$ and AdS$_7^{IR}$:} The IR coordinate extends to $y \to -\infty$. Because the geometric factors and $U(y)$ decay exponentially in the deep IR, all relevant boundary terms vanish. Thus, $F_{\text{IR}} = 0$ automatically.
	
	\item \textbf{D$_5^{IR}$:} Evaluated at the origin $y \to 0$, the boundary terms yield a finite contribution strictly proportional to an integration constant, $u_{ir}$, coming from $U(y)$. By simply imposing the regular boundary condition $u_{ir} = 0$, we find $F_{\text{IR}} = 0$.
	
	\item \textbf{W$^{IR}$ and MD$_2^{IR}$:} For these end-points at $y \to 0$, choosing $u_{ir} = 0$ leaves a residual, finite non-zero contribution to the free energy. For example, in the W$^{IR}$ case, this evaluates to
	\be \label{Fir0N}
	F^{W}_{\text{IR}} =  - \frac13 M_p^5 \ell_s r_4^4 V_6  w_1^4 w_3  \,,
	\ee
	with a similarly structured result for MD$_2^{IR}$. Note that when $\kappa \neq 0$, one can alternatively tune the integration constant to $u_{ir}=\frac{1}{12\kappa} r_4^2 w_1^2$ by using equation \eqref{FIRW}, which completely cancels the IR contribution ($F_{\text{IR}} = 0$). We emphasize that physical observables remain entirely independent of this boundary condition choice.
\end{itemize}

\subsubsection{UV contribution and holographic renormalization}

Having established the IR boundary pieces, we now evaluate the remaining free energy contribution corresponding to the solutions with an AdS$_7^{UV}$ boundary at $y \to \infty$. Due to the infinite volume of the asymptotic region, the unregularized free energy exhibits divergences that must be systematically canceled using the procedure of holographic renormalization. We introduce a dimensionless UV cutoff via
\begin{equation}\label{eps1}
	\epsilon = e^{-2 y_{\text{uv}}/\ell} \,,
\end{equation}
so that the strict UV boundary is reached as $\epsilon \to 0$.

To find the unregularized UV contribution, we determine the auxiliary function $U(y)$ governed by \eqref{Ueq}. Using the UV metric expansion in \eqref{Exp77g}, we solve for $U(y)$ order by order, finding
\begin{equation}\label{BADS}
	U(\e) = -\frac{\ell}{4} + \frac{3\ell\omega}{80} \epsilon + \mathcal{B} \ell \o^2 \epsilon^2 - \frac{27 \ell \omega^2}{1600} \epsilon^2 \log \epsilon + \mathcal{O}(\epsilon^3) \,,
\end{equation}
where $\mathcal{B} $ is a dimensionless integration constant and $\omega$ is defined in \eqref{om}. Substituting this alongside the metric into the UV boundary terms from \eqref{FE1},
\be \label{FUV}
F_{\text{UV}} = M_p^5 r_\theta \ell_s r_4^4 \,V_6 \left( \frac{4\kappa}{r_4^2} e^{Y-2A} U - \frac{5}{3} e^Y Y' \right)\bigg|^{y_{\text{uv}}}\,,
\ee
we obtain the unregularized expansion
\begin{gather}
	F_{\text{UV}} = \frac{1}{\ell} M_p^5\, r_\theta \ell_s r_4^4 V_6 u_1^4 u_2 u_3 \Bigg[ -\frac{10}{\epsilon^3} + \frac{3\omega }{\epsilon^2} + \frac{9\omega^2 }{80 \epsilon}+ \frac{9  + 3200 \mathcal{B}- 54 \log \epsilon}{800}\omega^3 + \mathcal{O}(\epsilon) \Bigg] \,. \label{FUVUR}
\end{gather}

To extract the physical free energy, we must renormalize the theory by adding a covariant local counter-term action $S_{\text{ct}}$ defined on the 6-dimensional cutoff slice. The effective counter-term action required to cancel divergences takes the form \cite{deHaro:2000vlm}
\begin{equation}\label{sc7}
	S_{\text{ct}} = M_p^5\,\int d^6x \sqrt{\gamma} \left( -\frac{10}{\ell} - \frac{\ell}{4} R_{\gamma} + \frac{\ell^3}{640} R_{\gamma}^2 - \frac{\ell^5}{25600} R_{\gamma}^3 \log \left(\sigma \epsilon\right) \right) \,.
\end{equation}
Here,  $\gamma_{ij}$ denotes the 6-dimensional induced boundary metric evaluated on the boundary. In the expression above, $\sigma$ is an arbitrary constant. Throughout the rest of this work, we consider a scheme where $\sigma=1$.

Since the $S^1 \times S^1$ transverse directions ($\theta$, $x_{11}$) are flat, the boundary Ricci scalar $R_\gamma$ is entirely determined by the intrinsic curvature of the 4-dimensional subspace $ds_4^2$, which expands in terms of the cutoff as
\begin{gather}
	R_\gamma  = \frac{12\kappa}{r_4^2} e^{-2A} = \frac{12 \omega}{\ell^2} \e \Bigg( 1 + \frac{9 \o}{20} \e + \frac{ 9\o^2}{50} \e^2
	\nn \\
	- \left(C_1-\frac{567 \o^3}{8000}-\frac{9\o^3 \log \epsilon }{1600}\right) \epsilon^3 + \mathcal{O}(\e^4) \Bigg) \,. \label{Rgex}
\end{gather}
By substituting the asymptotic limits of the boundary metric volume i.e.,
\begin{gather}
	\sqrt{\gamma} = e^Y =
	u_1^4 u_2 u_3  \Bigg(
	\frac{1}{\epsilon^3} - \frac{3 \omega}{5 \epsilon^2} + \frac{9\omega^2 }{160\epsilon} + \frac{9\omega^3}{800}
	+\mathcal{O}(\e) \Bigg)\,,\label{voex}
\end{gather}
and the induced curvature \eqref{Rgex}, the invariant terms expand precisely to match the divergent powers of the cutoff.

The renormalized free energy is defined as the finite remainder after subtraction: $F_{UV}^{ren} = \lim_{\e \to 0} \left( F_{\text{UV}} - S_{\text{ct}} \right)$. Taking the limit, the exact regularized UV free energy evaluates simply to
\begin{gather}
	F_{UV}^{ren} = \k \ell^5 M_p^5\, r_\theta \ell_s r_4^4 V_6 \frac{u_2 u_3}{u_1^2 r_4^6}  \left( 4\mathcal{B} - \frac{9}{200} \right)
	= \k \ell^5 M_p^5\, V_6 \frac{R_{\theta}R_{11}}{R_{4}^2}  \left( 4\mathcal{B} - \frac{9}{200} \right)
	\,,\label{freg1}
\end{gather}
where physical volumes $R_\theta, R_{11}$ and $R_4$ are defined in \eqref{PV}.
We define two dimensionless ratios in terms of the three UV sources $u_1, u_2$ and $u_3$ as
\be\label{R1R2}
\mathcal{L}_1 = \frac{u_2}{u_1} \frac{r_\theta}{r_4}= \frac{R_{\theta}}{R_{4}}
\sp \mathcal{L}_2 = \frac{u_3}{u_1} \frac{\ell_s}{r_4} = \frac{R_{11}}{R_{4}}\,.
\ee
The free energy \eqref{freg1} becomes
\begin{gather}
	F_{UV}^{ren}
	=\k\ell^5 M_p^5\, V_6 \mathcal{L}_1 \mathcal{L}_2 \left( 4 \mathcal{B} - \frac{9 }{200} \right)
	\,.\label{freg1x}
\end{gather}
We should note, that when $\k=0$, the free energy obtains a contribution from the IR side, if the IR end-point is either W$^{IR}$ or MD$_2^{IR}$ as we found in \eqref{Fir0} and \eqref{Fir0MD}.

\subsection*{Summary of the total free energy:}

Combining the UV and IR contributions, the final renormalized free energy, $F_{\text{ren}} = F_{\text{UV}}^{\text{ren}} + F_{\text{IR}}$, is summarized as follows.

For flat spatial slicing ($\kappa = 0$), the UV term vanishes, leaving only the IR contribution. For solutions with W$^{IR}$ and MD$_2^{IR}$ end-points, this yields
\begin{equation} \label{freg2}
	F_{\text{ren}} = - \frac13 M_p^5 \ell_s r_4^4 V_6  w_1^4 w_3 \,, \qquad (\kappa=0) \,.
\end{equation}

For curved spatial slicing ($\kappa \neq 0$), the UV contribution is non-trivial. The final expression takes different forms depending on how the integration constant $u_{ir}$, appeared in \eqref{UW} or \eqref{UyD}, is fixed at the IR boundary:
\begin{itemize}
	\item If we set $u_{ir}=0$ for D$_5^{IR}$, or if we explicitly tune $u_{ir}=\frac{1}{12\kappa} r_4^2 w_1^2$ for W$^{IR}$ and MD$_2^{IR}$, the IR contribution vanishes entirely. The free energy is given purely by the UV part
	\begin{equation} \label{freg2nz}
		F_{\text{ren}} = \kappa\ell^5 M_p^5\, V_6  \mathcal{L}_1  \mathcal{L}_2 \left( 4 \mathcal{B} - \frac{9 }{200} \right) \,.
	\end{equation}
	
	\item Alternatively, if we uniformly impose the regular boundary condition $u_{ir}=0$ across all geometries, the W$^{IR}$ and MD$_2^{IR}$ solutions retain a finite IR contribution, yielding
	\begin{equation} \label{freg2nx}
		F_{\text{ren}} = \kappa\ell^5 M_p^5\, V_6  \mathcal{L}_1  \mathcal{L}_2 \left( 4 \mathcal{B} - \frac{9 }{200} \right) - \frac13 M_p^5 \ell_s r_4^4 V_6  w_1^4 w_3 \,.
	\end{equation}
\end{itemize}

We emphasize that the physical properties of the solutions, and the final evaluated free energy, are entirely independent of the initial condition chosen for $u_{ir}$. For numerical purposes, we systematically set $u_{ir}=0$.

\subsection{Boundary energy-momentum tensor}\label{BEMT}

Having computed the renormalized free energy, we now turn to evaluating the holographic boundary energy-momentum tensor. According to the standard AdS/CFT dictionary, the expectation value of the boundary stress tensor is defined as the response of the renormalized on-shell action (or equivalently, the free energy) to variations of the background boundary metric. To systematically perform this variation, we first express the free energy obtained in the previous section in a fully covariant form, utilizing the intrinsic geometric invariants, specifically the curvature and volume, of the asymptotic boundary. This covariant formulation allows us to elegantly extract the individual components of the stress tensor along both the four-dimensional space-time and the internal compact directions, ultimately leading to the evaluation of the trace anomaly for the dual field theory.

The metric of the boundary is given by
\be\label{bo}
ds^2 = \g_{(0)ij} dx^i dx^j = u_1^2 ds_4^2+u_2^2 r_\theta^2 d\theta^2 + u_3^2 \ell_s^2 dx_{11}^2\,.
\ee
Since two circles have zero curvature, the curvature of the boundary only depends on the four dimensional sub-space. We find
\be
R_{\g_{(0)}} = \frac{12\k}{u_1^2 r_4^2}\sp \sqrt{\g_{(0)}} = r_\theta \ell_s r_4^4 u_1^4 u_2 u_3 \,. \label{Rg}
\ee
By employing the curvature relation \eqref{Rg}, the renormalized free energy introduced in equation \eqref{freg2nz} can be recast into the form
\be
F_{ren} =  \frac{1}{432}\ell^5 M_p^5\, \sqrt{\g_{(0)}} R_{\g_{(0)}}^3 \left( \mathcal{B} - \frac{9}{800} \right) \,.\label{freg3}
\ee
The boundary energy-momentum tensor is conventionally defined via the variation of the renormalized on-shell action with respect to the background metric
\begin{gather} \label{tij}
	\langle T_{ij}^{(ren)} \rangle = -\frac{2}{\sqrt{\g_{(0)}}} \frac{\delta S_{on-shell}^{(ren)}}{\delta \g_{(0)}^{ij}}= \frac{2}{\sqrt{\g_{(0)}}} \frac{\delta F_{ren}}{\delta \g_{(0)}^{ij}}\,.
\end{gather}
Applying this variational definition to the free energy \eqref{freg3}, we can extract the individual stress tensor components
\be
\langle T_{\m\n}^{(ren)} \rangle = \frac{1}{864} \ell^5 M_p^5 R_{\g_{(0)}}^3\left(R_{\g_{(0)}} \frac{\pa\mathcal{B}}{\pa R_{\g_{(0)}} } +\mathcal{B} -  \frac{9}{800}\right)\g_{(0)\m\n}\,,\label{tmn}
\ee
\be
\langle T_{\theta\theta}^{(ren)} \rangle = - \frac{1}{432} \ell^5 M_p^5  R_{\g_{(0)}}^3 \left(\mathcal{B} -  \frac{9}{800}\right)\g_{(0)\theta\theta}\,,\label{ttt}
\ee
\be
\langle T_{xx}^{(ren)} \rangle =  - \frac{1}{432} \ell^5 M_p^5  R_{\g_{(0)}}^3 \left(\mathcal{B} -  \frac{9}{800}\right)\g_{(0)xx}\,.\label{txx}
\ee
Contracting these components to find the trace of the energy-momentum tensor yields
\begin{gather} \label{ExpTr0}
	\langle {T^{(ren)i}}_{i} \rangle
	=  \frac{1}{216} \ell^5 M_p^5 R_{\g_{(0)}}^4 \frac{\pa\mathcal{B}}{\pa R_{\g_{(0)}} }
	= - \frac{\ell^5 M_p^5}{12800} R_{\g_{(0)}}^3
	\,.
\end{gather}

To verify the derivation of the boundary stress tensor and explicitly determine its individual components, one can alternatively employ the standard procedure of holographic renormalization utilizing the Fefferman-Graham (FG) expansion \cite{deHaro:2000vlm}. The detailed step-by-step computation is given in appendix \ref{HEMT}.

In brief, by transforming our radial coordinate $y$ to the standard FG coordinate $\rho = e^{-2y/\ell}$, the bulk metric can be expanded near the conformal boundary to extract the background metric $g_{(0)ij}$ and the sub-leading tensor coefficients $g_{(2)ij}$, $g_{(4)ij}$, and $g_{(6)ij}$, as detailed in equations \eqref{FGM2}--\eqref{gTen}. We note that the scalar field decays as $\mathcal{O}(\rho^6)$, which is too rapid to back-react on the leading boundary energy-momentum tensor appearing at $\mathcal{O}(\rho^3)$. The regularized stress tensor is constructed from the normalizable mode $g_{(6)ij}$, corrected by specific conformal anomaly counter-terms derived from $g_{(2)ij}$ and $g_{(4)ij}$. As derived in the appendix, the final explicit matrix form for the boundary energy-momentum tensor evaluates to
\begin{gather}
\resizebox{\hsize}{!}{$
	\displaystyle
	\langle T_{ij} \rangle = \frac{6 M_p^5}{\ell}
	\begin{pmatrix}
		u_1^2 \left(C_1  -\frac{9\k^3\ell^6}{3200 u_1^6 r_4^6}\right)\zeta_{\mu\nu} & 0 & 0\\
		0 & u_2^2 r_\theta^2 \left(C_2   -\frac{27\k^3\ell^6}{800 u_1^6 r_4^6}\right) & 0\\
		0 & 0 & -u_3^2 \ell_s^2\left(4C_1+C_2-\frac{9\k^3\ell^6}{400 u_1^6 r_4^6}\right)
	\end{pmatrix}\,.
	$} \label{ExpT2N} 
\end{gather}
Tracing this explicit tensor with respect to the background metric, identically reproduces the trace anomaly \eqref{ExpTr0} previously obtained via the variation of the free energy.

Furthermore, by comparing \eqref{ExpT2N} directly with our thermodynamically derived stress tensor components \eqref{tmn}--\eqref{txx}, we can systematically relate the Fefferman-Graham integration constants $C_1$ and $C_2$ to the free energy parameter $\mathcal{B}$
\be\label{C1C2B}
C_1 = \ell^6 R_{\g_{(0)}}^3\left(\frac{\mathcal{B}}{5184}-\frac{7}{1843200}\right)\sp
C_2 = -\ell^6 R_{\g_{(0)}}^3\left(\frac{\mathcal{B}}{2592}-\frac{11}{460800}\right)\,.
\ee
Moreover, one finds
\be \label{BCon}
\frac{\pa\mathcal{B}}{\pa R_{\g_{(0)}} }  = -\frac{27}{1600 R_{\g_{(0)}}}\,.
\ee
Finally, we can verify the consistency of both methods by evaluating the expected trace. Inserting the constraint \eqref{BCon} back into the free energy trace \eqref{ExpTr0}, we find
\begin{gather} \label{ExpTr0a}
	\langle {T^{(ren)i}}_{i} \rangle
	=  \frac{1}{216} \ell^5 M_p^5 R_{\g_{(0)}}^4 \frac{\pa\mathcal{B}}{\pa R_{\g_{(0)}} }
	=  -\frac{27\k^3\ell^5 M_p^5 }{200 u_1^6 r_4^6}
	= - \frac{\ell^5 M_p^5}{12800} R_{\g_{(0)}}^3
	\,.
\end{gather}
This is in perfect agreement with the holographic trace anomaly \eqref{ExpTr0} or \eqref{WeyAn}.

\subsection{Thermal entropy}\label{TES}

Having established the renormalized free energy and the exact holographic energy-momentum tensor, we now seek to complete the macroscopic thermodynamic picture of our solutions. To independently evaluate the thermal entropy and the internal energy of the system, it is highly convenient to transition from the cosmological slicing used thus far to a static patch coordinate frame. In this frame, the boundary cosmological horizon naturally extends into the bulk as a well-defined geometric horizon. By computing the ADM mass and the Bekenstein-Hawking area entropy associated with this horizon, we shall explicitly demonstrate that our holographic derivations perfectly satisfy the first law of black hole thermodynamics and seamlessly match the energy density extracted from the temporal component of the boundary stress tensor.

Consider a 7-dimensional bulk metric where the four-dimensional sub-space features de Sitter slices
\be \label{te06d}
ds_7^2=du^2+e^{2A(u)}\! \left[ r_4^2 \left(\!-d\t^2 \!+ \cosh^2\!\left(\frac{\t}{r_4}\right)\left(d\theta_1^2+\sin^2\theta_1 d\Omega_2^2\right)\!\right) \! + \! r_\theta^2 d\theta^2 \! +\! \ell_s^2 dx_{11}^2 \right]\,.
\ee
By applying a coordinate transformation to the de Sitter sub-space, the geometry can be rewritten in static patch coordinates. In this frame, the boundary cosmological horizon extends into the bulk space-time, yielding the metric
\be \label{te16d}
ds_7^2=du^2+e^{2A(u)} \left[-\left(1-\frac{r^2}{r_4^2}\right)dt^2+
\left(1-\frac{r^2}{r_4^2}\right)^{-1}\! \! dr^2+r^2 d\Omega_2^2 \!+\! r_\theta^2 d\theta^2 \!+\! \ell_s^2 dx_{11}^2 \right]\,.
\ee
Because the two $S^1$ directions ($\theta$ and $x_{11}$) are flat, they do not warp the $r-t$ plane. Thus, the horizon of this geometry is located precisely at $r = r_4$, and its associated Hawking temperature remains
\be \label{te26d}
T\equiv\frac{1}{\b}=\frac{1}{2\pi r_4}\,.
\ee
For static metrics like \eqref{te16d}, the ADM mass is computed over the spatial slice at the UV boundary
\be
M_{ADM}
= 2 M_p^5 \int_{UV} d^5x \, \sqrt{h_5}\, N K_{ADM}\,,
\label{mass16d}
\ee
where $h_5$ represents the induced spatial metric at the UV boundary, defined as
\begin{equation}
	h_{ab} dx^a dx^b
	= e^{2A(u)} \Big|_{UV}
	\left[
	\left(1 - \frac{r^2}{r_4^2} \right)^{-1} dr^2
	+ r^2 d\Omega_2^2
	+ r_\theta^2 d\theta^2 + \ell_s^2 dx_{11}^2
	\right].
	\label{mass26d}
\end{equation}
Additionally, the ADM extrinsic curvature $K_{ADM}$ for the 5-dimensional spatial slice and the lapse function $N$ evaluate to
\begin{gather}
	K_{ADM} = -5\frac{dA(u)}{du}\Big|_{UV}\sp
	N = e^{A(u)} \left(1 - \frac{r^2}{r_4^2} \right)^{\frac12} \,.
	\label{mass36d}
\end{gather}
Integrating over the spatial coordinates, and noting that the Euclidean continuation of this static patch spatial integral exactly generates the total 6-dimensional boundary volume $V_6$ divided by $\beta$ (i.e., $\int d^5x \sqrt{h_5} / e^{5A(u)} = V_6 / \beta$), we find
\begin{equation}
	\beta M_{ADM}
	= -10 M_p^5 \, V_6 e^{6A(u)} \frac{dA(u)}{du} \Big|_{UV}
	\,.
	\label{mass46d}
\end{equation}

Next, the thermal entropy is deduced via the Bekenstein-Hawking area law evaluated at the bulk horizon. The induced metric on the horizon's spatial slice ($r=r_4$) is given by $h_{\mathcal{H}} = e^{4A(u)} [r_4^2 d\Omega_2^2 + r_\theta^2 d\theta^2 + \ell_s^2 dx_{11}^2]$. Integrating over the angular coordinates gives
\begin{gather}
	S_{\text{th}} = \frac{\text{Area}}{4 G_7}
	= 4\pi M_p^5 \int_{UV}^{IR} du \int d\Omega_2 d\theta dx_{11} \sqrt{h_{\mathcal{H}}} \nn \\
	= 4\pi M_p^5 \Big[ 4\pi r_4^2 (2\pi r_\theta)(2\pi \ell_s) \Big] \int_{UV}^{IR} du\, e^{4A(u)} \,.\label{Sth1}
\end{gather}
By relating the angular horizon area to the total Euclidean boundary volume, we find the geometric identity $4\pi r_4^2 (2\pi r_\theta)(2\pi \ell_s) = \frac{3 r_\theta \ell_s r_4^2}{2\pi} V_6$. This allows us to compactly write the bare entropy as
\be
S_{th} = 6 M_p^5 V_6 r_\theta \ell_s r_4^2 \int_{UV}^{IR} du\, e^{4A(u)} \,. \label{te36d}
\ee
By defining an auxiliary scalar function $U(u)$ satisfying $4 \dot{A} U + \dot{U} = -1$, the integral reduces to a boundary evaluation
\be\label{Sth2}
S_{th} = 6 M_p^5 V_6 r_\theta \ell_s r_4^2 U(u) e^{4A(u)} \Big|_{UV} \,,
\ee
where the IR boundary contribution is taken to vanish. Holographic renormalization of this bare geometric entropy involves substituting the UV asymptotic expansions of the fields and subtracting divergent counter-terms evaluated at the cutoff surface.

Because the ADM mass represents the total energy evaluated at asymptotic infinity (the UV boundary), it is naturally identified with the thermodynamic internal energy of the system
\be  \label{te46d}
U_{th}= M_{ADM}\,.
\ee
Combining the macroscopic entropy and the boundary energies simply reproduces the first law of thermodynamics
\be  \label{te56d}
S_{th} = \b (U_{th}-F_{th})\,,
\ee
with the thermodynamic free energy identified exactly as the field theory regularized free energy
\be  \label{te66d}
\b F_{th}= F_{ren}\,.
\ee

To rigorously link the internal energy and entropy to the vacuum expectation values of the dual field theory, we compute the internal energy directly from the temporal component of the holographically renormalized stress tensor. Since the background geometry is evaluated in Euclidean signature, the integral over the boundary manifold yields
\be \label{te76d}
\b U_{th} = \int d^6x \sqrt{\g_{(0)}}\, \langle {T^{\,0}}_{0}^{(ren)} \rangle = V_6 \langle {T^{\,0}}_{0}^{(ren)} \rangle \,.
\ee
Utilizing the $\mu\nu$ scalar coefficient of the energy-momentum tensor derived in \eqref{tmn}, we find
\be \label{Uth6d}
\beta U_{th} =\frac{1}{864} \ell^5 M_p^5 V_6 R_{\g_{(0)}}^3\left(R_{\g_{(0)}} \frac{\pa\mathcal{B}}{\pa R_{\g_{(0)}} } +\mathcal{B} -  \frac{9}{800}\right)\,.
\ee

Inserting this internal energy along with the renormalized free energy \eqref{freg3} into the first law \eqref{te56d}, the system's thermal entropy becomes
\begin{gather}
	S_{th} = \b U_{th} - F_{ren}
	= \frac{1}{864} V_6 \ell^5 M_p^5 R_{\g_{(0)}}^3
	\left( R_{\g_{(0)}} \frac{\pa\mathcal{B}}{\pa R_{\g_{(0)}} } -  \mathcal{B} +  \frac{9}{800} \right) \,. \label{sth6d}
\end{gather}

Analogous to the four-dimensional case, one can verify that this expression is equivalent to a precise differential operation on the free energy. Defining the renormalized free energy density and thermal entropy density as
\be \label{Fd6d}
\mathcal{F}(R_{\g_{(0)}}) \equiv \frac{F_{ren}}{V_6 M_p^5 \ell^5} = \frac{1}{432}R_{\g_{(0)}}^3 \left( \mathcal{B} - \frac{9}{800} \right)\,,
\ee
\be \label{Sd6d}
\mathcal{S}_{th}(R_{\g_{(0)}}) \equiv \frac{S_{th}}{V_6 M_p^5 \ell^5} =\frac{1}{864} R_{\g_{(0)}}^3
\left( R_{\g_{(0)}} \frac{\pa\mathcal{B}}{\pa R_{\g_{(0)}} } -  \mathcal{B} +  \frac{9}{800} \right) \,,
\ee
we find that the thermodynamic relationship can be elegantly captured by the operator
\be \label{Sthop6d}
\mathcal{S}_{th} = \left( \frac12 R_{\g_{(0)}} \frac{\partial}{\partial R_{\g_{(0)}}} - 2 \right) \mathcal{F}(R_{\g_{(0)}}) \,.
\ee

Furthermore, the thermal entropy can be drastically simplified. By substituting the differential constraint \eqref{BCon} into the expression for the entropy \eqref{sth6d}, we find
\be \label{sth16d}
S_{th} = -\frac{1}{864} V_6 M_p^5 \ell^5 R_{\g_{(0)}}^3 \left( \mathcal{B} + \frac{9}{1600} \right) \,.
\ee

\section{Holographic geometries with AdS$_7^{UV}$ boundary: $\k=0$}
\label{N7D}

In this section, we analyze geometries featuring an AdS$_7^{UV}$ boundary with $\k=0$.
For our numerical analysis, we introduce the following holographic coordinate $u$ which depends on the location of IR, (at $y=0$ for W$^{IR}$, MD$_2^{IR}$ and 	D$_5^{IR}$ end-points and at $y\rightarrow -\infty$ for AdS$_{3,4}^{IR}$ and AdS$_7^{IR}$):
\begin{equation} \label{Defu}
y=
\begin{cases}
	-\ell\log(1-u) \sp & \text{W}^{IR}, \text{MD}_2^{IR}, \text{D}_5^{IR} \nn \\[0.3cm]
	-\ell\log(\frac{1-u}{u}) \sp & \text{AdS}_{3,4}^{IR}, \text{AdS}_7^{IR}\,,
\end{cases}
\end{equation}
where $\ell$ represents the length scale of the asymptotic UV AdS background. In $u$ coordinate IR end-point and UV boundary are located at
\begin{equation} \label{Deful}
	u=0 \; (\text{IR end-point}) \sp
	u=1 \; (\text{UV boundary}) \,.
\end{equation}
Accordingly, all numerical solutions are presented as functions of this compact coordinate $u$.

Throughout the figures in the subsequent sections, the blue, black, red, and green curves represent $\phi(u)$ (the scalar field), $A(u)$ (the warp factor of the four-dimensional maximally symmetric space), $p(u)$, and $q(u)$ (the warp factors associated with the two circles $S_\theta$ and $S_x$), respectively. The orange dashed curve depicts the seven-dimensional scalar potential $V(u)$ given in \eqref{red78}. Additionally, the red vertical dashed line indicates the location of the IR end-point, while the purple vertical dashed line marks the UV boundary at $u=1$.

As discussed previously in $d=11$, the system admits three distinct classes of solutions featuring an AdS$_7$ UV boundary with $\k=0$.
In this section, we analyze the behavior of these geometries by varying their infrared parameters. Subsequently, we determine the physical observables of the holographically dual field theories.

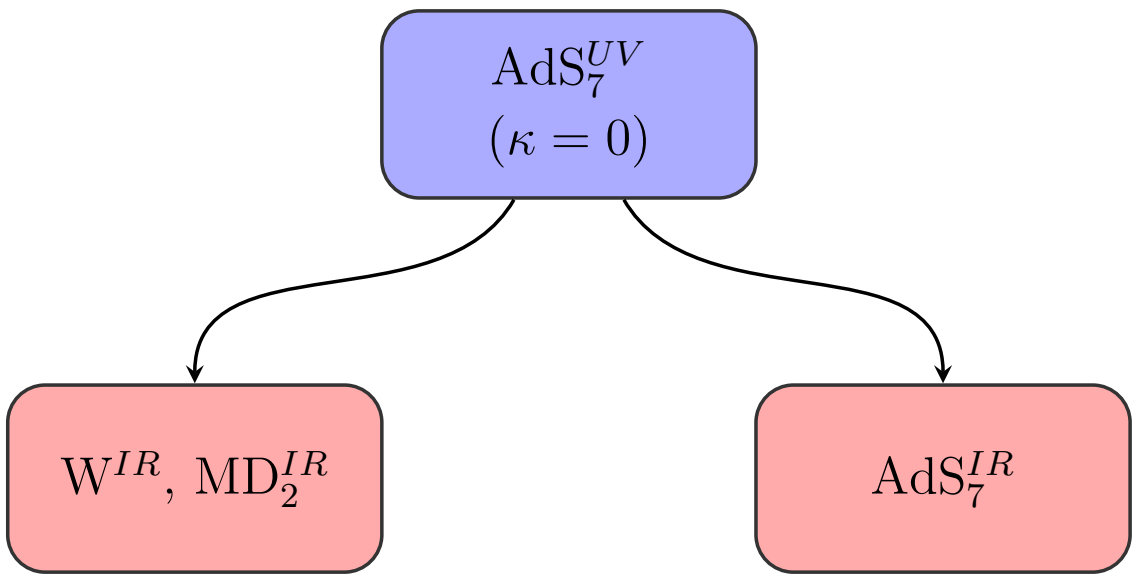
\begin{figure}[ht]
	\centering
	\resizebox{0.5\textwidth}{!}{%
		\begin{tikzpicture}[
			uvnode/.style={rectangle, rounded corners=3mm, draw=black!80, fill=blue!33, thick, minimum width=3cm, minimum height=1.5cm, align=center},
			irnode/.style={rectangle, rounded corners=3mm, draw=black!80, fill=red!33, thick, minimum width=3cm, minimum height=1.5cm, align=center},
			flow/.style={->, >=stealth, thick}
			]
			\node[uvnode] (UV) at (0,0) {AdS$_7^{UV}$ \\ $(\kappa = 0)$};
			\node[irnode] (IR1) at (-3, -3) {W$^{IR}$, MD$_2^{IR}$};
			\node[irnode] (IR2) at (3, -3) {AdS$_7^{IR}$};
			
			\draw[flow] (UV) to[out=240, in=90] node[left, xshift=-0.2cm] {} (IR1);
			\draw[flow] (UV) to[out=300, in=90] node[right, xshift=0.2cm] {} (IR2);
		\end{tikzpicture}
	}\caption{\footnotesize{Three distinct classes of solutions with an AdS$_7$ UV boundary ($\k=0$).}}
\end{figure}

\subsection{Solutions with W$^{IR}$ end-point}

In geometries that terminate at a regular W$^{IR}$ end-point
the infrared boundary conditions are determined by three independent parameters: $w_1, w_3$, and $\phi_{ir}$ (as shown in the expansions \eqref{Exp71f}--\eqref{Exp71V}). Numerical integration demonstrates that the global structure of the geometry is governed entirely by the initial scalar field value $\phi_{ir}$, remaining completely unaffected by the selections of $w_1$ and $w_3$.

\begin{figure}[htb]
	\centering
	\begin{subfigure}{0.48\textwidth}
		\centering
		\includegraphics[width=\textwidth]{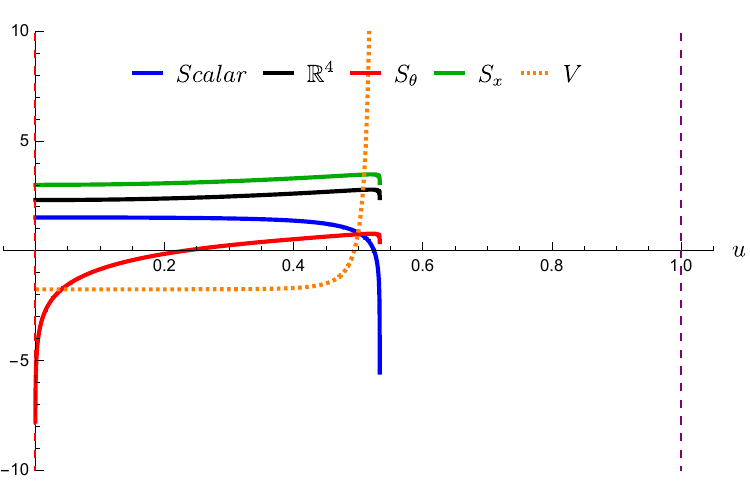}
		\caption{$\phi_{ir}=1.51$}
		\label{xf4}
	\end{subfigure}
	\hfill
	\begin{subfigure}{0.48\textwidth}
		\centering
		\includegraphics[width=\textwidth]{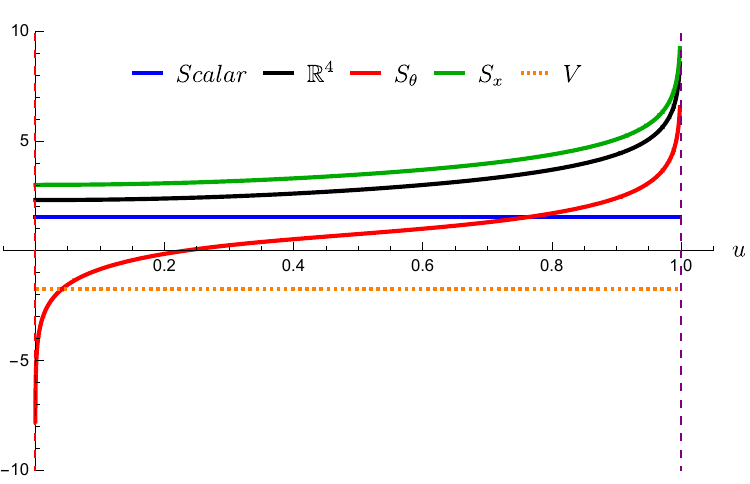}
		\caption{$\phi^c_{ir}=1.52$}
		\label{xf5}
	\end{subfigure}
	\begin{subfigure}{0.48\textwidth}
		\centering
		\includegraphics[width=\textwidth]{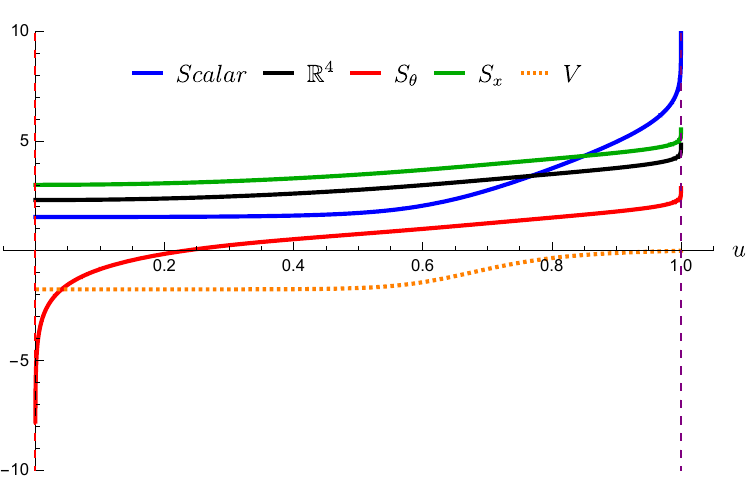}
		\caption{$\phi_{ir}=1.53$}
		\label{xf6}
	\end{subfigure}
	\hfill
\begin{subfigure}{0.48\textwidth}
	\centering
	\includegraphics[width=\textwidth]{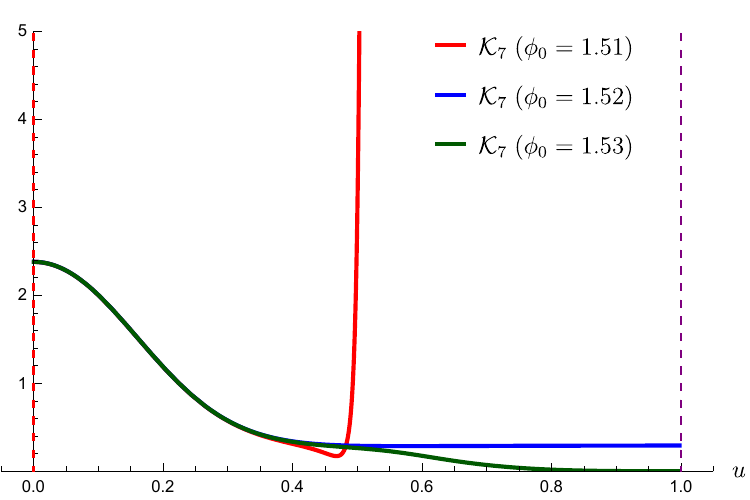}
	\caption{}
	\label{kk0}
\end{subfigure}	
\caption{\footnotesize{
	Numerical solutions with a regular W$^{IR}$ end-point located at $u=0$ with $\k=0$. The blue, black, red, and green curves denote $\phi(u)$, $A(u)$, $p(u)$, and $q(u)$, respectively, while the orange dashed curve shows the scalar potential $V(u)$ given in \eqref{red78}. The red vertical dashed line indicates the location of IR end-point, and the purple vertical dashed line marks the UV boundary at $u=1$. (a) Figure \ref{xf4} corresponds to the sub-critical regime ($\phi_{ir}<\phi_{ir}^c$), where the solution terminates at a singularity before reaching the UV boundary ($u<1$). (b) Figure \ref{xf5} shows the critical solution ($\phi_{ir}=\phi_{ir}^c$), which asymptotes to an AdS$_7^{UV}$ boundary at $u=1$. (c) Figure \ref{xf6} corresponds to the super-critical regime ($\phi_{ir}>\phi_{ir}^c$), where the solution approaches an F$^{UV}$ boundary at $u=1$. (d) Shows the Kretschmann scalar of each solution in figures (a)--(c). }}
	\label{XF1}
\end{figure}

For a fixed charge $Q$, a critical scalar field value emerges at the IR end-point, expressed as
\begin{equation}\label{phic}
	\phi_{ir}^c = \sqrt{\frac25}\log\frac{Q^2}{9\tilde r_4^6}\,,
\end{equation}
which matches the value of the scalar field at the potential's minimum (see \eqref{red79}). Based on how the scalar field at the IR end-point compares to this critical threshold, the solutions to the equations of motion fall into three distinct groups:

\begin{itemize}
	\item \textbf{Sub-critical regime ($\phi_{ir}<\phi_{ir}^c$):} As illustrated in figure \ref{xf4}, the solution develops a naked singularity at a radial coordinate $u<1$ before it can reach the boundary. At this location, all scale factors of the metric ($e^A,e^p,e^q$) collapse to zero.
	
	\item \textbf{Critical point ($\phi_{ir}=\phi_{ir}^c$):} The geometry extends entirely to $u=1$ and approaches an asymptotic AdS$_7^{UV}$ boundary (see figure \ref{xf5}). The scalar field does not flow; rather, it remains fixed at the minimum of the potential. We call these type of solutions as W$^{IR}$--AdS$_7^{UV}$.
	
	\item \textbf{Super-critical regime ($\phi_{ir}>\phi_{ir}^c$):} The solution successfully reaches the boundary at $u=1$, but instead asymptotes to an F$^{UV}$ geometry, as depicted in figure \ref{xf6}. In this scenario, the scalar potential vanishes smoothly as $u\rightarrow 1$, resulting in an asymptotically flat solution.
\end{itemize}

\paragraph*{Physical UV boundary parameters:}

If we restrict our analysis to the $W_{IR}$--AdS$_7^{UV}$ solutions, we should first recall that the exact analytical solutions of this type were already obtained in section \ref{BHs}. In particular, for $\kappa=0$, this solution describes the region beyond the horizon of the Schwarzschild black-brane solution, as given in equation \eqref{SCHADS7} in the $r$ coordinate. Nevertheless, as a warm-up for the numerical analysis in the $u$ coordinate, we present the corresponding analysis in this section.

Restricting our focus to the critical solutions ($\phi_{ir} = \phi_{ir}^c$) at a fixed charge $Q$, we explore the parameter space spanned by $w_1$ and $w_3$. The physical boundary parameters extract from the UV boundary expansion given in \eqref{Exp77f}--\eqref{Exp77g}, which includes $\{u_1, u_2, u_3, C_1, C_2, C_3\}$. Here, since we just focused on the solutions with AdS$_7^{UV}$ boundary, the scalar field is fixed therefore, $C_3=0$ automatically.
Using units where $r_4=r_\theta=\ell_s=1$ and setting $Q=10$, we obtain the following numerical relationships over a wide range of IR parameters.

We find that the UV parameter $u_2$ remains constant, whereas $u_1$ and $u_3$ exhibit linear dependencies on $w_1$ and $w_3$, respectively
\be\label{uW0}
u_1 \approx 0.9737 w_1 \sp u_2 \approx 1.0897 \sp u_3 \approx 0.9737 w_3\,.
\ee
The corresponding vacuum expectation values are constant
\be\label{CW0}
C_1 \approx 0.6667 \sp C_2 \approx -3.3333\,.
\ee
The relations in \eqref{uW0} and \eqref{CW0} completely match with the parameters we found in \eqref{mtc2}.
Finally, the dimensionless UV parameters defined in \eqref{R1R2}, are given by
\be\label{R1R2W0}
 \mathcal{L}_1 = \frac{u_2}{u_1} \frac{r_\theta}{r_4} \approx \frac{1.3729}{w_1}
\sp  \mathcal{L}_2 = \frac{u_3}{u_1} \frac{\ell_s}{r_4} \approx \frac{w_3}{w_1}\,.
\ee
Because the spatial slices are flat ($\k=0$), the UV boundary does not contribute to the renormalized free energy using \eqref{freg1}. The entire contribution originates from the IR side found in \eqref{Fir0} (setting $M_p^5 V_6=1$)
\be \label{Fr}
F^{\text{W}^{IR}-\text{AdS}_{7}^{UV}}_{ren} = - \frac13 M_p^5 \ell_s r_4^4 V_6  w_1^4 w_3 \approx -1.626 \frac{ \mathcal{L}_2} { \mathcal{L}_1^5}\,.
\ee

\subsection{Solutions with MD$_2^{IR}$ end-point}\label{RGMD1}

Replacing the W$^{IR}$ end-point with an MD$_2^{IR}$ end-point fundamentally alters the geometric nature of the smooth IR cap while leaving the underlying scalar dynamics unchanged. By applying the exchange $x_{11}\leftrightarrow\theta$ and $w_3\leftrightarrow w_2$ to the IR expansions, the metric now smoothly closes off by shrinking the $x_{11}$-cycle to zero size at $y=0$, instead of the $\theta$-cycle. Meanwhile, the $\theta$-cycle remains finite and its size is parameterized by the new independent IR parameter $w_2$. Because the expansions for the scalar field \eqref{Exp71f} and the scalar potential \eqref{Exp71V} are completely unaffected by this spatial exchange, the critical value of the initial scalar field $\phi_{ir}^c$ required to reach the UV fixed point remains exactly the same as in \eqref{phic}. 
The flows will still terminate at a naked singularity for $\phi_{ir} < \phi_{ir}^c$, perfectly reach the AdS$_7^{UV}$ boundary at $\phi_{ir} = \phi_{ir}^c$, and approach an MF$^{UV}$ boundary when $\phi_{ir} > \phi_{ir}^c$.

The most prominent physical distinction between the two end-points manifests in the boundary parameters, specifically the dimensionless UV curvatures $ \mathcal{L}_1$ and $ \mathcal{L}_2$. Because the geometrical roles of the two compactified cycles are perfectly inverted in the deep IR, their corresponding UV observables will mirror this exchange.
Specifically the renormalized free energy are given by
\be \label{FrN}
F^{\text{MD}_2^{IR}-\text{AdS}_{7}^{UV}}_{ren} = - \frac13 M_p^5 r_\theta r_4^4 V_6  w_1^4 w_2 \approx -1.626 \frac{ \mathcal{L}_1} { \mathcal{L}_2^5}\,.
\ee

\subsection{Solutions with AdS$_{7}^{IR}$ end-point}\label{SADS7}

In this section, we investigate solutions possessing a regular $\text{AdS}_{7}^{IR}$ end-point. The corresponding infrared expansions for the scalar field and the metric are provided in \eqref{Exp75f}--\eqref{Exp75V}. At a fixed charge $Q$, the independent IR parameters are $
{w_1, w_2, w_3, S_1}$.

Numerical integration demonstrates that the global topological structure of the geometry is governed entirely by the parameter $S_1$, while variations in $w_1, w_2$, and $w_3$ do not alter the qualitative asymptotic behavior. The resulting classes of solutions are summarized in figure \ref{TF1}:

\begin{figure}[t]
	\centering
	\begin{subfigure}{0.48\textwidth}
		\centering
		\includegraphics[width=\textwidth]{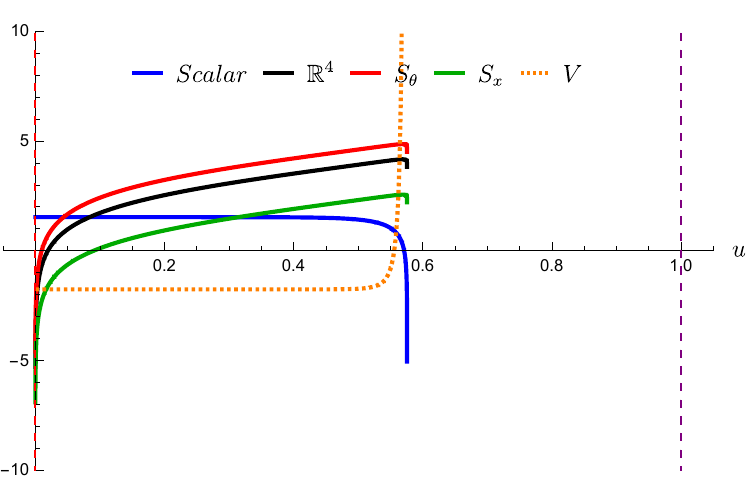}
		\caption{$S_1=-0.01$}
		\label{tf1}
	\end{subfigure}
	\hfill
	\begin{subfigure}{0.48\textwidth}
		\centering
		\includegraphics[width=\textwidth]{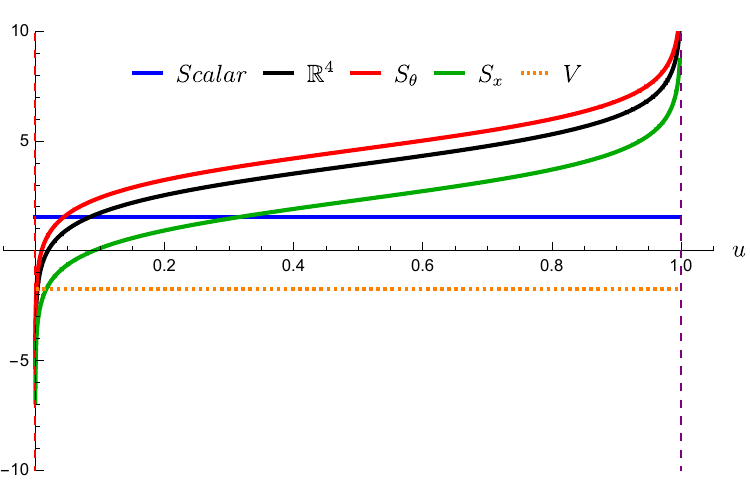}
		\caption{$S_1=0$}
		\label{tf2}
	\end{subfigure}
	\begin{subfigure}{0.48\textwidth}
		\centering
		\includegraphics[width=\textwidth]{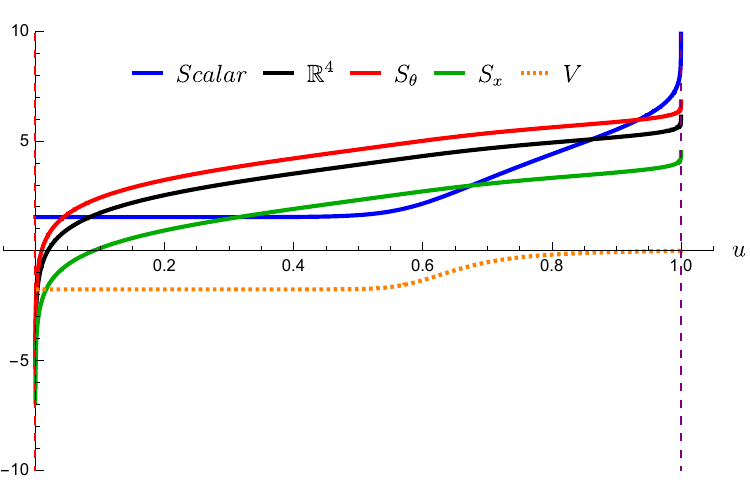}
		\caption{$S_1=0.01$}
		\label{tf3}
	\end{subfigure}
	\hfill
	\begin{subfigure}{0.48\textwidth}
		\centering
		\includegraphics[width=\textwidth]{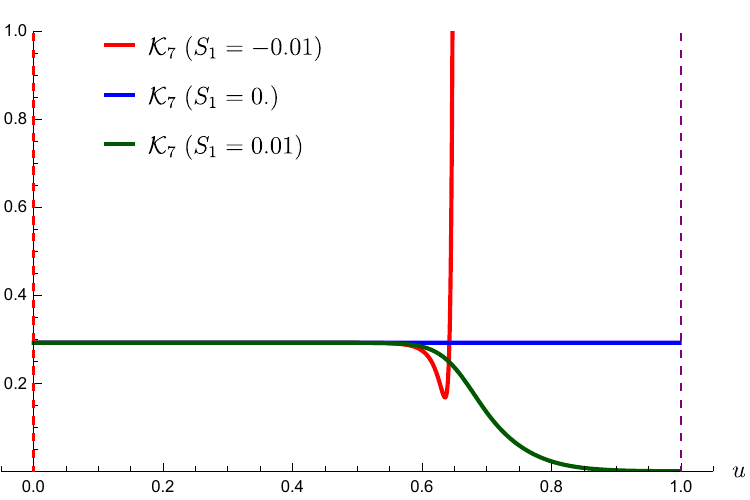}
		\caption{}
		\label{kkz}
	\end{subfigure}	
	\caption{\footnotesize{
	Solutions with a regular AdS$_7^{IR}$ end-point obtained by varying $S_1$, while keeping all other IR parameters fixed.
	(a) For $S_1<0$, the solution terminates at a singularity.
	(b) At $S_1=0$, the UV geometry is AdS$_7^{UV}(\k=0)$.
	(c) For $0<S_1<$, the solution reaches an F$^{UV}$ boundary.
	(d) Shows the Kretschmann scalar of three solutions.
	}}
	\label{TF1}
\end{figure}

\begin{itemize}
	\item \textbf{$S_1 < 0$:} As illustrated in figure \ref{tf1} (for $S_1=-0.01$), the solution evolves toward a singular end-point before reaching the boundary.
	
	\item \textbf{$S_1=0$:} The critical solution is shown in figure \ref{tf2}. At $S_1=0$, the singularity disappears, and the geometry smoothly matches onto an AdS$_7^{UV}(\k=0)$ boundary. This precisely corresponds to the global AdS$_7$ solution.
	
	\item \textbf{$S_1 > 0$:} For positive values of $S_1$, the UV geometry becomes $\mathrm{MF}^{UV}$ boundary. An example with $S_1=0.01$ is presented in figure \ref{tf3}.

\end{itemize}

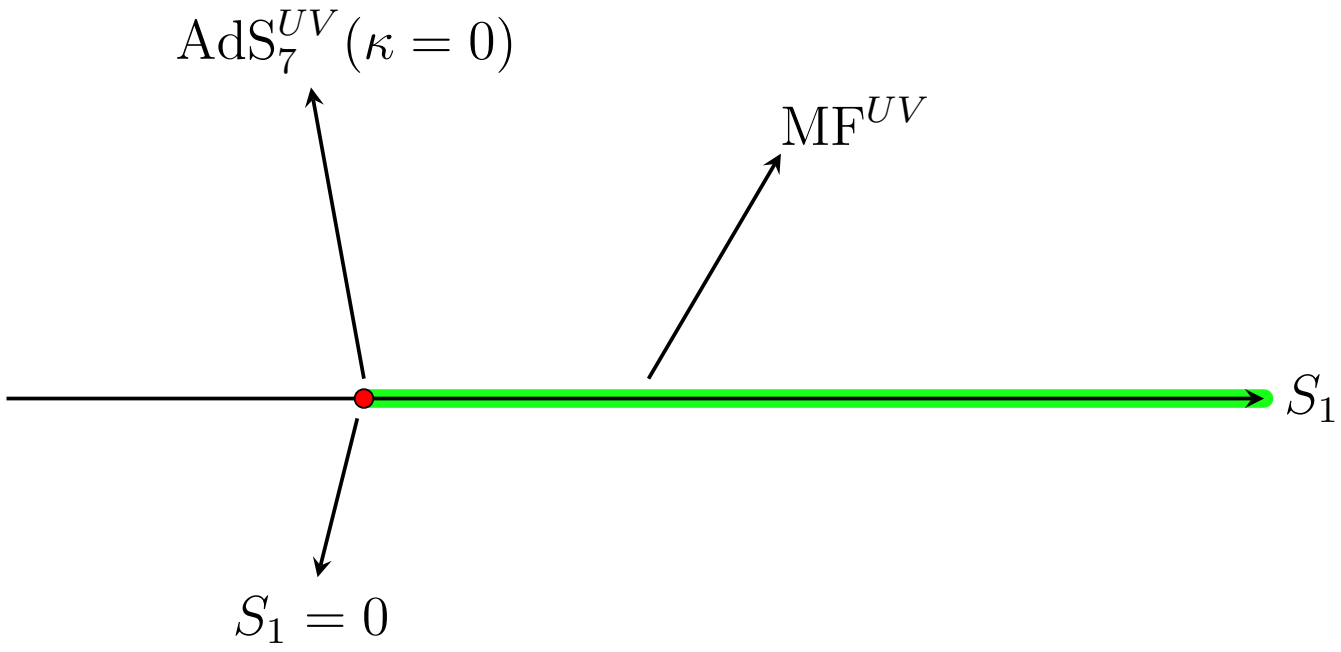
\begin{figure}[t]
	\centering
	\resizebox{0.6\textwidth}{!}{%
		\begin{tikzpicture}[
			>=stealth, 
			axis/.style={->, thick},
			arrow/.style={->, thick},
			point/.style={circle, draw=black, fill=red, inner sep=0pt, minimum size=4pt},
			rightpoint/.style={circle, draw=black, fill=blue, inner sep=0pt, minimum size=4pt},
			highlight/.style={line width=4pt, color=green, opacity=0.9, cap=round}
			]
			\coordinate (Origin) at (0,0);
			\coordinate (P1) at (-1.8, 0); 
			\coordinate (P2) at (5, 0);  
			\draw[highlight] (P1) -- (P2);
			\draw[axis] (-4.5,0) -- (5,0) node[right] {$S_1$};
			\node[point] at (P1) {};
			\draw[arrow] (P1) ++(0, 0.15) -- ++(-0.4, 2.2);
			\node[left] at (-0.5, 2.7) {$\text{AdS}_7^{{UV}}(\k=0)$};
			\draw[arrow] (P1) ++(-0.05, -0.15) -- ++(-0.3, -1.2);
			\node[below] at (-2.2, -1.35) {$S_1=0$};
			\coordinate (MidPoint) at (0.8, 0);
			\draw[arrow] (MidPoint) ++(-0.45, 0.15) -- ++(1, 1.7);
			\node[right] at (1.2, 2.1) {$\text{MF}^{{UV}}$};
		\end{tikzpicture}
	}
	\caption{\footnotesize{
			Phase structure of solutions possessing a regular AdS$_7^{IR}$ end-point as a function of the parameter $S_1$. The green highlighted segment corresponds to solutions with an F$^{UV}$ boundary. At the lower critical point ($S_1=0$), there is a unique solution exhibiting an AdS$_7^{UV}(\k=0)$ boundary. For  $S_1<0$, all flows terminate at a singular end-point.
	}}\label{TF2}
\end{figure}

Focusing exclusively on solutions that possess an AdS$_7^{UV}$ boundary, we must fix $S_1=0$. As previously mentioned, this corresponds exactly to the global AdS$_7$ background. The renormalized free energy for this configuration vanishes identically. As established in \eqref{f7ir}, the IR contribution is zero; furthermore, because $\k=0$, equation \eqref{freg1x} dictates that there is no contribution from the UV boundary counter-terms either. Therefore
\be \label{Fr0}
F_{ren}^{AdS_7} = 0\,.
\ee

\paragraph*{Dominant solution:}

To determine the thermodynamically favored ground state, we must compare the renormalized free energies of the available phases: the W$^{IR}$--AdS$_7^{UV}$ phase \eqref{Fr}, the MD$_2^{IR}$--AdS$_7^{UV}$ phase \eqref{FrN}, and the global AdS$_7$ vacuum \eqref{Fr0}.

First, it is immediately clear that both the W$^{IR}$ and MD$_2^{IR}$ geometries unconditionally dominate over the global AdS$_7$ phase. Their free energies are strictly negative for any non-zero physical parameters, making them always lower than that of the pure AdS$_7$ solution ($F_{ren} < 0 = F_{ren}^{AdS_7}$). From a holographic perspective, this is physically expected. The $\k=0$ condition implies that the dual field theory resides on a flat background. The W$^{IR}$ and MD$_2^{IR}$ geometries represent thermal plasma states (associated with the decoupling limit of non-extremal D$_4$-branes). Because there is no Hawking-Page transition for flat boundaries, these thermal states are unconditionally favored over the empty vacuum.

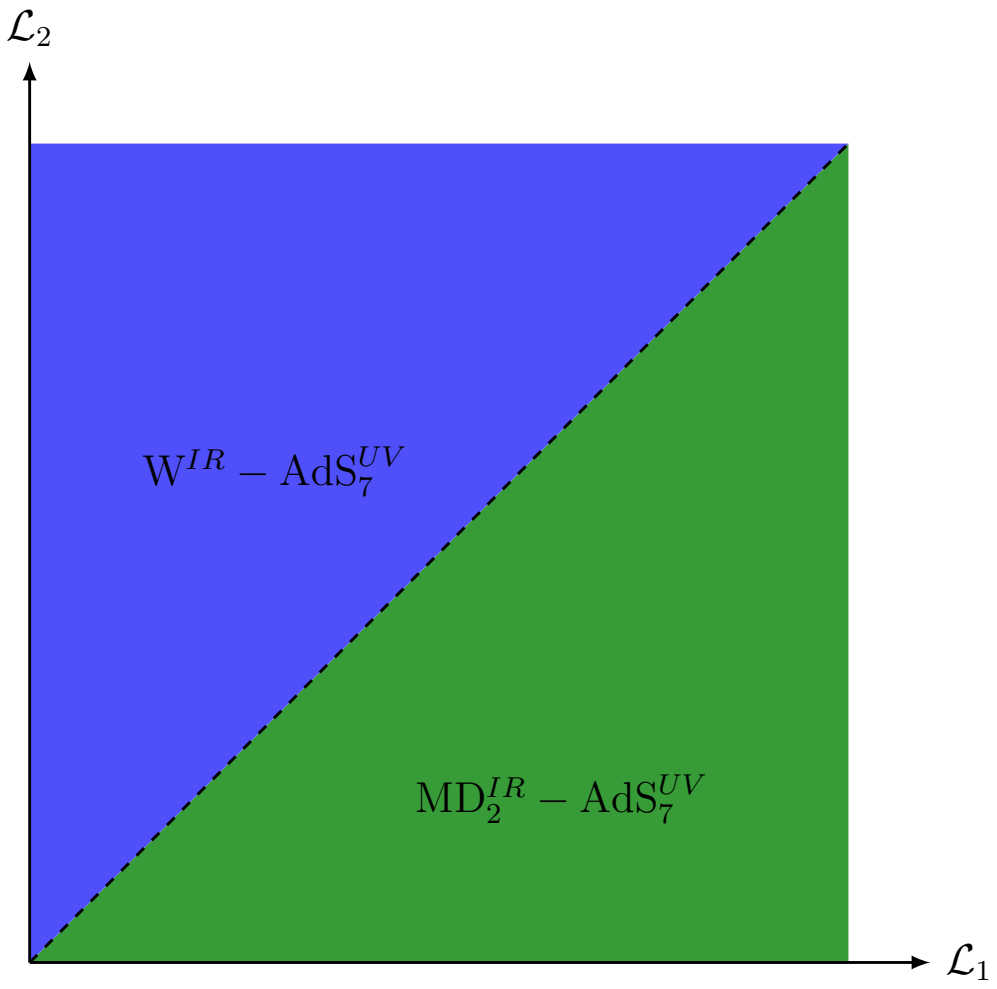
\begin{figure}[htbp]
	\centering
	\resizebox{0.45\textwidth}{!}{%
		\begin{tikzpicture}[x=1cm, y=1cm]
		\def\RegionTextSize{\normalsize} 
		\def\AxisTextSize{\normalsize}  
		\definecolor{myblue}{RGB}{80, 80, 250}
		\definecolor{mygreen}{RGB}{55, 155, 55}
		\definecolor{myred}{RGB}{220, 50, 50}
		\def\W{8} 
		\def\H{8}
		\fill[mygreen] (0,0) -- (\W,0) -- (\W,\H) -- cycle;
		\fill[myblue] (0,0) -- (0,\H) -- (\W,\H) -- cycle;
		\draw[dashed,thick, black] (0,0) -- (\W,\H);
		\draw[thick, -latex] (0,0) -- (\W + 0.8, 0)
		node[right] {\AxisTextSize $ \mathcal{L}_1$};
		\draw[thick, -latex] (0,0) -- (0, \H + 0.8)
		node[above] {\AxisTextSize $ \mathcal{L}_2$};
		\node at (0.3*\W, 0.6*\H) {\RegionTextSize W$^{IR} - \text{AdS}_7^{UV}$};
		\node at (0.65*\W, 0.2*\H) {\RegionTextSize MD$_2^{IR} - \text{AdS}_7^{UV}$};
		\end{tikzpicture}
	}
	\caption{\footnotesize{Phase diagram detailing the thermodynamically dominant solutions in the parameter space of the dimensionless UV parameters $( \mathcal{L}_1,  \mathcal{L}_2)$ for spatial slices with $\k=0$. The blue upper-triangular region ($ \mathcal{L}_2 >  \mathcal{L}_1$) represents the parameter space where the W$^{IR}$--AdS$_7^{UV}$ geometry is the favored ground state. The red lower-triangular region ($ \mathcal{L}_1 >  \mathcal{L}_2$) marks where the MD$_2^{IR}$--AdS$_7^{UV}$ geometry dominates. The dashed diagonal line indicates a first-order phase transition at $ \mathcal{L}_1 =  \mathcal{L}_2$, where the renormalized free energies of the two phases are exactly equal. Note that both of these phases possess strictly negative free energies, meaning the global AdS$_7$ vacuum is never the preferred state anywhere in this diagram.}}
	\label{fdk0}
\end{figure}

Next, we must determine which of the two thermal states (W$^{IR}$ or MD$_2^{IR}$) is dominant for a given set of boundary parameters. Comparing \eqref{Fr} and \eqref{FrN}, we observe that the preferred phase depends entirely on the ratio of the dimensionless UV parameters, $ \mathcal{L}_1$ and $ \mathcal{L}_2$. Setting $F^{\text{W}^{IR}-\text{AdS}_{7}^{UV}}_{ren} = F^{\text{MD}_2^{IR}-\text{AdS}_{7}^{UV}}_{ren}$ reveals a phase boundary at exactly $ \mathcal{L}_1 =  \mathcal{L}_2$.
\begin{itemize}
	\item When $ \mathcal{L}_2 >  \mathcal{L}_1$, the W$^{IR}$--AdS$_7^{UV}$ solution has a more negative free energy and is thus thermodynamically preferred.
	\item When $ \mathcal{L}_1 >  \mathcal{L}_2$, the MD$_2^{IR}$--AdS$_7^{UV}$ solution becomes the dominant ground state.
\end{itemize}
This exchange of dominance indicates a first-order phase transition in the dual field theory, driven by the geometry of the compactified cycles, as illustrated in the phase diagram in figure \ref{fdk0}, this was first found in \cite{Witten-1}.

While the W$^{IR}$--AdS$_7^{UV}$ and MD$_2^{IR}$--AdS$_7^{UV}$ geometries dominate the interior of the phase diagram for all finite boundary parameters, it is instructive to determine where the global AdS$_7$ vacuum fits into this thermodynamic picture. Because the pure AdS$_7$ solution possesses an identically zero renormalized free energy ($F_{ren}^{AdS_7} = 0$), it can only become thermodynamically competitive when the free energies of the thermal phases also vanish. Evaluating the free energies along the diagonal phase transition line where the W$^{IR}$ and MD$_2^{IR}$ geometries are degenerate ($ \mathcal{L}_1 =  \mathcal{L}_2 \equiv  \mathcal{L}$), we find that $F_{ren} \propto -1/ \mathcal{L}^4$. Consequently, the free energies of these thermal states approach zero strictly in the infinite limit. Therefore, the global AdS$_7$ vacuum manifests as a coexisting phase strictly at the asymptotic limit $ \mathcal{L}_1,  \mathcal{L}_2 \to \infty$. This is the de-compactification  limit, in which the six-dimensional manifold is flat.

\section{Geometries with AdS$_7^{UV}$ boundary: $\k=1$} \label{RG1}
As previously investigated in eleven dimensions, there are three types of IR end-points that flow toward the AdS$_7$ UV fixed point.

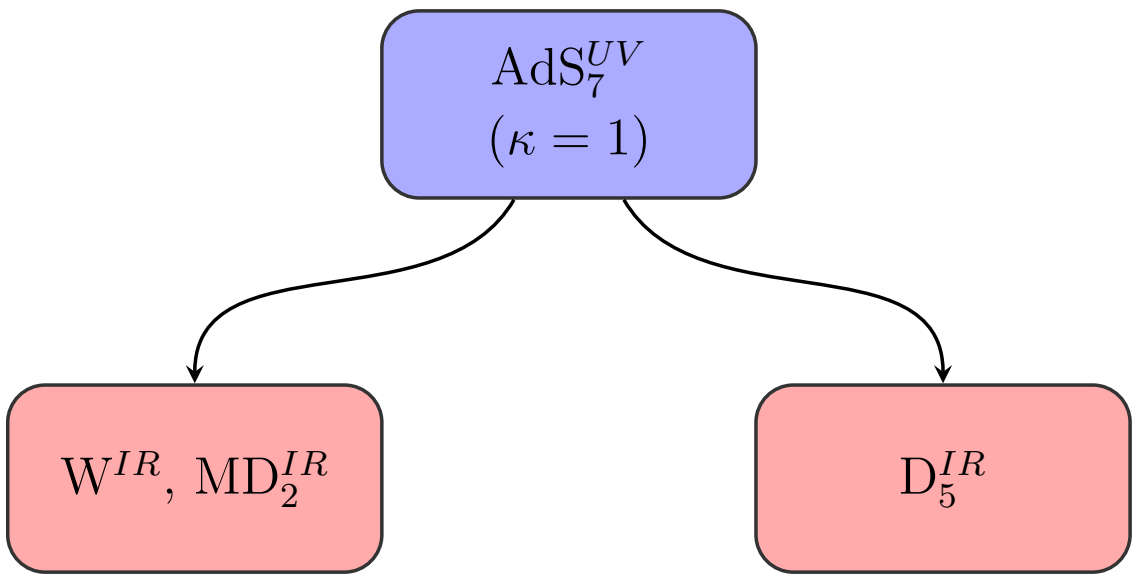
\begin{figure}[ht]
	\centering
	\resizebox{0.5\textwidth}{!}{%
		\begin{tikzpicture}[
			uvnode/.style={rectangle, rounded corners=3mm, draw=black!80, fill=blue!33, thick, minimum width=3cm, minimum height=1.5cm, align=center},
			irnode/.style={rectangle, rounded corners=3mm, draw=black!80, fill=red!33, thick, minimum width=3cm, minimum height=1.5cm, align=center},
			flow/.style={->, >=stealth, thick}
			]
			\node[uvnode] (UV) at (0,0) {AdS$_7^{UV}$ \\ $(\kappa = 1)$};
			\node[irnode] (IR1) at (-3, -3) {W$^{IR}$, MD$_2^{IR}$};
			\node[irnode] (IR2) at (3, -3) {D$_5^{IR}$};
			\draw[flow] (UV) to[out=240, in=90] node[left, xshift=-0.2cm] {} (IR1);
			\draw[flow] (UV) to[out=300, in=90] node[right, xshift=0.2cm] {} (IR2);
		\end{tikzpicture}
	}\caption{\footnotesize{Three distinct classes of solutions with an AdS$_7$ UV boundary ($\k=1$).}}
\end{figure}

In the following, we  analyze the behavior of these solutions as the IR parameters vary, and subsequently determine the physical parameters of the dual field theories.

\subsection{Solutions with W$^{IR}$ end-point}\label{RGW1}

\begin{figure}[htb]
	\centering
	\begin{subfigure}{0.48\textwidth}
		\centering
		\includegraphics[width=\textwidth]{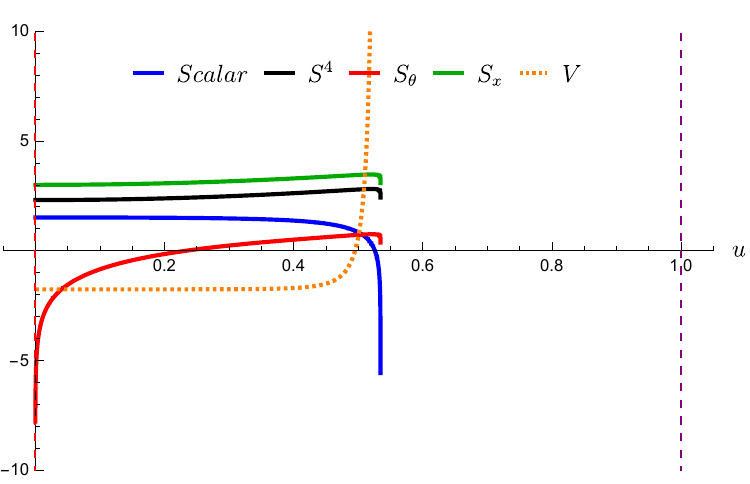}
		\caption{$\phi_{ir}=1.51$}
		\label{xf1}
	\end{subfigure}
	\hfill
	\begin{subfigure}{0.48\textwidth}
		\centering
		\includegraphics[width=\textwidth]{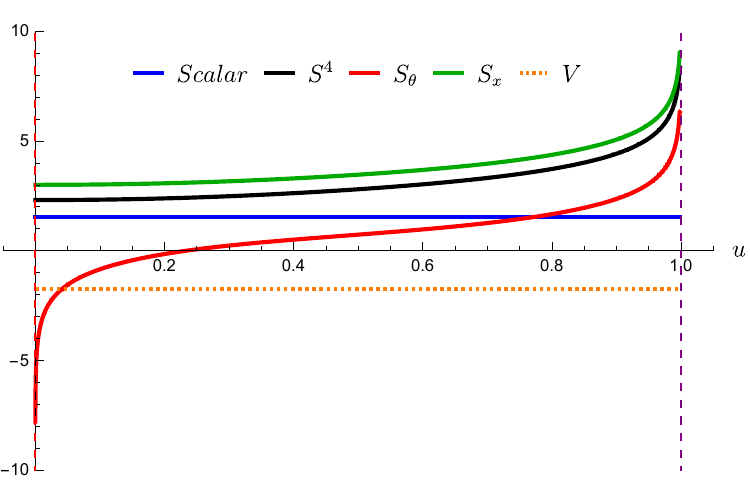}
		\caption{$\phi^c_{ir}=1.52$}
		\label{xf2}
	\end{subfigure}
	\begin{subfigure}{0.48\textwidth}
		\centering
		\includegraphics[width=\textwidth]{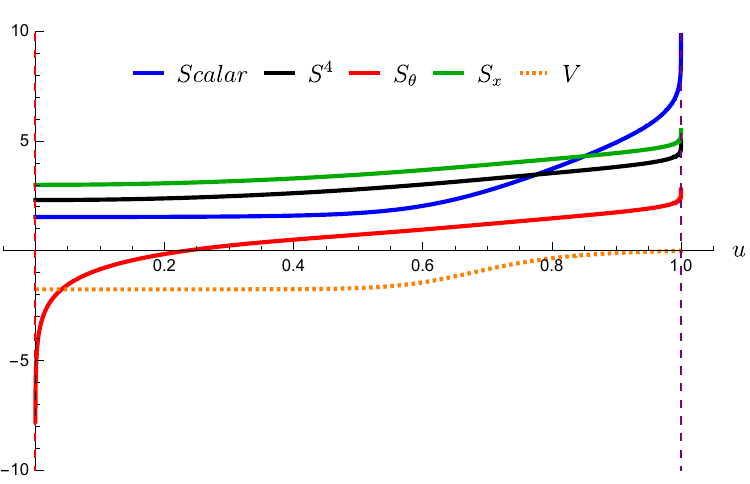}
		\caption{$\phi_{ir}=1.53$}
		\label{xf3}
	\end{subfigure}
	\hfill
	\begin{subfigure}{0.48\textwidth}
		\centering
		\includegraphics[width=\textwidth]{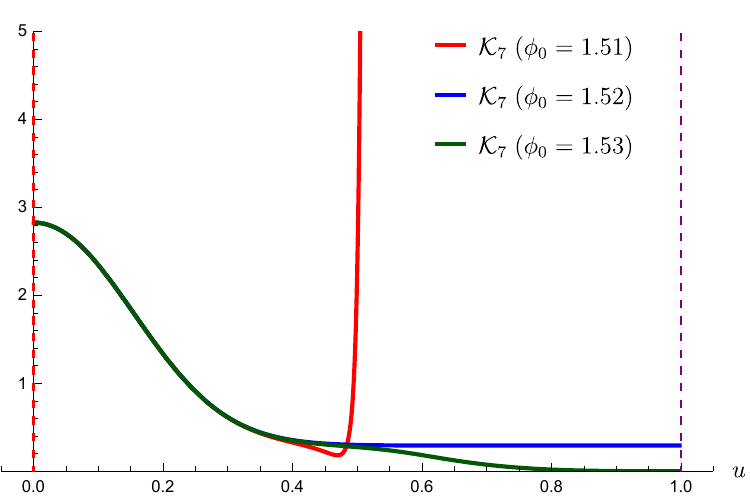}
		\caption{}
		\label{kk1}
	\end{subfigure}
	\caption{\footnotesize{
			Numerical solutions with a regular W$^{IR}$ and $\k=1$ end-point located at $u=0$.
			The parameters $w_1$, $w_3$, and the charge are kept fixed, with $Q=10$, while $\phi_{ir}$ is varied. Figure \ref{xf1} corresponds to $\phi_{ir}<\phi_{ir}^c$, for which the solution terminates at a singular end-point before reaching the UV boundary ($u<1$). Figure \ref{xf2} shows the critical solution, $\phi_{ir}=\phi_{ir}^c$, which asymptotes to an AdS$_7^{UV}$ boundary at $u=1$. Figure \ref{xf3} corresponds to $\phi_{ir}>\phi_{ir}^c$, where the solution instead approaches an MF$^{UV}$ boundary at $u=1$. }}
	\label{XF2}
\end{figure}

For solutions featuring a W$^{IR}$ end-point, the corresponding asymptotic expansions are provided in \eqref{Exp71f}--\eqref{Exp71V}. Keeping the charge $Q$ fixed, the independent IR parameters are
$
\{\phi_{ir},\, w_1,\, w_3\},
$
which span a three-dimensional parameter space of solutions.
Exploring this space reveals the following properties, which hold independently of the $w_1$ and $w_3$ parameters:

\begin{itemize}
	\item \textbf{Singular solutions ($\phi_{ir} < \phi_{ir}^c$):}
		For $\phi_{ir}<\phi_{ir}^c$, the solution ends at a singular point located at $u<1$, as demonstrated in figure \ref{xf1}. At this point, all scale factors and $e^{2\o_1}$ vanish.
	
	\item \textbf{Critical solutions ($\phi_{ir} = \phi_{ir}^c$):}
	At the critical value $\phi_{ir}=\phi_{ir}^c$, the geometry successfully reaches an AdS$_7^{UV}$ boundary (see figure \ref{xf2}). In this scenario, the potential \eqref{red78} remains constant, as indicated by the orange dashed curve.
	
	\item \textbf{MF$^{UV}$ boundary solutions ($\phi_{ir} > \phi_{ir}^c$):}
	For $\phi_{ir}>\phi_{ir}^c$, the solution instead approaches an MF$^{UV}$ boundary, as illustrated in figure \ref{xf3}. In this regime, the scalar potential approaches zero and we have an asymptotically flat geometry.
\end{itemize}

\paragraph*{Physical UV boundary parameters:}

Having obtained the solutions stretching between the IR and UV, one can extract the physical UV parameters of the dual CFT by using the expansions of the solutions near the fixed points.

\begin{figure}[t]
	\centering
	\begin{subfigure}{0.48\textwidth}
		\centering
		\includegraphics[width=\textwidth]{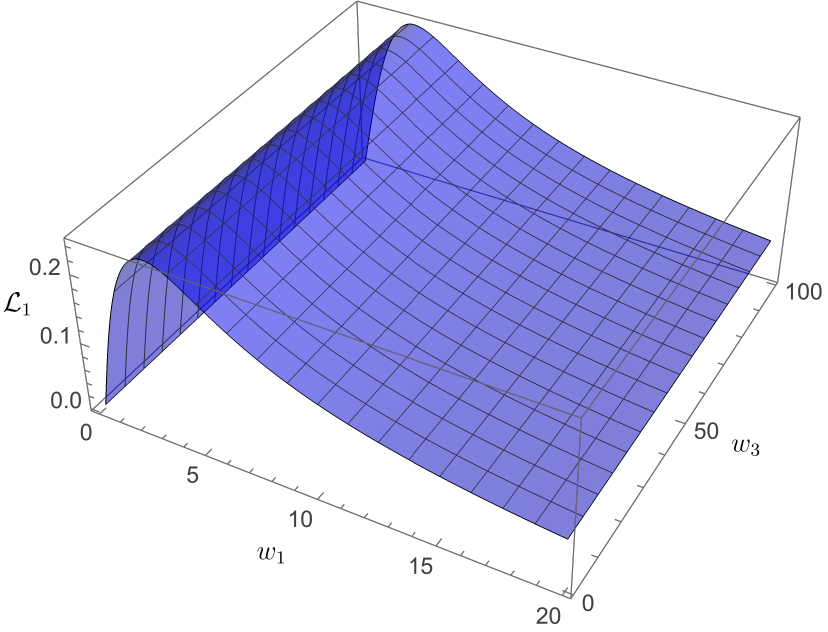}
		\caption{}
		\label{bf1}
	\end{subfigure}
	\hfill
	\begin{subfigure}{0.48\textwidth}
		\centering
		\includegraphics[width=\textwidth]{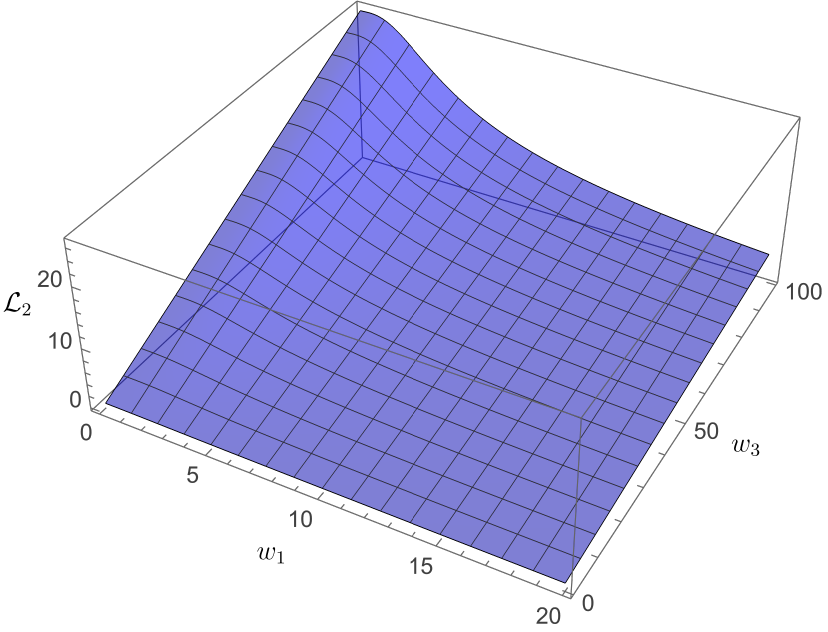}
		\caption{}
		\label{bf2}
	\end{subfigure}
	\begin{subfigure}{0.48\textwidth}
		\centering
		\includegraphics[width=\textwidth]{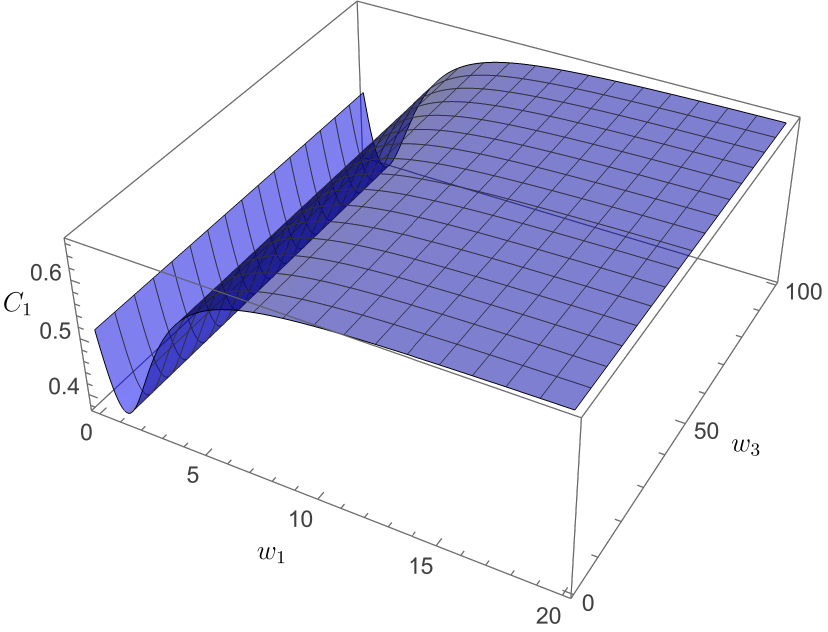}
		\caption{}
		\label{bf3}
	\end{subfigure}
	\hfill
	\begin{subfigure}{0.49\textwidth}
		\centering
		\includegraphics[width=\textwidth]{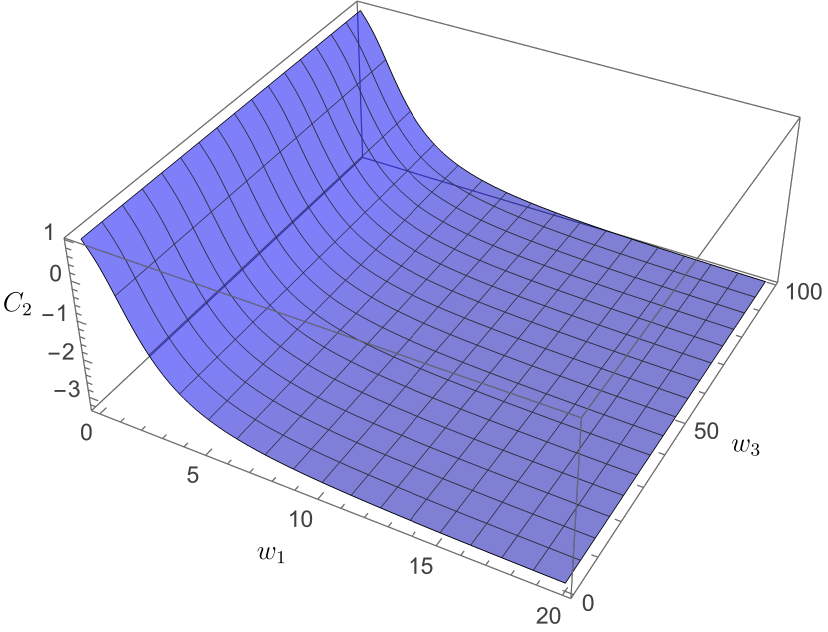}
		\caption{}
		\label{bf4}
	\end{subfigure}
	\begin{subfigure}{0.48\textwidth}
		\centering
		\includegraphics[width=\textwidth]{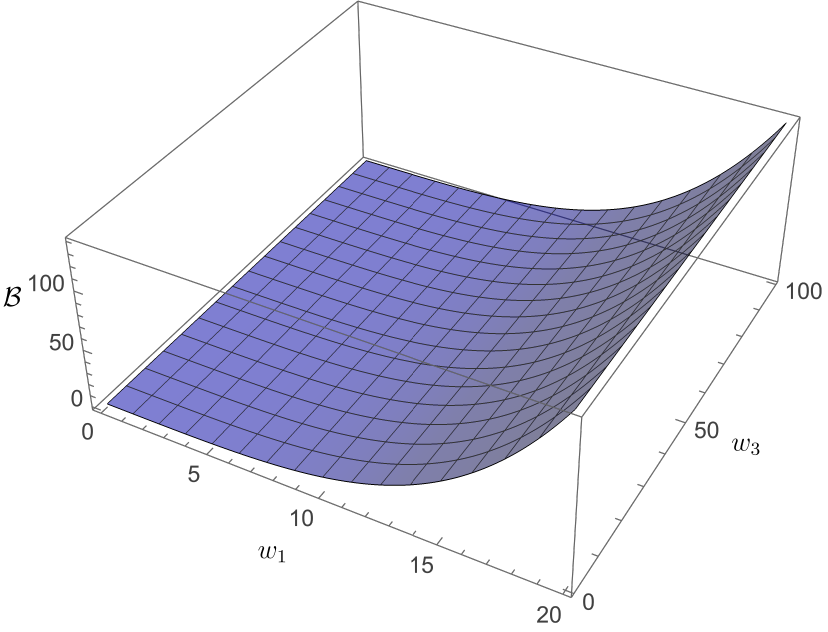}
		\caption{}
		\label{bf5}
	\end{subfigure}
	\hfill
	\begin{subfigure}{0.5\textwidth}
		\centering
		\includegraphics[width=\textwidth]{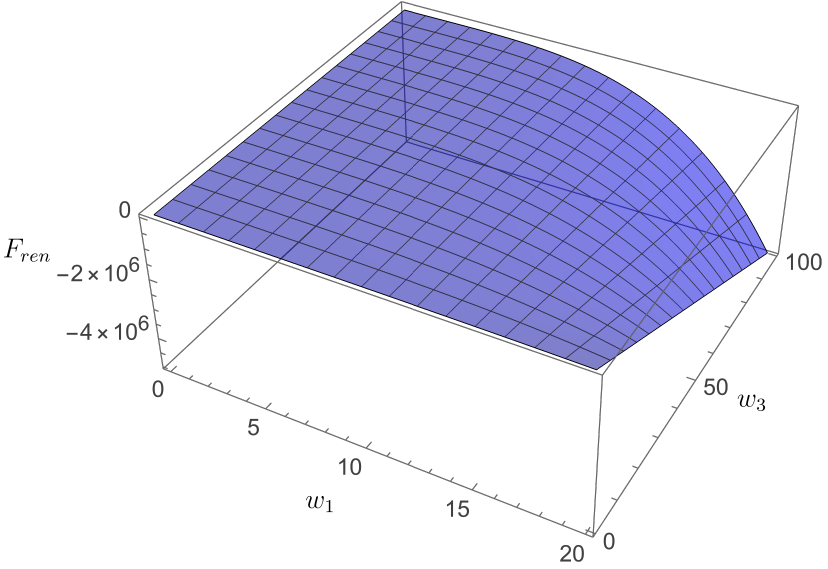}
		\caption{}
		\label{bf6}
	\end{subfigure}
	\caption{\footnotesize{For a fixed value of $Q=10$ and for solutions with W$^{IR}(\k=1)$ end-point, the physical parameters at UV boundary (AdS$_7^{UV}$) are sketched in terms of IR parameter $w_1$ and $w_3$.}}
	\label{BF1}
\end{figure}

As mentioned above, restricting the initial condition to $\phi_{ir}=\phi^c_{ir}$ yields geometries interpolating from W$^{IR}$ to AdS$_7^{UV}$ (see figure \ref{xf2} for an example). The behavior of the corresponding UV parameters is depicted in figure \ref{BF1}. To generate these plots, we utilized the UV expansions in \eqref{Exp77g} to extract $u_1, u_2, u_3, C_1,$ and $C_2$. The coefficient $C_3$ in \eqref{Exp77f} is automatically zero because the scalar field does not run in this geometry (the fixed point is located exactly at the minimum of the potential).

\begin{itemize}
	\item Figures \ref{bf1} and \ref{bf2} illustrate how the dimensionless parameters $ \mathcal{L}_1$ and $ \mathcal{L}_2$, defined as
	\be\label{R1R2W}
	 \mathcal{L}_1 = \frac{u_2}{u_1} \frac{r_\theta}{r_4}= \frac{R_{\theta}}{R_{4}}
	\sp  \mathcal{L}_2 = \frac{u_3}{u_1} \frac{\ell_s}{r_4} = \frac{R_{11}}{R_{4}}\,,
	\ee
	behave as functions of the IR parameters $w_1$ and $w_3$.
	As figure \ref{bf1} shows, $ \mathcal{L}_1$ goes to zero either as $w_1\rightarrow 0$ or at large values of $w_1$, and its value is strictly independent of $w_3$. It attains a maximum value that depends solely on the fixed charge $Q$. Conversely, figure \ref{bf2} indicates that $ \mathcal{L}_2$ vanishes when $w_3\rightarrow 0$ at each fixed value of $w_1$. For small values of $w_1$ and large values of $w_3$, this curvature diverges to infinity.
	
	\item The metric deformation coefficients $C_1$ and $C_2$, which are related to the vev of the boundary energy-momentum tensor (see \eqref{ExpT2}), are plotted in figures \ref{bf3} and \ref{bf4}. Both coefficients are independent of $w_3$ and remain finite everywhere, specifically as $w_1\rightarrow 0$. They also asymptotically approach a fixed constant when $w_1$ becomes very large. These constants are identical with the values we found in \eqref{CW0} for W$^{IR}$--AdS$_7^{UV}$ solutions with $\k=0$.
	
	\item The expansion constant $\mathcal{B}$ defined in \eqref{BADS} exhibits monotonic growth with increasing $w_1$, as seen in figure \ref{bf5}. Its value is computed by solving \eqref{Ueq} and imposing the boundary condition $u_{ir}=0$ in \eqref{UW}.
	
	\item Because we have set $u_{ir}=0$, the renormalized free energy, $F_{ren}$, receives contributions from both the UV boundary and IR end-point, i.e.,
	\be \label{fren}
	F_{ren} = F_{UV}^{ren} + F_{IR}
	=
	\ell^5 M_p^5\, V_6  \mathcal{L}_1  \mathcal{L}_2 \left( 4 \mathcal{B} - \frac{9 }{200} \right)- \frac13 M_p^5 \ell_s r_4^4 V_6  w_1^4 w_3\,.
	\ee
	Figure \ref{bf6} demonstrates that the free energy grows rapidly to large negative values when both $w_1$ and $w_3$ become large, while $F_{ren}\rightarrow 0$ as $w_1\rightarrow 0$. This behavior is consistent with \eqref{fren} and figures \ref{bf1} and \ref{bf2}: at a constant finite value of $w_3$, as $w_1\rightarrow 0$, the IR contribution vanishes, and the UV part also tends to zero because $ \mathcal{L}_1\rightarrow 0$.
\end{itemize}

\begin{figure}[t]
	\centering
	\begin{subfigure}{0.48\textwidth}\hspace{0.2cm}
		\centering
		\includegraphics[width=\textwidth]{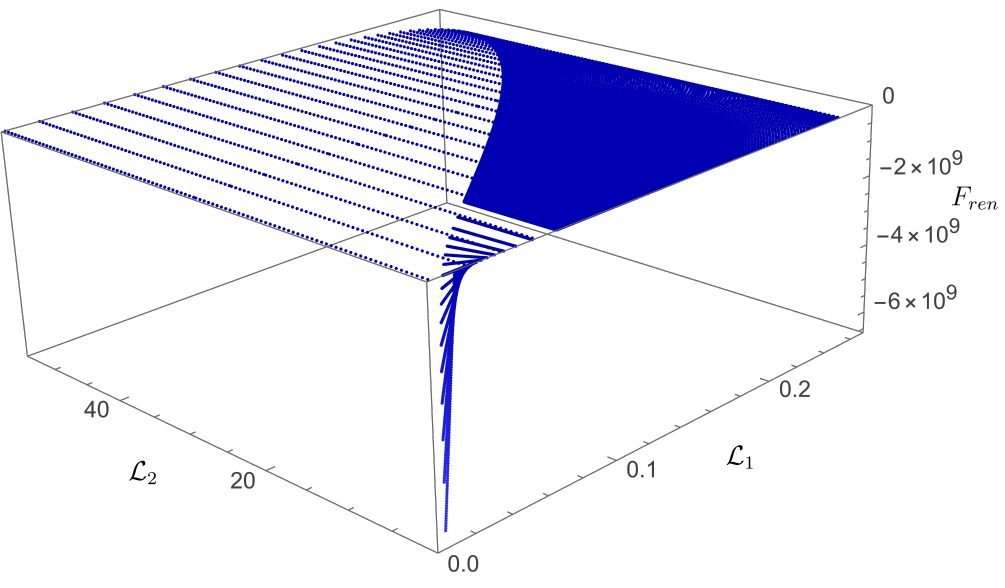}
		\caption{}
		\label{bf7}
	\end{subfigure}
	\hfill
	\begin{subfigure}{0.48\textwidth}\hspace{0.2cm}
		\centering
		\includegraphics[width=\textwidth]{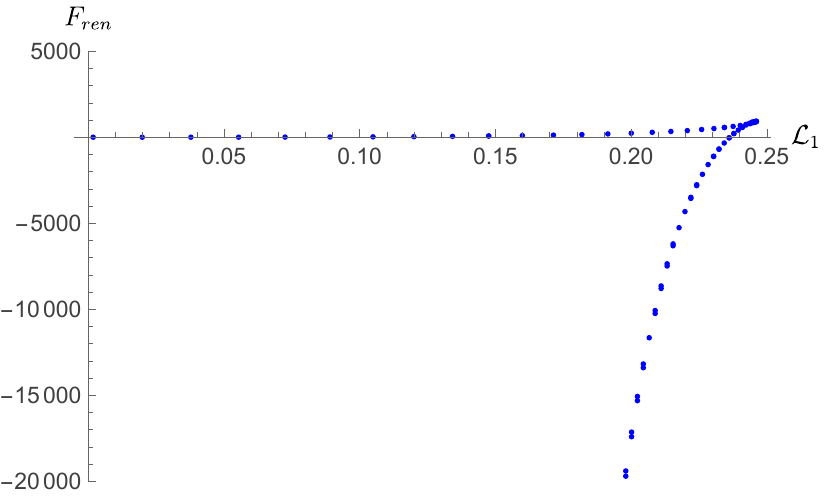}
		\caption{}
		\label{bf7z}
	\end{subfigure}
	\caption{\footnotesize{(a) Evolution of the renormalized free energy for W$^{IR}$--AdS$_7^{UV}$ solutions as a function the dimensionless curvatures $ \mathcal{L}_1$ and $ \mathcal{L}_2$. (b) At a fixed $ \mathcal{L}_2\approx 20$, $F_{ren}$ is sketched vs. $ \mathcal{L}_1$.}}
	\label{BF2}
\end{figure}

\begin{figure}[t]
	\centering
	\centering
	\includegraphics[width=0.5\textwidth]{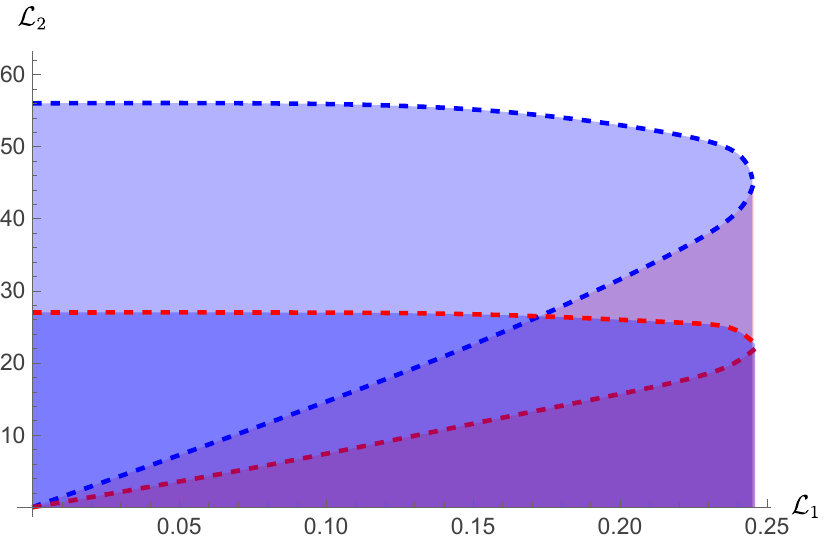}
	\caption{\footnotesize{Projection of the figure \ref{BF2} onto the $( \mathcal{L}_1,  \mathcal{L}_2)$ plane, illustrating the domain of the double-valued free energy $F_{ren}$. The shaded region bounded between the red dashed curves and the $ \mathcal{L}_1$--axis corresponds to the parameter range $0 < w_3 < 100$, while the extended region bounded by the blue dashed curve corresponds to $0 < w_3 < 200$. As $w_3$ increases, the allowed region expands, confirming that $F_{ren}$ possesses two distinct branches everywhere within the valid parameter space.}}
	\label{BF3}
\end{figure}

Figure \ref{BF2} further explores the properties of the renormalized free energy in terms of the dimensionless curvatures $ \mathcal{L}_1$ and $ \mathcal{L}_2$.
As can be seen in panel (a) for general values of curvature and in panel (b) for a fixed value of $ \mathcal{L}_2$, the free energy appears to be a double-valued function of dimensionless curvatures.
When $w_1\rightarrow 0$ (which corresponds to $ \mathcal{L}_1\rightarrow 0$), the free energy tends to zero. Conversely, when $w_1\rightarrow \infty$ (where again $ \mathcal{L}_1\rightarrow 0$), $F_{ren}\rightarrow -\infty$.

It should be noted that figure \ref{BF2} seemingly displays regions near the boundaries where $F_{ren}$ has a single value, but this is an artifact of the finite parameter range plotted. To demonstrate that there are two possible branches for $F_{ren}$ at every point in the allowed $( \mathcal{L}_1,  \mathcal{L}_2)$ plane, we present figure \ref{BF3}, which projects the surface onto the base plane (dropping the $F_{ren}$-axis). In this figure, restricting the parameter to $0<w_3<100$ yields the inner shaded region delimited by the red dashed boundary. Expanding the range to $0<w_3<200$ extends the covered domain to the region enclosed by the blue dashed boundary. As $w_3$ increases further, this region continues to expand, confirming the double-valued nature of the free energy over the entire physically accessible parameter space.

\begin{figure}[t]
	\centering
	\begin{subfigure}{0.48\textwidth}
		\centering
		\includegraphics[width=\textwidth]{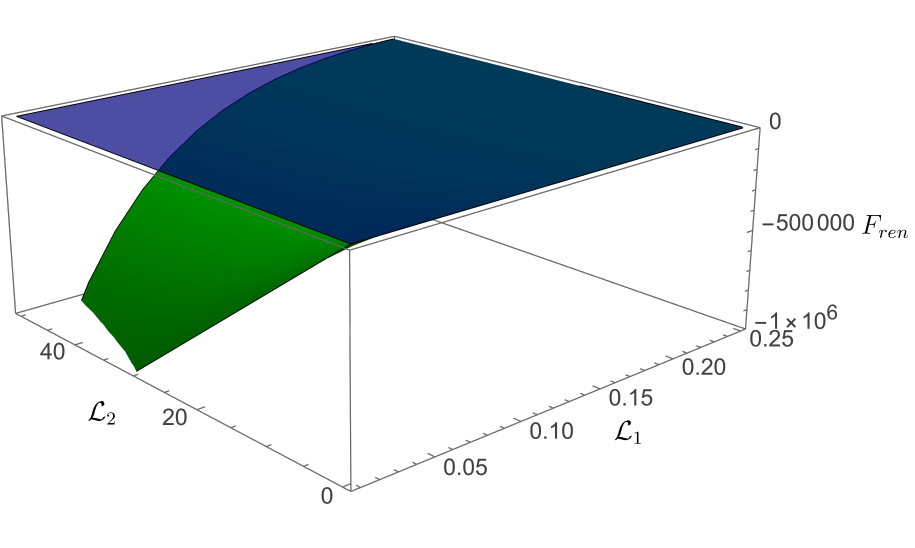}
		\caption{}
		\label{np1}
	\end{subfigure}
	\hfill
	\begin{subfigure}{0.48\textwidth}
		\centering
		\includegraphics[width=\textwidth]{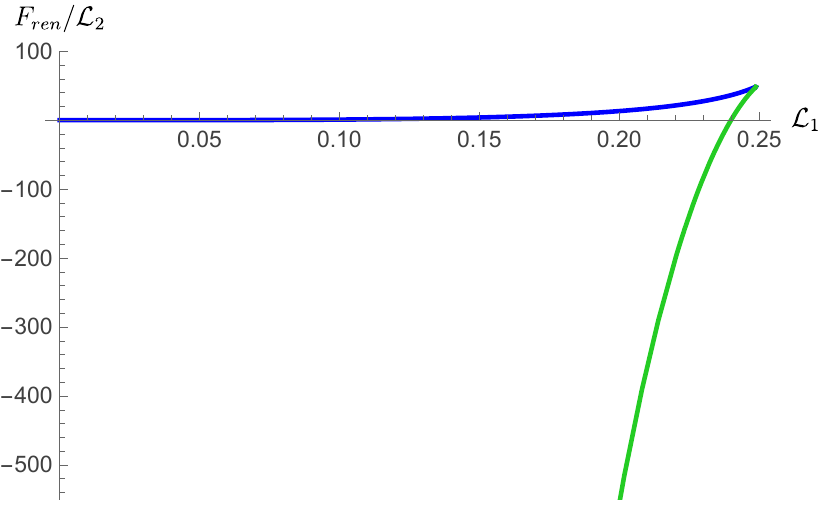}
		\caption{}
		\label{np2}
	\end{subfigure}
	\caption{\footnotesize{(a) Evolution of the renormalized free energy for W$^{IR}$--AdS$_7^{UV}$ solutions as a function the dimensionless curvatures $ \mathcal{L}_1$ and $ \mathcal{L}_2$. (b)  $F_{ren}/\mathcal{L}_2$ is sketched as a function of $ \mathcal{L}_1$.}}
	\label{NP}
\end{figure}

As a numerical approximation near small values of $w_1$ and $w_3$ we have found the following functions for physical parameters in the UV
\begin{gather}
u_1 \approx 1.996 + 0.256 w_1 + 0.052 w_1^2 \,, \nn \\
u_2 \approx 0.009 + 0.390 w_1 - 0.042 w_1^2 \,, \nn \\
u_3 \approx \left(0.547 + 0.081 w_1 - 0.008 w_1^2\right) w_3\,.
\end{gather}
\begin{gather}
C_1 \approx 0.519 - 0.312 w_1 + 0.217 w_1^2 - 0.049 w_1^3 + 0.004 w_1^4\,, \nn \\
C_2 \approx 0.952 - 0.575 w_1 - 0.439 w_1^2 + 0.147 w_1^3 - 0.013 w_1^4\,, \nn \\
\mathcal{B} \approx 0.0109 + 0.0002 w_1 + 0.0061 w_1^2 + 0.0001 w_1^3 + 0.0008 w_1^4\,.
\end{gather}
Using the approximations above, one finds that the free energy is given by
\be
F_{ren} = f(w_1) w_3 = g(\mathcal{L}_1) \mathcal{L}_2\,.
\ee
where $f$ and $g$ are some complicated functions with two branches.
We have sketched free energy for these branches (in blue and green) in figure \ref{NP}.

\subsection{Solutions with D$_5^{IR}$ end-point}\label{RGD1}

We now analyze another type of solutions, which feature a regular D$_5^{IR}$ end-point in the infrared. For geometries terminating at a D$_5^{IR}$ end-point, the corresponding asymptotic expansions are given in equations \eqref{Exp73f}--\eqref{Exp73V}. At fixed charge $Q$, the system is characterized by three independent IR parameters,
$
\{\phi_{ir}, w_2, w_3\}
$.

\begin{figure}[t]
	\centering
	\begin{subfigure}{0.48\textwidth}
		\centering
		\includegraphics[width=\textwidth]{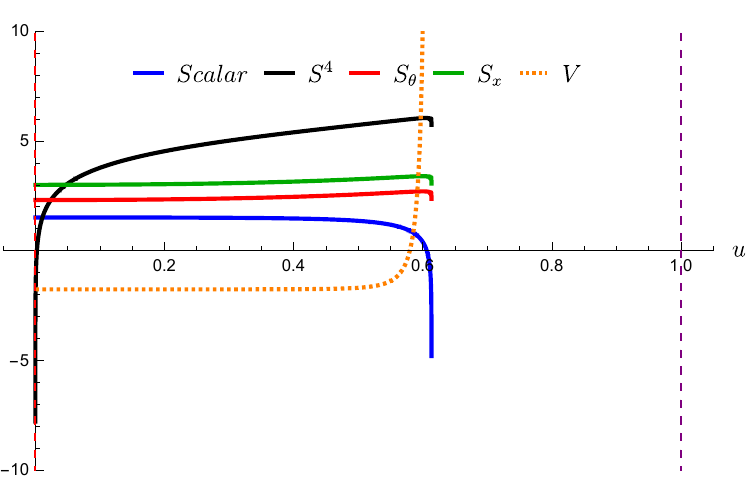}
		\caption{$\phi_{ir}=1.51$}
		\label{Df1}
	\end{subfigure}
	\hfill
	\begin{subfigure}{0.48\textwidth}
		\centering
		\includegraphics[width=\textwidth]{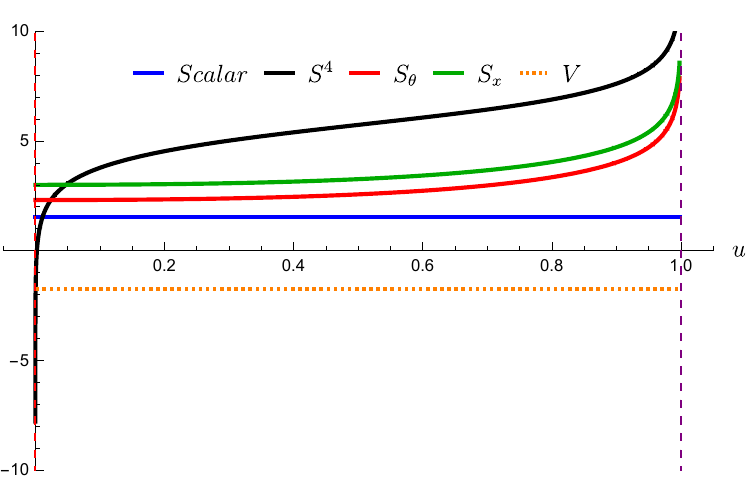}
		\caption{$\phi^c_{ir}=1.52$}
		\label{Df2}
	\end{subfigure}
	\begin{subfigure}{0.48\textwidth}
		\centering
		\includegraphics[width=\textwidth]{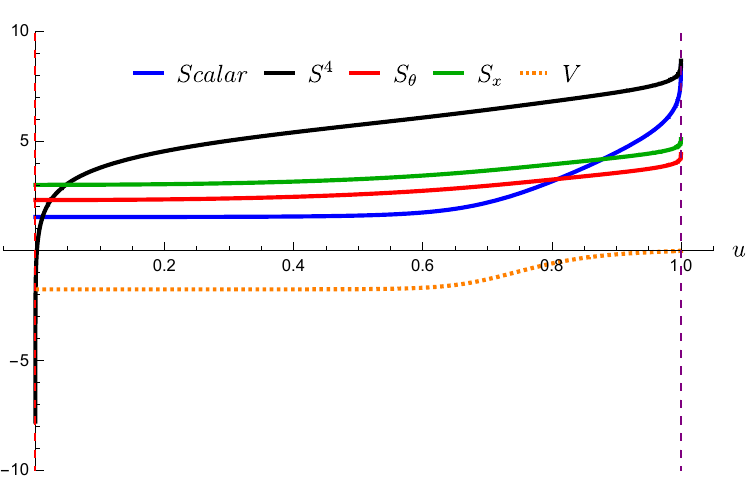}
		\caption{$\phi_{ir}=1.53$}
		\label{Df3}
	\end{subfigure}
	\hfill
	\begin{subfigure}{0.48\textwidth}
		\centering
		\includegraphics[width=\textwidth]{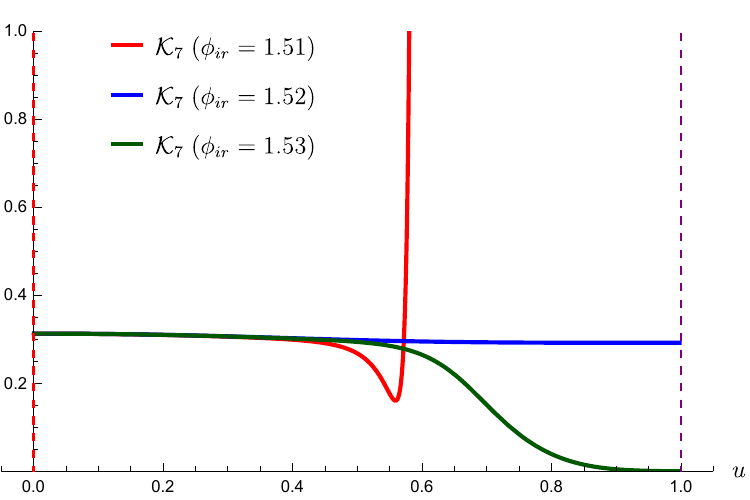}
		\caption{}
		\label{kkw}
	\end{subfigure}
	\caption{\footnotesize{
			Numerical solutions with a regular D$_5^{IR}$ end-point located at $u=0$.
			The parameters $w_2$, $w_3$, and the charge are kept fixed ($Q=10$), while $\phi_{ir}$ is varied. (a) For $\phi_{ir}<\phi_{ir}^c$, the solution terminates at a singular end-point at $u<1$, driven by a diverging potential. (b) The critical solution, $\phi_{ir}=\phi_{ir}^c$, which smoothly approaches an AdS$_7^{UV}$ boundary at $u=1$. (c) For $\phi_{ir}>\phi_{ir}^c$, the solution instead approaches an MF$^{UV}$ boundary at $u=1$. (d) Show the Kretschmann scalar for these solutions.}}
	\label{DF1}
\end{figure}

The behavior of these solutions under variations of the IR parameters closely resembles that of the solutions with a W$^{IR}$ end-point. Independently of $w_2$ and $w_3$, as illustrated in figure \ref{DF1}, the flow equations exhibit three distinct regimes depending on the value of $\phi_{ir}$:

\begin{itemize}
	\item \textbf{Singular solutions ($\phi_{ir} < \phi_{ir}^c$):} For values below the critical threshold, the numerical integration terminates prematurely at a coordinate $u < 1$. As shown in Figure \ref{Df1}, the scalar field (blue line) decreases sharply, while the potential $V$ (orange dotted line) diverges before the solution reaches the UV boundary, signaling the presence of a naked singularity.
	
	\item \textbf{Critical solutions ($\phi_{ir} = \phi_{ir}^c$):} At precisely the critical value, the geometry smoothly interpolates between the IR region and an asymptotic AdS$_7^{UV}$ boundary at $u=1$. Figure \ref{Df2} illustrates this well-behaved limit, in which the scale factors associated with the $S^4$, $S_\theta$, and $S_x$ geometries diverge with the appropriate behavior expected for AdS asymptotics.
	
	\item \textbf{MF$^{UV}$ boundary solutions ($\phi_{ir} > \phi_{ir}^c$):} For values above the critical threshold, the solutions successfully reach $u=1$. However, as shown in Figure \ref{Df3}, they asymptote to a different MF$^{UV}$ boundary solution, characterized by distinct asymptotic behaviors of the fields near $u=1$.
	
\end{itemize}

\begin{figure}[t]
	\centering
	\includegraphics[width=0.6\textwidth]{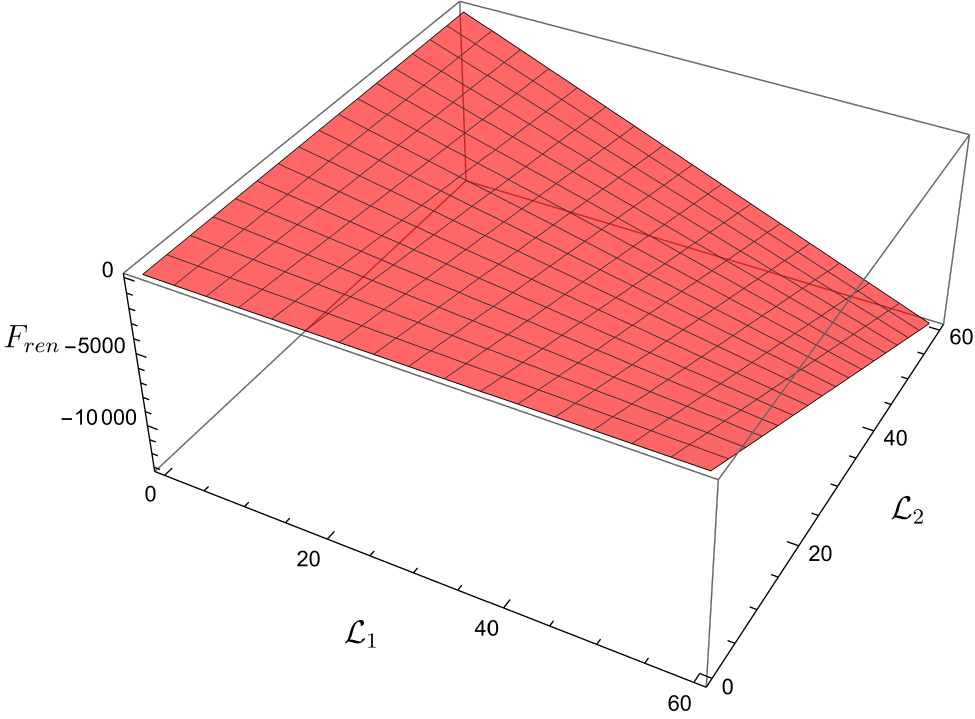}
	\caption{\footnotesize{Renormalized free energy, $F_{ren}$, shown as a monotonically decreasing function of the dimensionless curvatures $ \mathcal{L}_1$ and $ \mathcal{L}_2$.}}
	\label{Df7}
\end{figure}

\paragraph*{Physical UV boundary parameters:}

Once again we consider the critical solutions ($\phi_{ir} = \phi_{ir}^c$) at fixed charge $Q$ and investigate the parameter space spanned by $w_2$ and $w_3$. The following numerical results are obtained in units of $r_4=r_\theta=\ell_s=1$ and for $Q=10$, over a wide range of values of $w_2$ and $w_3$.

While $u_1$ remains constant, $u_2$ and $u_3$ depend linearly on $w_2$ and $w_3$, respectively, as follows
\be \label{uD5}
u_1 \approx 2.0252 \sp u_2 \approx 0.5507 w_2 \sp u_3 \approx 0.5507 w_3\,.
\ee
Both vevs and $\mathcal{B}$ remain fixed
\be \label{CBD5}
C_1 \approx 0.5132 \sp C_2 \approx 0.9587 \sp \mathcal{B} \approx 0.0105\,.
\ee
Therefore, the dimensionless curvatures are given by
\be\label{R1R2D5}
 \mathcal{L}_1 = \frac{u_2}{u_1} \frac{r_\theta}{r_4} \approx 0.2719 w_2
\sp  \mathcal{L}_2 = \frac{u_3}{u_1} \frac{\ell_s}{r_4} \approx 0.2719 w_3\,,
\ee
and the renormalized free energy is ($M_p^5 V_6=1$)
\be \label{frenD5}
F_{ren} = \ell^5 M_p^5 V_6  \mathcal{L}_1  \mathcal{L}_2 \left( 4 \mathcal{B} - \frac{9 }{200} \right) \approx -0.2680 w_2 w_3 \approx -3.6247  \mathcal{L}_1  \mathcal{L}_2,.
\ee
Figure \ref{Df7} illustrates the behavior of the renormalized free energy, $F_{ren}$. The surface plot clearly demonstrates that $F_{ren}$ is a monotonically decreasing function of the dimensionless curvature parameters $ \mathcal{L}_1$ and $ \mathcal{L}_2$.

\subsection{Phase diagram}\label{HPPT}

Because the W$^{IR}$--AdS$_7^{UV}$, MD$_2^{IR}$--AdS$_7^{UV}$, and D$_5^{IR}$--AdS$_7^{UV}$ geometries share identical UV boundary conditions (parameterized here by the dimensionless curvatures $ \mathcal{L}_1$ and $ \mathcal{L}_2$), they represent competing macroscopic states in the dual field theory. To determine the thermodynamically favored ground state, we must compare their renormalized free energies, identifying the dominant phase as the one that globally minimizes the free energy.

\begin{figure}[t]
	\centering
	\includegraphics[width=0.6\textwidth]{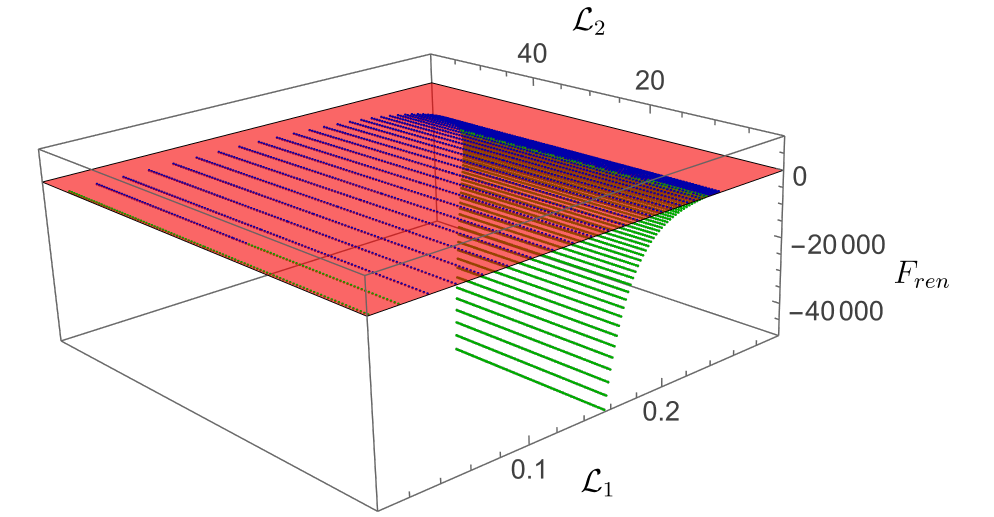}
	\caption{\footnotesize{A 3D comparison of the renormalized free energies for the W$^{IR}$--AdS$_7^{UV}$ and D$_5^{IR}$--AdS$_7^{UV}$ geometries as functions of the UV parameters $ \mathcal{L}_1$ and $ \mathcal{L}_2$. The red sheet represents the D$_5$ phase. The W phase is shown in green,  where it is thermodynamically dominant ($F_{W} < F_{D_5}$) and in blue where it is subdominant ($F_{W} > F_{D_5}$).}}
	\label{Df8}
\end{figure}

Figure \ref{Df8} overlays the free energy profiles of the W$^{IR}$--AdS$_7^{UV}$ and D$_5^{IR}$--AdS$_7^{UV}$ solutions into a single plot. The D$_5^{IR}$--AdS$_7^{UV}$ geometry is represented by the red plane. For the W$^{IR}$--AdS$_7^{UV}$ solutions, the regions plotted in blue indicate states with higher free energy than the D$_5$ phase (hence, subdominant or metastable), while the green regions indicate states with lower free energy, representing the true stable vacuum of the system.

\begin{figure}[t]
	\centering
	\begin{subfigure}{0.48\textwidth}
		\includegraphics[width=\textwidth]{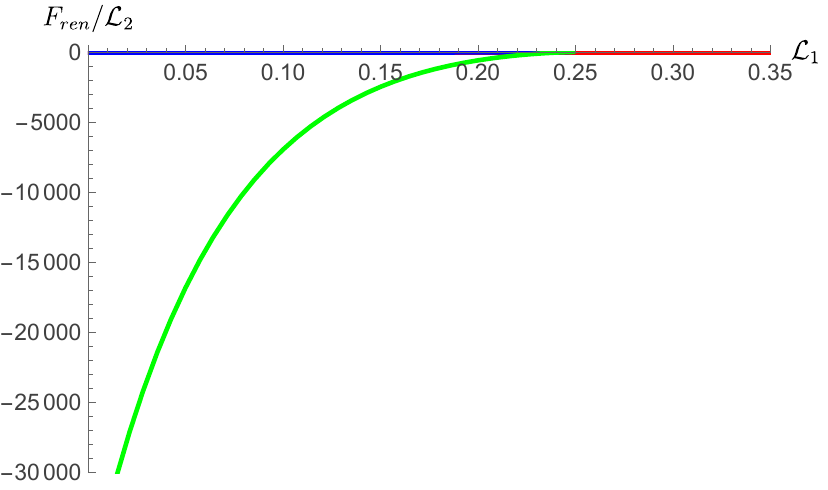}
		\caption{}
		\label{Df9}
	\end{subfigure}
	\hfill
	\begin{subfigure}{0.48\textwidth}
		\includegraphics[width=\textwidth]{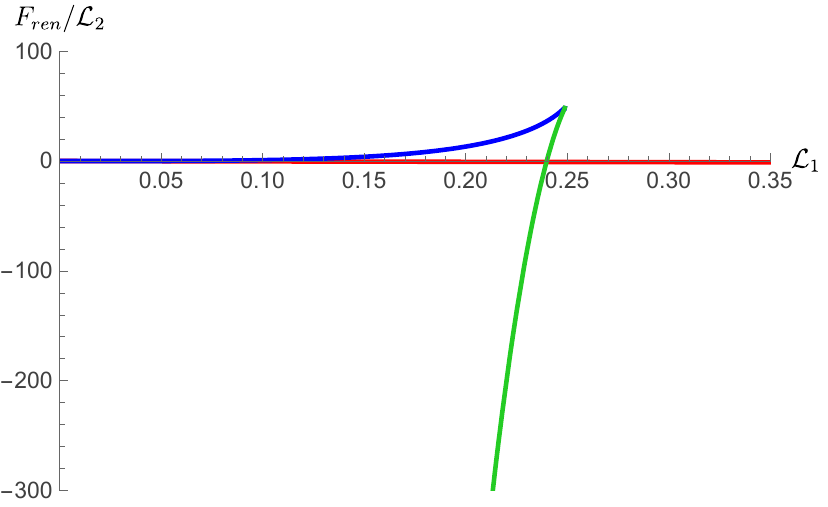}
		\caption{}
		\label{Df10}
	\end{subfigure}
	\caption{\footnotesize{(a) Rescaled renormalized free energy $F_{ren}/( \mathcal{L}_2)$ versus $ \mathcal{L}_1$ for $\kappa=1$, illustrating a Hawking-Page phase transition. The red line represents the confined D$_5$ phase. The W phase splits into a stable large black hole branch (green) and an unstable small black hole branch (blue). (b) A magnified view of the transition region. The crossing of the green curve and the red line at $ \mathcal{L}_1 \approx 0.239$ marks the first-order confinement/deconfinement phase transition. The black hole branches meet at a turning point near $ \mathcal{L}_1 \approx 0.249$.}}
	\label{CoF1}
\end{figure}

To clearly visualize the dynamics of this transition, we can exploit the scaling flat-direction with respect to $ \mathcal{L}_2$ for both phases. By plotting the rescaled free energy, $F_{ren}/( \mathcal{L}_1 \mathcal{L}_2)$, as a function of $ \mathcal{L}_1$, figure \ref{CoF1} perfectly captures the transition mechanics.

The physics of these curves can be understood by analogy to the Hawking-Page transition as follows: For $ \mathcal{L}_1 \lesssim 0.239$, three competing solutions exist. The D$_5$ phase (red line) acts as the confined vacuum (analogous to thermal AdS) and has a relatively constant free energy. The lower W branch (green curve) is the large black hole; its highly negative free energy in the low-$ \mathcal{L}_1$ limit makes it strictly dominant. The upper W branch (blue curve) represents the small black hole branch, whose higher free energy reflects its thermodynamic instability.

At $ \mathcal{L}_1 \approx 0.239$, the crossing of the green curve and the red line marks the exact location of the first-order Hawking-Page transition. In the narrow window $0.239 <  \mathcal{L}_1 < 0.249$, the D$_5$ confined phase becomes the global minimum, rendering the large black hole phase metastable. Finally, at $ \mathcal{L}_1 \approx 0.249$, the large (green) and small (blue) black hole branches merge.

As discussed in section \ref{RGMD1}, the system also admits MD$_2^{IR}$--AdS$_7^{UV}$ solutions. These are geometrically analogous to the W$^{IR}$--AdS$_7^{UV}$ solutions, but their free energy profiles are related by an exchange of the boundary parameters, $ \mathcal{L}_1 \leftrightarrow  \mathcal{L}_2$. This exchange reflects a physical symmetry in the UV boundary conditions that corresponds to swapping the roles of the internal cycles in the IR geometry. To provide a complete thermodynamic picture that includes this third class of solutions, we present figure \ref{Df11}. Here, the rescaled free energies of all three competing geometries (W, MD$_2$, and D$_5$) are plotted together in the same parameter space.

Based on the minimization of the free energy across the $( \mathcal{L}_1,  \mathcal{L}_2)$ parameter space, the system exhibits a rich and highly competitive phase structure. The full thermodynamic phase space, summarized in the 2D phase diagram of figure \ref{pdk1}, is characterized by four distinct types of phase transitions between the different solutions, along with one triple point:

\begin{figure}[t]
	\centering
	\includegraphics[width=0.6\textwidth]{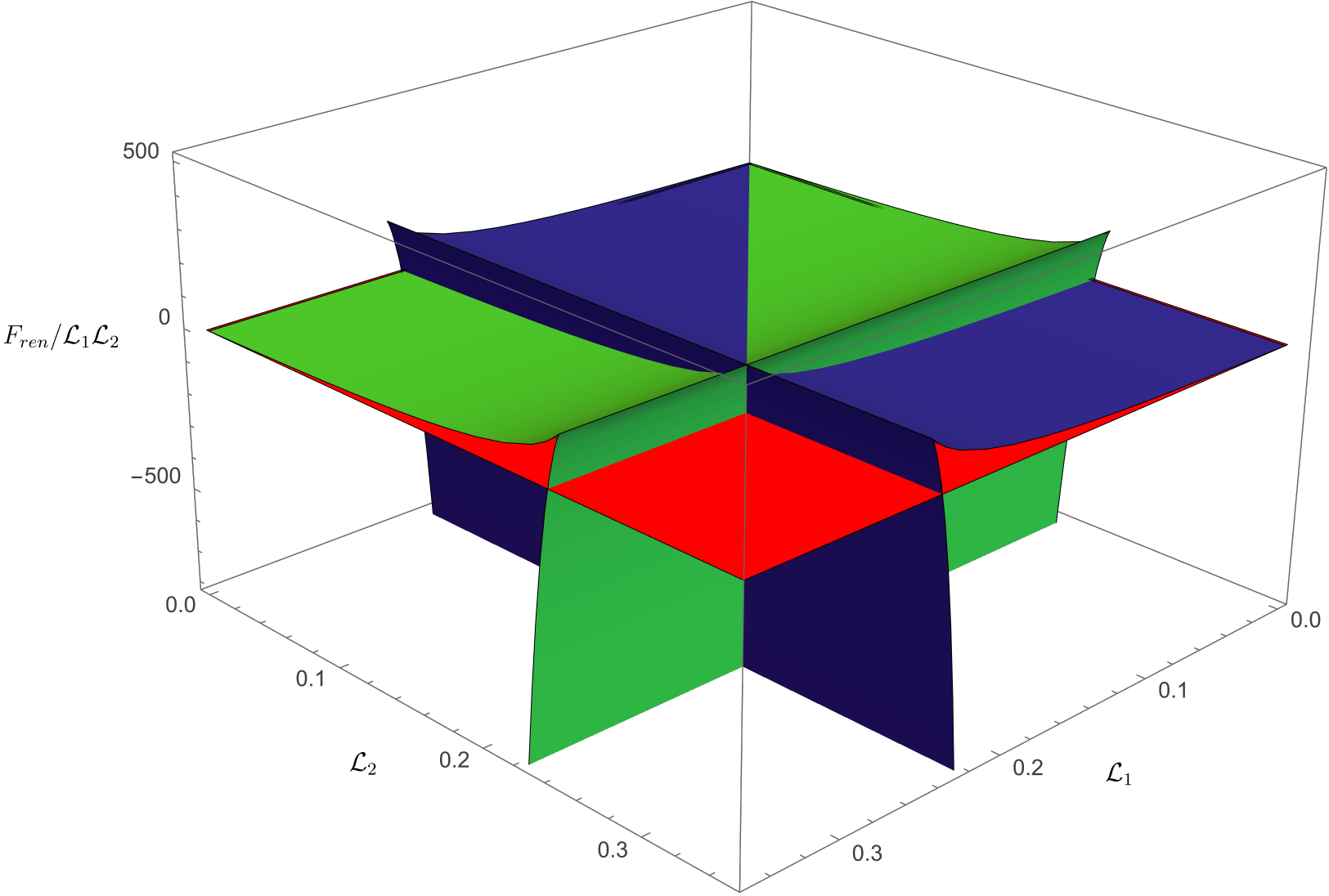}
	\caption{\footnotesize{A 3D phase diagram incorporating the rescaled free energies of the W$^{IR}$--AdS$_7^{UV}$ (blue), MD$_2^{IR}$--AdS$_7^{UV}$ (green), and D$_5^{IR}$--AdS$_7^{UV}$ (red plane) solutions. The reflection symmetry between the W and MD phases under the exchange of $ \mathcal{L}_1$ and $ \mathcal{L}_2$ is clearly visible. The thermodynamically preferred ground state at any coordinate $( \mathcal{L}_1,  \mathcal{L}_2)$ is given by the lowest-lying surface, see figure \ref{pdk1}.}}
	\label{Df11}
\end{figure}

\begin{figure}[ht]
	\centering
	\resizebox{0.6\textwidth}{!}{%
		\begin{tikzpicture}
			\def\xone{3}
			\def\xtwo{6}
			\def\xmax{9}
			\def\yone{3}
			\def\ytwo{6}
			\def\ymax{9}
			\colorlet{cD}{red!55}
			\colorlet{cWD}{blue!60!red!55}    
			\colorlet{cDW}{red!60!blue!55}     
			\colorlet{cDMD}{red!60!green!55}  
			\colorlet{cMDD}{green!60!red!55}  
			\colorlet{cWMDD}{blue!40!gray!55} 
			\colorlet{cDWMD}{red!40!gray!55}  
			\colorlet{cMDWD}{green!40!gray!55} 
			\fill[cWD] (0, \ytwo) rectangle (\xone, \ymax);
			\fill[cDW] (\xone, \ytwo) rectangle (\xtwo, \ymax);
			\fill[cD]  (\xtwo, \ytwo) rectangle (\xmax, \ymax);
			\fill[cWMDD] (0, \yone) rectangle (\xone, \ytwo);
			\fill[cDWMD] (\xone, \yone) rectangle (\xtwo, \ytwo);
			\fill[cDMD]  (\xtwo, \yone) rectangle (\xmax, \ytwo);
			\fill[cWMDD] (0,0) -- (0,\yone) -- (\xone,\yone) -- cycle;
			\fill[cMDWD] (0,0) -- (\xone,\yone) -- (\xone,0) -- cycle;
			\fill[cMDWD] (\xone, 0) rectangle (\xtwo, \yone);
			\fill[cMDD]  (\xtwo, 0) rectangle (\xmax, \yone);
			\draw[thick] (\xone,0) -- (\xone,\ymax);
			\draw[thick] (0,\yone) -- (\xmax,\yone);
			\draw[thick, dashed] (\xtwo,0) -- (\xtwo,\ymax);
			\draw[thick, dashed] (0,\ytwo) -- (\xmax,\ytwo);
			\draw[thick, dashed] (0,0) -- (\xone, \yone);
			\draw[thick, -latex] (0,0) -- (\xmax+0.8, 0) node[right] {\small $\mathcal{L}_1$};
			\draw[thick, -latex] (0,0) -- (0, \ymax+0.8) node[above] {\small $\mathcal{L}_2$};
			\draw[thick] (\xone, 0.1) -- (\xone, -0.1) node[below=2pt] {\small $0.239$};
			\draw[thick] (\xtwo, 0.1) -- (\xtwo, -0.1) node[below=2pt] {\small $0.249$};
			\draw[thick] (0.1, \yone) -- (-0.1, \yone) node[left=2pt] {\small $0.239$};
			\draw[thick] (0.1, \ytwo) -- (-0.1, \ytwo) node[left=2pt] {\small $0.249$};
			\node at ({\xone/2}, {\ytwo + (\ymax-\ytwo)/2}) {\scriptsize $\text{W}-\text{D}_5$};
			\node at ({\xone + (\xtwo-\xone)/2}, {\ytwo + (\ymax-\ytwo)/2}) {\scriptsize $\text{D}_5-\text{W}$};
			\node at ({\xtwo + (\xmax-\xtwo)/2}, {\ytwo + (\ymax-\ytwo)/2}) {\scriptsize $\text{D}_5$};
			\node at ({\xone/2}, {\yone + (\ytwo-\yone)/2}) {\scriptsize $\text{W}-\text{MD}_2-\text{D}_5$};
			\node at ({\xone + (\xtwo-\xone)/2}, {\yone + (\ytwo-\yone)/2}) {\scriptsize $\text{D}_5-\text{W}-\text{MD}_2$};
			\node at ({\xtwo + (\xmax-\xtwo)/2}, {\yone + (\ytwo-\yone)/2}) {\scriptsize $\text{D}_5-\text{MD}_2$};
			\node at ({\xone/3+0.1}, {2*\yone/3+0.2}) {\scriptsize $\text{W}-\text{MD}_2-\text{D}_5$};
			\node at ({2*\xone/3}, {\yone/3-0.2}) {\scriptsize $\text{MD}_2-\text{W}-\text{D}_5$};
			\node at ({\xone + (\xtwo-\xone)/2}, {\yone/2}) {\scriptsize $\text{MD}_2-\text{W}-\text{D}_5$};
			\node at ({\xtwo + (\xmax-\xtwo)/2}, {\yone/2}) {\scriptsize $\text{MD}_2-\text{D}_5$};
		\end{tikzpicture}%
	}
	\caption{\footnotesize{Phase diagram illustrating the regions of existence for various solutions, with each region labeled by its respective IR end-point. Labels (such as, D$_5$--W--MD$_2$) denote the coexistence of multiple solutions, where the leftmost identifier indicates the dominant solution within that specific area.}}
	\label{cls}
\end{figure}
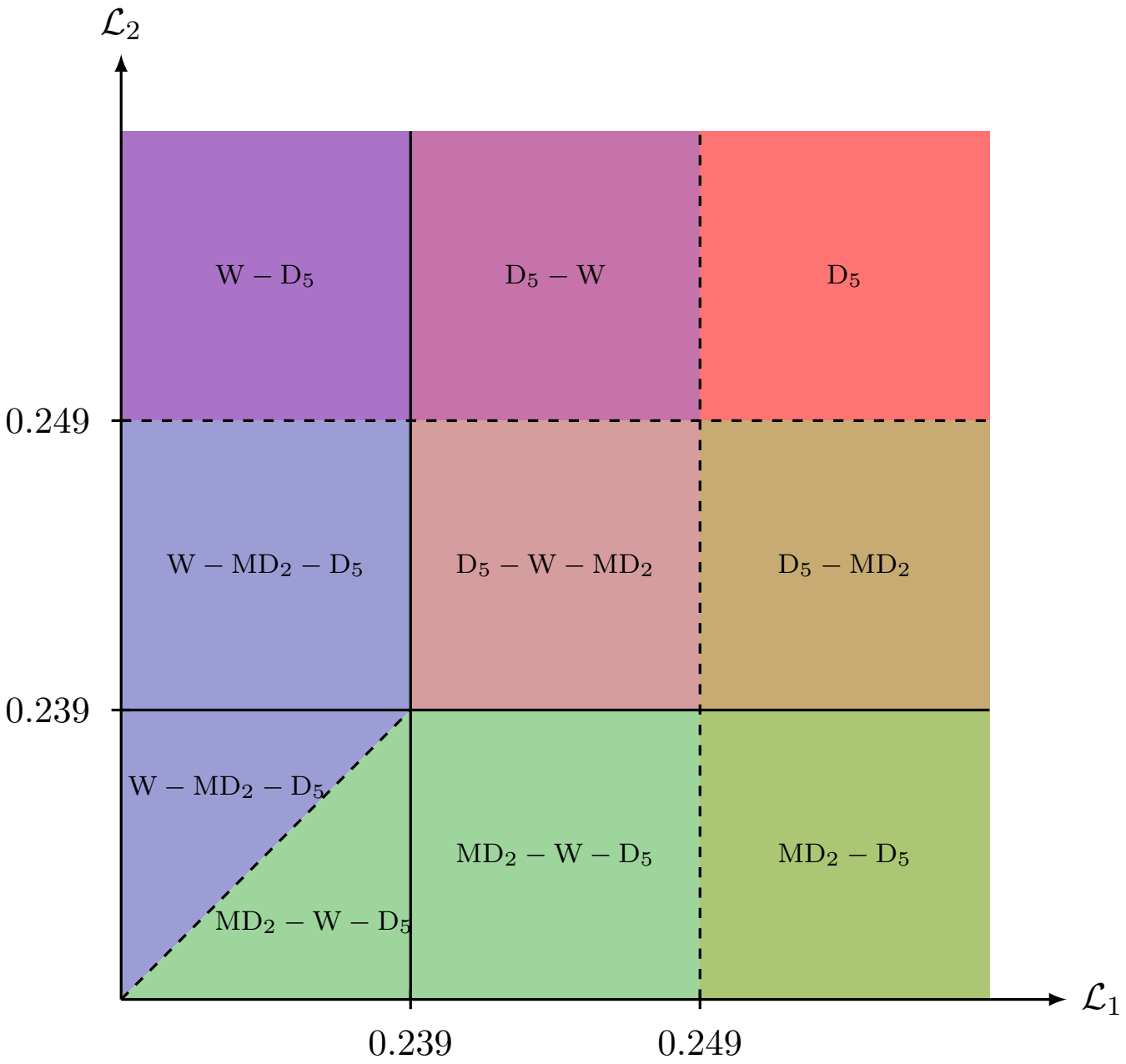
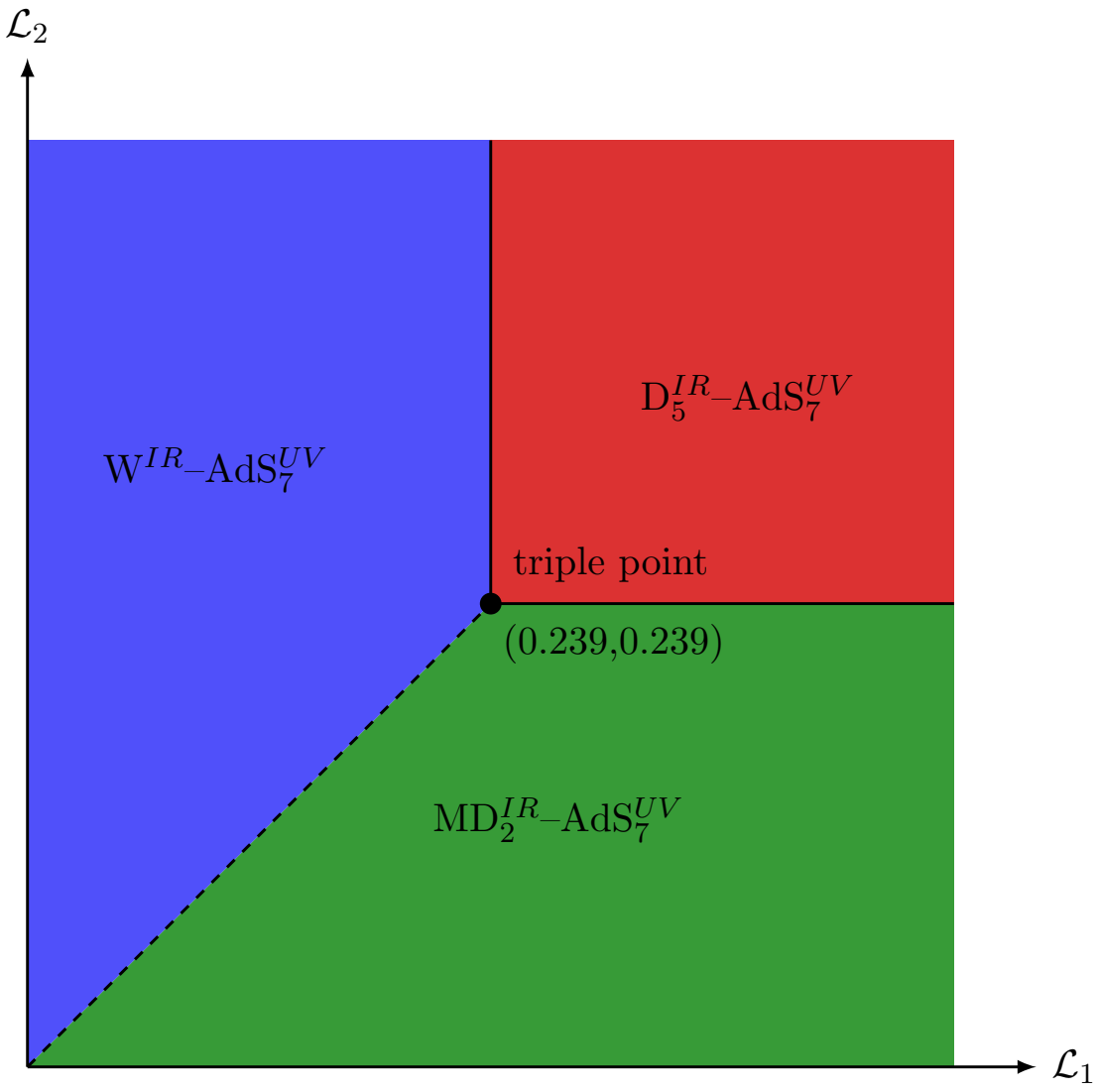
\begin{figure}[ht]
	\centering
	\resizebox{0.5\textwidth}{!}{%
		\begin{tikzpicture}[x=1cm, y=1cm]
		\def\RegionTextSize{\small}    
		\def\AxisTextSize{\small}      
		\def\TriplePointTextSize{\small} 
		\definecolor{myblue}{RGB}{80, 80, 250}
		\definecolor{mygreen}{RGB}{55, 155, 55}
		\definecolor{myred}{RGB}{220, 50, 50}
		\def\W{9}  
		\def\H{9} 
		\def\tw{4.5} 
		\def\th{4.5} 
		\fill[mygreen] (\tw,0) rectangle (\W, \th);
		\fill[myblue] (0,\th) rectangle (\tw, \H);
		\fill[myred] (\tw,\th) rectangle (\W, \H);
		\fill[myblue] (0,0) -- (0,\th) -- (\tw,\th) -- cycle;
		\fill[mygreen] (0,0) -- (\tw,0) -- (\tw,\th) -- cycle;
		\draw[thick] (\tw,\th) -- (\W,\th);
		\draw[thick, dashed] (0,0) -- (\tw,\th);
		\draw[thick] (\tw,\th) -- (\tw,\H);
		\draw[thick, -latex] (0,0) -- (\W + 0.8, 0)
		node[right] {\AxisTextSize $ \mathcal{L}_1$};
		\draw[thick, -latex] (0,0) -- (0, \H + 0.8)
		node[above] {\AxisTextSize $ \mathcal{L}_2$};
		\node at (1.83, 5.8) {\RegionTextSize \text{W$^{IR}$--AdS$_7^{UV}$}};
		\node at (5.16, 2.4) {\RegionTextSize \text{MD$_2^{IR}$--AdS$_7^{UV}$}};
		\node at (7, 6.5) {\RegionTextSize \text{D$_5^{IR}$--AdS$_7^{UV}$}};
		\fill[black] (\tw,\th) circle (3pt);
		\node[anchor=south west, xshift=2pt, yshift=2pt] at (\tw,\th) {\TriplePointTextSize triple point};
		\node[anchor=south west, xshift=2pt, yshift=2pt] at (\tw-0.1,\th-0.8) {\TriplePointTextSize (0.239,0.239)};
		\end{tikzpicture}
	}
	\caption{\footnotesize{The phase diagram for $\kappa=1$  as a function of the parameters $ \mathcal{L}_1$ and $ \mathcal{L}_2$.}}
	\label{pdk1}
\end{figure}

\begin{itemize}
	\item \textbf{Hawking-Page transition (W$^{IR} \leftrightarrow$ D$_5^{IR}$):}
	This is a first-order confinement/deconfinement phase transition. Because the boundary spatial sections are curved ($\kappa=1$), the geometry introduces a finite volume and an associated IR mass gap in the dual field theory. At small values of $ \mathcal{L}_1$ (corresponding to the high-temperature regime in the dual CFT),
\be \label{rt}
T = \frac{1}{2\pi r_\theta} \rightarrow  \mathcal{L}_1 \sim r_\theta \sim \frac{1}{T}\,,
\ee
 the thermodynamically stable ``large black hole'' (the W phase, shown in the green region of Fig.\ \ref{pdk1}) strictly dominates due to its massively negative free energy. As $ \mathcal{L}_1$ increases (meaning the temperature lowers), its free energy rises and crosses that of the confined D$_5$ vacuum (red region) at 
 $\mathcal{L}_1 \approx 0.239$. This transition occurs across the horizontal dashed boundary in figure \ref{pdk1}.

	\item \textbf{Hawking-Page transition (MD$_2^{IR} \leftrightarrow$ D$_5^{IR}$):}
	Due to the underlying physical symmetry under the exchange of the boundary parameters ($ \mathcal{L}_1 \leftrightarrow  \mathcal{L}_2$), an identical first-order phase transition occurs between the MD$_2$ large black hole phase and the D$_5$ confined vacuum. This transition occurs across the vertical dashed boundary in Figure \ref{pdk1}, where the MD$_2$ phase (blue region) ceases to be the dominant ground state.
	
	\item \textbf{Geometric exchange transition (W$^{IR} \leftrightarrow$ MD$_2^{IR}$):}
	In the deconfined regime ($ \mathcal{L}_{1},  \mathcal{L}_{2} \lesssim 0.239$), a first-order phase transition occurs across the diagonal dashed line ($ \mathcal{L}_1 =  \mathcal{L}_2$). Along this boundary, the free energies of the two deconfined black hole phases (W and MD$_2$) are strictly equal. Crossing this line represents a phase transition in which the dominant internal spatial cycle of the IR geometry abruptly swaps.
	
	\item \textbf{Black hole branch merging (Large BH $\leftrightarrow$ Small BH):}
	Within the W (and similarly MD$_2$) geometry, there exist two distinct branches of solutions for the same UV parameters: a stable large black hole branch and an unstable small black hole branch.  When the spatial curvature reaches a critical maximum threshold ($ \mathcal{L}_1 \approx 0.249$ for the W phase), these two branches merge at a turning point, e.g. see the pinched point in figure \ref{Df10}.
\end{itemize}

\paragraph*{The triple point:}
At the precise coordinate where the three dashed boundaries intersect in figure \ref{pdk1} (located at $ \mathcal{L}_{1} =  \mathcal{L}_{2} \approx 0.239$), the system reaches a triple point. At this exact location, the renormalized free energies of all three macroscopic states, the W large black hole, the MD$_2$ large black hole, and the D$_5$ confined vacuum, are perfectly equal ($F_{W} = F_{MD_2} = F_{D_5}$). Here, all three phases can coexist in thermodynamic equilibrium.

\paragraph{Phase transitions}
Having identified the three types of phase transitions in the previous section, we now proceed to determine their order by examining the behavior of the free energy derivatives.

\begin{figure}[t]
	\centering
	\begin{subfigure}{0.48\textwidth}
		\includegraphics[width=\textwidth]{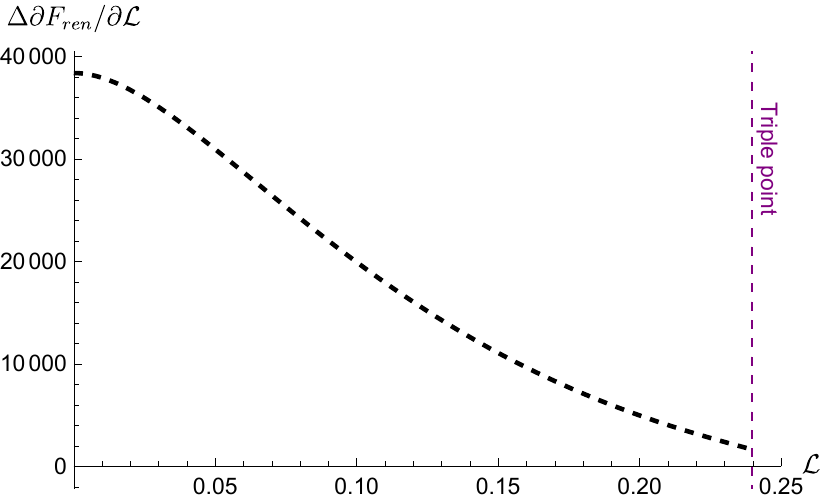}
		\caption{}
		\label{LH1}
	\end{subfigure}
	\hfill
	\begin{subfigure}{0.48\textwidth}
		\includegraphics[width=\textwidth]{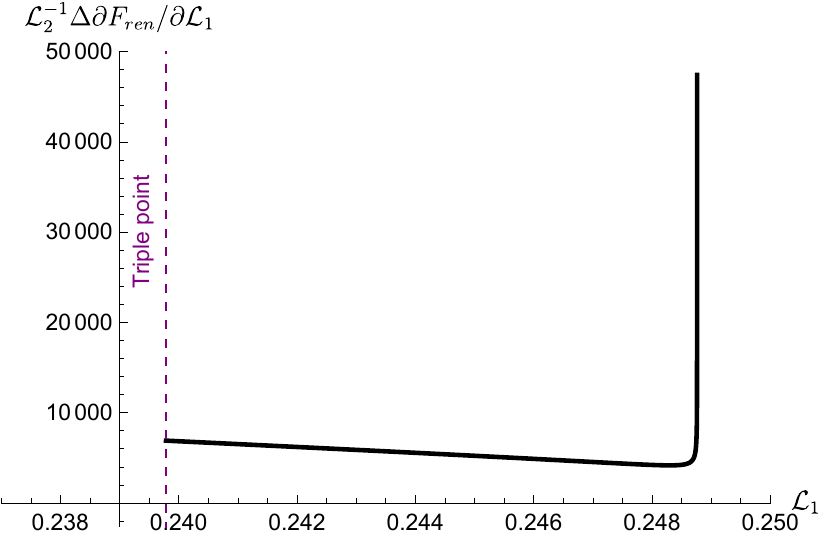}
		\caption{}
		\label{LH2}
	\end{subfigure}
	\vspace{0.2cm}
	\begin{subfigure}{0.48\textwidth}
		\includegraphics[width=\textwidth]{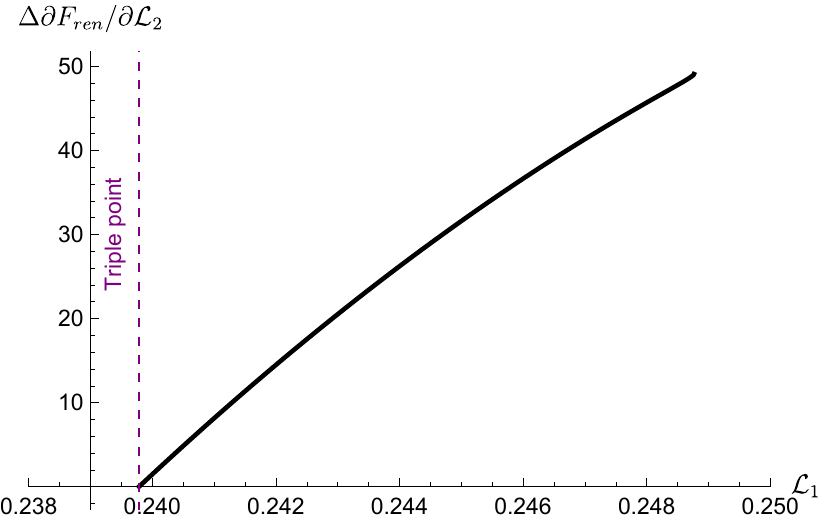}
		\caption{}
		\label{LH3}
	\end{subfigure}
	\caption{\footnotesize{The difference in the first derivatives of the renormalized free energy ($\Delta \partial F_{ren}$) evaluated along the respective phase transition lines to determine the order of the transitions. {(a):} The difference with respect to $\mathcal{L}$ along the symmetric line $\mathcal{L}_1=\mathcal{L}_2=\mathcal{L}$ for the W $\leftrightarrow$ MD$_2$ transition. {(b):} The scaled difference with respect to $\mathcal{L}_1$ for the W $\leftrightarrow$ $D_5$ transition. {(c):} The difference with respect to $\mathcal{L}_2$ for the W $\leftrightarrow$ $D_5$ transition. In all plots, the vertical dashed purple line indicates the location of the triple point. The non-zero values of these differences across the domains demonstrate that all corresponding phase transitions are first-order.}}
	\label{LH}
\end{figure}

\begin{itemize}
	\item The phase transition between the W$^{IR} - \text{AdS}_7^{UV}$ and MD$_2^{IR} - \text{AdS}_7^{UV}$ geometries occurs along the symmetric line $\mathcal{L}_1=\mathcal{L}_2 \equiv \mathcal{L}$ (corresponding to the dashed line in figure \ref{pdk1}). Figure \ref{LH1} plots the difference between the first derivatives of the free energies for these two solutions evaluated along this transition line. As is evident from the plot, this difference is strictly non-zero everywhere, indicating a discontinuous first derivative. Therefore, this is a first-order phase transition.
	
	\item The phase transition between the W$^{IR} - \text{AdS}_7^{UV}$ and $D_5^{IR} - \text{AdS}_7^{UV}$ phases takes place at a constant value of $\mathcal{L}_1 \approx 0.239$ for $\mathcal{L}_2 > 0.239$ (depicted as the vertical line in figure \ref{pdk1}). Because the free energies of both solutions scale linearly with $\mathcal{L}_2$ in this regime, figure \ref{LH2} shows the difference in their first derivatives with respect to $\mathcal{L}_1$, scaled by a factor of $\mathcal{L}_2^{-1}$. The non-vanishing nature of this difference along the transition line confirms that this is also a first-order phase transition.
	
	\item To complete the analysis for the W$^{IR} \leftrightarrow D_5^{IR}$ transition, Figure \ref{LH3} illustrates the difference between the first derivatives of the free energies with respect to the second parameter, $\mathcal{L}_2$. Similar to the previous cases, this difference remains non-zero everywhere along the transition line, vanishing only exactly at the triple point where the distinct phases merge.
	
	\item Finally, by symmetry, the phase transition between the MD$_2^{IR} - \text{AdS}_7^{UV}$ and $D_5^{IR} - \text{AdS}_7^{UV}$ solutions (which occurs at a constant $\mathcal{L}_2 \approx 0.239$ with $\mathcal{L}_1 > 0.239$) behaves identically to the W $\leftrightarrow D_5$ transition described above, but with the roles of $\mathcal{L}_1$ and $\mathcal{L}_2$ interchanged. Consequently, this transition is also first-order.
	
	\item  Finally, we examine the triple point where all three phases coexist (indicated by the vertical dashed purple lines in figure \ref{LH}). To determine the order of the transition exactly at this point, we check the continuity of the first derivatives. While figure \ref{LH3} shows that the difference in the first derivative with respect to $\mathcal{L}_2$ vanishes at the triple point (reaching zero), figures \ref{LH1} and \ref{LH2} clearly demonstrate that the differences in the first derivatives with respect to $\mathcal{L}$ and $\mathcal{L}_1$ remain strictly non-zero. Because at least one of the first derivatives of the free energy is discontinuous, any phase transition passing directly through the triple point is also a first-order phase transition.
\end{itemize}

\section{Geometries with AdS$_7^{UV}$ boundary: $\k=-1$} \label{RG-1}

As we showed already in the $d=11$ analysis, when $\k=-1$, we have three distinct classes of solutions featuring an AdS$_7$ UV boundary.

\begin{figure}[ht]
	\centering
	\resizebox{0.5\textwidth}{!}{%
\begin{tikzpicture}[
	uvnode/.style={rectangle, rounded corners=3mm, draw=black!80, fill=blue!33, thick, minimum width=3cm, minimum height=1.5cm, align=center},
	irnode/.style={rectangle, rounded corners=3mm, draw=black!80, fill=red!33, thick, minimum width=3cm, minimum height=1.5cm, align=center},
	flow/.style={->, >=stealth, thick}
	]
	\node[uvnode] (UV) at (0,0) {AdS$_7^{UV}$ \\ $(\kappa = -1)$};
	\node[irnode] (IR1) at (-3, -3) {W$^{IR}$, MD$_2^{IR}$};
	\node[irnode] (IR2) at (3, -3) {AdS$_{3,4}^{IR}$};
	
	\draw[flow] (UV) to[out=240, in=90] node[left, xshift=-0.2cm] {} (IR1);
	\draw[flow] (UV) to[out=300, in=90] node[right, xshift=0.2cm] {} (IR2);
\end{tikzpicture}
}\caption{\footnotesize{Three distinct classes of solutions with an AdS$_7$ UV boundary ($\k=-1$).}}
\end{figure}
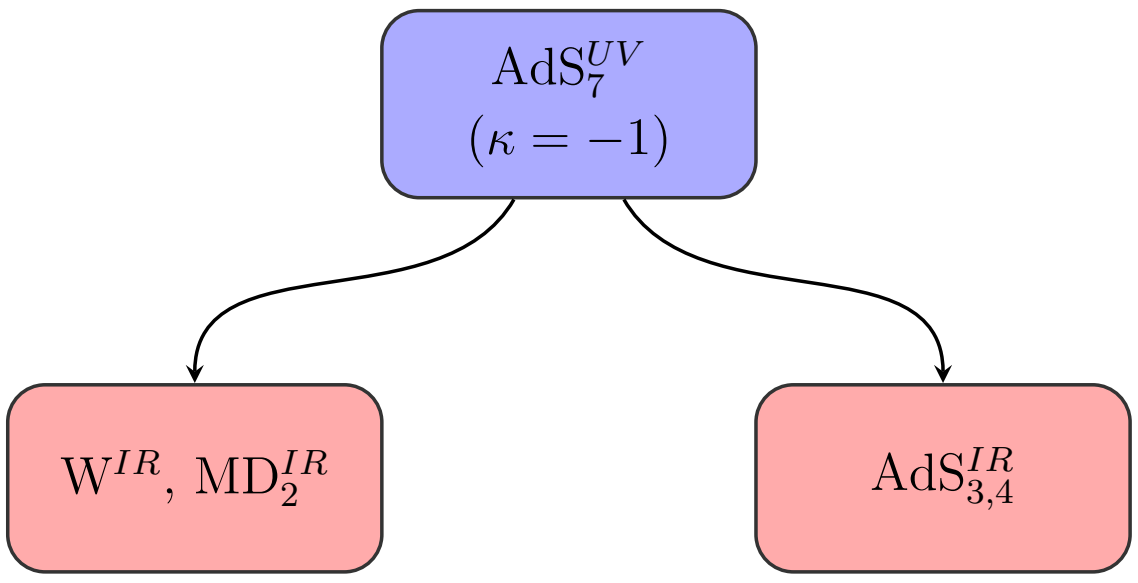

In this section, we investigate the behavior of these geometries as the infrared parameters are varied. We then determine the corresponding physical observables of the dual field theories.
\subsection{Solutions with a W$^{IR}$ end-point}

For solutions featuring a W$^{IR}$ end-point, the corresponding asymptotic expansions are provided in \eqref{Exp71f}--\eqref{Exp71V}. Keeping the charge $Q$ fixed, the independent IR parameters are
$
\{\phi_{ir},\, w_1,\, w_3\}
$.
Exploring this three-dimensional parameter space of solutions reveals the following properties:

\begin{figure}[htb]
	\centering
	\begin{subfigure}{0.48\textwidth}
		{\includegraphics[width=\textwidth]{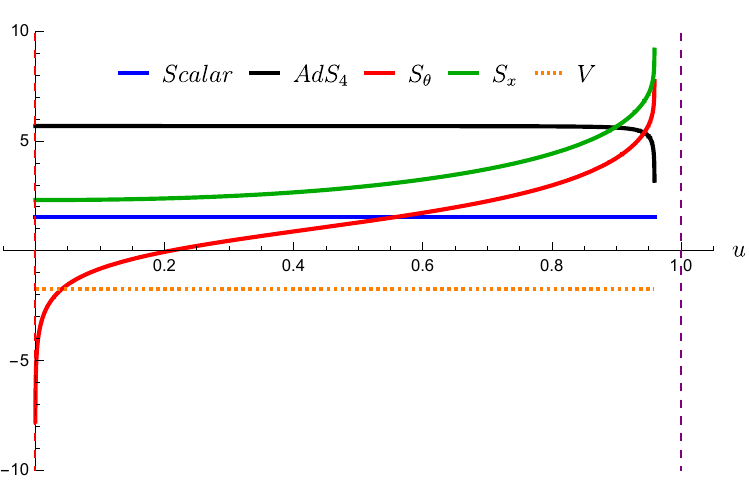}}
		\caption{$\phi^c_{ir}=1.52, w_1=291$}
		\label{xf7}
	\end{subfigure}
	\hfill
	\begin{subfigure}{0.48\textwidth}
		{\includegraphics[width=\textwidth]{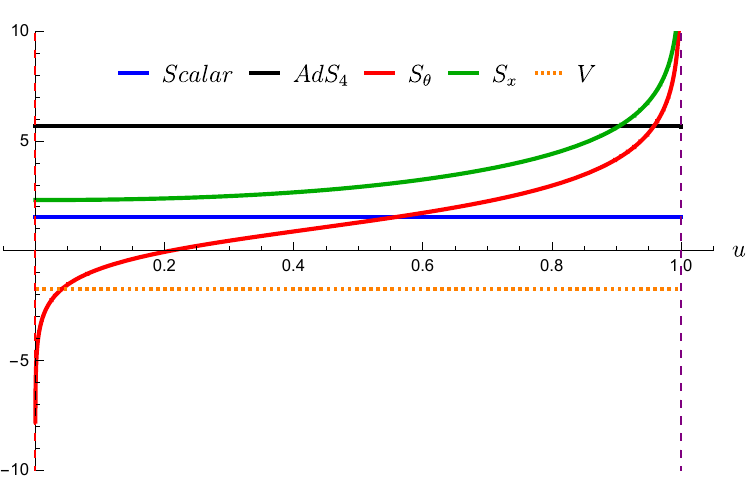}}
		\caption{$\phi^c_{ir}=1.52, w^c_1=291.234$}
		\label{xf8c}
	\end{subfigure}
	\vspace{0.2cm}
	\begin{subfigure}{0.48\textwidth}
		{\includegraphics[width=\textwidth]{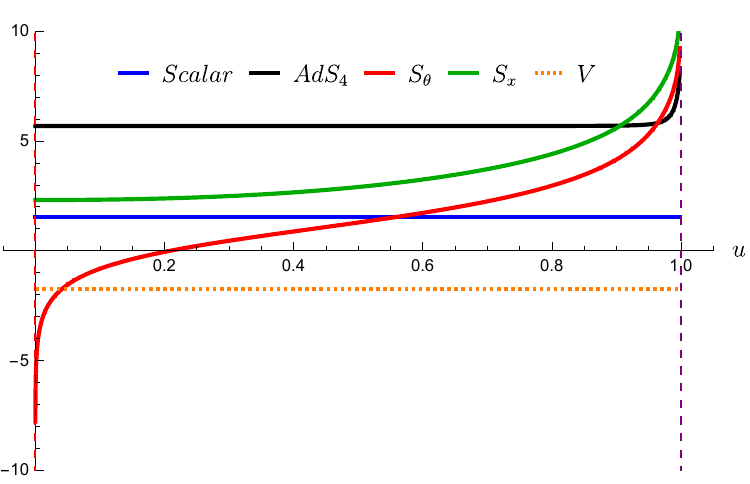}}
		\caption{$\phi^c_{ir}=1.52, w_1=291.3$}
		\label{xf8}
	\end{subfigure}
	\hfill
	\begin{subfigure}{0.48\textwidth}
		\centering
		\includegraphics[width=\textwidth]{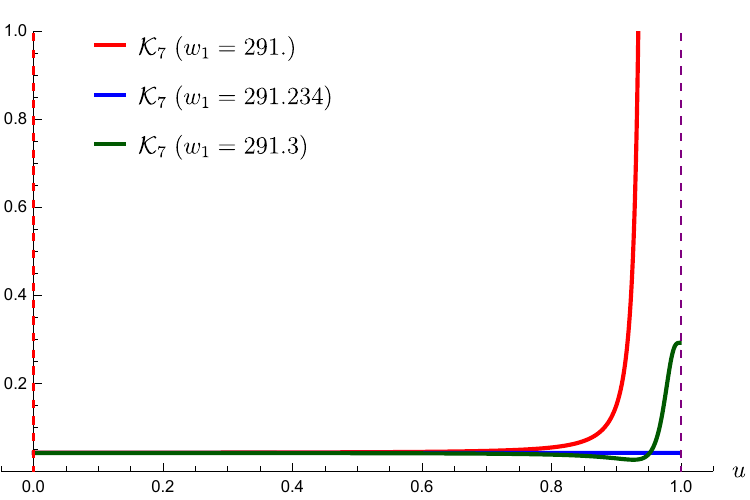}
		\caption{}
		\label{kkx}
	\end{subfigure}
	\caption{\footnotesize{Evolution of the solutions for $W^{IR}(\kappa=-1)$.
	For fixed $\phi_{ir}=\phi_{ir}^c$, varying $w_1$ reveals a critical value $w_1^c$: (a) A solution terminates at a singular end-point for $w_1<w_1^c$. (b): At $w_1=w_1^c$ an AdS$_{3,4}^{UV}$ boundary appears. (c): Above $w_1^c$, the solution has an AdS$_7^{UV}$ boundary. (d) The Kretschmann scalar of three solutions above.}}
	\label{XF3}
\end{figure}

\begin{figure}[htb]
	\centering
	\begin{subfigure}{0.49\textwidth}
		{\includegraphics[width=\textwidth]{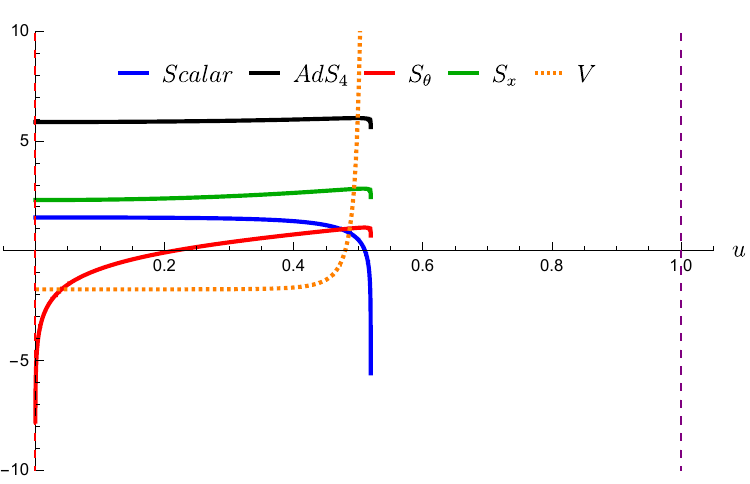}}
		\caption{$\phi_{ir}=1.51, w_1=350$}
		\label{xf9}
	\end{subfigure}
	\hfill
	\begin{subfigure}{0.49\textwidth}
		{\includegraphics[width=\textwidth]{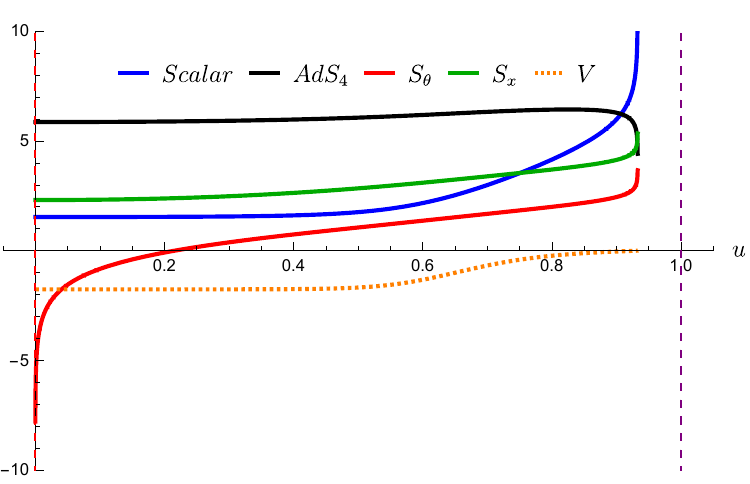}}
		\caption{$\phi_{ir}=1.53, w_1=350$}
		\label{xf10}
	\end{subfigure}
		\begin{subfigure}{0.48\textwidth}
		\centering
		\includegraphics[width=\textwidth]{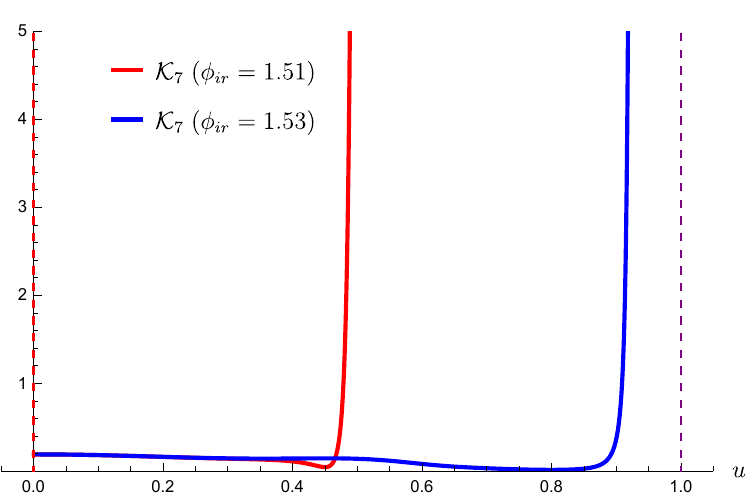}
		\caption{}
		\label{kky}
		\end{subfigure}
	\caption{\footnotesize{Evolution of the solutions for $W^{IR}(\kappa=-1)$.
	Keeping $w_1>w_1^c$ fixed and varying $\phi_{ir}$, the AdS$_7^{UV}$ solution exists only at the critical value $\phi_{ir}=\phi_{ir}^c$, whereas solutions with $\phi_{ir}\neq\phi_{ir}^c$ end at a singularity (figures (a) and (b)). Figure (c) shows how the Kretschmann scalar diverges.}}
	\label{XF3n}
\end{figure}

\begin{itemize}
	\item
	Fixing the scalar field at its critical value $\phi_{ir}=\phi_{ir}^c$, the solution ends at a singular point with $u<1$ whenever $w_1<w_1^c$, as shown in figure \ref{xf7}.
	
\item Precisely at the critical threshold $w_1=w_1^c$, the solution successfully reaches an AdS$_{3,4}^{UV}$ boundary (figure \ref{xf8c}). To understand the origin of this critical value, one must examine the expansion of $W^{IR}$ in \eqref{Exp71g}. At the point where the warp factor of the AdS$_4$ space becomes independent of $y$, the leading-order expansion of the IR geometry is governed by the following condition
\be
\left(\frac{1}{10} V_{ir} - \frac{3\k}{2 w_1^2 r_4^2} \right)=0 \quad \rightarrow \quad
w_1=w_1^c =
\frac{ \sqrt{2} Q^\frac35}{3^\frac35 r_4 \tilde r_4^\frac45}\,,
\label{w1c}
\ee
where we have evaluated \eqref{Exp71V} at $\phi_{ir}=\phi^c_{ir}$. Consequently, the expansion of the metric \eqref{Exp71g} reduces to
\begin{gather}
	ds^2 = dy^2 + y^2  \left(1+ \frac{3^{\frac65} \tilde{r}_4^{\frac85}}{4 Q^{\frac65}} y^2 \right) d\theta^2
	+ w_3^2 \left( 1 + \frac{3^{\frac{11}{5}} \tilde{r}_4^{\frac85} }{4 Q^{\frac65}}y^2 \right)  dx_{11}^2\nn \\
	+ \frac{2 Q^{\frac65}}{3^{\frac65} r_4^2 \tilde{r}_4^{\frac85}} dH_4^2+\cdots\,,\label{Exp71gc}
\end{gather}
This geometry exactly matches with the near horizon geometry of AdS$_4\times$ BTZ black hole we found in section \ref{BHs}, see equation \eqref{hBTZ}, specifically the critical value of $w_1^c$ already found in \eqref{mtc3} in terms of charge $Q$.

The numerical result in figure \ref{xf8c} shows that this decoupling persists even at the UV limit, and the scale factor for AdS$_4$ (the black line) remains constant globally.

	\item  For all values $w_1>w_1^c$, the geometry continues to asymptote to AdS$_7^{UV}$ boundary, as illustrated in Figure \ref{xf8}.
	
	\item Keeping $w_1>w_1^c$ fixed, the solution develops a singular end-point at $u<1$ if $\phi_{ir}<\phi_{ir}^c$, as shown in Figure \ref{xf9}. At exactly $\phi_{ir}=\phi_{ir}^c$, the geometry reaches an AdS$_{7}^{UV}$ boundary (resembling figure \ref{xf8}). Increasing $\phi_{ir}$ beyond this critical value causes the solution to once again terminate at a singular end-point, as illustrated in Figure \ref{xf10}.
	
	\item For $w_1<w_1^c$, varying $\phi_{ir}$ entirely fails to produce any solution that reaches a valid UV boundary.
\end{itemize}

\paragraph*{UV physical parameters:}

\begin{figure}[t]
	\centering
	\begin{subfigure}{0.48\textwidth}
		\centering
		\includegraphics[width=\textwidth]{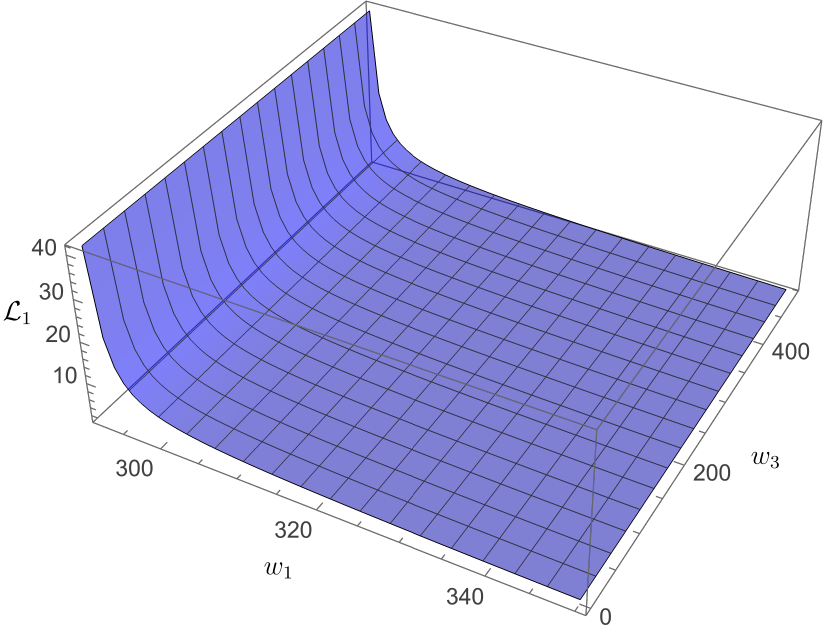}
		\caption{}
		\label{af1}
	\end{subfigure}
	\hfill
	\begin{subfigure}{0.48\textwidth}
		\centering
		\includegraphics[width=\textwidth]{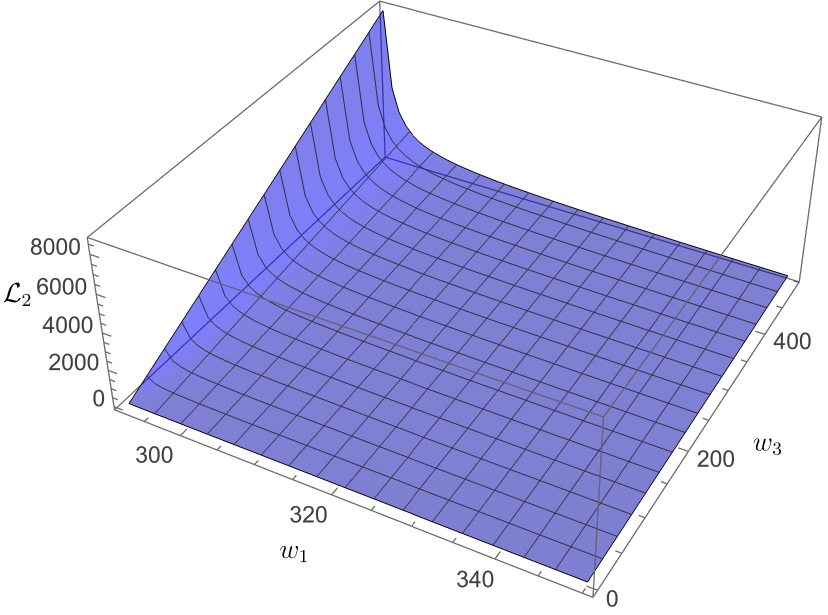}
		\caption{}
		\label{af2}
	\end{subfigure}
	\begin{subfigure}{0.48\textwidth}
		\centering
		\includegraphics[width=\textwidth]{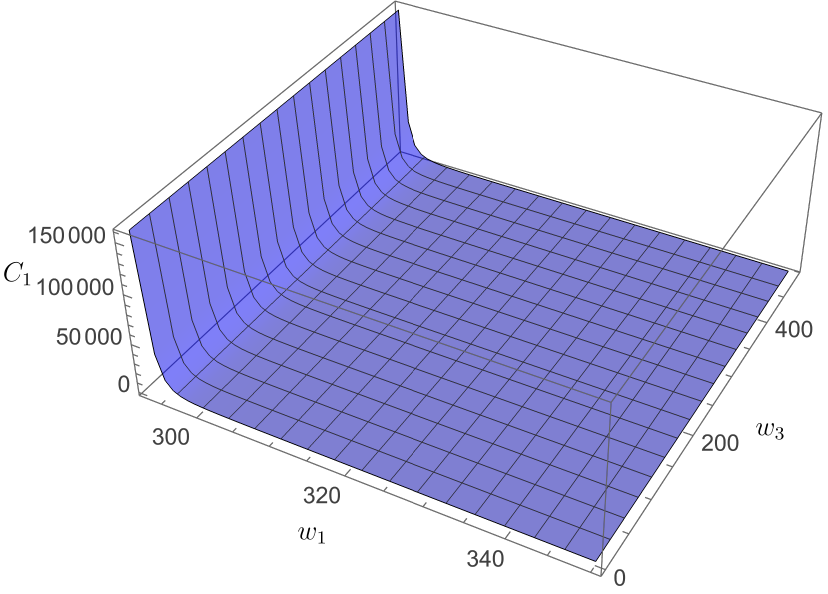}
		\caption{}
		\label{af3}
	\end{subfigure}
	\hfill
	\begin{subfigure}{0.49\textwidth}
		\centering
		\includegraphics[width=\textwidth]{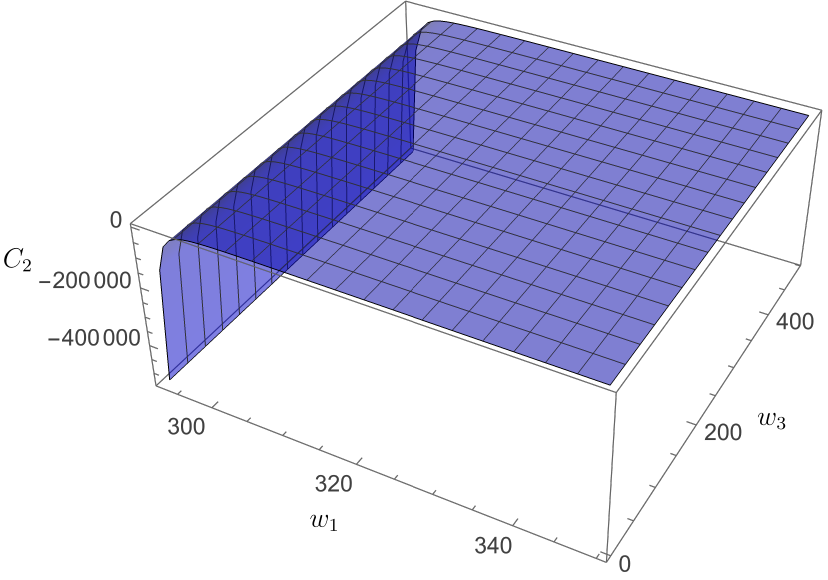}
		\caption{}
		\label{af4}
	\end{subfigure}
	\begin{subfigure}{0.48\textwidth}
		\centering
		\includegraphics[width=\textwidth]{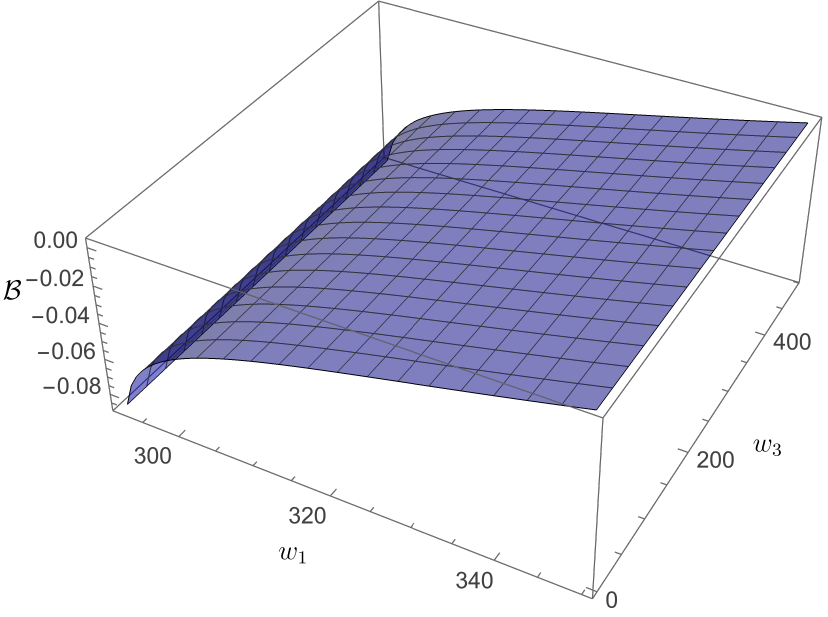}
		\caption{}
		\label{af5}
	\end{subfigure}
	\hfill
	\begin{subfigure}{0.5\textwidth}
		\centering
		\includegraphics[width=\textwidth]{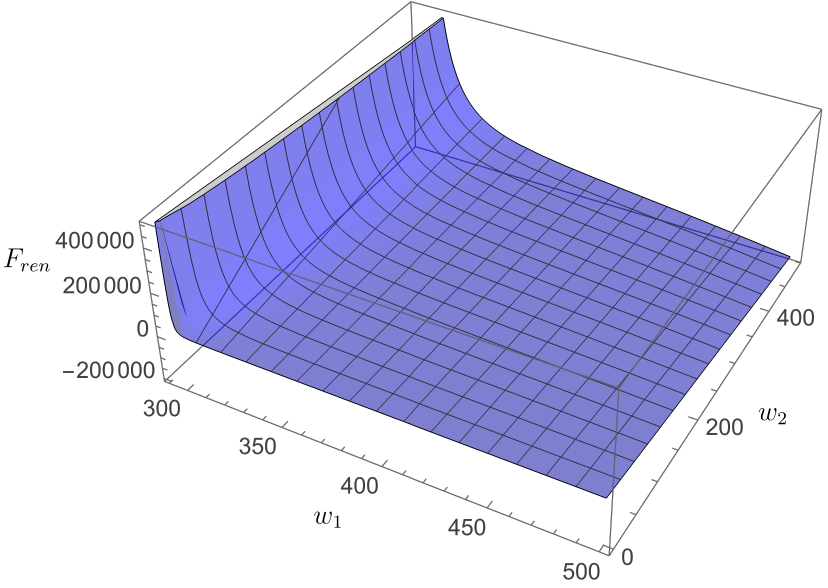}
		\caption{}
		\label{af6}
	\end{subfigure}
	\caption{\footnotesize{For a fixed value of charge $Q=10$ and for solutions with W$^{IR}(\k=-1)$ end-point, the physical parameters at the UV boundary (AdS$_7^{UV}$) are plotted as functions  of the IR parameters $w_1$ and $w_3$. Here $w_1 > w^c_1\approx 291.234$.}}
	\label{AF1}
\end{figure}

As in the previous sections, the holographic dictionary allows us to map the deep infrared  physics to the ultraviolet boundary. The physical parameters of the boundary QFT can be extracted from the asymptotic AdS$_7^{UV}$ boundary expansion. These UV observables are expressed as functions of the free IR integration parameters, $w_1$ and $w_3$, while keeping the charge $Q$ fixed. We restrict this analysis strictly to the dynamically allowed parameter space, $w_1 > w_1^c$. These parameters are shown in figures \ref{af1}--\ref{af6}.

\begin{figure}[t]
	\centering
	\begin{subfigure}{0.48\textwidth}
		\includegraphics[width=\textwidth]{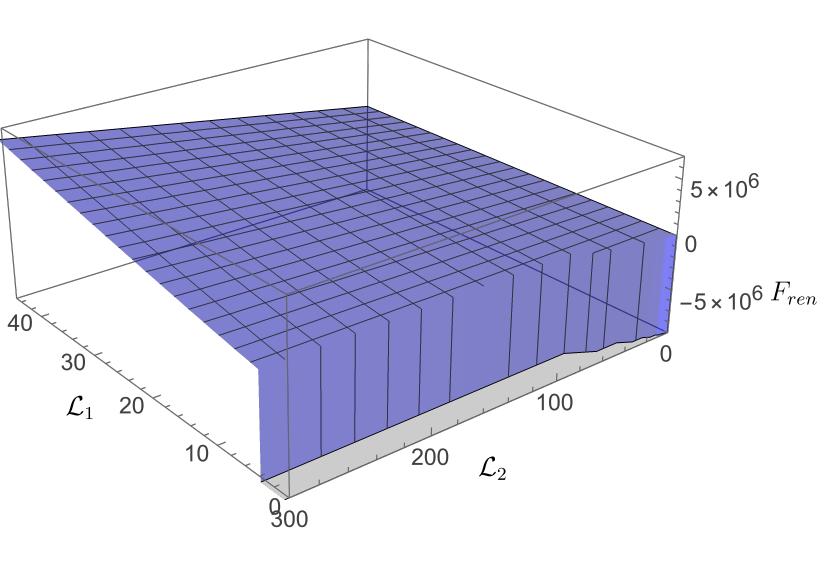}
		\caption{}
		\label{af7}
	\end{subfigure}
	\hfill
	\begin{subfigure}{0.48\textwidth}
		\includegraphics[width=\textwidth]{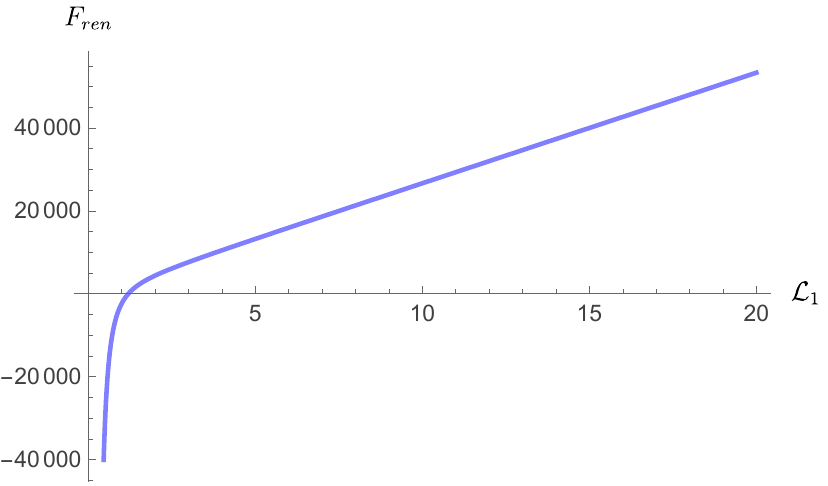}
		\caption{}
		\label{af7z}
	\end{subfigure}
	\caption{\footnotesize{(a): Evolution of the renormalized free energy for W$^{IR}$--AdS$_7^{UV}$ solutions with $\kappa=-1$ as a function the physical parameters $ \mathcal{L}_1$ and $ \mathcal{L}_2$. (b) An slice of figure (a) at $\mathcal{L}_2=50$.}}
\end{figure}

Building on these numerical analysis, figure \ref{af7} provides a visual representation of the thermodynamic landscape. It illustrates how the renormalized free energy, $F_{ren}$, depends parametrically on the physical curvature ratios $ \mathcal{L}_1$ and $ \mathcal{L}_2$. The resulting three-dimensional surface reveals a strictly monotonic relationship. To isolate the effects of the individual parameters, figure \ref{af7z} displays a two-dimensional cross-section showing the free energy purely as a function of $ \mathcal{L}_1$ while holding the second ratio fixed at $ \mathcal{L}_2=50$. This monotonic trend is a universal feature of the system and holds consistently for any fixed choice of $ \mathcal{L}_2$.

By setting the charge $Q=10$ and fixing the characteristic length scales to $r_\theta=\ell_s=1$ and $r_4=0.01$, we find that the critical threshold for the IR parameter is $w_1^c=291.234$. By using the numerical data, we extract the behavior of physical parameters near the critical point and far from it as follows.
The asymptotic radii of the different internal sub-geometries, evaluated at the UV boundary, exhibit power-law scaling behaviors. These numerical fits near the critical point $w_1 \to w_1^c$ are given by
\be \label{u123a}
u_1 \approx 21.45\, (w_1-w_1^c)^{0.49} \sp
u_2 \approx 7.54\, (w_1-w_1^c)^{-0.35} \sp
u_3 \approx 3.11\, (w_1-w_1^c)^{-0.29} w_3 \,,
\ee
and for $w_1\gg w_1^c$
\be
u_1 \approx 0.22\, w_1^{1.18} \sp u_2 \approx 4.39\, w_1^{-0.20} \sp u_3 \approx 1.39\, w_1^{-0.08} w_3\,.
\ee
Using these radii, we can construct the dimensionless physical parameters $ \mathcal{L}_1$ and $ \mathcal{L}_2$. These ratios are crucial as they characterize the relative scales of the sub-geometries and dictate the physical curvature deformations in the dual field theory. For $w_1 \to w_1^c$ they are evaluated as
\be\label{R1R2t}
\mathcal{L}_1 = \frac{u_2}{u_1} \frac{r_\theta}{r_4} \approx 35.18 (w_1-w_1^c)^{-0.84}
\sp  \mathcal{L}_2 = \frac{u_3}{u_1} \frac{\ell_s}{r_4} \approx 14.52 (w_1-w_1^c)^{-0.78} w_3\,,
\ee
and for $w_1\gg w_1^c$ we find
\be
\mathcal{L}_1  \approx 2014.5 w_1^{-1.38}
\sp  \mathcal{L}_2 \approx 637.23 w_1^{-1.26} w_3\,,
\ee

Furthermore, the vev parameters $C_1$ and $C_2$, which correspond to the metric expansion coefficients introduced in \eqref{Exp77g}, show a rapid power-law response as the system approaches the critical point $w_1 \to w_1^c$
\be \label{C12a}
C_1 \approx 1.61\times 10^6 (w_1-w_1^c)^{-3.37} \sp
C_2 \approx -1.50\times 10^5 (w_1-w_1^c)^{-14.02}\,.
\ee
For $w_1\gg w_1^c$ one finds
\be
C_1 \approx 0.83\, w_1^{-0.03} \sp
C_2 \approx -53.42 \, w_1^{-0.40}\,.
\ee

Similarly, the dimensionless integration constant $\mathcal{B}$, which is tied to the thermodynamic state of the system, is derived from the asymptotic expansion of the scalar function $U$ given in \eqref{BADS}. The behavior of $\mathcal{B}$ as $w_1 \to w_1^c$ can be numerically expressed as
\be \label{Ba}
\mathcal{B}  \approx  -1.04 + 0.02435.18 (w_1-w_1^c)^{-0.84} \,,
\ee
and for $w_1\gg w_1^c$ we have
\be
\mathcal{B}  \approx  5.23\times 10^{-13} \, w_1^{4.40}\,.
\ee

Finally, we compute the total renormalized free energy of the system. As previously discussed for solutions terminating at a regular W$^{IR}$ end-point, choosing the initial condition $u_{ir}=0$ for the scalar function $U(u)$ implies that the free energy is not purely a boundary quantity. Instead, $F_{ren}$ receives distinct, finite contributions from both the holographically renormalized UV asymptotic boundary and the IR end-point in the bulk. Therefore, the total free energy is the sum of these two components. As $w_1 \to w_1^c$ or equivalently at large values of $\mathcal{L}_1$ and $\mathcal{L}_2$
\begin{gather}
	F_{ren} = F_{UV}^{ren} + F_{IR}
	=
	-\ell^5 M_p^5\, V_6  \mathcal{L}_1  \mathcal{L}_2 \left( 4 \mathcal{B} - \frac{9 }{200} \right)- \frac13 M_p^5 \ell_s r_4^4 V_6  w_1^4 w_3
	\nn \\
	\approx
	\left(-{0.14\left(1+4.2\,\mathcal{L}_1^{1.2}\right)^4
		{\mathcal{L}_1^{-5.7}}}
	-521
	\left(1-1.05\,\mathcal{L}_1^{0.42}\right)
	\mathcal{L}_1^{0.58}\right)\mathcal{L}_2
	\,.\label{frenm}
\end{gather}
Moreover, for $w_1\gg w_1^c$ or equivalently at small values of $\mathcal{L}_1$ and $\mathcal{L}_2$
\be
F_{ren} \approx \left(-20.61\, \mathcal{L}_1^{-3.81} - 80.57\, \mathcal{L}_1^{-2.18}+53.33 \mathcal{L}_1\right)\mathcal{L}_2\,.
\ee
The final line provides an approximation of the total free energy, expressed entirely in terms of the physical UV parameters $\mathcal{L}_1$ and $\mathcal{L}_2$, obtained by substituting the empirical scaling relations derived above.

\subsection{Solutions with an AdS$_{3,4}^{IR}$ end-point}\label{SADS34}

\begin{figure}[htb]
	\centering
	\begin{subfigure}{0.48\textwidth}
		\centering
		\includegraphics[width=\textwidth]{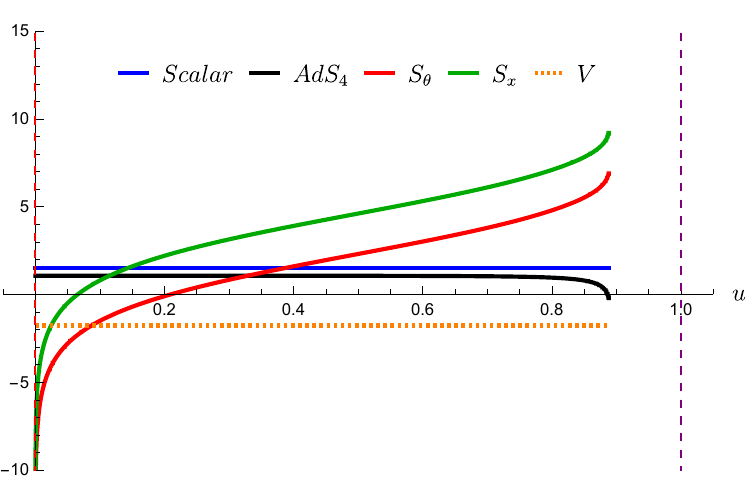}
		\caption{$S_1=-0.01$}
		\label{hf1}
	\end{subfigure}
		\hfill
	\begin{subfigure}{0.48\textwidth}
		\centering
		\includegraphics[width=\textwidth]{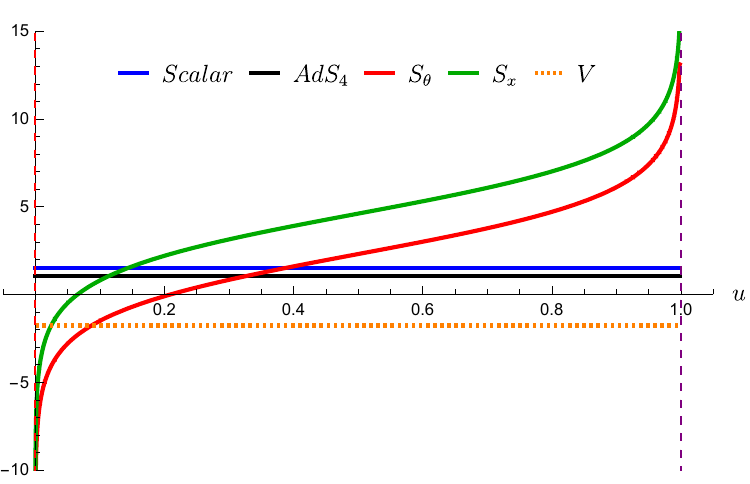}
		\caption{$S_1=0$}
		\label{hf2}
	\end{subfigure}
	\begin{subfigure}{0.48\textwidth}
		\centering
		\includegraphics[width=\textwidth]{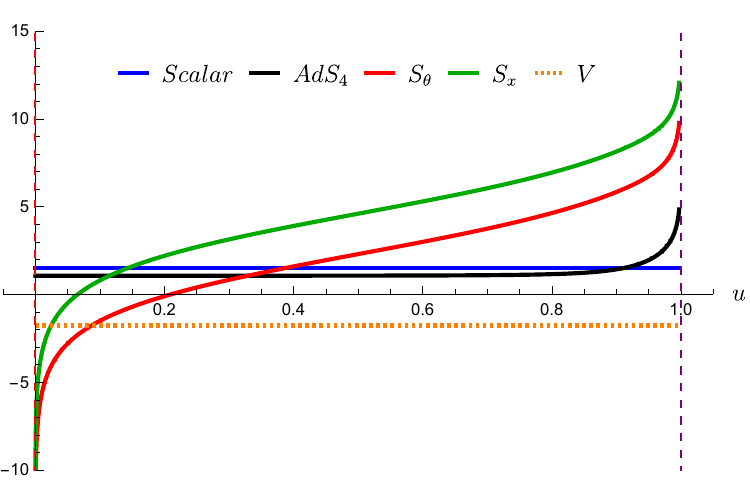}
		\caption{$S_1=0.01$}
		\label{hf3}
	\end{subfigure}
		\hfill
		\begin{subfigure}{0.48\textwidth}
		\centering
		\includegraphics[width=\textwidth]{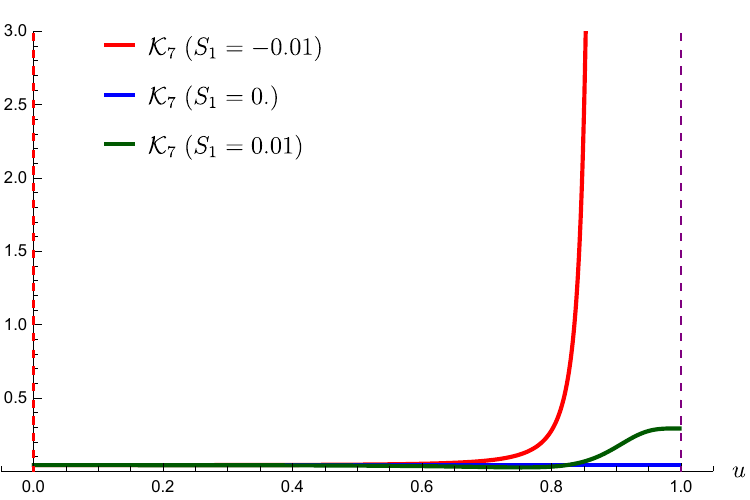}
		\caption{}
		\label{hf4}
	\end{subfigure}
	\caption{\footnotesize{
			Evolution of geometric solutions featuring an AdS$_{3,4}^{IR}$ infrared endpoint. The parameters $w_2$, $w_3$, and $Q$ are held constant, with $S_2$ fixed to 0. Varying $S_1$ reveals distinct phases: (a) A singular endpoint appears for $S_1 < 0$. (b) An AdS$_{3,4}^{UV}$ boundary emerges at the critical threshold $S_1 = 0$. (c) An AdS$_7^{UV}$ boundary is present for $0 < S_1$. (d) Shows the Kretschmann scalar for the three solutions.	
	}}
	\label{HF1}
\end{figure}

In this section, we analyze the behavior of solutions containing an $\text{AdS}_{3,4}^{IR}$ end-point in the infrared. The expansions of the scalar field and metric are given in \eqref{Exp74f}--\eqref{Exp74V}. The free parameters at a fixed charge $Q$  are
${w_2,w_3,S_1,S_2}$.
By keeping the parameters $w_2$ and $w_3$ fixed, we observe how tuning the parameters $S_1$ and $S_2$ fundamentally alters the resulting geometry. The various phases of this geometric evolution are illustrated in figure \ref{HF1}.

We turn off the running of scalar field by setting $S_2=0$. Depending on the value of $S_1$, the system exhibits distinct asymptotic behaviors,

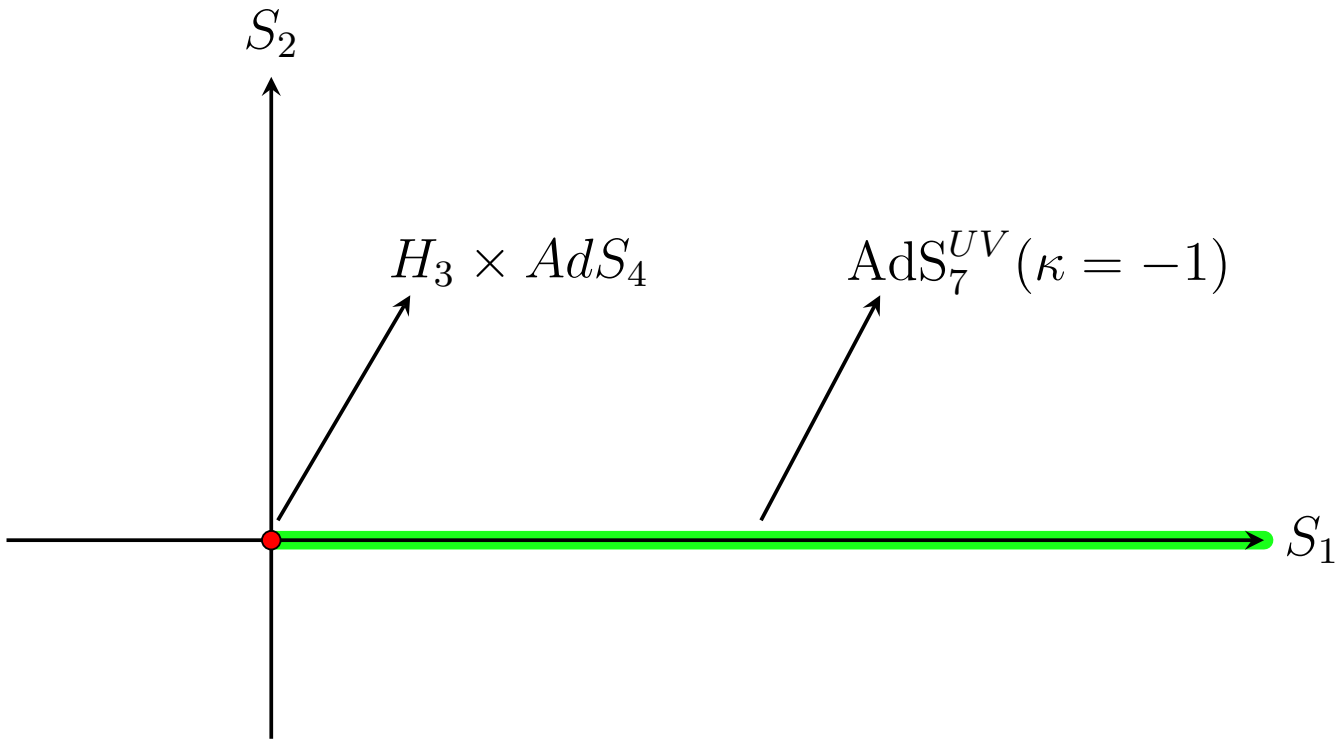
\begin{figure}[t]
	\centering
	\resizebox{0.6\textwidth}{!}{%
		\begin{tikzpicture}[
			>=stealth, 
			axis/.style={->, thick},
			arrow/.style={->, thick},
			point/.style={circle, draw=black, fill=red, inner sep=0pt, minimum size=4pt},
			highlight/.style={line width=4pt, color=green, opacity=0.9, cap=round}
			]
			\coordinate (Origin) at (0,0);
			\coordinate (P1) at (-2.5, 0); 
			\coordinate (P2) at (5, 0);  
			\draw[highlight] (P1) -- (P2);
			\draw[axis] (-4.5,0) -- (5,0) node[right] {$S_1$};
			\draw[axis] (-2.5,-1.5) -- (-2.5,3.5) node[above] {$S_2$};
			\node[point] at (P1) {};
			\draw[arrow] (P1) ++(0.05, 0.15) -- ++(1, 1.7);
			\node[left] at (0.5, 2.1) {$H_3\times AdS_4$};
			\coordinate (MidPoint) at (1.2, 0);
			\draw[arrow] (MidPoint) ++(0, 0.15) -- ++(0.9, 1.7);
			\node[right] at (1.7, 2.1) {$\text{AdS}_{7}^{{UV}}(\k=-1)$};
		\end{tikzpicture}
	}
	\caption{\footnotesize{Phase space of solutions with an AdS$_{3,4}^{IR}$ end-point. On the green line solutions with AdS$_7^{UV}$ boundary exist. At $S_1=0$ a single solution with AdS$_{3,4}^{UV}$ boundary exists (A globally $H_3\times AdS_4$ solution). Beyond the colored region, where $S_2\neq0 $, all solutions end to a singular point.}}\label{HF2}
\end{figure}

\begin{itemize}
	\item \textbf{$S_1 < 0$:} As shown in Figure \ref{hf1} for $S_1 = -0.01$, the geometry encounters a singular end-point. This is visually characterized by the sudden downward divergence of the black curve representing the AdS$_4$ factor.
	
	\item \textbf{$S_1 =0$:} Figure \ref{hf2} depicts the critical case where $S_1 = 0$. At this point, the singular behavior is avoided, and the geometry resolves into a smooth AdS$_{3,4}^{UV}$ boundary. This point corresponds to the globally $H_3 \times AdS_4$ geometry, since the warped factor of AdS$_4$ remains constant.
	
	\item \textbf{$S_1>0 $:} Increasing the parameter further, as seen in figure \ref{hf3} with $S_1 = 0.01$, leads to the emergence of an $\text{AdS}_7^{UV}$ boundary. This behavior persists for all positive values of $S_1$.
	
\end{itemize}

Note that, the emergence of a regular boundary, strictly depends on $S_2$. When $S_2$ is non-zero, there are no solutions that reach a valid boundary; instead, the geometry inevitably terminates in a singular end-point regardless of the other parameter choices, as summarized in the phase diagram in figure \ref{HF2}.

\paragraph*{The UV physical parameters:}

Here we focus on the solutions that successfully interpolate between the AdS$_{3,4}^{IR}$ end-point and an AdS$_7^{UV}$ boundary. Unlike the geometries analyzed previously, we find that all UV parameters exhibit a non-linear dependence on the continuous IR parameter $S_1$, spanning the dynamically allowed range $0 S_1>0 $.

The physical boundary radii, denoted by $u_1$, $u_2$, and $u_3$, factorize into $S_1$-dependent profile functions and linear dependencies on the IR scales $w_2$ and $w_3$
\be \label{u123}
u_1 \approx 294.7 \, S_1^{0.467}  \sp u_2 \approx 0.971 \, S_1^{-0.342} w_2 \sp u_3 \approx 0.971 \, S_1^{-0.342}  w_3\,,
\ee
where these functions are found for fixed charge $Q=10$ and the base length scales to unity, $r_4=r_\theta=\ell_s=1$.
The corresponding vacuum expectation values parameterized by $C_1$ and $C_2$, as well as the expansion parameter $\mathcal{B}$, are strictly functions of $S_1$
\be \label{CCB}
C_1 \approx 0.063 \, S_1^{2.99} \sp C_2 \approx 0.289 \, S_1^{2.93} \sp \mathcal{B} \approx -9.74  \left(1- S_1^{0.0016}\right)\,.
\ee
Near $S_1 \to 0$, the metric deformation coefficients $C_1$ and $C_2$ exhibit sharp, divergence-like behaviors (positive and negative, respectively) before rapidly decaying to near-zero values when $S_1$ becomes large. Meanwhile, $\mathcal{B}$ remains negative for $S_1<0.885$ and gradually goes to large positive values as $S_1 \to \infty$.

Consequently,  the dimensionless UV curvatures are given directly by the ratio of these profile functions
\be\label{R1R2a0}
 \mathcal{L}_1 = \frac{u_2}{u_1} \frac{r_\theta}{r_4} \approx 0.329 \, S_1^{-0.809} w_2
\sp  \mathcal{L}_2 = \frac{u_3}{u_1} \frac{\ell_s}{r_4} \approx  0.329 \, S_1^{-0.809}  w_3\,.
\ee
Because, as we demonstrated earlier, there is no finite IR contribution to the on-shell action for the AdS$_{3,4}^{IR}$ geometry, the entire renormalized free energy originates purely from the UV boundary
\be \label{Fra}
F_{ren} = \k\ell^5 M_p^5 V_6  \mathcal{L}_1  \mathcal{L}_2 \left( 4 \mathcal{B} - \frac{9 }{200} \right) \approx -46166 \left(S_1^{0.0016}-1.001\right)  \mathcal{L}_1  \mathcal{L}_2\,.
\ee

\subsection{Free energy comparison and dominant phase}\label{domAA}

In the framework of the AdS/CFT correspondence, determining the thermodynamically favored ground state of the dual field theory, requires us to compare the renormalized on-shell actions, or equivalently, the free energies, of all possible competing bulk geometries. Specifically, for the negative spatial curvature case ($\kappa=-1$), we must evaluate solutions that satisfy identical UV asymptotic boundary conditions. In this parameter regime, the system exhibits  three distinct bulk solutions: the W$^{IR}$--AdS$_7^{UV}$,   MD$_2^{IR}$--AdS$_7^{UV}$, and the AdS$_{3,4}^{IR}$--AdS$_7^{UV}$ configuration.

Using the semi-analytic evaluations derived in previous sections, we can express the free energies of these three competing phases, in terms of the  boundary observables, $\mathcal{L}_1$ and $\mathcal{L}_2$. The renormalized free energies for these respective branches are given by
\begin{gather}
	F^{\text{W}-\text{AdS}_7}_{ren} \approx
	\left(-20.61\, \mathcal{L}_1^{-3.81} - 80.57\, \mathcal{L}_1^{-2.18}+53.33 \mathcal{L}_1\right)\mathcal{L}_2\,,  \nn \\
	F^{\text{MD}_2-\text{AdS}_7}_{ren} \approx	\left(-20.61\, \mathcal{L}_2^{-3.81} - 80.57\, \mathcal{L}_2^{-2.18}+53.33 \mathcal{L}_2\right)\mathcal{L}_1\,,   \nn \\
	F^{\text{AdS}_{3,4}-\text{AdS}_7}_{ren} \approx -46166 \left(S_1^{0.0016}-1.001\right)  \mathcal{L}_1  \mathcal{L}_2\,.\label{3Fs}
\end{gather}

The analytic expression for $F^{\text{AdS}_{3,4}-\text{AdS}_7}_{ren}$ shows that it is a strictly monotonically decreasing function with respect to $S_1$. Consequently, while the free energy for this phase is bounded from above, it remains completely unbounded from below, yielding the following inequality
\be \label{ls}
-\infty<F^{\text{AdS}_{3,4}-\text{AdS}_7}_{ren} \lesssim 46210 \mathcal{L}_1 \mathcal{L}_2\,.
\ee

This unbounded nature has profound thermodynamic implications. When comparing the free energy of the W$^{IR}$--AdS$_7^{UV}$ phase ($F^{\text{W}-\text{AdS}_7}_{ren}$) with that of the AdS$_{3,4}^{IR}$--AdS$_7^{UV}$ phase, it becomes evident that one can always select a value for the parameter $S_1$ such that the free energy of the latter becomes strictly more negative than the former. In other words, the AdS$_{3,4}$ geometry can always access a smaller free energy.

\begin{figure}[t]
	\centering
	\includegraphics[width=0.5\textwidth]{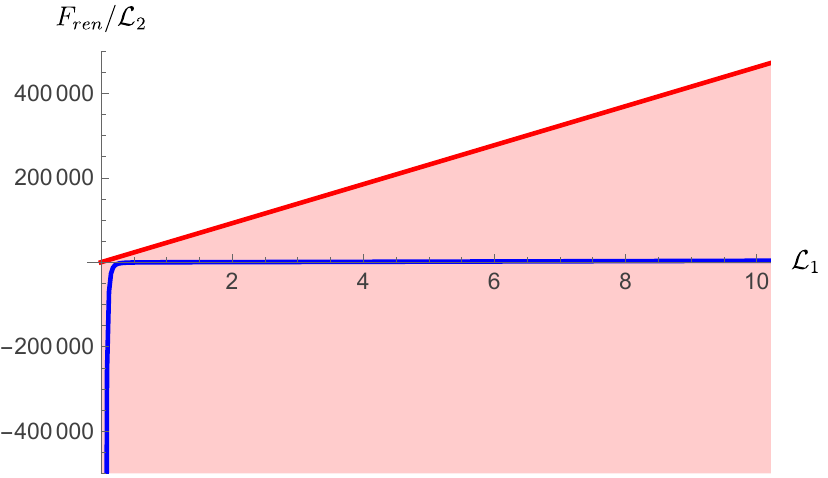}
	\caption{\footnotesize{Comparison of the scaled renormalized free energies $F_{ren}/\mathcal{L}_2$ as a function of the physical parameter $\mathcal{L}_1$. The blue curve represents the W$^{IR}$--AdS$_7^{UV}$ phase. The red line marks the upper bound of the AdS$_{3,4}^{IR}$--AdS$_7^{UV}$ phase, with the shaded pink region indicating its accessible, unbounded lower energy states.}}
	\label{hf5}
\end{figure}

This thermodynamic property is sketched in figure \ref{hf5}, which shows the scaled free energy $F_{ren}/\mathcal{L}_2$ as a function of the geometric parameter $\mathcal{L}_1$. The solid red line represents the absolute maximum (upper bound) of the AdS$_{3,4}^{IR}$--AdS$_7^{UV}$ free energy as established in \eqref{ls}. The shaded pink region, extending downward from this red line, encompasses the entire continuum of physically accessible thermodynamic states for this phase. In contrast, the blue curve illustrates the free energy of the competing W$^{IR}$--AdS$_7^{UV}$ solution. Because the shaded pink area extends infinitely downward, it will always contain regions that lie strictly below the blue curve, meaning a lower energy state is continuously available.

By using the symmetry of the system, an identical geometric and algebraic argument applies when comparing the MD$_2^{IR}$--AdS$_7^{UV}$ phase against the AdS$_{3,4}^{IR}$--AdS$_7^{UV}$ phase; one simply interchanges the roles of $\mathcal{L}_1$ and $\mathcal{L}_2$ in the analysis. Therefore, because it universally achieves the lowest possible free energy across the entire parameter space, we conclude that solutions of the AdS$_{3,4}^{IR}$--AdS$_7^{UV}$ type consistently represent the global minimum of the thermodynamic potential and are thus the thermodynamically favored ground states of the system.
We do not have any phase transitions when $\kappa=-1$.

\section{Solutions with two boundaries}\label{defect}

To achieve a solution with two boundaries, a bounce (a local minimum) must be present in at least one of the scale factors. For instance, assuming a bounce occurs in the 4-dimensional internal subspace at $y=y_b$, we require
\be
\lim_{y\to y_b^{\pm}} A'(y) \rightarrow 0\sp A''(y_b) >0\,.
\ee
To determine the conditions under which a bounce can arise in the warp factors of the geometry \eqref{ansatz7D}, we must examine the equations of motion \eqref{eqsc7}--\eqref{const7}. In this analysis, we focus on configurations where the scalar field $\o_1$ is stabilized at $\o_1=\o_{1*}$, corresponding to the minimum of the potential \eqref{red78}. At this extremum,
\be \label{vs}
V(\o_1)=V(\o_{1*})<0\,.
\ee
\begin{figure}[t]
	\centering
	\begin{subfigure}{0.48\textwidth}
		\centering
		\includegraphics[width=\textwidth]{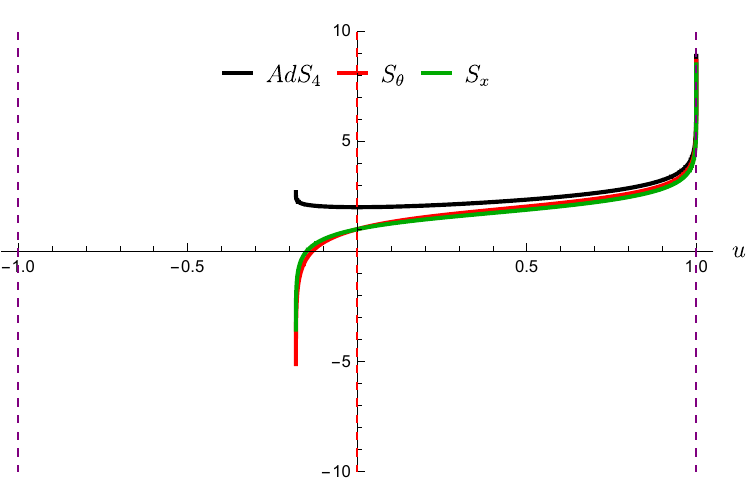}
		\caption{}
		\label{bc}
	\end{subfigure}
		\hfill
	\begin{subfigure}{0.48\textwidth}
		\centering
		\includegraphics[width=\textwidth]{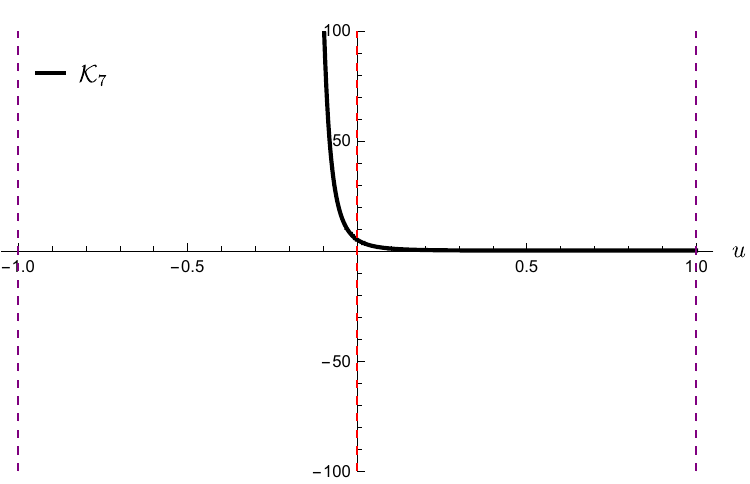}
		\caption{}
		\label{bck}
	\end{subfigure}
	\begin{subfigure}{0.48\textwidth}
		\centering
		\includegraphics[width=\textwidth]{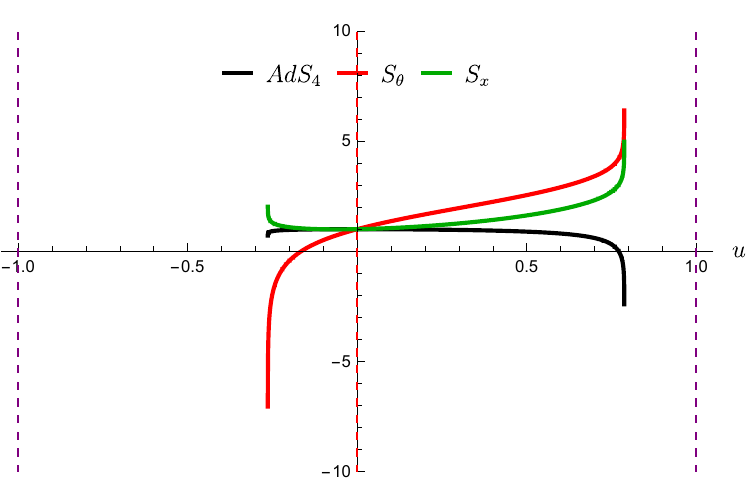}
		\caption{}
		\label{bc1}
	\end{subfigure}
		\hfill
	\begin{subfigure}{0.48\textwidth}
		\centering
		\includegraphics[width=\textwidth]{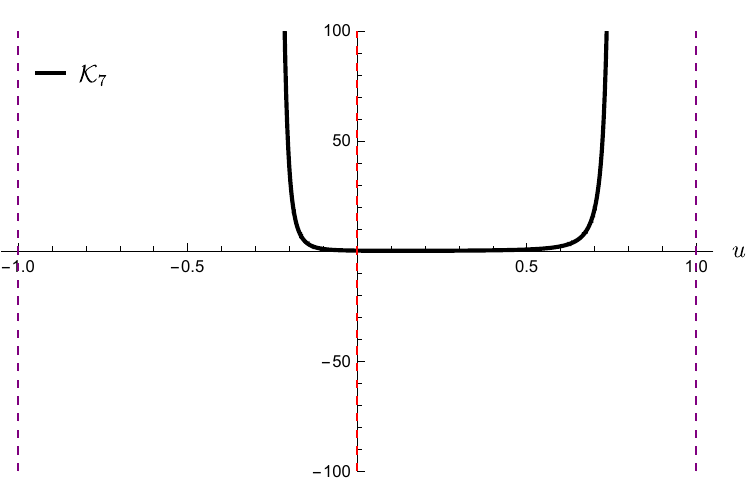}
		\caption{}
		\label{bck1}
	\end{subfigure}
	\caption{\footnotesize{
	Two numerical solutions (a) and (c) featuring a bounce at $u=0$. In (a) the geometry terminates at the right boundary ($u=+1$) but fails to reach the left boundary ($u=-1$). In (c) there is no boundary. Figures (b) and (d) show the Kretschmann tensor for both solutions.
	}}
\end{figure}
Generally, regardless of the spatial slice curvature $\k$, integrating \eqref{eqp} yields
\begin{gather}
	\left( e^{Y} p' \right)_y - \left( e^{Y} p' \right)_{y_b} = -\int_{y_b}^y \frac{1}{5} e^{Y(y')} V(\f_{1})  dy' \nn \\
	\rightarrow p'(y)  = - e^{-Y(y)}V(\f_{1*})\int_{y_b}^y \frac{1}{5} e^{Y(y')}  dy' >0\,,\label{pp}
\end{gather}
where $y_b$ represents the point at which $p'(y_b) = 0$ as $y\, \to y^+_b$. Consequently, the warp factor associated with the $\theta-$cycle cannot exhibit a bounce, as it must grow monotonically with respect to the $y$ coordinate. This exact reasoning also holds for the $x_{11}-$ cycle when evaluating equation \eqref{eqq}, as well as for $A(y)$ based on equation \eqref{eqA}, provided that $\k\geq 0$. The sole exception occurs when $\k<0$, in which case
\be
A'(y)  =  e^{-Y(y)}\int_{y_b}^y e^{Y(y')} \left( \frac{3\kappa}{r_4^2} e^{-2A(y')} - \frac{1}{5} V(\o_{1*}) \right)  dy'\,,\label{Ap}
\ee
allowing $A'(y)$ to take either positive or negative values. Assuming the existence of such a bounce, the corresponding expansions for the scale factors, near the bounce  take the form
\begin{equation}\label{bq1}
	A(y) =	a_0 + \frac{3}{4} \left( -\frac{2 e^{-2 a_0}}{r_4^2} + \frac{ 3^{6/5} \tilde r_4^{8/5}}{Q^{6/5}} \right) y^2+\cdots\,,
\end{equation}

\begin{equation}\label{bq2}
	p(y) = p_0 + p_1 y + \left( -\frac{p_1^2}{2} + \frac{3 e^{-2 a_0}}{r_4^2} - \frac{ 3^{16/5} \tilde r_4^{8/5}}{8 Q^{6/5}} \right) y^2 + \cdots
\end{equation}

\begin{gather}
	q(y) = q_0 + \frac{3}{4 p_1} \left( -\frac{8 e^{-2 a_0}}{r_4^2} + \frac{5 \cdot 3^{6/5} \tilde r_4^{8/5}}{Q^{6/5}} \right) y \nn \\
	- \frac{3 }{p_1^2}\left( \frac{6 e^{-4 a_0}}{r_4^4}
	+ \frac{  3^\frac{11}{5} \tilde r_4^{\frac85}}{Q^{\frac{6}{5}}} \left( \frac{p_1^2}{8} + \frac{25 \cdot 3^{\frac65} \tilde r_4^{\frac85}}{32 Q^{\frac65}} \right)
	- \frac{e^{-2 a_0} }{r_4^2} \left( p_1^2 + \frac{5 \cdot 3^{\frac{11}{5}} \tilde r_4^{\frac85}}{2 Q^{\frac65}} \right)\right) y^2+\cdots\,,\label{bq3}
\end{gather}
where $a_0, p_0, p_1, q_0$ denote integration constants. However, performing a numerical scan over the parameter space of solutions containing this bounce reveals that a regular two-boundary configuration is never realized. An illustrative example of this is presented in figure \ref{bc}. For this plot, the holographic coordinate has been redefined as $y=-\frac{\ell}{2}\log\frac{1-u}{1+u}$ in order to map the asymptotic boundaries at $y\to \pm \infty$ to finite locations at $u=\pm 1$ (indicated by dashed purple lines). In these coordinates, the bounce is situated at $u=0$.

This is result is similar to a related result shown in \cite{Ahmad-S} for holographic CFTs on AdS$_d\times S^n$.

\section{Geometries with an AdS$_{3,4}^{UV}$ boundary}
\label{ADS34PH}

In this section, we summarize the thermodynamic properties and the phase diagram of solutions featuring an AdS$_{3,4}^{UV}$ boundary limit. The detailed derivations, including holographic renormalization, the Fefferman-Graham expansions, and the detailed extraction of the boundary energy-momentum tensor, are given in appendix \ref{UVFE1}. The numerical derivation of the free energy is discussed in appendix \ref{X7D}.

\subsection{Renormalized free energy and energy-momentum tensor}

To evaluate the free energy of the configurations, we introduce a dimensionless UV cutoff and add the necessary covariant local counter-term action to cancel the volume divergences (see appendix \ref{UVFE1} for the explicit counterterm action and expansions). The finite, renormalized free energy is found to depend on a dimensionless integration constant $\mathcal{B}$ extracted from the UV asymptotic expansion of the fields.

The effective 2-dimensional boundary CFT possesses a flat geometry. As derived in appendix \ref{UVFE1}, the holographic boundary energy-momentum tensor $\langle T_{ij} \rangle$ can be obtained either via the direct metric variation of the renormalized free energy or through the holographic Fefferman-Graham dictionary. A direct physical consequence of the flat boundary geometry is that the trace of the boundary energy-momentum tensor must vanish identically,
\begin{gather} \label{ExpTr34N}
	\langle {T^{i}}_{i} \rangle = 0\,.
\end{gather}
This consistency condition fundamentally constrains the variation of the integration constant $\mathcal{B}$ with respect to the boundary metric. Furthermore, the sub-leading normalizable modes in the bulk metric expansion precisely determine the stress tensor vacuum expectation values , while the scalar field fall-offs map to the relevant operator deformations driving the holographic RG flow.

\subsection{Phase diagram of holographic RG flows}

We now analyze the valid geometries that successfully reach the AdS$_{3,4}^{UV}$ boundary. As illustrated in the flow diagram below, the UV boundary can be connected to deep IR geometries that either close off smoothly (W$^{IR}$ and MD$_2^{IR}$) or flow to an unbroken conformal fixed point AdS$_{3,4}^{IR}$.

\begin{figure}[ht]
	\centering
	\resizebox{0.5\textwidth}{!}{%
		\begin{tikzpicture}[
			uvnode/.style={rectangle, rounded corners=3mm, draw=black!80, fill=blue!33, thick, minimum width=3cm, minimum height=1.5cm, align=center},
			irnode/.style={rectangle, rounded corners=3mm, draw=black!80, fill=red!33, thick, minimum width=3cm, minimum height=1.5cm, align=center},
			flow/.style={->, >=stealth, thick}
			]
			\node[uvnode] (UV) at (0,0) {AdS$_{3,4}^{UV}$ \\ $(\kappa = -1)$};
			\node[irnode] (IR1) at (-3, -3) {W$^{IR}$, MD$_2^{IR}$};
			\node[irnode] (IR2) at (3, -3) {AdS$_{3,4}^{IR}$};
			\draw[flow] (UV) to[out=240, in=90] node[left, xshift=-0.2cm] {} (IR1);
			\draw[flow] (UV) to[out=300, in=90] node[right, xshift=0.2cm] {} (IR2);
		\end{tikzpicture}
	}\caption{\footnotesize{Three distinct classes of solutions with an AdS$_{3,4}$ UV boundary ($\k=-1$).}}
\end{figure}
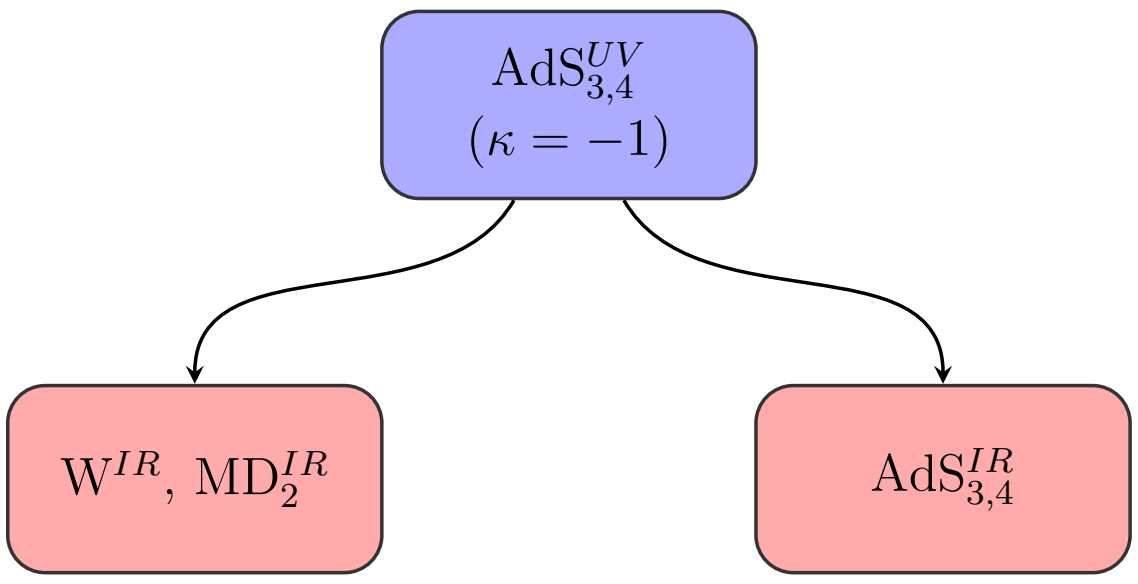

\paragraph*{Solutions with W$^{IR}$ end-point:}
For a geometry to smoothly close off at the origin (the W$^{IR}$ expansion) and reach the AdS$_{3,4}^{UV}$ boundary, the IR parameters must be highly tuned (free of conical singularity). The exact form of the metric is given by
\be\label{EBTZ}
ds_7^2 = dy^2 + \ell^2 \sinh^2\left(\frac{y-y_0}{\ell}\right) d\theta^2 + \cosh^2\left(\frac{y-y_0}{\ell}\right) \ell_s^2 dx_{11}^2 + \frac{3\ell^2}{2} dH_4^2\,.
\ee
The total finite free energy for this flow receives contributions both from the UV boundary and from the geometric capping at the IR end-point (see Appendix \ref{IRFE} for the evaluation of the IR boundary term). Summing these contributions, see appendix \ref{X7D} for more details
\be \label{FWN}
F_{ren} \approx -1027  \mathcal{L}_1 \mathcal{L}_2\,.
\ee
For solutions with MD$_2^{IR}$ end-point, as we already mentioned by symmetric arguments, the renormalized free energy would be the same as \eqref{FWN}.

\paragraph*{Solutions with AdS$_{3,4}^{IR}$ end-point:}
Unlike the capping-off cases, the AdS$_{3,4}^{IR}$ end-point corresponds to a true conformal fixed point in the deep infrared without any geometric capping mechanism.
The exact solution $(H_3\times AdS_4)$ is given by
\be\label{H}
ds_7^2 = dy^2 +e^{\pm 2\frac{y-y_0}{\ell}}\left(r_\theta^2 d\theta^2 + \ell_s^2 d x_{11}^2 \right)+  \frac{3\ell^2}{2} dH_4^2\,.
\ee
This purely conformal background is physically trivial, requiring all operator VEV perturbations in the UV metric to vanish (including $\mathcal{B}$). Because both the IR boundary term and the UV holographic free energy density independently vanish, the total finite renormalized free energy for the AdS$_{3,4}^{IR}$ phase is strictly zero
\be \label{GA4N}
F_{ren} = 0\,.
\ee

We should note that, in our case,  since the boundary geometry of the $H_3$ subspace is $S_\theta^1 \times S_x^1$, the corresponding $H_3$ geometry is
naturally described in Poincar\'e coordinates. In this case, the
resulting free energy vanishes. This is related to the fact that
the Poincaré slicing describes a geometry with a flat boundary, and
there is no intrinsic curvature scale that could generate a
nonzero contribution to the free energy.

On the other hand, if we consider $H_3$ in global coordinates,
where the spatial section is $S^2$, the boundary geometry is no
longer flat but instead has the topology and curvature of a
sphere. Consequently, the free energy acquires a non-vanishing
contribution, yielding a negative constant value.

\paragraph*{Thermodynamic Phase Comparison:} As detailed in section \ref{BHs},
we previously identified two distinct types of smooth, capped-off solutions,
which are physically related to one another simply by the exchange of the
spatial coordinates $\theta$ and $x_{11}$ (as seen in equations \eqref{BTZ} and
\eqref{BTZM}), corresponding to an exchange of the UV parameters $\mathcal{L}_1 \leftrightarrow \mathcal{L}_2$. Comparing these branches thermodynamically reveals a clear
preference in the ensemble. These are regular geometries, which we denote as
EBTZ$_\theta\times AdS_4$ and EBTZ$_x\times AdS_4$, where EBTZ stands for a Euclidean BTZ geometry. Such geometries are locally $H_3$ with specific metric boundary conditions at the $H_3$ boundary.
\begin{figure}[ht]
	\centering
	\resizebox{0.45\textwidth}{!}{%
		\begin{tikzpicture}[x=1cm, y=1cm]
			\def\RegionTextSize{\normalsize} 
			\def\AxisTextSize{\normalsize}  
			\definecolor{mygreen}{RGB}{55, 155, 55}
			\def\W{8}
			\def\H{8}
			\fill[mygreen] (0,0) -- (\W,0) -- (\W,\H) -- cycle;
			\draw[dashed, thick, black] (0,0) -- (\W,\H)
			node[above right] {\AxisTextSize $\mathcal{L}_1 = \mathcal{L}_2$};
			\draw[thick, -latex] (0,0) -- (\W + 0.8, 0)
			node[right] {\AxisTextSize $\mathcal{L}_1$};
			\draw[thick, -latex] (0,0) -- (0, \H + 0.8)
			node[above] {\AxisTextSize $\mathcal{L}_2$};
			\node at (0.65*\W, 0.22*\H) {\RegionTextSize EBTZ$\times AdS_4$};
			\node[align=center, text=black!65] at (0.32*\W, 0.72*\H)
			{\RegionTextSize Equivalent by \\ $\mathcal{L}_1 \leftrightarrow \mathcal{L}_2$ symmetry};
		\end{tikzpicture}
	}
	\caption{\footnotesize{Schematic phase diagram in the parameter space of the dimensionless UV parameters $(\mathcal{L}_1, \mathcal{L}_2)$. Because the two regular branches EBTZ$_\theta\times AdS_4$ and EBTZ$_x\times AdS_4$ are related by the coordinate exchange $\theta \leftrightarrow x_{11}$ (equivalently $\mathcal{L}_1 \leftrightarrow \mathcal{L}_2$) and share the same negative free energy proportional to $-\mathcal{L}_1 \mathcal{L}_2$, the diagram is symmetric about the dashed diagonal line $\mathcal{L}_1 = \mathcal{L}_2$. It therefore suffices to display the fundamental domain $\mathcal{L}_1 > \mathcal{L}_2$ (green region), where the degenerate EBTZ$\times AdS_4$ solutions are always thermodynamically favored over the unbroken $H_3 \times$ AdS$_4$ background (which has zero free energy).}}
	\label{pdBTZ}
\end{figure}
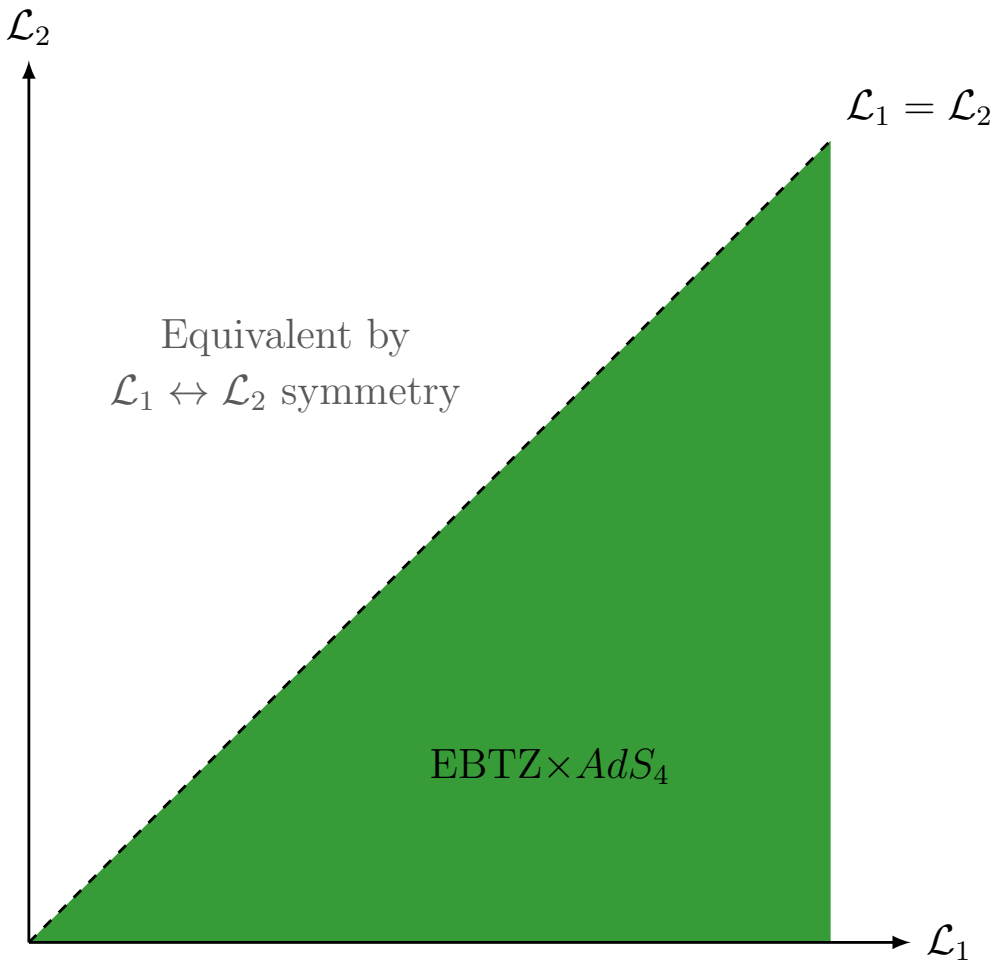

By the $\theta \leftrightarrow x_{11}$ ($\mathcal{L}_1 \leftrightarrow \mathcal{L}_2$) symmetry, the EBTZ$_\theta\times AdS_4$ and EBTZ$_x\times AdS_4$ geometries generate strictly equal, negative total free energies proportional to $-\mathcal{L}_1 \mathcal{L}_2$ \eqref{FWN}. In contrast, the unbroken conformal $H_3 \times$ AdS$_4$ background has zero free energy.
Therefore, across the parameter space, the thermodynamically preferred configurations are the degenerate regular EBTZ$\times AdS_4$ geometries in which the corresponding circle smoothly caps off in the IR, rather than the trivial, scale-invariant $H_3 \times$ AdS$_4$ background. Because the system is symmetric under $\mathcal{L}_1 \leftrightarrow \mathcal{L}_2$, it suffices to restrict attention to the fundamental domain $\mathcal{L}_1 \ge \mathcal{L}_2$; the resulting phase diagram is schematically illustrated in figure \ref{pdBTZ}.

\newpage
\section*{Acknowledgments}

We would like to thank F. Bigazzi, Jose Manuel Penin-Ascariz, Jean Loup Raymond, and C. Rosen for useful discussions.

This work was partially supported by the H.F.R.I. call  ``Basic research Financing"
(Horizontal support of all Sciences) under the National Recovery and Resilience
Plan ``Greece 2.0" funded by the European Union -NextGenerationEU (H.F.R.I.
Project Number: 15384), by the In2p3 grant ``Extreme Dynamics", the ANR grant
``XtremeHolo" (ANR project n.284452), by the H.F.R.I. Project Number: 23770
of the H.F.R.I call ``3rd Call for H.F.R.I.'s Research Projects to Support Faculty
Members \& Researchers", the ERC starting grant 101078061 SINGinGR, under the
European Unio's Horizon Europe program for research and innovation" and the
UoC grant number 12030.

This work is based upon research funded by Iran National Science Foundation (INSF) under project No 40506389.

\appendix

\section*{Appendices}

\renewcommand{\theequation}{\thesection.\arabic{equation}}
\addcontentsline{toc}{section}{Appendix\label{app}}

\section{Exact supergravity backgrounds}\label{Exact}

In type II supergravity, the classical backgrounds sourced by a stack of
$N$ coincident D$_p$-branes admit a finite--temperature (non-extremal)
generalization known as the \emph{black D$_p$-brane} solution, \cite{book}.
These solutions are supported by a warped geometry, a running dilaton, and a
$(p+2)$--form RR field strength (or its magnetic dual).
The geometry is characterized by two radial functions, the harmonic function
$H(r)$ and the blackening factor $f(r)$, defined as
\begin{gather}
	H(r) = 1 + \frac{a^{7-p}}{r^{7-p}}
	\sp
	f(r) = 1 - \frac{r_h^{7-p}}{r^{7-p}}\,,
	\label{DpHf}
\end{gather}
where $a$ is the characteristic radius of the brane distribution and
$r_h$ controls the non-extremality and determines the horizon position.

The ten-dimensional metric in the \emph{Einstein frame} takes the warped
product form
\begin{gather}
	ds_E^2 =
	H^{-\frac{7-p}{8}}
	\left( -f\,dt^2 + dx_1^2 + \cdots + dx_p^2 \right)
	+ H^{\frac{p+1}{8}}
	\left( f^{-1} dr^2 + r^2 d\Omega_{8-p}^2 \right)\,,
	\label{Dp}
\end{gather}
where the first term represents the world-volume directions of the brane and
the second term describes the transverse spherical geometry.
The exponents of $H$ follow from transforming the string-frame D$_p$-brane
solution to the Einstein frame using the standard dilaton rescaling \cite{Johnson:2000ch}.

\vspace{0.3cm}
The dilaton profile depends on the dimensionality $p$ of the brane and is
given by
\begin{equation}
	e^{\phi} =  H^{\frac{3-p}{4}} \,.
	\label{Dpd}
\end{equation}
For $p=3$ the dilaton is constant, consistent with the self-duality of
$F_5$ and the fact that type IIB has a constant dilaton in the D$_3$-brane
background.

\vspace{0.3cm}
The RR \emph{electric} field strength supporting the brane takes the form
\begin{equation}
	F_{p+2}
	= d(H^{-1}) \wedge dt \wedge dx^1 \wedge \cdots \wedge dx^p ,
	\label{Dpef}
\end{equation}
and in components one obtains
\begin{equation}
	F_{r t x^1 \cdots x^p}
	= \partial_r(H^{-1})
	= (7-p)\,a^{7-p}\, r^{-(8-p)} H^{-2}\,.
	\label{Dpec}
\end{equation}
This form ensures that the electric flux is proportional to the D$_p$-brane
charge and integrates to a quantized value determined by $N$.

\vspace{0.3cm}
Equivalently, one may work with the \emph{magnetic} dual description.
The magnetic flux threading the transverse sphere $S^{8-p}$ is
\begin{equation}
	F_{8-p} = *_{10} F_{p+2} = Q \, \mathrm{vol}(S^{8-p})\,,
	\label{Dpmf}
\end{equation}
where the constant $Q$ is proportional to the brane charge and satisfies the
appropriate flux quantization condition.

\subsection{Black D$_4$-branes}\label{D4br}

When $p=4$, the general geometry describes a black D$_4$-brane. This explicitly corresponds to the physical setup detailed in section \ref{STM}, where the equations of motion \eqref{steq1}--\eqref{steq6} are studied.

In the standard convention \eqref{Dp}, the corresponding ten-dimensional Einstein frame metric and fields for the D$_4$-brane take the form
\begin{gather}
	ds_E^2=\Big(1+\frac{a^3}{r^3}\Big)^{-\frac38}\!\!\left(\!\Big(1-\frac{r_h^3}{r^3}\Big) d\theta^2+ds_4^2\right)+
	\Big(1+\frac{a^3}{r^3}\Big)^{\frac58}\!\!\left(\!\Big(1-\frac{r_h^3}{r^3}\Big)^{-1} \!\! dr^2+r^2 d\Omega_4^2\right),
	\nn	\\
	e^{2\phi}= \Big(1+\frac{a^3}{r^3}\Big)^{-\frac12}
	\sp	Q^2=9a^3(a^3+r_h^3) \sp C_0=\frac32 r_h^3\,, \label{D4Ef}
\end{gather}
where $C_0$ is a constant of integration and defined in \eqref{extm}.
Going to string frame, the metric is given by
\begin{gather}
	ds_{st}^2=\Big(1+\frac{a^3}{r^3}\Big)^{-\frac12}\!\!\left(\!\Big(1-\frac{r_h^3}{r^3}\Big) d\theta^2+ds_4^2\right)+
	\Big(1+\frac{a^3}{r^3}\Big)^{\frac12}\!\!\left(\!\Big(1-\frac{r_h^3}{r^3}\Big)^{-1} \!\! dr^2+r^2 d\Omega_4^2\right)\,. \label{D4Sf}
\end{gather}
By performing a change of variable as
\be \label{cv}
r^3 = u^3 - a^3\sp b^3=a^3+r_h^3\,,
\ee
one obtains the following metric given for example in Witten's paper \cite{Witten-1}
\begin{gather}
	ds_{st}^2=\Big(1-\frac{a^3}{u^3}\Big)^{-\frac12}\left(1-\frac{b^3}{u^3}\right)d\theta ^2+
	\Big(1-\frac{a^3}{u^3}\Big)^{-\frac56}\left(1-\frac{b^3}{u^3}\right)^{-1}du^2
	\nn \\
	+u^2 \Big(1-\frac{a^3}{u^3}\Big)^{\frac16} d\Omega_4^2
	+ \Big(1-\frac{a^3}{u^3}\Big)^{\frac12} ds_4^2\,,
	\nn \\
	e^{2\phi}= \Big(1-\frac{a^3}{u^3}\Big)^{\frac12}
	\,. \label{D4SfW}
\end{gather}

\paragraph{Near horizon geometry of extremal D$_4$-branes: }
The extremal solution is given by inserting $r_h=0$ in \eqref{D4Ef}. The near horizon geometry then can be computed by sending $r\rightarrow 0$. Then the geometry in \eqref{D4Ef} becomes
\be
ds^2= 256 d\rho^2 + \frac{\rho^{18}}{a^{18}}\left(d\theta^2+ds_4^2\right)+ \rho^2  d\Omega_4^2\sp 	e^{2\phi}  =  \frac{\rho^{24}}{a^{24}}\sp	Q^2=9a^6\,,\label{nhd4}
\ee
where we have changed the radial variable as
\be \label{cnh}
\frac{r}{a}= \frac{\rho^{16}}{a^{16}}\,.
\ee

\paragraph{Near horizon geometry of non--extremal D$_4$-branes: }
Here we first consider the decoupling limit $\frac{a^3}{r^3}\gg 1$, and then  send $r\rightarrow r_h$ in \eqref{D4Ef} by choosing
\be
r = r_h +  \frac{3 r_h^\frac78}{4 a^\frac{15}{8}} \rho^2\,,
\ee
therefore,
\be
ds^2 = d\rho^2 + \frac{9 r_h }{4 a^3} \rho^2 d\theta^2
+ \left(\frac{r_h}{a^9}\right)^\frac18\left(r_h ds_4^2 + a^3 d\Omega_4^2\right) \sp
e^{2\phi} = \left(\frac{r_h}{a}\right)^\frac32\,.
\ee
To have a regular solution at $\rho=0$ we should have $r_h=\frac49 a^3$, therefore the solution becomes
\be
ds^2 = d\rho^2 + \rho^2 d\theta^2
+ \left(\frac23 a\right)^\frac14\left( ds_4^2 + \frac94 d\Omega_4^2\right) \sp
e^{2\phi} = \left(\frac23 a\right)^3
\sp	Q^2=9a^6\,.
\ee

In summary, a single supergravity geometry can indeed interpolate between the near-horizon limits of an extremal and a non-extremal D$_4$-brane. In the UV region, corresponding to high energies in the dual field theory, the effects of temperature become negligible and the geometry approaches the supersymmetric extremal throat. In the IR, where low-energy physics dominates, thermal corrections grow large and the geometry behaves like the near-horizon region of a non-extremal black brane. This structure is characteristic of finite-temperature D-brane backgrounds, where the radial flow naturally connects an extremal asymptotic region to a non-extremal horizon, providing a holographic description of a RG flow between these two regimes.

Finally, uplifting the metric \eqref{D4Ef} to 11 dimensions using the transformation equation \eqref{ds11}, one finds
\begin{gather}
	ds_{11}^2 =  \left(1+\frac{a^3}{r^3}\right)^{-\frac13}
	\left[  r_{\theta}^2\! \left(1-\frac{r_h^3}{r^3}\right) d\theta^2  +  r_4^2 dR_4^2 +  \ell_s^2 dx_{11}^2\right]
	\nn \\
	+ \left(1+\frac{a^3}{r^3}\right)^{\!\!\frac23} \!
	\left[\left(1-\frac{r_h^3}{r^3}\right)^{\!\!-1} \! \!\! dr^2 \!+\! r^2 d\tilde\Omega_4^2\right]\!\!\,. \label{SF11D}
\end{gather}

\subsection{$H_3\times AdS _4\times S^4$ solution}\label{AASS}

We now turn to the case in which the four dimensional sub-manifold of the ten dimensional space-time is maximally symmetric with non-vanishing curvature, namely $AdS_4$ or $S^4$.  In this case, the equations of motion established in section \ref{EOMsec} admit the following exact solution when $\k=-1$
\begin{gather}
	ds_{10}^2 = a_0 \frac{32 r_4^2}{3 r_0^2} \left(p+2\right)^2\left(\frac{r}{r_0}-1\right)^p dr^2 + r_4^2 \left(\frac{r}{r_0}-1\right)^{p+2}  \left(dH_4^2 +\frac{1}{2} d\tilde\Omega_4^2\right)\nn \\ + c_0 r_\theta^2 \left(\frac{r}{r_0}-1\right)^{9(p+2)} d\theta^2\,, \label{exsm}
	\\
	e^{2\phi}=\left(\frac{9 a_0^3 r_4^6}{8 Q^2}\right)^4
	\left(\frac{r}{r_0}-1\right)^{12(p+2)}\sp
	C_0=0\,. \label{exs0}
\end{gather}
Here $a_0$, $c_0$, $p$, and $r_0$ are constants.
The scalar curvature and the Kretschmann scalar associated with the solution above (analogous to the formulas derived in Appendix \ref{CUV}) take the form
\be
\mathcal{R}_{10}=
\frac{63 r_0^2}{16 a_0 r_4^2}\left(\frac{r}{r_0}-1\right)^{-(p+2)}\sp
\mathcal{K}_{10}=
\frac{134913 r_0^4}{1024 a_0^2 r_4^4 } \left(\frac{r}{r_0}-1\right)^{-2 ({p}+2)}\,.
\label{sings}
\ee
Both curvature invariants diverge at $r=r_0$ for $p>-2$ and zero for $p<-2$.

By uplifting  the metric in \eqref{exsm} to 11-dimensions and defining
\begin{equation} \label{uL}
	u = L \left(\frac{r}{r_0}-1\right)^{4(p+2)}\sp \text{with} \quad L = \left(\frac{8 Q^2}{9 a_0^3 r_4^6}\right)^{\frac16} r_4\,,
\end{equation}
we would find
\begin{equation}
	ds_{11}^2 = \frac{2 a_0}{3} \frac{L^2 }{u^2}du^2 + \frac{u^2}{L^2} \left[ \ell_s^2 \left(\frac{r_4}{L}\right)^{16} dx_{11}^2 + c_0 r_\theta^2 \left(\frac{L}{r_4}\right)^{2} d\theta^2 \right] + L^2 \left( dH_4^2 + \frac{1}{2} d\tilde\Omega_4^2 \right)\,.\label{LLL}
\end{equation}
This metric describes the geometry, $H_3 \times AdS_4 \times S^4$.

\section{Ricci and Kretschmann tensors}\label{CUV}
In this section we present the Ricci and Kretschmann scalars in different dimensions. These curvature invariants play an essential role in investigating the smoothness and singularity structure of the general solutions developed in different sections.

\paragraph*{\boldmath$d=10:$} The metric is given in \eqref{stanz1} together with the relation \eqref{1} and \eqref{stanz2} which define the four-dimensional maximally symmetric space-time. Using the main framework of section \ref{STM}, the ten-dimensional Ricci scalar takes the form
\begin{gather}
	\mathcal{R}_{10} =
	e^{-2 (f+h+{\phi_1})}\bigg(\frac{12\kappa}{r_4^2}\, e^{2 (f+{\phi_1})}+2  e^{2 h} \Big(e^{2 {\phi_1}} f' \left(4 (h'+{\phi'_1})+{\phi'_2}\right)+\frac{6}{\tilde{r}_4^2} e^{2 f}
	\nn \\
	-e^{2 {\phi_1}} \left(4 (h''+{\phi''_1})+4 {\phi'_2} (h'+{\phi'_1})+2 (8 h' {\phi'_1}+5 {h'}^2+5 {\phi'_1}^2)
	+{\phi''_2}+{\phi'_2}^2\right)\Big)\bigg)
	\nn \\[2mm]
	= \frac{1}{8} \left(4 e^{-2 f} {\phi'}^2+\frac{Q^2}{\tilde{r}_4^8} e^{\frac{\phi }{2}-8 {\phi_1}}\right)\,,\label{Rstr}
\end{gather}
where the second equality follows from the equations of motion \eqref{steq1}--\eqref{steq4}. The corresponding Kretschmann scalar is
\begin{gather}
	\mathcal{K}_{10} =
	4 e^{-4 f} \bigg(4 \left(h''+{h'}^2-f' h'\right)^2+4 \left({\phi''_1}+{\phi'_1}^2-f' {\phi'_1}\right)^2
	\nn \\
	+\left({\phi''_2}+{\phi'_2}^2-f' {\phi'_2}\right)^2+6 e^{-4 h} \left(\k  r_4^{-2} e^{2 f}- e^{2 h} {h'}^2\right)^2+6 e^{-4 {\phi_1}} \left(\tilde{r}_4^{-2} e^{2 f}-e^{2 {\phi_1}} {\phi'_1}^2\right)^2
	\nn \\
	+16 {h'}^2 {\phi'_1}^2+4 {h'}^2 {\phi'_2}^2+4 {\phi'_1}^2 {\phi'_2}^2\bigg)\,.\label{Kstr}
\end{gather}
\paragraph*{\boldmath$d=11:$} Upon uplifting to eleven dimension, the metric is given by \eqref{ds11a}, therefore the eleven-dimensional Ricci scalar for this metric is
\begin{gather}
	\mathcal{R}_{11} =
	\frac{1}{6} e^{\frac{\phi}{6}} \bigg(\frac{72 e^{-2 {\phi_1}}}{\tilde r_4^2} + e^{-2 f} \Big(-120 h'^2 - 3 {\phi'}^2 + 4 \phi' {\phi'_1} - 120 {\phi'_1}^2
	\nn \\
	+ \left(\phi' - 48 {\phi'_1}\right) {\phi'_2} - 12 {\phi'_2}^2 + f' \left(48 h' - \phi' + 48 {\phi'_1} + 12 {\phi'_2}\right)
	\nn \\
	+ 4 h' \left(\phi' - 12 \left(4 {\phi'_1} + {\phi'_2}\right)\right) - 48 h'' + \phi'' - 12 \left(4 {\phi''_1} + {\phi''_2}\right)\Big)\bigg)
	= \frac{1}{6} \frac{Q^2}{\tilde r_4^2} e^{\frac{2 \phi}{3}-8 {\phi_1}}\,,\label{RM}
\end{gather}
where again the final equality follows from the ten-dimensional equations of motion. The eleven-dimensional Kretschmann scalar is
\begin{gather}
	\mathcal{K}_{11}=\frac{1}{2592} e^{-4 f + \frac{\phi}{3}} \bigg(128 {\phi'}^2 \left( \phi'-12 h'\right)^2 + 3 \left( \phi'-12 h' \right)^4+ 128 {\phi'}^2 \left(\phi' - 12 {\phi'_1}\right)^2
	\nn \\
	+ 8 \left(\phi'-12 h' \right)^2 \left(\phi' - 12 {\phi'_1}\right)^2 + 32 {\phi'}^2 \left(\phi' - 12 {\phi'_2}\right)^2+ 2 \left( \phi'-12 h' \right)^2 \left(\phi' - 12 {\phi'_2}\right)^2
	\nn \\
	+ 2 \left(\phi' - 12 {\phi'_1}\right)^2 \left(\phi' - 12 {\phi'_2}\right)^2	+ \frac{3 e^{-4 {\phi_1}}}{\tilde r_4^4} \Big( e^{2 {\phi_1}} \tilde r_4^2 \left(\phi' - 12 {\phi'_1}\right)^2-144 e^{2 f} \Big)^2
	\nn \\
	+ 288 \Big(\left(f' - h'\right) \left(12 h' - \phi'\right) - 12 h'' + \phi''\Big)^2 + 288 \left(-4 f' \phi' + 3 {\phi'}^2 + 4 \phi''\right)^2
	\nn \\
	+ 288 \Big(\left(\phi' - 12 {\phi'_1}\right) \left(-f' + {\phi'_1}\right) + \phi'' - 12 {\phi''_1}\Big)^2
	\nn \\
	+ 72 \Big(\left(\phi' - 12 {\phi'_2}\right) \left(-f' + {\phi'_2}\right) + \phi'' - 12 {\phi''_2}\Big)^2\bigg)\,.\label{KM}
\end{gather}
\paragraph*{\boldmath$d=7:$} By a reduction on $S^4$ the 7-dimensional metric is given by \eqref{ansatz7D}, where the new scale factors are related to the 10-dimensional ones through \eqref{defApq}.
In $d=7$, the Ricci scalar is
\begin{gather}
	\mathcal{R}_7
	=
	\frac{12\k }{r_4^2} e^{-2A}- 2\left(10 A'^2 + p'^2 + p' q' + q'^2 +4 A' (p' + q') +4 A'' + p'' + q''\right)\,,
	\label{R7}
\end{gather}
and the Kretschmann tensor becomes
\begin{gather}
	\mathcal{K}_7 = 4 \Bigg( \frac{6\k^2}{r_4^4} e^{-4A} + 10 A'^4 + p'^4 + q'^4 + 4 A''^2 + 4 A'^2 \left( -\frac{3\k}{r_4^2} e^{-2A} + p'^2 + q'^2 + 2 A'' \right) \nn \\
	+ p''^2 + p'^2 \left( q'^2 + 2 p'' \right) + 2 q'^2 q'' + q''^2 \Bigg)\,.\label{K7}
\end{gather}

\section{Shrinking end-point expansions in 10 dimensions}\label{Exps}
In this section, we analyze the most general leading behavior of the metric scale factors and dilaton near an end-point $r=r_0$. By expanding all fields in power-law form and inserting them into the equations of motion, we systematically classify all algebraically consistent asymptotic branches.
\subsection{Expansions in leading terms} \label{Elt}
We assume that at $r=r_0$, the expansions of the scale factor of the metric, \eqref{stanz1}, and dilaton are given by (for simplicity we assume $f(r)=0$ in the metric)
\begin{gather}
	e^{2h}= a_0^2 (r-r_0)^{p_1}+\cdots \sp
	e^{2\phi_1}= s_0^2 (r-r_0)^{p_2}+\cdots\,,
	\nn \\
	e^{2\phi_2}= c_0^2 (r-r_0)^{p_3}+\cdots \sp
	e^{2\phi}= f_0^2 (r-r_0)^{p_4}+\cdots \,,\label{eps01}
\end{gather}
where $a_0, s_0, c_0$ and $f_0$ are constants and the exponents $p_1,\cdots,p_4$ are real numbers.
For the rest of our analysis we consider $r_4=\tilde r_4 = \ell_s =1$ but at the end, we  reconsider our solution for arbitrary radii.

Substituting the leading terms above into the equations of motion \eqref{steq1}--\eqref{steq5}, and for simplicity setting $r_0=0$, we obtain the following set of algebraic relations at the leading order
\begin{gather}
	3  a_0^2  f_0^{\frac12} Q^2 r^{ \frac{p_4}{4}-4 p_2+2}-4  a_0^2  s_0^8 p_1 \left( 4 p_1 + 4 p_2 + p_3-2\right)+48 \kappa s_0^8 r^{2-p_1}+\cdots=0\,, \label{eps2}
	\\
	f_0^\frac12 Q^2 r^{\frac{{p_4}}{4}-4p_2 +2}- \frac{2s_0^8}{3} \left( 8({p_1}-2) {p_1}+ 8({p_2}-2) {p_2}+2({p_3}-2) {p_3}+ p_4^2\right)+\cdots=0\,,  \label{eps2a}
	\\
	-5 f_0^\frac12 Q^2 r^{\frac{{p_4}}{4}-4 {p_2}+2}-4  {s_0^8}  (4 {p_1}+4 {p_2}+{p_3}-2){p_2}+48 s_0^6 r^{2-{p_2}}+\cdots=0\,,  \label{eps2b}
	\\
	3 {f_0^\frac12} Q^2 r^{\frac{{p_4}}{4}-4 {p_2}+2}-4 {p_3} (4 {p_1}+4 {p_2}+{p_3}-2)s_0^8+\cdots=0\,,  \label{eps2c}
	\\
	-{f_0^\frac12} Q^2 r^{\frac{{p_4}}{4}-4 {p_2}+2}+{p_4} (4 {p_1}+4 {p_2}+{p_3}-2)s_0^8+\cdots=0\,. \label{eps3}
\end{gather}
Moreover, the constraint equation \eqref{extm} gives
\be \label{cxp}
\frac{1}{8} c_0 a_0^4 s_0^4 (4 {p_3}-3 {p_4}) r^{\frac{1}{2} (4 {p_1}+4 {p_2}+{p_3}-2)}+\cdots = C_0 \,.
\ee
Close to $r=0$, the expansion of the 10 dimensional Ricci scalar is given by
\begin{gather}
	\mathcal{R}_{10}=-\frac{1}{2 r^2}\Big(10 p_1^2+10 p_2^2+4 {p_1} (4 {p_2}+{p_3}-2)+(4 {p_2}+p_3) ({p_3}-2)\Big)
	\nn \\
	+\frac{12 r^{-{p_2}}}{{s_0^2}}+\frac{12\kappa r^{-{p_1}}}{{a_0^2} }+\cdots\,,\label{Rxp}
\end{gather}
and the expansion of the Kretschmann scalar takes the form
\begin{gather}
	\mathcal{K}_{10}=\frac{1}{4r^4}\Big(
	2 \big( 5 p_1^4-8 p_1^3  + 8 p_1^2 (1 + p_2^2) +
	p_2^2 (8 + p_2 ( 5 p_2-8))\big) - 4 p_3^3 + p_3^4 \nn \\
	+ 4 (1 + p_1^2 + p_2^2) p_3^2\Big)
	+\frac{24 \k^2 r^{-2 {p_1}}}{a_0^4}-\frac{12 \k p_1^2 r^{-{p_1}-2}}{{a_0^2}}-\frac{12 p_2^2 r^{-{p_2}-2}}{{s_0^2}}+\frac{24 r^{-2 {p_2}}}{s_0^4}
	+\cdots\,.\label{Kxp}
\end{gather}

\subsection*{Derivation of the leading-order terms:}

\textbf{Step 1:}
We first analyze the three equations \eqref{eps2a}, \eqref{eps2c}, and \eqref{eps3}, which all contain the same radial power
$r^{\frac{p_4}{4}-4p_2+2}$ (and a constant term). The structure of these equations naturally splits into two cases depending on whether this exponent is strictly positive or vanishes:

\begin{itemize}
	\item \textbf{Case 1:}
	If
	\be
	\frac{p_4}{4}-4p_2+2>0\,,
	\label{conss}
	\ee
	then the flux terms are sub-leading and the algebraic parts of \eqref{eps2a}, \eqref{eps2c}, and \eqref{eps3} must vanish independently. Solving these conditions yields two distinct families of relations:
	\begin{enumerate}
		\item Family 1:
		\be
		p_3 = 2 - 4p_1 - 4p_2 \sp
		p_4 = \pm \sqrt{8} \left( p_1 (4 - 8 p_2) + p_2 (4 - 5 p_2) - 5 p_1^2 \right)^{\frac12}\,,
		\label{solv1}
		\ee
		
		\item Family 2:
		\be
		p_3 = p_4 = 0 \sp
		p_2 = 1 \pm \sqrt{1 + 2 p_1 - p_1^2}\sp p_2<\frac12\,.
		\label{solv2}
		\ee
		
	\end{enumerate}
	
	\item \textbf{Case 2:}
	Alternatively, if the radial power vanishes,
	\be
	\frac{p_4}{4}-4p_2+2=0\,,
	\label{zc}
	\ee
	then the flux terms must be kept at leading order. In this case, solving \eqref{eps2a}, \eqref{eps2c}, and \eqref{eps3} gives
	\be
	p_1 = 1 + \frac{p_3}{2} \pm \frac{1}{4 \sqrt{3}} \sqrt{(14 + p_3)(6 + 5 p_3)} \sp
	p_2 = \frac{1}{12}(6 + p_3)\,.
	\label{solv3}
	\ee
	with
	\begin{gather}
		f_0^2 = (6 + 5 p_3)^2 p_3^4 \left(\frac{2s_0^4}{3Q}\right)^8\Bigg(
		{p_3} (769 {p_3}+6684)+8388
		\nn \\
		\pm 8  \sqrt{3({p_3}+14) (5 {p_3}+6)} (23 {p_3}+66)\Bigg)\,. \label{fx}
	\end{gather}
	
\end{itemize}

\paragraph{Step 2:}
For each of the solution families obtained in step 1, we next analyze equation \eqref{eps2}. Since it contains the competing powers $r^{\frac{p_4}{4}-4 p_2+2}$ and $r^{2-p_1}$, consistency at leading order requires either $p_1<2$ (so that the curvature term dominates) or $p_1=2$ (so that both contributions scale equally).
Note that for $\k = 0$, the term $r^{2-p_1}$ vanishes, and equation \eqref{eps2} must be taken into account in step 1.

\paragraph{Step 3:}
Similarly, equation \eqref{eps2b} contains two potentially dominant powers, $r^{2-p_2}$ and $r^{\frac{p_4}{4}-4 p_2+2}$. For each case arising from steps 1 and 2, consistency of \eqref{eps2b} therefore requires either $p_2<2$ or $p_2=2$.

\paragraph{Step 4:}
Finally, all candidate branches obtained from the previous steps must obey the constraint equation \eqref{cxp}. Since this equation depends on a different power of $r$, it is imposed at the end to eliminate any remaining inconsistent solutions.

\begin{table}[h!]
	\centering
	\setlength{\tabcolsep}{7pt}
	\renewcommand{\arraystretch}{1.1}
	
	\begin{tabular}{|c|c|c|c|c|c|c|}
		\hline
		\!\!\!\!\ Case \!\!\!\!&
		\!\!$\frac{p_4}{4}-4p_2+2$\!\!   &
		\!\!\!\!$p_1$\!\!\!\! &
		\!\!\!\!$p_2$\!\!\!\! &  		\eqref{eps2a}, \eqref{eps2c}, \eqref{eps3} &
		\eqref{eps2}, \eqref{eps2b}, \eqref{cxp} &
		\!\!\!\! Set \!\!\!\!
		\\[3mm]
		\hline
		1 & $>0$ & $<2$ & $<2$ & \eqref{solv1}$\pm$, \eqref{solv2}$\pm$  & \eqref{solv1}$\pm$, \eqref{solv2}$-$  & 1, 2 \\ \hline
		2 & $>0$ & $<2$ & $=2$ &  --  & -- & \\  \hline
		3 & $>0$ & $=2$ & $<2$ & \eqref{solv2}$-$    & \eqref{solv2}$-$  & 3 \\  \hline
		4 & $>0$ & $=2$ & $=2$ & --   & -- & \\ \hline
		5 & $=0$ & $<2$ & $<2$ & \eqref{solv3}$\pm$    &  \eqref{solv3}$-$  & 4 \\ \hline
		6 & $=0$ & $<2$ & $=2$ & --   & --  & \\ \hline
		7 & $=0$ & $=2$ & $<2$ & \eqref{solv3}$+$     & \eqref{solv3}$+$   &  5 \\ \hline
		8 & $=0$ & $=2$ & $=2$ & \eqref{solv3}$-$    &  \eqref{solv3}$-$   & 6 \\ \hline
	\end{tabular}
	\caption{\footnotesize{Structure of the algebraic conditions and solution branches for the parameters $(p_1,p_2,p_3,p_4)$.
			The fifth column indicates which relations extracted from equation \eqref{eps2a}, \eqref{eps2c}, and \eqref{eps3} are imposed in each case.
			The next column shows the corresponding conditions on $p_1$ and $p_2$ arising from equations \eqref{eps2}, \eqref{eps2b} and \eqref{cxp}.
	}}
	\label{soltab}
\end{table}

The four steps above, lead to eight distinct candidate branches, which are summarized in table \ref{soltab}. The last two columns indicate whether each candidate survives the consistency conditions imposed by \eqref{eps2}, \eqref{eps2b}, and the constraint \eqref{cxp}. In the following, we summarize the explicit solutions admitted by these branches.

\paragraph{Case 1:}
	For case 1 in table \ref{soltab}, two distinct sets of solutions arise.
	For the branch corresponding to the positive sign in equations \eqref{solv2}, one finds that the leading terms of equations \eqref{eps2} and \eqref{eps2b} admit no solution.
	The remaining consistent solutions split into two sets, described below.
	
\paragraph{\bf Set 1:}
	In this set, the algebraic relations following from equations \eqref{eps2a}, \eqref{eps2c}, and \eqref{eps3} lead to the solution given in equations \eqref{solv1}.
	It is then straightforward to verify that the leading terms of equations \eqref{eps2} and \eqref{eps2b} are automatically satisfied, provided
	$p_1<2$ and $p_2<2$.
	The remaining constraint \eqref{cxp} fixes the integration constant to
	\be\label{C0s1}
	C_0=\frac18 c_0 a_0^4 s_0^4(4 p_3 - 3 p_4)\, .
	\ee
	
	\begin{figure}[!ht]
		\centering
		\includegraphics[width=0.55\textwidth]{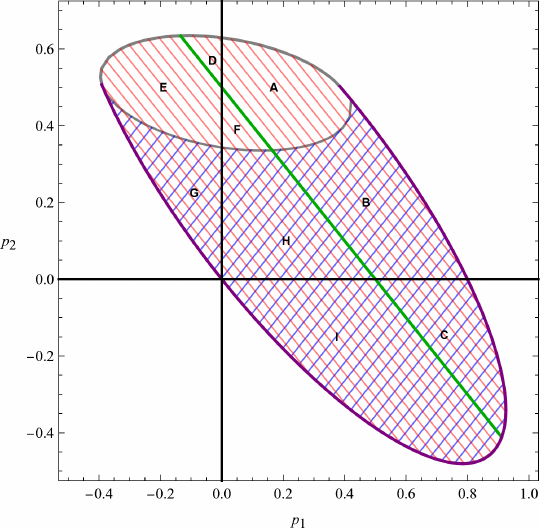}
		\caption{\footnotesize{In the region denoted by red lines $p_4<0$ while in the blue region $p_4>0$. The purple curve on the border of the shaded region corresponds to $p_4=0$. The green line indicates $p_3=0$. Above the green line one has $p_3<0$, while below it $p_3>0$.}}
		\label{str1}
	\end{figure}
	
	The corresponding parameter space is displayed in the $(p_1,p_2)$ plane in figure \ref{str1}.
	This domain is determined by the reality condition for $p_4$ in equation \eqref{solv1}, together with the bounds $p_1<2$ and $p_2<2$.
	The red region corresponds to $p_4<0$, while the blue region corresponds to $p_4>0$, and the two partially overlap.
	Across the shaded region, $p_3<0$ above the green line and $p_3>0$ below it.
	The resulting behavior of the warped factors is summarized in table \ref{sumtab}.
	
	\begin{table}[t!]
	\centering
\setlength{\tabcolsep}{7pt}
\renewcommand{\arraystretch}{1.3}

		\begin{tabular}{|c|c|c|c|c|}
			\hline
			\textbf{Region} & \(\ (S^4\ \text{or}\ AdS_4)\ \) & \(\ \tilde S^4\ \) & \(\ S^1\ \) &
			$e^{2\phi}$ \\[2pt]
			\hline
			A & \( 0 \) & \( 0 \) & \( \infty \) & \( \infty \) \\ \hline
			B & \( 0 \) & \( 0 \) & \( \infty \) & \( 0\ \text{or}\ \infty \) \\ \hline
			C & \( 0 \) & \( \infty \) & \( \infty \) & \( 0\ \text{or}\ \infty \) \\ \hline
			D & \( \infty \) & \( 0 \) & \( \infty \) & \( \infty \) \\ \hline
			E & \( \infty \) & \( 0 \) & \( 0 \) & \( \infty \) \\ \hline
			F & \( 0 \) & \( 0 \) & \( 0 \) & \( \infty \) \\ \hline
			G & \( \infty \) & \( 0 \) & \( 0 \) & \( 0\ \text{or}\ \infty \) \\ \hline
			H & \( 0 \) & \( 0 \) & \( 0 \) & \( 0\ \text{or}\ \infty \) \\ \hline
			I & \( 0 \) & \( \infty \) & \( 0 \) & \( 0\ \text{or}\ \infty \) \\ \hline
		\end{tabular}
		\caption{\footnotesize{Local behavior of the submanifold scale factors and the dilaton near the end-point.
				Each column lists the asymptotic leading behaviour of the indicated factor: `$0$' denotes that the scale factor shrinks to zero, `\(\infty\)' denotes that it blows up, and `\(0\ \text{or}\ \infty\)' indicates that different parameter choices within the region lead to either vanishing or divergent behaviour. The first column labels the region in figure \ref{str1}.}}
		\label{sumtab}
	\end{table}

	\smallskip
	\noindent
	{\bf Singularities:}
	From the leading behavior of the scalar curvature in \eqref{Rxp}, which scales as $\mathcal{O}(1/r^2)$, the curvature diverges throughout the region shown in figure \ref{str1}, except on the curve where $p_4=0$.
	Using equation \eqref{solv1}, one finds
	\be \label{rp4}
	\mathcal{R}_{10}=\frac{p_4^2}{8r^2}+\cdots\,,
	\ee
	so regular points lie only on the purple curve.
	The Kretschmann scalar \eqref{Kxp}, scaling as $\mathcal{O}(1/r^4)$, is strictly positive across the plane except at the origin $(p_1,p_2)=(0,0)$.
	
	In summary, there are two regular solutions here:
	
	$\star$ \,\,  {\bf{W$^{IR}$}}: At the origin, the regular leading--order geometry is
	\begin{gather}
		ds^2 = dr^2 + a_0^2 ds_4^2 + s_0^2 d\tilde\Omega_4^2 + c_0^2 r^2 d\theta^2+\cdots\,,
		\nn \\
		\phi=\text{const}+\cdots \sp C_0=c_0 a_0^4 s_0^4 \, ,
		\label{org}
	\end{gather}
	
	$\star$ \,\,  {\bf{MD$_2^{IR}$}}:	Among the solutions in this set, one configuration is singular in ten dimensions but becomes regular after uplifting to eleven dimensions. It is given by
	\begin{gather}
		ds^2= dr^2 + r^\frac29
		\left(a_0^2 d s_4^2 + c_0^2 d\tilde\Omega_4^2 + s_0^2 d\theta^2\right)+\cdots\,,
		\nn \\
		e^{2\phi} = f_0^2 r^\frac83 +\cdots \sp
		C_0 = -\frac89 c_0 a_0^4 s_0^4 \,,
		\label{reg11}
	\end{gather}
	where regularity in 11 dimensions can be checked from equations for scalar and Kretschmann curvatures in \eqref{RM} and \eqref{KM}.
	
\paragraph{Set 2:}
	
	The second set arises from the negative-sign branch of equation \eqref{solv2}.
	Here, equation \eqref{eps2a}, \eqref{eps2c}, and \eqref{eps3} impose the relations in equation \eqref{solv2}, while the leading terms of equations \eqref{eps2} and \eqref{eps2b} fix the values of $p_1$ and $p_2$.
	Two distinct solutions are obtained.
	
	The first solution corresponds to $p_1=p_2=0$ which is regular at $r_0$ and this point is not an end-point. To leading order the geometry is
	\begin{equation}
		ds^2= dr^2 + a_0^2 ds_4^2 + s_0^2 d \tilde\Omega_4^2 + c_0^2 d\theta^2+\cdots \sp
		\phi=\text{const}+\cdots\,.
		\label{sol2a}
	\end{equation}
	
	The second solution is characterized by
	$p_1=\frac14(1+\sqrt{7})$ and $p_2=\frac14(1-\sqrt{7})$, leading to
	\begin{gather}
		ds^2= dr^2 + a_0^2 r^{\frac14(1+\sqrt{7})}ds_4^2
		+ s_0^2 r^{\frac14(1-\sqrt{7})} d \tilde\Omega_4^2
		+ c_0^2 d\theta^2+\cdots\,,
		\nn \\
		\phi=\text{const}+\cdots \sp C_0=0\, .
		\label{sol2b}
	\end{gather}
	This solution is not independent, since it also appears in set 1.

\paragraph{Case 2 and Case 4}
	
	In these two cases, one has $p_1\leq 2$ and $p_2=2$.
	No consistent solution exists for two reasons:
	(i) the expression for $p_4$ in equation \eqref{solv1} becomes imaginary, and
	(ii) the condition $p_2<\tfrac12$ required by equation \eqref{solv2} is violated.
	
\paragraph{Case 3 (set 3)}
	
	For this case, $\frac{p_4}{4}-4p_2+2>0$, $p_1=2$, and $p_2<2$.
	No real solution exists from equation \eqref{solv1}, and likewise the positive branch of equation \eqref{solv2} yields no real $p_2$.
	For the negative branch of equation \eqref{solv2}, one finds $p_2=0$.
	In this situation, equation \eqref{eps2b} is automatically satisfied, while equations \eqref{eps2} and \eqref{cxp} fix $a_0$ and $C_0$.
	This leads to the unique solution:
	
	$\star$ \,\,  {\bf{D$_5^{IR}$}}:
	\begin{gather}
		ds^2 = dr^2 + \k r^2 ds_4^2 + s_0^2 d\tilde\Omega_4^2 + c_0^2 d\theta^2+\cdots\,,
		\nn \\
		\phi=\text{const}+\cdots \sp C_0=0\, .
		\label{sj1}
	\end{gather}
	This solution is regular and lies outside the region shown in equation \ref{str1}.
	Both the scalar curvature \eqref{Rxp} and the Kretschmann scalar \eqref{Kxp} vanish at leading order.
	
\paragraph{Case 5 (set 4)}
	
	In this case, $p_1<2$ and $p_2<2$.
	Using equations \eqref{zc} and \eqref{solv3}, only the negative branch yields a consistent solution after imposing equations \eqref{eps2} and \eqref{eps2b}.
	The constraint \eqref{cxp} is automatically satisfied and $C_0$ remains unfixed at this order.
	There is only one singular unique solution in this case and is given by
	\begin{gather}
		ds^2 = dr^2 + r^{-\frac27}
		(a_0^2 ds_4^2+ c_0^2 d\theta^2) +
		s_0^2 r^{\frac{10}{21}} d\tilde\Omega_4^2+\cdots\,,
		\nn \\
		e^{2\phi} = \left(\frac{16 s_0^4}{21 Q}\right)^8
		r^{-\frac{8}{21}}+\cdots\,.
		\label{sj2a}
	\end{gather}
	
\paragraph{\bf Case 6}
	
	Fixing $p_2=2$ in equation \eqref{solv3} yields $p_1=2,18$, both of which lie outside the allowed range $p_1<2$.
	Hence, no solution exists in this case.
	
\paragraph{\bf Case 7 (set 5)}
	
	For the negative branch of equation \eqref{solv3} and $p_1=2$, one finds $p_2=2$, which violates the condition $p_2<2$.
	For the positive branch, there is a unique singular solution which is  given by
	\begin{gather}
		ds^2 = dr^2 + \frac{441\k}{640} r^2 ds_4^2 +
		s_0^2 r^{\frac{10}{21}} d\tilde\Omega_4^2 +  c_0^2 r^{-\frac27} d\theta^2 +\cdots \,,
		\nn \\
		e^{2\phi} = \left(\frac{16\sqrt{5} s_0^4}{21 Q}\right)^8 r^{-\frac{8}{21}}+\cdots \,. \label{sj2b}
	\end{gather}
	
\paragraph{Case 8 (set6)}
	For the positive branch of equation \eqref{solv3}, no consistent solution is found.
	For the negative branch, one obtains $p_3=18$ and $f_0$ is fixed.
	Equations \eqref{eps2}, \eqref{eps2b}, and \eqref{cxp} then determine $a_0$, $s_0$, and $C_0$, leading to the following unique solution:
	
	$\star$ \,\,  {\bf{AdS$_{3,4}^{IR}$}}:
	\begin{gather}
		ds^2 = dr^2 +  r^{2}\left( a_0^2 ds^2_{4} +
		s_0^2  d\tilde\Omega^2_4\right)	+  c_0^2 r^{18} d\theta^2 +\cdots\,,
		\nn \\
		e^{2\phi}= f_0^2 r^{24}+\cdots\, ,
		\label{sj3}
	\end{gather}
	with
	\be
	a_0^2=-\frac{3\k}{128}\sp
	s_0^2=\frac{3}{256}\sp
	f_0^2=\left(\frac{9\sqrt{3}}{4096 Q}\right)^8 \sp
	C_0=0\, .
	\label{sj3v}
	\ee
	This coincides with the exact solution previously obtained in equation \eqref{exs0} for $p=0$.
	
 \paragraph{Flat slices, {$\k=0$:}}	

	When the four-dimensional submanifold $M_4$ is flat, the same analysis applies as above.
	For $\tfrac{p_4}{4} - 4p_2 + 2 > 0$, the solution in \eqref{solv1} remains valid, while the solution in \eqref{solv2} must be replaced by the following  solution
	\be \label{kzs2}
	p_1=p_2=p_3=p_4=0\,.
	\ee
	Solving equations \eqref{eps2b} and \eqref{cxp}, one obtains
	
	\begin{itemize}
		\item All solutions in figure \ref{str1} are still valid when $\k=0$ with $C_0$ given in \eqref{C0s1}.
		
		\item The solution in \eqref{kzs2} is a regular point not an end point.
		
	\end{itemize}

$\star$ \,\,  {\bf{AdS$^{IR}_7$}}:
When $\tfrac{p_4}{4} - 4p_2 + 2 = 0$ there is just one single solution given by
\begin{gather}
	ds^2 = dr^2 + r^{18} \left(a_0^2 ds_4^2+ c_0^2 d\theta^2\right) + \frac{1}{256} r^2 d\tilde\Omega_4^2 +\cdots\,,
	\nn \\
	e^{2\phi} = \left(\frac{3}{4096 Q}\right)^8 r^{24}+\cdots \sp C_0=0\,.\label{bh}
\end{gather}

\begin{figure}[!ht]
	\centering
	\includegraphics[width=0.6
	\textwidth]{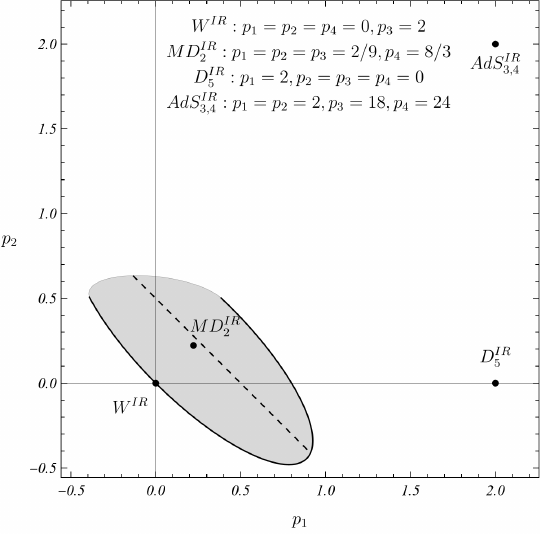}
	\caption{\footnotesize{ Summary of the solution space in the $(p_1,p_2)$ plane.
			The gray shaded region corresponds to singular solutions, while the isolated black points represent all regular end--point solutions with $\k\neq 0$.
			Each point is annotated by the corresponding values of $(p_1,p_2,p_3,p_4)$.
	}}\label{str2}
\end{figure}

\paragraph{Summary.}
The complete classification of regular end-points obtained in this section is summarized in figure \ref{str2} for $\k\neq 0$.
The gray region in the $(p_1,p_2)$ plane corresponds to singular geometries for which at least one of the ten dimensional curvature invariants diverges.
In figure \ref{str2}, only a finite number of isolated points correspond to regular solutions.

In addition to these four points, there is another regular end-point (in 11 dimensions) for $\k=0$ where $p_1=p_3=18,\, p_2=2$ and $p_4=24$.

\subsection{Perturbative analysis around the shrinking end-points}\label{PIR}

We now study linear perturbations around the shrinking end-points by expanding the metric scale factors and the dilaton about their leading-order expansions. This analysis allows us to determine how many free parameters characterize the corresponding near-end-point expansions.

We consider the following perturbative ansatz:
\begin{gather}
	e^{2h}=a_0^2 (r-r_0)^{p_1}\left(1 + \epsilon H(r) \right)\,, \nn \\
	e^{2\phi_1}=s_0^2 (r-r_0)^{p_2}\left(1 + \epsilon \Phi_1(r) \right)\,, \nn \\
	e^{2\phi_2}=c_0^2 (r-r_0)^{p_3}\left(1 + \epsilon \Phi_2(r) \right)\,, \nn \\
	e^{2\phi}=f_0^2 (r-r_0)^{p_4}\left(1 + \epsilon F(r) \right)\,,
	\label{per1}
\end{gather}
where $\epsilon$ is a small dimensionless parameter controlling the perturbative expansion. The functions $H(r)$, $\Phi_1(r)$, $\Phi_2(r)$, and $F(r)$ represent sub-leading corrections to the corresponding background fields.

Substituting the ansatz above into the equations of motion \eqref{steq1}--\eqref{extm} and expanding to linear order in $\epsilon$, we obtain a coupled system of linear differential equations for the perturbations. A key simplification is that this system can always be reduced to a single higher-order differential equation for the dilaton perturbation $F(r)$. Once $F(r)$ is determined, the remaining perturbations are uniquely fixed by the linearized equations of motion.

In what follows, we analyze this equation for each  solution separately. For each case, we first determine the most general near-end-point expansion of $F(r)$, then impose regularity and sub-leading behavior to constrain the integration constants. Finally, we use the remaining equations of motion to fix any residual free parameters.

\paragraph*{W$^{IR}$:}
For W$^{IR}$ background, the perturbation equation for $F(r)$ as $r\rightarrow 0$ takes the form
\begin{gather}
	F^{(4)}(r)+\frac{2 F^{(3)}(r)}{r}-\frac{F''(r)}{r^2}+\frac{F'(r)}{r^3}-\frac{5 f_0 Q^4 F(r)}{64 s_0^{16}}-\frac{5 f_0 Q^4}{16 s_0^{16}}+\frac{12 f_0^\frac12 Q^2}{s_0^{10}}
	=0\,,
	\label{pir11}
\end{gather}
which is a fourth-order differential equation with a source term determined by the background parameters. To understand its implications near the end-point, we expand the solution around $r=0$.
The most general near $r=0$ expansion consistent with \eqref{pir11} is
\begin{gather}
	F(r)=\frac{768 s_0^6 }{5  Q^2}f_0^{-\frac12}-4+C_1+C_2 r^2+C_3 \log r+C_4 r^2 \log r
	\nn \\
	-\frac{5 f_0 Q^4(3 C_3-2 C_1)}{8192 s_0^{16}} r^4
	+\frac{5 C_3 f_0 Q^4}{4096 s_0^{16}} r^4 \log r +\cdots\,. \label{pir12}
\end{gather}
Since $F(r)$ corresponds to a sub-leading deformation of the dilaton, it must remain finite and vanish sufficiently fast as $r\to 0$. These requirements immediately fix two of the four integration constants,
\be \label{pir13}
C_1=4-\frac{768 s_0^6 f_0^{-\frac12}}{5  Q^2} \sp C_3=0\,.
\ee
At this stage, two integration constants $C_2$ and $C_4$ remain unfixed. Their values are determined by examining the remaining perturbation equations. In particular, the linearized equations of motion imply the following relation between $\Phi_1(r)$ and $F(r)$
\be \label{pir14}
\Phi_1(r)=\frac{1}{16}\left(-\frac{8 s_0^8}{ Q^2}f_0^{-\frac12} F''(r)
-\frac{8 s_0^8}{ Q^2 r}f_0^{-\frac12} F'(r)+F(r)+4\right)\,.
\ee
Substituting the leading behavior of $F(r)$ together with the conditions \eqref{pir13} into the equation \eqref{pir14}, and demanding that $\Phi_1(r)$ also represents a sub-leading deformation, uniquely fixes the remaining constants to
\be  \label{pir15}
C_2=\frac{ Q^2}{8 s_0^8}f_0^{\frac12}\sp C_4=0\,.
\ee
We therefore conclude that the W$^{IR}$ background does not admit any free perturbative parameters at next-to-leading order. The rest of equations of motion are
\be  \label{pir16}
\left(r \Phi'_2(r)\right)' = \frac{8+r^\frac29}{12 r^\frac29} \left(r F'(r)\right)'\,,
\ee
and
\begin{gather}
	H(r) = \frac{s_0^8} {2 Q^2}f_0^{-\frac12} F''(r)+ \left(\frac{s_0^8}{2 Q^2 r}f_0^{-\frac12}-\frac{27r}{128} \right)F'(r)-\frac{1}{16} F(r)
	\nn \\
	+\frac{9}{32} r \Phi'_2(r)-\frac14 \Phi_2(r)-\frac14\,.  \label{pir17}
\end{gather}
\paragraph*{MD$_2^{IR}$:}
For the MD$_2^{IR}$ geometry, the decoupled equation for $F(r)$ becomes
\be \label{pir21}
81 r^{4/9} F^{(4)}(r)+\frac{279 F^{(3)}(r)}{r^{5/9}}-\frac{86 F''(r)}{r^{14/9}}+\frac{98 F'(r)}{r^{23/9}}+{z_2} F(r)+{z_1}=0\,,
\ee
where the constants $z_1$ and $z_2$ are given by
\begin{gather}
z_1 = -\frac{2 a_0^2 r^{2/9} \left(5 a_0^2 \left(5 f_0^\frac12 Q^2 - 18 s_0^6\right) + 72 s_0^8 \kappa\right)}{ \left(49\kappa a_0^2 \left(5 f_0^\frac12 Q^2 - 18 s_0^6\right) + 1026 s_0^8 \right)}\sp 
z_2= \frac{N}{D}\,,
\end{gather}
where
\begin{gather}
N = - a_0^2 \Bigg(  98 a_0^8 \left(5 f_0^\frac12 Q^2 - 18 s_0^6\right)^4 + 1152 s_0^{24} \left(27 f_0^\frac12 Q^2 r^{16/9} - 392 s_0^8\right) \nn \\
+ \left(5 f_0^\frac12 Q^2 - 18 s_0^6\right)^2  a_0^4 s_0^8\left(588 a_0^2 \left(5 f_0^\frac12 Q^2 - 18 s_0^6\right)- \left(243 f_0^\frac12 Q^2 r^{16/9} + 20776 s_0^8\right)
 \kappa\right) \nn \\
+ 18 a_0^2 s_0^{16} \left(5 f_0^\frac12 Q^2 - 18 s_0^6\right) \left(405 f_0^\frac12 Q^2 r^{16/9} - 30968 s_0^8\right) \kappa \Bigg)\,,\nn\\
D =
2 s_0^{10} \kappa^2 \left(49 a_0^2 \left(5 f_0^\frac12 Q^2 - 18 s_0^6\right) + 1026 s_0^8 \kappa\right) \big(  98 a_0^4 \left(5 f_0^\frac12 Q^2 - 18 s_0^6\right)^2 \nn \\
+ 3528 a_0^2 s_0^8 \left(5 f_0^\frac12 Q^2 - 18 s_0^6\right) \kappa
+ 81 s_0^8 \left(-3 f_0^\frac12 Q^2 r^{16/9} + 392 s_0^8 \right) \,.\nn
\end{gather}
The fractional powers of $r$ indicate a nontrivial scaling structure of the geometry.

Solving this equation near $r=0$ end-point yields
\be \label{pir22}
F(r)=-\frac{z_1}{z_2}+C_1+C_2 r^\frac{16}{9}+\frac{C_3}{r}+C_4 r^\frac{16}{9}\log r+\cdots\,.
\ee	
Regularity and sub-leading behavior once again eliminate the divergent and logarithmic modes, fixing
\be \label{pir23}
C_1=\frac{z_1}{z_2} \sp C_3=0\,.
\ee
The remaining constants $C_2$ and $C_4$ is then fixed by the other linearized equations of motion, giving
\be \label{pir24}
C_2=\frac{81}{1600 a_0^2 s_0^8}
\left(5 f_0^{\frac12} a_0^2 Q^2-24 s_0^6 (3 a_0^2+k s_0^2)\right)\sp C_4=0\,.
\ee
\paragraph*{D$_5^{IR}$:}
For D$_5^{IR}$ solution, the perturbation equation reads
\begin{gather}
	F^{(4)}(r)+\frac{8 F^{(3)}(r)}{r}+\frac{8 F''(r)}{r^2}-\frac{8 F'(r)}{r^3}-\frac{5 f_0 Q^4 F(r)}{64 s_0^{16}}-\frac{5 f_0 Q^4}{16 s_0^{16}}+\frac{12 f_0^\frac12 Q^2}{s_0^{10}}=0\,, \label{FRS}
\end{gather}
where near the end-point solution of the differential equation above is
\be
F(r)=\frac{768 s_0^6 f_0^{-\frac12}}{5  Q^2}-4
+\frac{C_1}{r^3}+\frac{C_2}{r}+C_3-\frac{5 C_1 f_0 Q^4}{512 s_0^{16}} r+C_4 r^2 +\frac {5 C_2 f_0 Q^4}{4608 s_0^{16}} r^3+\cdots\,.  \label{FRSj}
\ee
Imposing regularity and the sub-leading nature of the perturbation removes all divergent and constant modes, leading to
\be  \label{FRC}
C_1=C_2=0 \sp C_3=4-\frac{768 s_0^6 f_0^{-\frac12}}{5  Q^2}\,,
\qquad
C_4=\frac{f_0^{\frac12} Q^2}{20 s_0^8}\,.
\ee

\paragraph*{AdS$_{3,4}^{IR}$:}
In the AdS$_{3,4}^{IR}$ case, the decoupled equation for $F(r)$ becomes a homogeneous fifth order differential equation
\begin{gather}
	F^{(5)}(r)+\frac{43}{r}F^{(4)}(r)-\frac{1281}{r^2} F^{(3)}(r)
	\nn \\
	-\frac{34474}{r^3} F''(r)+\frac{332866}{r^4}F'(r)+\frac{393216}{r^5}F(r)=0\,. \label{FAAS}
\end{gather}
The solution of the equation above, contains several power-law modes
\be \label{FAASj}
F(r)=C_1 r^{-8-8\sqrt{5}}+C_2 r^{-8+8\sqrt{5}}
+\frac{C_3}{r^{48}}+\frac{C_4}{r}+C_5 r^{32}\,.
\ee
Regularity at the IR end-point removes the most singular terms,
\be \label{FAASC}
C_1=C_3=C_4=0\,,
\ee
leaving two independent integration constants, $C_2$ and $C_5$. This indicates the presence of two types of deformations for this background.

\paragraph*{AdS$^{IR}_7$:}
Finally, for the AdS$^{IR}_7$ background the perturbation equation takes the form
\be \label{FAS}
F^{(4)}(r)+\frac{103}{r}F^{(3)}(r)-\frac{1910}{r^2} F''(r)
-\frac{225598}{r^3} F'(r)-\frac{221184 }{r^4}F(r)=0\,,
\ee
whose solution reads
\be \label{FASj}
F(r)=\frac{C_1}{r^{96}}+\frac{C_2}{r^{48}}+\frac{C_3}{r}+C_4 r^{48}\,.
\ee
Regularity at center fixes
\be \label{FASC}
C_1=C_2=C_3=0\,,
\ee
and just a single free parameter $C_4$ remains.

\section{Asymptotic analysis of the exponential-law ansatz}\label{expl}

In this section, we look for asymptotic solutions that follow an exponential law. We start by writing down a general metric and dilaton ansatz using a coordinate $u$
\begin{equation}\label{ExpA}
	ds^2 = du^2 + a_0^2 e^{p_1 u} ds_4^2 + s_0^2 e^{p_2 u} d\tilde \Omega_4^2 +c_0^2 e^{p_3 u} d\theta^2 + \cdots\,,
\end{equation}
and
\be
e^{2\phi} = f_0^2 e^{p_4 u}+\cdots\,.
\ee
It is easier to study the asymptotic behavior near the origin by introducing a radial coordinate $r$ defined by $u = \ln r$. The limit $u \to -\infty$ then corresponds to $r \to 0$, and the ansatz takes a power-law form
\begin{equation}
	ds^2 = \frac{dr^2}{r^2} + a_0^2 r^{p_1} ds_4^2 + s_0^2 r^{p_2} d\tilde \Omega_4^2 +c_0^2 r^{p_3} d\theta^2 + \cdots\,,
\end{equation}
with the dilaton given by
\be
e^{2\phi} = f_0^2 r^{p_4}+\cdots\,.
\ee
Plugging this setup into the equations of motion \eqref{steq1}--\eqref{steq5} yields the following algebraic system
\be
	\frac{48}{a_0^2} \k r^{-p_1}  -16 p_1^2 - 4 p_1 (4 p_2 + p_3) + \frac{3 f_0^{\frac12} Q^2 }{s_0^8} r^{-4 p_2 + \frac{p_4}{4}} =0\,,\label{Exp1}
\ee
\be
	-16 p_1^2 - 16 p_2^2 - 4 p_3^2 - 2 p_4^2 + \frac{3 f_0^{\frac12} Q^2 }{s_0^8}r^{-4 p_2 + \frac{p_4}{4}} =0\,,\label{Exp2}
\ee
\be
	48 r^{-p_2}  - 4 p_2 (4 p_1 + 4 p_2 + p_3) s_0^2 - \frac{5 f_0^{\frac12} Q^2 }{s_0^6} r^{-4 p_2 + \frac{p_4}{4}}=0\,,\label{Exp3}
\ee
\be
	-4 p_3\left(4 p_1 + 4 p_2 + p_3\right) + \frac{3 f_0^{\frac12} Q^2 }{s_0^8} r^{-4 p_2 + \frac{p_4}{4}}=0\,,\label{Exp4}
\ee
\be
	4 p_4\left(4 p_1 + 4 p_2 + p_3\right) - \frac{f_0^{\frac12} Q^2 }{s_0^8} r^{-4 p_2 + \frac{p_4}{4}}=0\,,\label{Exp5}
\ee
\be
	\frac{3 p_1^2}{4} + 2 p_1 p_2 + \frac{3 p_2^2}{4} + \frac{p_3}{2} \left(p_1 + p_2\right) - \frac{p_4^2}{32} + \frac{f_0^{\frac12} Q^2 }{8 s_0^8}r^{-4 p_2 + \frac{p_4}{4}} - \frac{3 \k }{a_0^2}r^{-p_1} - \frac{3 }{s_0^2}r^{-p_2}=0\,.\label{Exp6}
\ee
To understand the leading-order behavior as $r \to 0$, we need to see how the geometric terms balance against the flux. To make the equations more compact, we define a combination of the exponents,
\be
P_0 \equiv 4 p_1 + 4 p_2 + p_3\,,
\ee
and write the $r$-dependent part of the flux as follow
\begin{equation}
	\Phi(r) \equiv \frac{f_0^{\frac12} Q^2}{s_0^8} r^{\Delta}\,, \quad \text{where} \quad \Delta = -4 p_2 + \frac{p_4}{4} \,.
\end{equation}
With these definitions, equations \eqref{Exp2}, \eqref{Exp4}, \eqref{Exp5} and \eqref{Exp3} simplify to
\begin{gather}
	-16 p_1^2 - 16 p_2^2 - 4 p_3^2 - 2 p_4^2 + 3 \Phi(r)+\cdots = 0 \,, \label{asymp2} \\
	-4 p_3 P_0 + 3 \Phi(r) +\cdots= 0 \,, \label{asymp4} \\
	p_4 P_0 - \Phi(r) +\cdots= 0 \,, \label{asymp5} \\
	\frac{48}{s_0^2} r^{-p_2}- 4 p_2 P_0 - 5 \Phi(r) +\cdots = 0 \,. \label{asymp3}
\end{gather}
We are interested in physical solutions with a non-zero flux ($\Phi \neq 0$). The behavior of the system near the origin is dictated entirely by the sign of the flux exponent $\Delta$. There are two possibilities to check:

\vspace{0.5em}
\noindent \textbf{Case 1: $\Delta > 0$} \\
Here, the flux term dies off as $r \to 0$. Dropping it from the leading-order part of equation \eqref{asymp2} leaves us with
\begin{equation}
	16 p_1^2 + 16 p_2^2 + 4 p_3^2 + 2 p_4^2 = 0 \,.
\end{equation}
Assuming the scaling exponents are real, this forces all of them to vanish ($p_1 = p_2 = p_3 = p_4 = 0$). But this immediately gives $\Delta = 0$, which contradicts our initial assumption. So, this regime is ruled out.

\vspace{0.5em}
\noindent \textbf{Case 2: $\Delta = 0$} \\
If the flux is to balance the $O(r^0)$ geometrical terms, we must have exactly $\Delta = 0$. This fixes $p_4$ to be
\begin{equation} \label{p4c}
	p_4 = 16 p_2 \,.
\end{equation}
Feeding this back into \eqref{asymp2}--\eqref{asymp5} allows us to solve for the remaining parameters
\be
p_1 = \frac{1}{340}(45 \pm 4\sqrt{15})P_0 \sp
p_2 = \frac{1}{340}(10 \mp \sqrt{15})P_0, \sp
\frac{4}{85}(10 \mp \sqrt{15})P_0^2 = \frac{f_0^{\frac12} Q^2}{s_0^8}\,.
\ee
Substituting these values into the final equation \eqref{asymp3} results in
\be
\frac{48}{s_0^2} r^{\frac{1}{340}(-10\pm \sqrt{15})P_0}
+\frac{21}{85}(-10\pm \sqrt{15})P_0^2 = 0 \,.
\ee
Because $P_0 \neq 0$, this equation requires a purely $r$-dependent term to exactly cancel a constant, which is impossible.

Consequently, we conclude that the proposed ansatz \eqref{ExpA} fails to produce any valid asymptotic solutions.

\section{Near-boundary asymptotic expansions}\label{BEUV}

The asymptotic behavior of the solutions can be obtained by extending the power-law expansions introduced in \eqref{eps01}.
We assume the following large $r$ ansatz for the metric functions and the dilaton
\begin{gather}
	e^{2h}= a_\i^2\, r^{p_1}+\cdots \,, \qquad
	e^{2\phi_1}= s_\i^2\, r^{p_2}+\cdots \,, \nn\\
	e^{2\phi_2}= c_\i^2\, r^{p_3}+\cdots \,, \qquad
	e^{2\phi}= f_\i^2\, r^{p_4}+\cdots \,,
	\label{eps1a}
\end{gather}
where the ellipses denote sub-leading terms in the limit $r\to+\infty$.
Substituting these expansions into the equations of motion \eqref{eps2}--\eqref{eps3} and solving them at leading order yields several distinct asymptotic geometries.

\paragraph*{AdS$^{UV}_7$:}
The first asymptotic solution originates from the dimensional reduction of $AdS_7 \times S^4$ to ten dimensions.
The asymptotic behavior is given by
\begin{gather}
	ds^2 = dr^2
	+ r^{18} \left( a_\i^2 ds^2_{4} + c_\i^2 r_\theta^2\, d\theta^2 \right)
	+ \frac{1}{256}\, r^{2} d\tilde\Omega_4^2 + \cdots \,, \nn\\
	e^{2\phi} = \left( \frac{3}{4096 Q} \right)^8 r^{24} + \cdots \, .
	\label{uvsol2}
\end{gather}
Here, $ds_4^2$ denotes a four--dimensional space of constant curvature, which may be either positive or negative.
The rapid growth of both the warp factors and the dilaton reflects the higher--dimensional $AdS_7$ origin of this solution.

\paragraph*{AdS$_{3,4}^{UV}$:}
The second asymptotic solution corresponds to the $H_3 \times AdS_4 \times S^4$ geometry in eleven dimensions.
In ten dimensions, its asymptotic expansion is
\begin{gather}
	ds^2 = dr^2
	+ \frac{3}{256}\, r^{2} \left( r_4^2 dH_4^2 + \tilde r_4^2 d\tilde \Omega_4^2 \right)
	+ c_\i^2 r^{18} r_\theta^2 d\theta^2 + \cdots \,, \nn\\
	e^{2\phi} = \left( \frac{9\sqrt{3}}{4096 Q} \right)^8 r^{24} + \cdots \, ,
	\label{uvsol3}
\end{gather}
which coincides with the exact solution previously obtained in \eqref{exs0}.
In this case, the four--dimensional space has negative curvature, while the circle direction undergoes a rapid expansion.

\paragraph*{MF$^{UV}$:}
The third type of solutions approaches an asymptotically conical geometry. This solution exists just for $\k=1$.
At leading order, the metric and dilaton take the form
\be \label{uvsol1}
ds^2 = dr^2
+ \frac{3}{7}\, r^2 \left(d \Omega_4^2 + d\tilde\Omega_4^2 \right)
+ c_\i^2 r_\theta^2\, d\theta^2 + \cdots \sp
\phi = \text{const} + \cdots \, .
\ee
Both four--dimensional submanifolds scale quadratically with the radial coordinate, while the circle parameterized by $\theta$ remains of finite size.
The dilaton asymptotes to a constant in this asymptotic regime.

\paragraph*{F$^{UV}$:}
The last asymptotic solution is a special case which exists at $\k=0$. The metric and dilaton expansions are given by
\begin{gather}
	ds^2 = dr^2 + r^2 d\Omega_4^2 + s_\i^2 r_4^2 dR_4^2
	+ c_\i^2 r_\theta^2 d\theta^2+\cdots \sp \phi = \text{const} + \cdots\,.
	\label{uvsol4}
\end{gather}
Up to the leading terms the geometry describes a ten dimensional flat geometry.

All the asymptotic solutions presented above are regular.
In particular, as $r \to +\infty$, both the Ricci scalar $ \mathcal{R}$ and the Kretschmann invariant $\mathcal{K}$ vanish, confirming the absence of curvature singularities in this limit.

\subsection{Asymptotic expansion: next-to-leading terms}\label{PUV}

In this subsection, we determine the sub-leading corrections to the asymptotic solutions obtained previously.
To this end, we perturb the leading power-law behavior by introducing small fluctuations around the leading terms.
We consider the following expansions:
\begin{gather}
	e^{2h}=a_\i^2 r^{p_1}\left(1 + \epsilon\, H(r) \right)\,, \nn \\
	e^{2\phi_1}=s_\i^2 r^{p_2}\left(1 + \epsilon\, \Phi_1(r) \right)\,, \nn \\
	e^{2\phi_2}=c_\i^2 r^{p_3}\left(1 + \epsilon\, \Phi_2(r) \right)\,, \nn \\
	e^{2\phi}=f_\i^2 r^{p_4}\left(1 + \epsilon\, F(r) \right)\,,
	\label{per2}
\end{gather}
where $\epsilon$ is an auxiliary expansion parameter.
The coefficients $a_\i, s_\i, c_\i, f_\i$ and the exponents $p_i$ are fixed by the leading solutions discussed in the previous subsection.

The computational procedure closely follows the analysis performed for the shrinking end-points.
The essential difference is that here the expansion is carried out near the asymptotic region, $r\to +\infty$.
Substituting \eqref{per2} into the equations of motion and working consistently to first order in $\epsilon$, one obtains a system of linear differential equations for the correction functions.
Below, we summarize the results for each asymptotic branch.
We note that the equations of motion possess a translational symmetry under
\be
r \rightarrow r + r_\infty \,.
\ee
Therefore, any translated solution is also a valid solution. In the following, without loss of generality, we fix this freedom by setting ($r_\infty = 0$) in the large $r$ region.

\begin{itemize}
	\item {\bf AdS$^{UV}_7$}
\end{itemize}

Substituting \eqref{per2} into the equations of motion and expanding around the leading AdS$^{UV}_7$ solution \eqref{uvsol2}, one obtains the following system of linearized equations:
\be
	-\frac{6\k}{{a_\i^2} r^{16}} + r \left(r H''+85 H'+36 \Phi'_1+9 {\Phi'_2}\right)+3456 \Phi_1-216 F=0\,, \label{uv21}
\ee
\be
	r \left(r(4 H''+4 \Phi''_1+ \Phi''_2)+12 F'+72 H'+8 \Phi'_1+18 \Phi' _2\right)+3456 \Phi_1-216 F=0\,, \label{uv22}
\ee
\be
	-\frac{ 45}{4} F-\frac{1}{32} r \left(4 H'+r \Phi''_1+53 \Phi'_ 1+\Phi'_2\right)+132 \Phi_1=0\,, \label{uv23}
\ee
\be
	-216 F+r \left(36 H'+36 \Phi'_1+r \Phi''_2+58 \Phi'_2\right)+3456 \Phi_1=0\,, \label{uv24}
\ee
\be
	r \left(r F''+49 F'+48 H'+48 \Phi'_1+12\Phi'_2\right)-288 F+4608 \Phi_1=0\,, \label{uv25}
\ee
\be
	524288 C_0 + c_\i a_\i^4 r^{49} \left(3 F'-4 \Phi'_2\right)=0\,. \label{uv26}
\ee
By solving \eqref{uv26} and \eqref{uv25} for $\Phi'_2$ and $H'$, respectively, and substituting into the remaining equations, one can construct a suitable linear combination that yields a decoupled equation for $F(r)$.
Specifically, the combination
\be
\eqref{uv21}-\frac{49  r^{18}}{128 } \eqref{uv22}
-\frac{ r^{19}}{256 }\eqref{uv22}'
-192 r^{16}\eqref{uv23}
\ee
leads to
\be \label{FUV2}
F^{(4)}(r)+\frac{103 F^{(3)}(r)}{r}
-\frac{1910 F''(r)}{r^2}
-\frac{225598 F'(r)}{r^3}
-\frac{221184 F(r)}{r^4}
-\frac{18432 \k}{a_\i^2 r^{20}}=0\,.
\ee
The asymptotic solution of this equation is
\be \label{FUV2j}
F(r) = \frac{3\k}{400 a_\i^2}\frac{1}{r^{16}}
+ \frac{C_1}{r^{48}}
+ \frac{C_2}{r^{96}}
+ \frac{C_3}{r}
+ C_4 r^{48}
+\cdots\,.
\ee
Requiring  the expansion at $r\to \infty$, imposes
\be \label{FUV2c}
C_4=0\,.
\ee
The expansion found in \eqref{FUV2j} is a guide to solve equations of motion as a series expansion without missing any possible terms. The scale factors in metric \eqref{stanz1} and dilaton then would be as follows:
\begin{gather}
	e^{2h(r)} = a_\i^2 \,  r^{18} \bigg[ 1 + a_1  r^{-16} + a_2 r^{-32} + ( {\bf{S_1}} + \tilde{a}_3 \log r)  r^{-48} + (a_4 + \tilde{a}_4 \log r)  r^{-64} \nn \\
	+ (a_5 + \tilde{a}_5 \log r)  r^{-80} + ( {\bf{S_3}} + \tilde{a}_6 \log r + \hat{a}_6 \log^2 r)  r^{-96} +\cdots\bigg], \label{huv2}
\end{gather}
\begin{gather}
	e^{2\phi_1(r)} = \frac{1}{256 \tilde r_4^2} \,  r^{2} \bigg[ 1 + b_1  r^{-16} + b_2 r^{-32} + ({\bf{S_2}} + \tilde{b}_3 \log r)  r^{-48} + (b_4 + \tilde{b}_4 \log r)  r^{-64} \nn \\
	+ (b_5 + \tilde{b}_5 \log r)  r^{-80} + (b_6 + \tilde{b}_6 \log r + \hat{b}_6 \log^2 r)  r^{-96} +\cdots\bigg], \label{f1uv2}
\\
	e^{2\phi_2(r)} = c_\i^2 \,  r^{18} \bigg[ 1 + c_1  r^{-16} + c_2  r^{-32} + (c_3 + \tilde{c}_3 \log r)  r^{-48} + (c_4 + \tilde{c}_4 \log r)  r^{-64} \nn \\
	+ (c_5 + \tilde{c}_5 \log r)  r^{-80} + (c_6 + \tilde{c}_6 \log r + \hat{c}_6 \log^2 r)  r^{-96} +\cdots \bigg], \label{f2uv2}
\\
	e^{2\phi(r)} = f_\infty^2 \,  r^{24} \bigg[ 1 + f_1  r^{-16} + f_2  r^{-32} + (f_3 + \tilde{f}_3 \log r)  r^{-48} + (f_4 + \tilde{f}_4 \log r)  r^{-64} \nn \\
	+ (f_5 + \tilde{f}_5 \log r)  r^{-80} + (f_6 + \tilde{f}_6 \log r + \hat{f}_6 \log^2 r)  r^{-96} +\cdots \bigg],\label{fuv2}
\end{gather}
where
\begin{equation}
	f_\infty^2 = \left(\frac{3}{4096 \, Q}\right)^8\,.
\end{equation}
The exact values for all coefficients are given below. Note that ${\bf{S_1}}, {\bf{S_2}},$ and ${\bf{S_3}}$ denote the fundamental integration constants of the system.
\vspace{0.5cm}

\noindent\textbf{Coefficients for $e^{2h(r)}$:}
\begin{gather}
	a_1 = -\frac{39 \kappa}{6400 a_\i^2} \sp
	a_2 = \frac{6609 \kappa^2}{2539520000 a_\i^4} \sp
	\tilde{a}_3 = \frac{297 \kappa^3}{1232076800 a_\i^6} \,, \notag \\
	a_4 = \frac{3 (10 {\bf{S_1}} - 3 {\bf{S_2}}) \kappa}{35840 a_\i^2} - \frac{114026419557 \kappa^4}{2970483939082240000000 a_\i^8} \,, \notag \\
	\tilde{a}_4 = \frac{4941 \kappa^4}{22078816256000 a_\i^8} \sp
	\tilde{a}_5 = \frac{538807491 \kappa^5}{346054534470041600000 a_\i^{10}} \,, \notag \\
	a_5 = \frac{(1562255 {\bf{S_1}} - 692757 {\bf{S_2}}) \kappa^2}{280870912000 a_\i^4} - \frac{51811126514253423 \kappa^5}{593241288441992314880000000000 a_\i^{10}} \,,
	\notag \\
	\tilde{a}_6 = \frac{27 (2198 {\bf{S_1}} + 6439 {\bf{S_2}}) \kappa^3}{1170472960000 a_\i^6} + \frac{6454540441585593 \kappa^6}{1342058808309301903360000000000 a_\i^{12}} \,, \notag \\
	\hat{a}_6 = -\frac{575181 \kappa^6}{1442112579043328000000 a_\i^{12}} \,. \label{huv2c}
\end{gather}

\noindent\textbf{Coefficients for $e^{2\phi_1(r)}$:}
\begin{gather}
	b_1 = \frac{\kappa}{1600 a_\i^2} \sp
	b_2 = \frac{677 \kappa^2}{634880000 a_\i^4} \sp
	\tilde{b}_3 = -\frac{27 \kappa^3}{308019200 a_\i^6} \,, \notag \\
	b_4 = \frac{(25 {\bf{S_1}} + 192 {\bf{S_2}}) \kappa}{33600 a_\i^2} + \frac{2664153957 \kappa^4}{371310492385280000000 a_\i^8} \,, \notag \\
	\tilde{b}_4 = -\frac{4437 \kappa^4}{13799260160000 a_\i^8} \sp
	\tilde{b}_5 = -\frac{135353439 \kappa^5}{61795452583936000000 a_\i^{10}} \,,  \notag \\
	b_5 = \frac{(549475 {\bf{S_1}} + 5270874 {\bf{S_2}}) \kappa^2}{150466560000 a_\i^4} - \frac{7194562715229 \kappa^5}{847487554917131878400000000 a_\i^{10}} \,, \notag \\
	b_6 = -\frac{{\bf{S_1}}^2}{8} - \frac{47 {\bf{S_3}}}{52} - \frac{95 {\bf{S_1}} {\bf{S_2}}}{104} - \frac{57 {\bf{S_2}}^2}{26} \notag \\
	+ \frac{36145678287289 {\bf{S_1}} \kappa^3}{834721386856448000000 a_\i^6} + \frac{348390320385253 {\bf{S_2}} \kappa^3}{1669442773712896000000 a_\i^6}\notag \\
	- \frac{107136638552669991032282037 \kappa^6}{207688015422520283824501293056000000000000 a_\i^{12}} \,, \notag \\
	\tilde{b}_6 = -\frac{81 (47 {\bf{S_1}} - 54 {\bf{S_2}}) \kappa^3}{146309120000 a_\i^6} - \frac{7164067258153971 \kappa^6}{58715072863531958272000000000 a_\i^{12}} \,, \notag \\
	\hat{b}_6 = -\frac{1603071 \kappa^6}{360528144760832000000 a_\i^{12}} \,. \label{f1uv2c}
\end{gather}

\noindent\textbf{Coefficients for $e^{2\phi_2(r)}$:}
\begin{gather}
	c_1 = \frac{9 \kappa}{1600 a_\i^2} \sp
	c_2 = \frac{15021 \kappa^2}{634880000 a_\i^4} \sp
	c_3 = -4 {\bf{S_1}} - 2 {\bf{S_2}} + \frac{1112217 \kappa^3}{7638876160000 a_\i^6} \,, \notag \\
	\tilde{c}_3 = -\frac{243 \kappa^3}{308019200 a_\i^6} \sp
	c_4 = -\frac{3 (120 {\bf{S_1}} + 97 {\bf{S_2}}) \kappa}{8960 a_\i^2} + \frac{210401955963 \kappa^4}{185655246192640000000 a_\i^8} \,, \notag \\
	\tilde{c}_4 = -\frac{18873 \kappa^4}{2759852032000 a_\i^8} \sp
	\tilde{c}_5 = -\frac{4285980621 \kappa^5}{86513633617510400000 a_\i^{10}}\,, \notag \\
	c_5 = -\frac{3 (14402090 {\bf{S_1}} + 13149077 {\bf{S_2}}) \kappa^2}{140435456000 a_\i^4} + \frac{1153613552355295263 \kappa^5}{148310322110498078720000000000 a_\i^{10}} \,, \notag \\
	c_6 = \frac{15 {\bf{S_1}}^2}{2} + {\bf{S_3}} + \frac{21 {\bf{S_1}} {\bf{S_2}}}{2} + 3 {\bf{S_2}}^2 - \frac{55067203359 {\bf{S_1}} \kappa^3}{24138848665600000 a_\i^6} \notag \\
	\quad - \frac{503139838631 {\bf{S_2}} \kappa^3}{241388486656000000 a_\i^6} + \frac{2214612136757946657 \kappa^6}{43391362811757152174080000000000 a_\i^{12}} \,, \notag \\
	\tilde{c}_6 = \frac{27 (29762 {\bf{S_1}} + 23341 {\bf{S_2}}) \kappa^3}{292618240000 a_\i^6} - \frac{15198681313104201 \kappa^6}{41939337759665684480000000000 a_\i^{12}} \,, \notag \\
	\hat{c}_6 = \frac{85299561 \kappa^6}{360528144760832000000 a_\i^{12}} \,. \label{f2uv2c}
\end{gather}

\noindent\textbf{Coefficients for $e^{2\phi(r)}$:}
\begin{gather}
	f_1 = \frac{3 \kappa}{400 a_\i^2} \sp
	f_2 = \frac{6123 \kappa^2}{158720000 a_\i^4} \sp
	f_3 = 12 {\bf{S_2}} + \frac{35981 \kappa^3}{253952000000 a_\i^6} \,, \notag \\
	\tilde{f}_3 = -\frac{81 \kappa^3}{77004800 a_\i^6} \sp
	f_4 = \frac{(25 {\bf{S_1}} + 423 {\bf{S_2}}) \kappa}{2800 a_\i^2} + \frac{118725477393 \kappa^4}{232069057740800000000 a_\i^8} \,, \notag \\
	\tilde{f}_4 = -\frac{38259 \kappa^4}{3449815040000 a_\i^8} \sp
	\tilde{f}_5 = -\frac{1897860483 \kappa^5}{21628408404377600000 a_\i^{10}} \,, \notag \\
	f_5 = \frac{(1846825 {\bf{S_1}} + 22651551 {\bf{S_2}}) \kappa^2}{17554432000 a_\i^4} + \frac{57474505636741311 \kappa^5}{37077580527624519680000000000 a_\i^{10}} \,, \notag \\
	f_6 = -\frac{2 {\bf{S_1}}^2}{3} + \frac{4 {\bf{S_3}}}{3} + \frac{2 {\bf{S_1}} {\bf{S_2}}}{3} + 66 {\bf{S_2}}^2 + \frac{513635591027 {\bf{S_1}} \kappa^3}{633644777472000000 a_\i^6} \notag \\
	\quad + \frac{3742431004581 {\bf{S_2}} \kappa^3}{422429851648000000 a_\i^6} + \frac{50092608680567059711 \kappa^6}{11769907162689127527219200000000000 a_\i^{12}} \,, \notag \\
	\tilde{f}_6 = -\frac{81 (141 {\bf{S_1}} + 5063 {\bf{S_2}}) \kappa^3}{36577280000 a_\i^6} - \frac{84368287251625113 \kappa^6}{146787682158829895680000000000 a_\i^{12}} \,, \notag \\
	\hat{f}_6 = \frac{40899087 \kappa^6}{90132036190208000000 a_\i^{12}} \,. \label{fuv2c}
\end{gather}

\begin{itemize}
	\item {\bf AdS$_{3,4}^{UV}$}
\end{itemize}

For this asymptotic branch, an appropriate linear combination of the equations of motion yields the following decoupled equation for $F(r)$
\begin{gather}
	F^{(5)}(r)+\frac{43 F^{(4)}(r)}{r}
	-\frac{1281 F^{(3)}(r)}{r^2}
	-\frac{34474 F''(r)}{r^3}
	+\frac{332866 F'(r)}{r^4}
	\nn\\
	+\frac{3\times 2^{17} F(r)}{r^5}
	+\frac{2^{46} {C_0}}{9 c_\i \k^2 r^{21}}=0\,.
	\label{FUV3}
\end{gather}
The corresponding asymptotic solution is
\be \label{FUV3j}
F(r) = \frac{2^{29} C_0}{405 c_\i^2 \k^2 r^{16}}
+ \frac{C_1}{r^{48}}
+ \frac{C_2}{r}
+ \frac{C_3}{r^{ \delta_1}}
+ \frac{C_4}{r^{ \delta_2}}
+\cdots\,,
\ee
where
\be \label{D12}
\delta_1 = 8(1-\sqrt{5}) \,, \qquad
\delta_2 = 8(1+\sqrt{5})\,.
\ee
Regularity at $r\to\infty$ requires the elimination of the growing mode, which implies
\be \label{FUV3c}
C_3=0\,.
\ee
The resulting asymptotic expansions for the metric and dilaton are
\begin{gather}
	ds^2 = d r^2
	+\frac{3 r^2 }{128} \left(1 + \frac{{S_1}}{ r^{16}}
	+ \frac{(9 \delta_2-248)\, {S_2}}{32\,  r^{ \delta_2}}
	-\frac{56 S_1^2}{31  r^{32}}	+ \frac{S_3}{ r^{48}}
	+ \cdots \right) dH_4^2
	\nn\\
	+ \frac{3  r^2}{256}  \left(1+ \frac{S_1}{ r^{16}}
	+ \frac{S_2}{ r^{ \delta_2}}	-\frac{56 S_1^2}{31  r^{32}}
	+ \left(\frac{595 S_1^3}{62}-\frac{23 S_3}{24}\right)\frac{1}{ r^{48}}
	+ \cdots \right) d\tilde\Omega_4^2
	\nn\\
	+ c_\i^2  r^{18} \left(1 - \frac{6 S_1}{ r^{16}}
	+ \frac{9 S_2}{ r^{ \delta_2}}+ \frac{147 S_1^2}{31  r^{32}}
	+\left(\frac{602 S_1^3}{31}+\frac{7 S_3}{6}\right) \frac{1}{ r^{48}}
	+ \cdots \right) r_\theta^2 d\theta^2\,,
	\label{UV3M}
\end{gather}
\be \label{UV3f}
e^{2\phi}
=f_\infty^2 r^{24}
\left(1+ \frac{12 S_1}{ r^{16}}+ \frac{12 S_2}{ r^{ \delta_2}}
+ \frac{1374 S_1^2}{31  r^{32}}+ \left(\frac{3044 S_1^3}{93}+\frac{14 S_3}{9}\right)\frac{1}{ r^{48}}+ \cdots \right)\,,
\ee
where
\be
f_\infty^2  = \left(\frac{9\sqrt{3}}{4096 Q}\right)^8 \,.
\ee
The independent parameters are $c_\i , S_1, S_2, S_3$.

\begin{itemize}
	\item {\bf MF$^{UV}$}
\end{itemize}

For this asymptotic solution, the fluctuation $F(r)$ decouples from the remaining perturbations and satisfies the fifth--order differential equation
\begin{gather}
	F^{(5)}(r)+\frac{43}{r} F^{(4)}(r)+\frac{630}{r^2} F^{(3)}(r)
	+\frac{3686 }{r^3}F''(r)+\frac{7168 }{r^4}F'(r)
	\nn\\
	-\frac{16807 f_\i^{\frac12} Q^2}{324 r^{11}} F(r)
	-\frac{16807 f_\i^{\frac12} Q^2}{81 r^{11}}=0\,,
	\label{FUV1}
\end{gather}
whose large $r$ solution can be written as
\be \label{FUV1j}
F(r) = -4 + C_1
-\frac{2401 C_1 f_\i^{\frac12} Q^2}{3888 r^6}
+ \frac{C_2}{r^7}
+ \frac{C_3}{r^7}\log r
+ r^{-\frac{19}{2}}
\left(C_4 r^{\frac{i\sqrt{7}}{2}}
+ C_5 r^{-\frac{i\sqrt{7}}{2}}\right)
+\cdots \, .
\ee
Consistency with the full system of equations of motion fixes one of the integration constants to
\be \label{FUV1C}
C_1=4\,.
\ee
As a result, the asymptotic expansion of the metric for the MF$^{UV}$ branch takes the form
\begin{gather}
	ds^2  = dr^2
	+\frac{3}{7} r^2 \bigg(1	+\frac{2401 f_\i^{\frac12} Q^2}{1080 r^6}
	+\frac{3706767043 f_\i Q^4 }{1553644800 r^{12}}+\cdots
	\nn \\
	+S_1 r^{-\frac{19}{2}-\frac{i \sqrt{7}}{2}}
	+	a_1 r^{-\frac{19}{2}-\frac{i \sqrt{7}}{2}} \log r
	+\cdots\bigg) d{\Omega}_4^2
	\nn\\
	+\frac{3}{7} r^2 \bigg(1-\frac{2401 f_\i^{\frac12} Q^2}{1620 r^6}
	-\frac{1735205101 f_\i Q^4 }{4660934400 r^{12}}+\cdots
	\nn \\
	+S_2 r^{-\frac{19}{2}-\frac{i \sqrt{7}}{2}}
	+	b_1 r^{-\frac{19}{2}-\frac{i \sqrt{7}}{2}} \log r
	+\cdots\bigg) d\tilde\Omega_4^2
	\nn\\
	+c_\i^2 \bigg(1-\frac{2401 f_\i^{\frac12} Q^2}{1296 r^6}
	+\frac{167179229 f_\i Q^4 }{50388480 r^{12}}+\cdots
	\nn \\
	+c_1 r^{-\frac{19}{2}-\frac{i \sqrt{7}}{2}}+ c_2 r^{-\frac{19}{2}-\frac{i \sqrt{7}}{2}} \log r
	+\cdots\bigg) r_\theta^2 d\theta^2\,,
	\label{UV1M}
\end{gather}
and the expansion of the dilaton would be
\begin{gather}
	e^{2\phi}
	= f_\i^2 \bigg(1-\frac{2401 f_\i^{\frac12} Q^2}{972 r^6}
	+\frac{98001617 f_\i Q^4 }{18895680 r^{12}}+\cdots
	\nn \\
	+f_1 r^{-\frac{19}{2}-\frac{i \sqrt{7}}{2}}+ f_2 r^{-\frac{19}{2}-\frac{i \sqrt{7}}{2}} \log r
	+\cdots\bigg)\,, \label{UV1f}
\end{gather}
where
\begin{gather}
	a_1 =  \frac{98875 S_1-22469 S_2}{38656}+ \frac{i\sqrt{7} (10799 S_1+1583 S_2)}{38656}\,, \nn \\
	b_1 = \frac{98875 S_2-22469 S_1}{38656} + \frac{i\sqrt{7} (1583 S_1+10799 S_2)}{38656}\,, \nn \\
	c_1 = -\frac{7  \left(946403+ 4663 i \sqrt{7}\right)  (S_1+S_2)}{2166784}\sp 
	c_2 = -\frac{7 \left(20729 +3509 i \sqrt{7}\right)  (S_1+S_2)}{23552}\,, \nn \\
	f_1 = -\frac{7  \left(946403 +4663 i \sqrt{7}\right)  (S_1+S_2)}{1625088} \sp 
	f_2 = -\frac{7  \left(20729 +3509 i \sqrt{7}\right)  (S_1+S_2)}{17664}\,.\label{UV1c}
\end{gather}
The free parameters of this solution are $c_\i,f_\i , S_1, S_2,$.

\begin{itemize}
	\item {\bf F$^{UV}$}
\end{itemize}

In the last case, we find the following decoupled equation for $F(r)$
\begin{gather}
	\left(\frac{r^9}{8 f_\i^\frac12  Q^2}-\frac{64 r^{15}}{3 f_\i  Q^4}\right) F^{(4)}(r)
	+ \left(\frac{3 r^8}{f_\i^\frac12  Q^2}-\frac{1600 r^{14}}{3 f_\i  Q^4}\right) F^{(3)}(r)\nn \\
	+\left(-\frac{11200 r^{13}}{3 f_\i  Q^4}+\frac{653 r^7}{12 f_\i^\frac12  Q^2}-\frac{r}{4}\right) F''(r) +
	\left(-\frac{20480 r^{12}}{3 f_\i  Q^4}+\frac{526 r^6}{3 f_\i^\frac12  Q^2}-\frac{65}{48}\right) F'(r)\nn \\
	+\left(-\frac{5 f_\i^\frac12  Q^2}{512 r^7}+\frac{8 r^5}{f_\i^\frac12  Q^2}+\frac{131}{96 r}\right) F(r) -\frac{5 f_\i^\frac12  Q^2}{128 r^7}-\frac{{C_0}}{2  c_\i  a_\i^4 r^4}+\frac{131}{24 r}+\frac{32 r^5}{f_\i^\frac12  Q^2}
	=0\,.\label{UV4F}
\end{gather}
The corresponding asymptotic solution to the equations above is
\begin{gather}
	F(r) = -4+C_1+\frac{C_2}{r^3}+\frac{C_1 {f_\i^\frac12} Q^2}{144 r^6}+\frac{C_3}{r^7}+\frac{C_4}{r^9}+\frac{101 C_1 f_\i Q^4}{622080 r^{12}}+\cdots\,.\label{UV4FS}
\end{gather}
Obviously, $C_1=4$, is fixed by demanding that $F(r)$ is the perturbed function.

On the other hand, solving equations of motion by using the power series expansion give rises to the following answers for metric and dilaton in $d=10$
\begin{gather}
	ds_{10}^2 = dr^2
	+ a_\i^2 \left(1+\frac{S_1}{r^3}
	+\frac{f_\i^\frac12 Q^2+ 24 S_1 \left(S_1-S_2\right)}{48 r^6}+\mathcal{O}\left(\frac{1}{r^9}\right)\right) r_4^2 dR_4^2
	\nn \\
	+ r^2 \left(1+\frac{S_2}{r^3}
	-\frac{16 f_\i^\frac12 Q^2+72 (5 S_1^2 + 4 S_1 S_2 + S_2^2) + 9 S_3^2}{480 r^6}+\mathcal{O}\left(\frac{1}{r^9}\right)\right) d\tilde\Omega_4^2
	\nn \\
	+ c_\i^2 \left(1-\frac{2 (2 S_1 + S_2)}{r^3}
	+\frac{ f_\i^\frac12 Q^2+48 (2 S_1 + S_2) (4 S_1 + 3 S_2)}{48 r^6}+\mathcal{O}\left(\frac{1}{r^9}\right)\right) r_\theta^2 d\theta^2\,,
	\nn \\
	e^{2\phi} = {f_\i^2}\left(1+\frac{S_3}{r^3}
	+\frac{f_\i^\frac12 Q^2-18 S_3 (S_2 - S_3)}{36 r^6}+\mathcal{O}\left(\frac{1}{r^9}\right)\right).\label{UVS4s}
\end{gather}

\subsection{Global structure of solutions}\label{Global}

Beyond the (sub)leading expansion behavior in the shrinking end-points and asymptotic regions, the equations of motion also impose several global inequalities which stringently restrict the physical phase space. Starting from \eqref{steq1} and assuming $\kappa>0$, one obtains
\be \label{non-eq1}
e^{4h-f+4\phi_1+\phi_2}h'(r)\Big|_{r_0}^{r}
=\int_{r_0}^{r}\left(\frac{3}{16}e^{2h+f-4\phi_1+\phi_2}\left(\frac{Q^2}{\tilde r_4^8}e^{2h+\frac12\phi}+ \frac{16}{r_4^2}\kappa  e^{8\phi_1}\right)\right)\,dr>0 .
\ee
Moreover, near the shrinking end-point we have
\be \label{lnon-eq1}
\lim_{r\to r_0} e^{4h-f+4\phi_1+\phi_2}h'(r)\sim \lim_{r\to r_0} (r-r_0)^{2p_1+2p_2+\frac{p_3}{2}-1}\,,
\ee
which, for all shrinking end-points, it vanishes or approaches a non-negative constant. Consequently, $h(r)$ is a monotonically increasing function, i.e.
\be \label{nq1}
h'(r)>0\qquad (\kappa>0)\,.
\ee
A similar conclusion holds regardless of the sign of $\kappa$. Starting from \eqref{steq3} and \eqref{steq4} one finds
\be \label{nq2}
\phi'_2(r)>0 \qquad \text{and}\qquad \phi'(r)>0\,.
\ee

\section{Numerical analysis of the 11--dimensional solutions} \label{flows}

In this section we present the numerical solutions in $d=11$. To display the global behavior of the solutions we employ the holographic coordinate change
\be \label{rlnu}
r=-\ln(1-u)\,,
\ee
after uplifting to 11 dimensions. In this new coordinate, the shrinking end-points correspond to $u=0$ and asymptotic region maps to $u\to 1$.
\begin{table}[ht]
	\centering
	\setlength{\tabcolsep}{2pt}
	\small
	\renewcommand{\arraystretch}{1.2}
	\begin{tabular}{|c|c|c|c|c|c|c|}
		\hline
		& $\k$
		& $ds_4^2$
		& \blue{$S^4$}
		& \red{$S^1$}
		& \green{$x^{11}$}
		& $du^2$
		\\ \hline\hline
		
		\multicolumn{7}{|c|}{\(\boldsymbol{u \to 0}\)} \\ \hline
		
		W$^{IR}$
		& $\pm 1,0$
		& finite
		& finite
		& $ \log u$
		& finite
		& $ u$
		\\ \hline
		
		MD$_2^{IR}$
		& $\pm 1,0$
		& finite
		& finite
		&finite
		& $ \log u$
		& $ \log u$
		\\ \hline
		
		D$_5^{IR}$
		& $+1$
		& $ \log u$
		& finite
		& finite
		& finite
		& $ u$
		\\ \hline
		
		AdS$_{3,4}^{IR}$
		& $-1$
		& finite
		& finite
		& $ \log u$
		& $ \log u$
		& $ \log u$
		\\ \hline
		
		AdS$_7^{IR}$
		& 0
		& $ \log u$
		& finite
		& $ \log u$
		& $ \log u$
		& $ \log u$
		\\ \hline\hline
		
		\multicolumn{7}{|c|}{\(\boldsymbol{u \to   1}\)} \\ \hline
		
		AdS$_7^{UV}$
		& $\pm 1,0$
		& $ \log \log (1-
		u)^2$
		& finite
		& $ \log \log (1-
		u)^2$
		& $ \log \log (1-
		u)^2$
		& $ \log (1-
		u)$
		\\ \hline
		
		AdS$_{3,4}^{UV}$
		& $-1$
		& finite
		& finite
		& $ \log \log (1-
		u)^2$
		& $ \log \log (1-
		u)^2$
		& $ \log (1-
		u)$
		\\ \hline
		
		MF$^{UV}$
		& $+1$
		& $ \log \log (1-
		u)^2$
		& $ \log \log (1-
		u)^2$
		& finite
		& finite
		& $ \log (1-u)$
		\\ \hline
		
		F$^{UV}$
		& 0
		& finite
		& $ \log \log (1-
		u)^2$
		& finite
		& finite
		& $  \log (1-
		u)$
		\\ \hline	
	\end{tabular}
	\caption{\footnotesize{Asymptotic behavior of the logarithm of the scale factors at $d=11$.  We have used \eqref{rlnu} after uplifting to 11 dimensions.}}
	\label{u18}
\end{table}
Starting from the regular end-points identified in the previous section, we scan all admissible configurations.  For each branch, W\(^{IR}\), MD\(_{2}^{IR}\), D\(_{5}^{IR}\), AdS\(_{3,4}^{IR}\) and AdS\(_{7}^{IR}\), the asymptotic expansions of the logarithm of the scale factors are listed in table \ref{u18} (see also section \ref{IREP}).  Likewise, the asymptotics behavior at \(u=1\) for the four classes AdS\(_{7}^{UV}\), AdS\(_{3,4}^{UV}\),  F\(^{UV}\) and MF\(^{UV}\) are given in the same table.  Although each solution depends on several free parameters that must be scanned, in practice only a limited set of consistent solutions arise.  As we shall see, these solutions either terminate at another singular end-point or extend all the way to $u=1$.

\subsection{W$^{IR}$ flows with $\k=1$ and $\k=0$}\label{flowsWp}

As we already found from the 10-dimensional expansion in \eqref{SRMS}, the W$^{{IR}}$ end-point involves three free parameters  $\{a_0, s_0, f_0 \}$.
To find the space of solutions with W$^{IR}$ end-point,
we fix the charge $Q$, and then gradually increase the three free parameters. The resulting solutions exhibit the following behaviors:

		\begin{figure}[!ht]
	\centering
	\begin{subfigure}{0.49\textwidth}
		\centering
		\includegraphics[width=\textwidth]{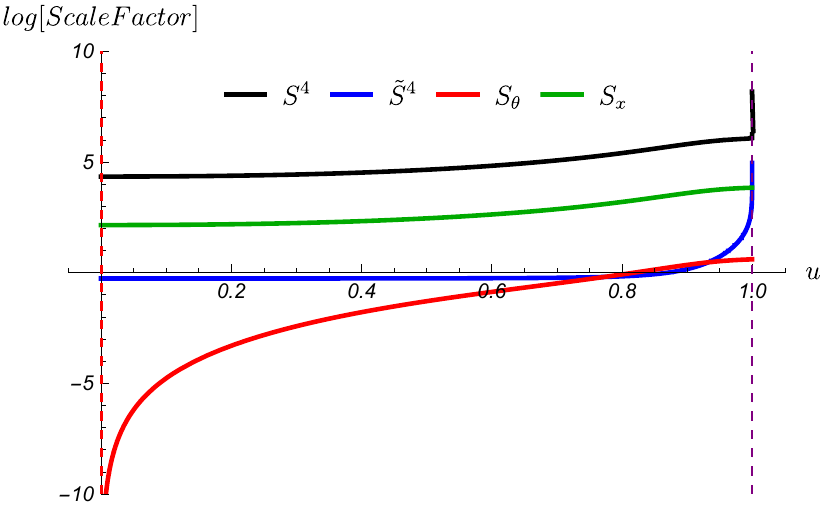}
		\caption{$f_0^2=25, \k=1$}
		\label{fwp1}
	\end{subfigure}
	\hfill
\begin{subfigure}{0.49\textwidth}
	\centering
	\includegraphics[width=\textwidth]{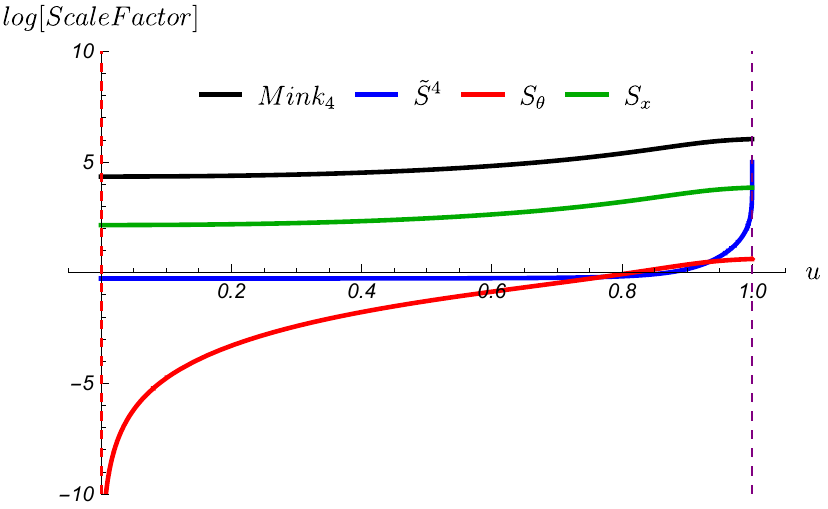}
	\caption{$f_0^2=25, \k=0$}
	\label{ax1}
\end{subfigure}
	\begin{subfigure}{0.49\textwidth}
		\centering
		\includegraphics[width=\textwidth]{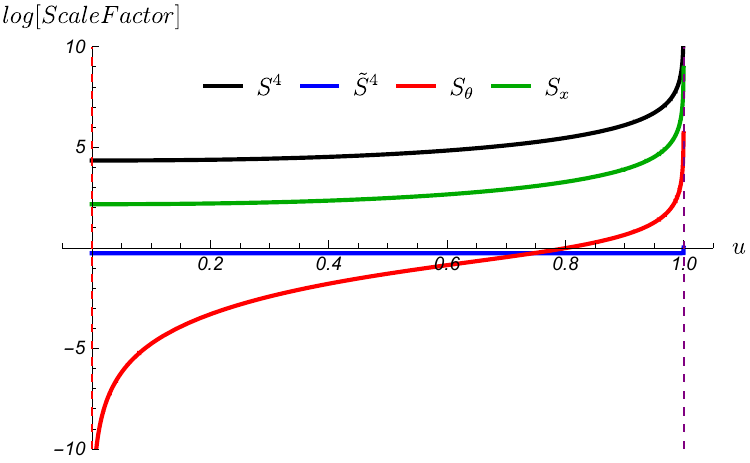}
		\caption{$f_0^2=25.62$}
		\label{fwp2}
	\end{subfigure}
\hfill
	\begin{subfigure}{0.49\textwidth}
		\centering
		\includegraphics[width=\textwidth]{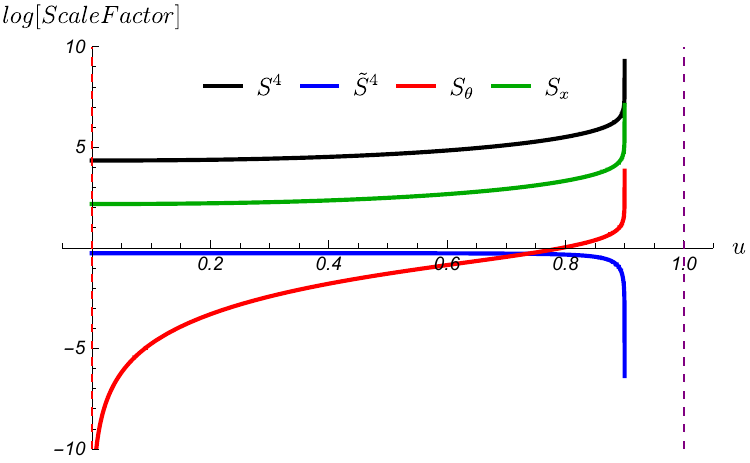}
		\caption{$f_0^2=26$}
		\label{fwp3}
	\end{subfigure}
	\begin{subfigure}{0.49\textwidth}
		\centering
		\includegraphics[width=\textwidth]{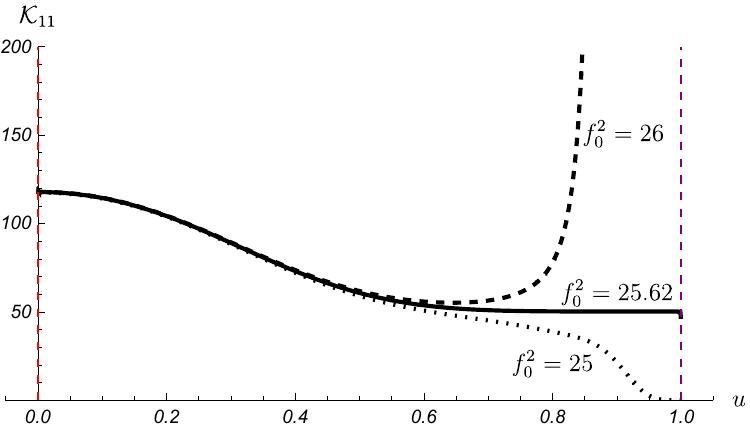}
		\caption{}
		\label{k1}
	\end{subfigure}
	\caption{\footnotesize{Solutions with a regular W$^{IR}$ near the end-point at $u=0$ (red vertical dashed line).
			(a) For $\k=1$, below a critical value at $f_0^2=25$, there is an asymptotic solution of MF$^{UV}$ type at $u=1$ (purple vertical dashed line).
			(b) For $\k=0$, at $f_0^2=25$, the asymptotic solution is F$^{UV}$.
			(c) At the critical value  $f_0^2=25.62$ a UV boundary of AdS$_7^{UV}$ type appears.
			(d) Above the critical value, a singular end-point appears at $u<1$, where the internal $S^4$ collapses while other factors diverge. (e) The Kretschmann scalar for figures (a)--(c).}}
	\label{figpw}
\end{figure}

\begin{itemize}
	
	\item For $\k=1$, independent of $a_0$ and $s_0$ for values of $f_0$ below a critical threshold, we find solutions similar to figure \ref{fwp1}. The plot shows the logarithms of the scale factors for a configuration with a regular W$^{{IR}}$ end-point located at $u=0$. As $u \rightarrow 1$, the solution moves to the MF$^{UV}$ asymptotic solution, where the radii of two 4-spheres diverge while the scale factors of two circles become a finite value.
	
	\item For $\k=0$, we have the same story, the only exception is at $u\to 1$,  where we have the F$^{UV}$ asymptotic solution now, see figure \ref{ax1}. In this boundary, only the radii of the internal 4-sphere diverges while the rest of scale factors remain finite, see table \ref{u18}.
	
	\item At a critical  value of $f_0$, a distinct solution appears in which, at $u\to 1$, the internal sphere attains a constant radius while the other scale factors diverge. This configuration corresponds to the AdS$_7^{UV}$ asymptotic solution with $\k = 1$ (similarly for $\k=0$), as illustrated in figure \ref{fwp2}.
	
	\item For values of $f_0$ greater than the critical value, the flux grows large enough to produce a singular end-point. As illustrated in figure \ref{fwp3}, the solution terminates at a point with $u<1$, where the internal $S^4$ collapses to zero size while the remaining scale factors diverge. Since this end-point does not correspond to any of the expansions discussed in section \ref{IREP}, it should be regarded as a genuinely singular configuration. This is further supported by the behavior of the Kretschmann scalar tensor: as shown in figure \ref{k1}, for  values of $f_0$ larger than the critical value this tensor diverges before the solution reaches $u=1$. This plot also confirms that the asymptotic solutions near $u=1$ in figures \ref{fwp1} and \ref{fwp2} are flat and AdS respectively.
	
\end{itemize}

\subsection{W$^{IR}$ end-point with $\k=-1$} \label{flowsWn}

The final case in which the end-point is of type W$^{IR}$ corresponds to negative-slice geometries, i.e. $\k = -1$.
Here we have two distinct behaviors at a fixed charge $Q$:
\begin{itemize}
	\item Case 1: We fix $f_0$ to its critical value and change $a_0$ while fixing the other parameter $s_0$ to an arbitrary value.
	\item Case 2: We fix $a_0$ and $s_0$ and gradually change $f_0$ around its critical value.
\end{itemize}

\subsubsection{Case 1}
\begin{figure}[ht]
	\centering
	\begin{subfigure}{0.48\textwidth}
		\centering
		\includegraphics[width=\textwidth]{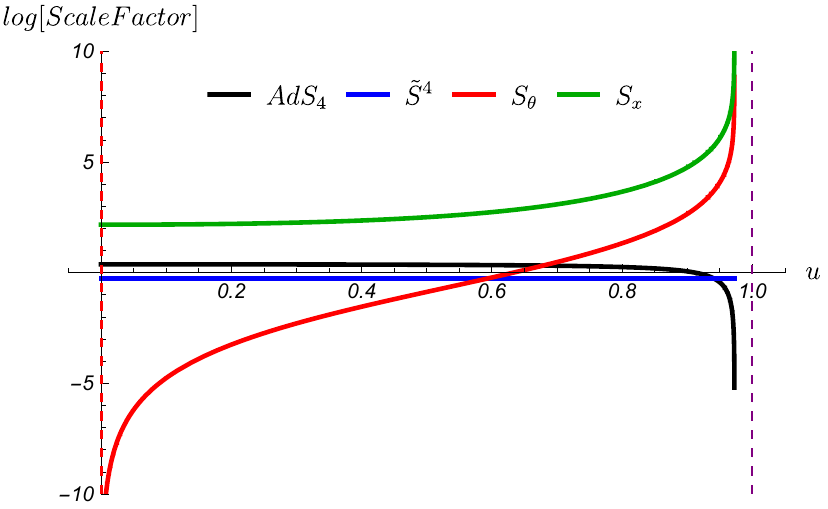}
		\caption{$a_0^2=1.9$}
		\label{fwn1}
	\end{subfigure}
	\hfill
	\begin{subfigure}{0.48\textwidth}
		\centering
		\includegraphics[width=\textwidth]{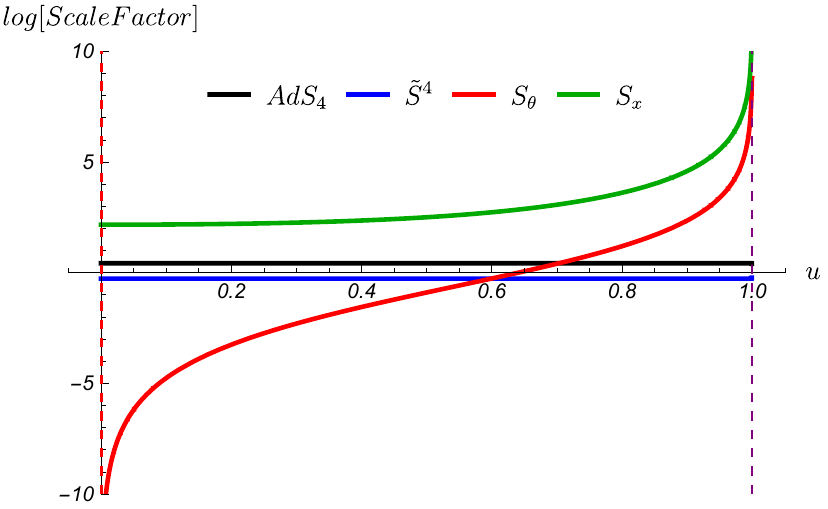}
		\caption{$a_0^2={a_0^c}^2=2.0$}
		\label{fwn2}
	\end{subfigure}
	\begin{subfigure}{0.48\textwidth}
		\centering
		\includegraphics[width=\textwidth]{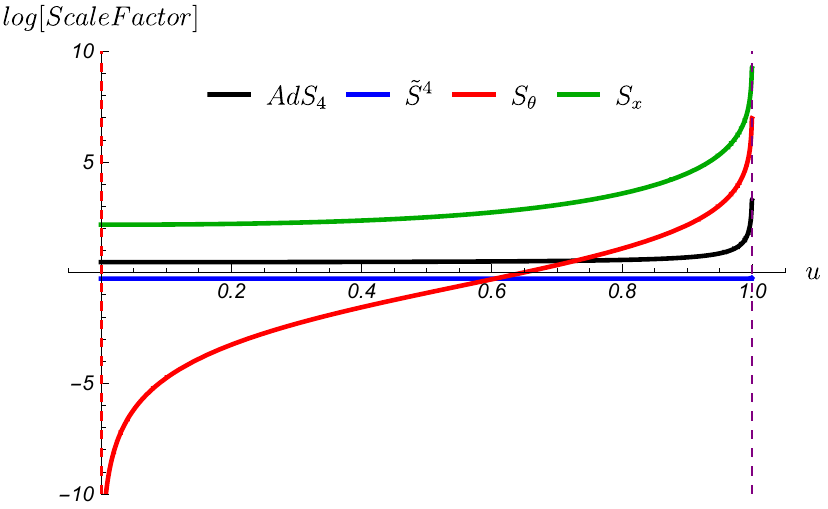}
		\caption{$a_0^2=2.1$}
		\label{fwn3}
	\end{subfigure}
	\hfill
	\begin{subfigure}{0.49\textwidth}
		\centering
		\includegraphics[width=\textwidth]{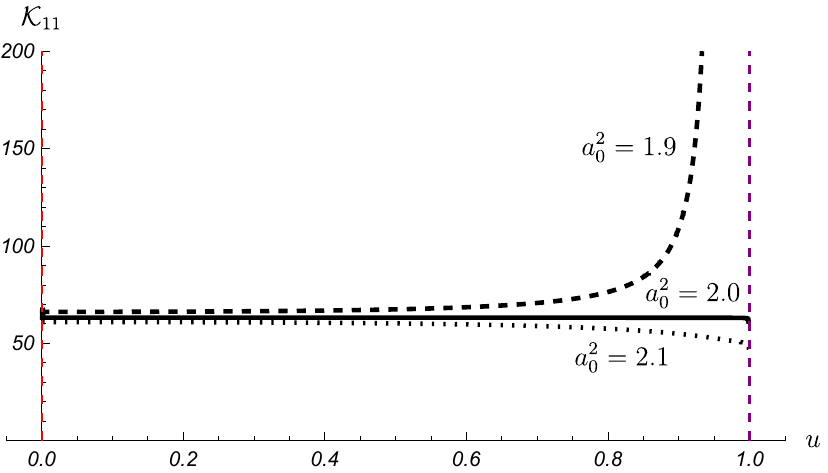}
		\caption{}
		\label{k3}
	\end{subfigure}
	\caption{\footnotesize {Case 1: Solutions with a regular W$^{IR}$ end-point for $\k=-1$, when $f_0$ is in its critical value.
			(a) For $a_0 < a_0^{c}$, the $AdS_4$ collapses, resulting in a singular end-point.
			(b) For $a_0 = a_0^{c}$, there is a AdS$_{3,4}^{UV}$ boundary.
			(c) For $a_0 > a_0^{c}$, there is a AdS$_{7}^{UV}$ boundary. (d) Shows the Kretschmann scalar of figures (a)--(c).
	}}
	\label{FWNC1}
\end{figure}

\begin{itemize}
	
	\item Below a critical value for $a_0<a_0^c$, the scale factor of the $AdS_4$ subspace collapses to zero at the end-point, while the scale factors of the remaining submanifolds diverge.	This end-point does not match any of those listed in table \ref{u18} for $\k = -1$, indicating a loss of regularity. As depicted in figure \ref{k3}, there is a divergence in the Kretschmann scalar in this case.
	
	\item At $a_0=a_0^c$, as illustrated in figure \ref{fwn2} there is a UV boundary of AdS$_{3,4}^{UV}$ type, where the scale factors of $AdS_4$ and $\tilde S^4$ remain finite at boundary.

	\item For $a_0>a_0^c$, the UV boundary changes to AdS$_7^{UV}$ (see figure \ref{fwn3}). In this case, except the scale factor of 4-sphere, the rest of sub-spaces scale factors diverge at boundary.

\end{itemize}

Figure \ref{k3} illustrates the behavior of the Kretschmann scalar for the three solutions shown in figures \ref{fwn1}--\ref{fwn3}.

\subsubsection{Case 2}

\begin{figure}[ht]
	\centering
	\begin{subfigure}{0.48\textwidth}
		\centering
		\includegraphics[width=\textwidth]{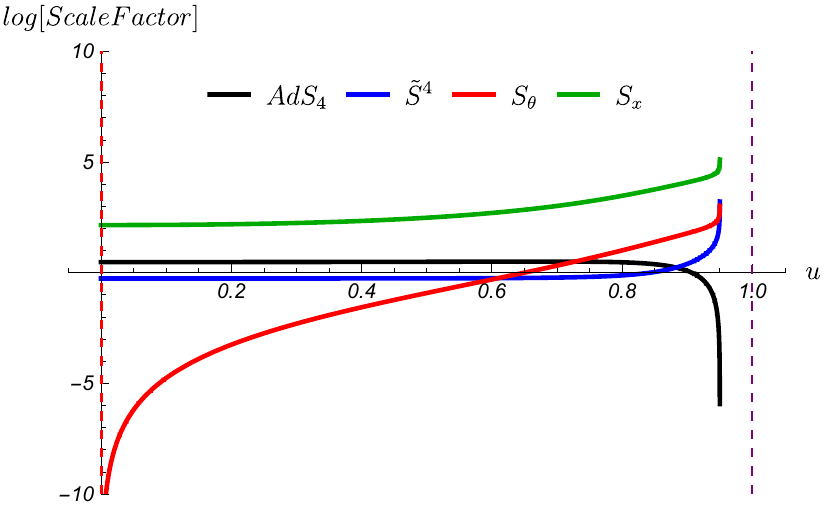}
		\caption{$f_0^2=25$}
		\label{fwn1z}
	\end{subfigure}
	\hfill
	\begin{subfigure}{0.48\textwidth}
		\centering
		\includegraphics[width=\textwidth]{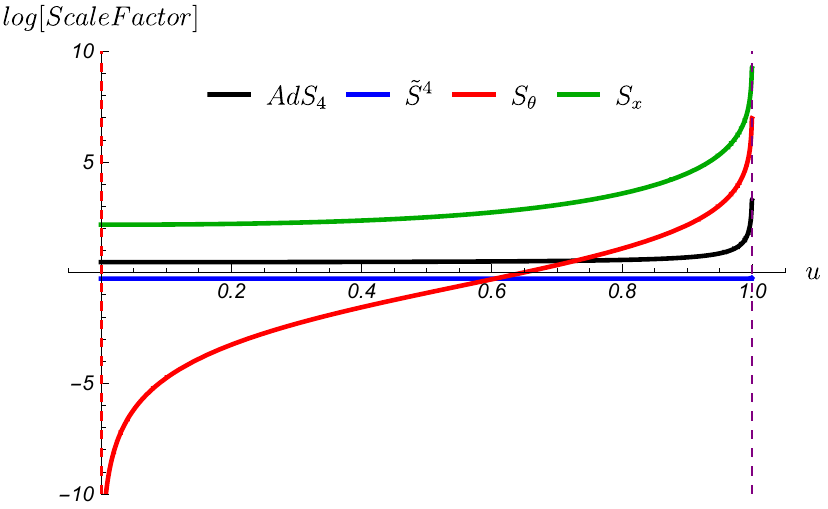}
		\caption{$f_0^2=25.62$}
		\label{fwn2z}
	\end{subfigure}
	\begin{subfigure}{0.48\textwidth}
		\centering
		\includegraphics[width=\textwidth]{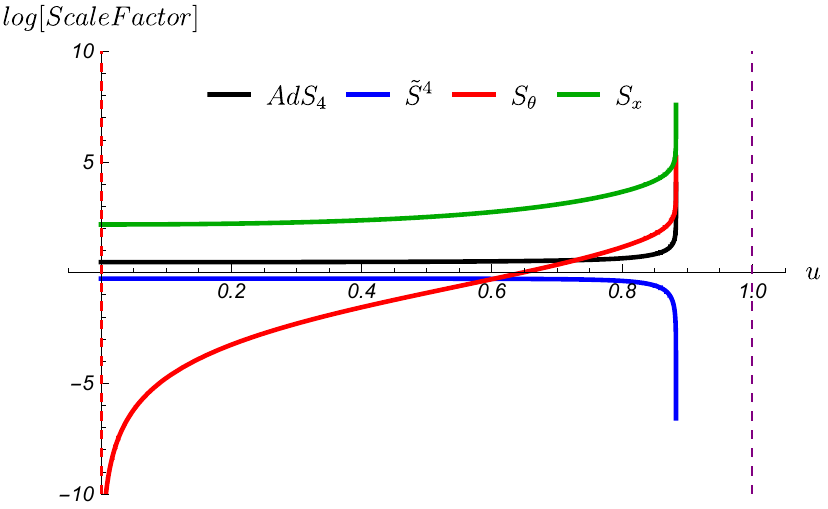}
		\caption{$f_0^2=26$}
		\label{fwn3z}
	\end{subfigure}
	\hfill
	\begin{subfigure}{0.49\textwidth}
		\centering
		\includegraphics[width=\textwidth]{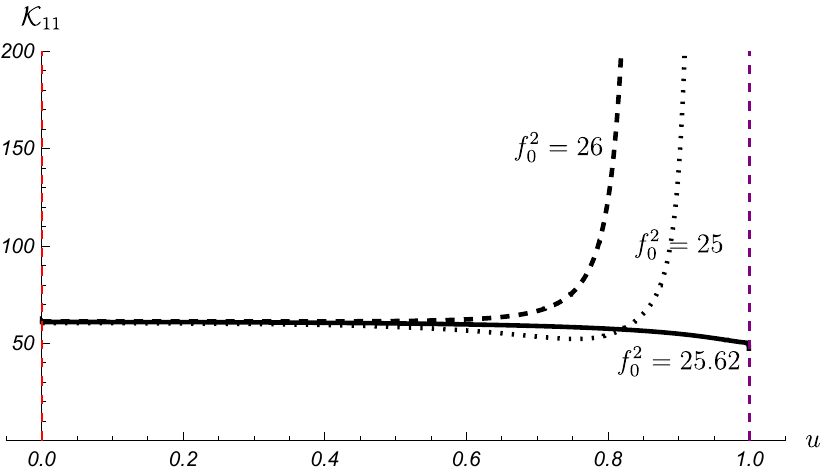}
		\caption{}
		\label{k4}
	\end{subfigure}
	\caption{\footnotesize {Case 2: Solutions with a regular W$^{IR}$ end-point for $\k=-1$.
			The initial values of $a_0$ and $s_0$ are fixed and $f_0$ is changing.
			(a) For $f_0$ below the critical value, the $AdS_4$ radius collapses, producing a singular end-point.
			(b) At critical value of $f_0$, a UV boundary of AdS$_{7}^{UV}$ type appears.
			(c) For larger values of $f_0$, a new singularity with shrinking $S^4$ appears. (d) Shows the Kretschmann scalar of figures (a)--(c).
	}}
	\label{FWNC2}
\end{figure}

A different behavior arises when the parameters $a_0$ and $s_0$ are kept fix and $f_0$ are changing around its critical value:

\begin{itemize}
	
	\item Below the critical value of $f_0$, a singular solution appears as shown in figure \ref{fwn1z}.
	Here, the singularity occurs at $u < 1$, where the scale factor of the $AdS_4$ collapses to zero.
	
	\item At the critical value $f_0$, the internal $S^4$ attains a finite radius at the boundary ($u=1$), while all other scale factors diverge, as depicted in figure \ref{fwn2z}. This corresponds to the UV boundary of type AdS$_7^{UV}$.
	
	\item For larger value of $f_0$, another singular end-point appears in which the internal $S^4$ shrinks to zero size (see figure \ref{fwn3z}).

\end{itemize}

Figure \ref{k4} illustrates that the Kretschmann scalar of these three types of solutions.

\subsection*{MD$_2^{IR}$ end-point} \label{flowsMD}

As demonstrated earlier, in eleven dimensions there exists a symmetry between W$^{IR}$ and MD$_2^{IR}$ shrinking end-points that arises from interchanging the coordinates $\theta$ and $x_{11}$.
This symmetry extends to the entire space of solutions containing these two types of end-points: for every solution with a W$^{IR}$ end-point, one can obtain a corresponding solution with an MD$_2^{IR}$ end-point, and vice versa.
Consequently, the qualitative structure of the solutions is identical in both cases.

\subsection{D$_5^{IR}$ end-point} \label{flowsD5}

When the regular end-point is of the D$_5^{IR}$ type, characterized by $\k=1$, the geometry inherently contains two $S^4$ spheres.
By fixing the parameters $s_0$, $c_0$, and varying $f_0$, we observe three distinct classes of solutions:
\begin{figure}[ht]
	\centering
	\begin{subfigure}{0.48\textwidth}
		\centering
		\includegraphics[width=\textwidth]{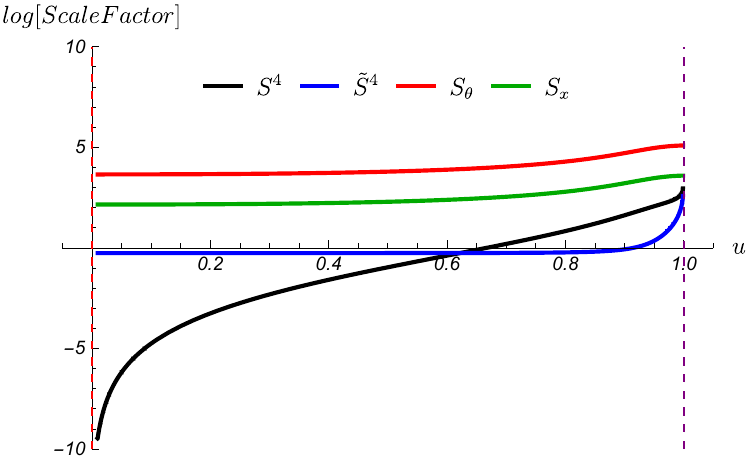}
		\caption{$f_0^2=25$}
		\label{fd51}
	\end{subfigure}
	\hfill
	\begin{subfigure}{0.48\textwidth}
		\centering
		\includegraphics[width=\textwidth]{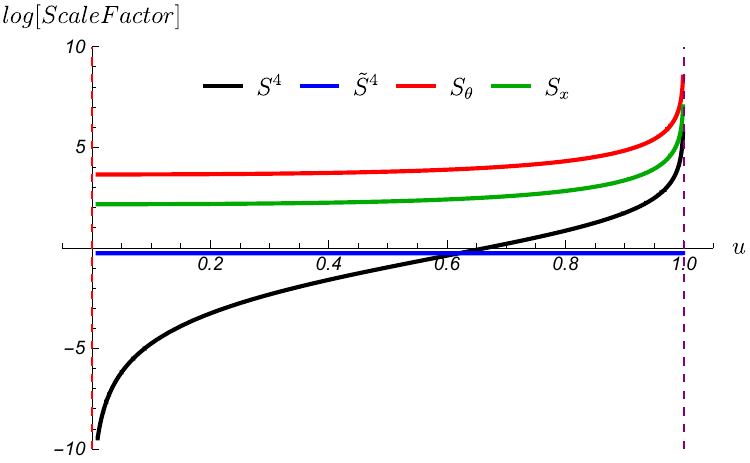}
		\caption{$f_0^2=25.62$}
		\label{fd52}
	\end{subfigure}
	\begin{subfigure}{0.48\textwidth}
		\centering
		\includegraphics[width=\textwidth]{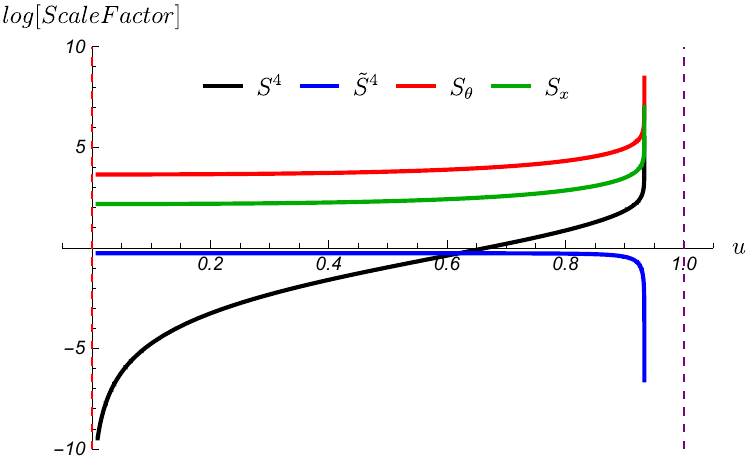}
		\caption{$f_0^2=26$}
		\label{fd53}
	\end{subfigure}
	\hfill
	\begin{subfigure}{0.48\textwidth}
		\centering
		\includegraphics[width=\textwidth]{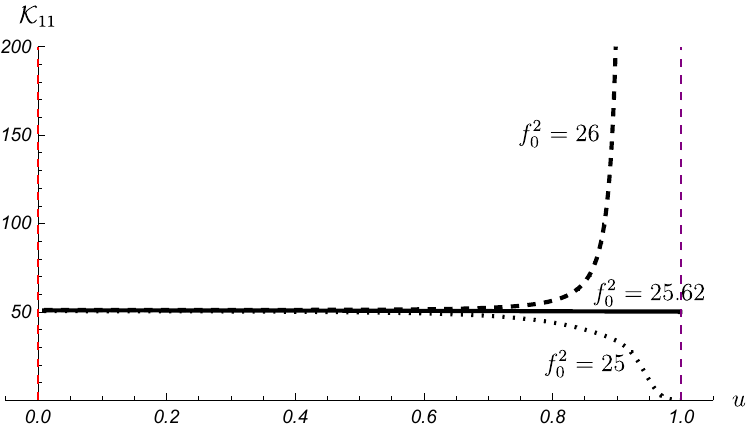}
		\caption{}
		\label{k9}
	\end{subfigure}	\caption{\footnotesize{Solutions with a regular D$_5^{IR}$ end-point, with all IR parameters fixed except for $f_0$.
	(a) Below the critical value of $f_0$, the UV boundary is of MF$^{UV}$ type.
	(b) At the critical point, the UV boundary transitions to AdS$_7^{UV}$.
	(c) Above the critical point, a singularity emerges where the internal $S^4$ shrinks to zero size.  (d) shows the Kretschmann scalar of figures (a)--(c).}}
	\label{fd5}
\end{figure}

\begin{itemize}
	\item As illustrated in figure \ref{fd51}, for a sub-critical value of $f_0$, an asymptotic region at $u=1$ is always present. At this point, the scale factors of the two $S^1$ spheres attain finite values, while the scale factors of the two $S^4$ spheres diverge. According to table \ref{u18}, this configuration corresponds to the MF$^{UV}$ asymptotic solution.
	
	\item At a specific critical value of $f_0$, a novel type of boundary emerges. In this scenario, the scale factor of the internal $S^4$ remains constant, while all other scale factors diverge. This is depicted in figure \ref{fd52} and represents a solution with an AdS$_7^{UV}$ asymptotic region when $\k=1$.
	
	\item For those $f_0$ exceeding the critical value, the system transits to a singular end-point. As shown in figure \ref{fd53}, the internal sphere shrinks to zero size, signaling a breakdown of regularity.
\end{itemize}

To check the singularity of the solutions in figures \ref{fd51}--\ref{fd53} we have sketched the Kretschmann scalar in figure \ref{k9}.

\subsection{AdS$_{3,4}^{IR}$ end-point} \label{flows34}

The AdS$_{3,4}^{IR}$ end-point is characterized by three free parameters:  $c_0$ and two parameters, $s_1$ and $s_2$, originating from the next-to-leading terms in the expansion (see equation \eqref{AAS}).
To analyze the behavior of these solutions, we fix $Q$ and $c_0$, set $s_2=0$, and systematically vary $s_1$. This approach is generic, as our analysis is independent of the specific choice between $s_1$ and $s_2$.

\begin{figure}[t]
	\centering
	\begin{subfigure}{0.48\textwidth}
		\centering
		\includegraphics[width=\textwidth]{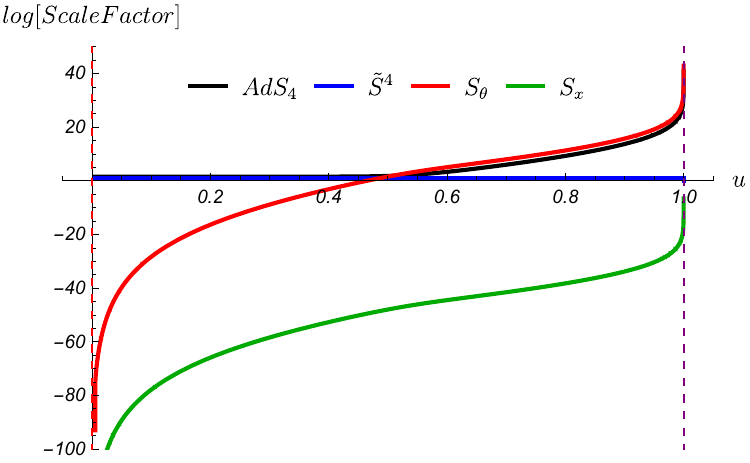}
		\caption{$s_1=-1$}
		\label{fad1}
	\end{subfigure}
	\hfill
	\begin{subfigure}{0.48\textwidth}
		\centering
		\includegraphics[width=\textwidth]{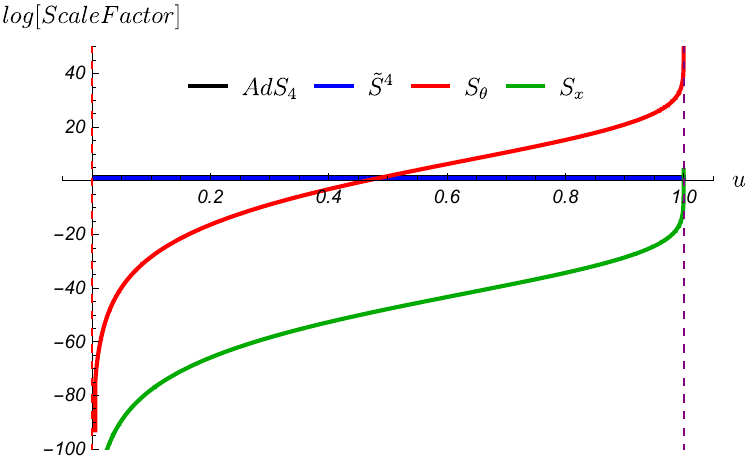}
		\caption{$s_1=0$}
		\label{fad2}
	\end{subfigure}
	\begin{subfigure}{0.48\textwidth}
		\centering
		\includegraphics[width=\textwidth]{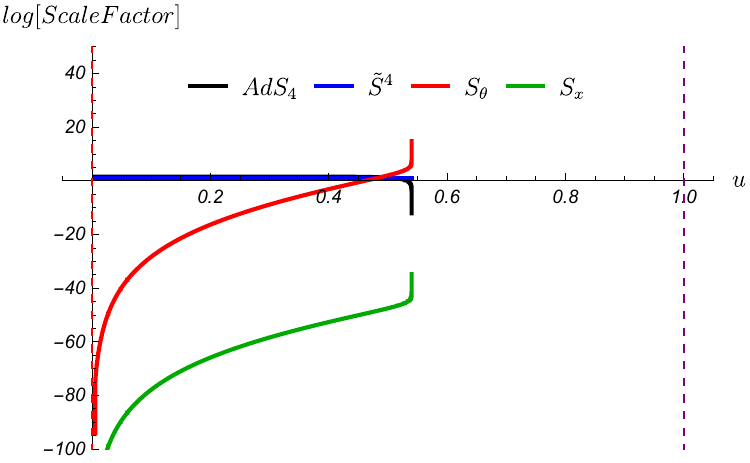}
		\caption{$s_1=1$}
		\label{fad3}
	\end{subfigure}
	\hfill
	\begin{subfigure}{0.48\textwidth}
		\centering
		\includegraphics[width=\textwidth]{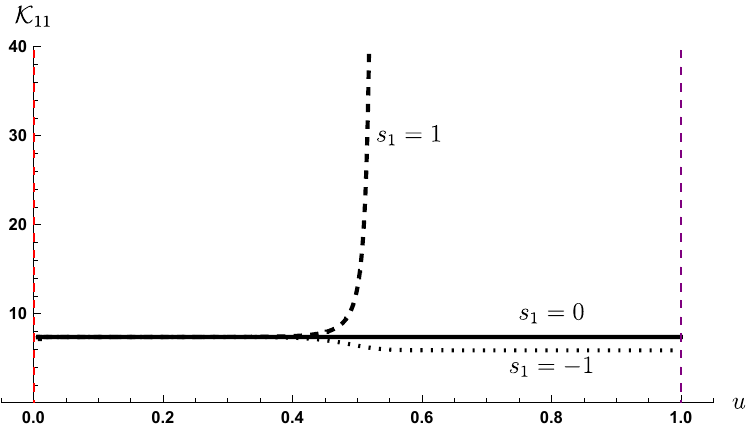}
		\caption{}
		\label{k10}
	\end{subfigure}
	\caption{\footnotesize{Solutions with a regular AdS$_{3,4}^{IR}$ end-point, with all free parameters fixed except $s_1$.
			(a) For $s_1<0$, the UV boundary is AdS$_7^{UV}$.
			(b) At $s_1=0$, the UV boundary becomes AdS$_{3,4}^{UV}$.
			(c) For $s_1>0$, a singularity emerges where the $AdS_4$ space shrinks to zero. (d) Shows the Kretschmann scalar for figures (a)--(c).}}
	\label{fad}
\end{figure}

\begin{itemize}
	\item For $s_1<0$, the scale factor of the internal sphere approaches a constant value at the boundary $u=1$. All other scale factors diverge, as depicted in figure \ref{fad1}. This configuration corresponds to an AdS$_7^{UV}$ boundary.
	
	\item At $s_1=0$, the nature of the UV boundary fundamentally changes to AdS$_{3,4}^{UV}$. As shown in figure \ref{fad2}, the scale factors for the internal $S^4$ and the $AdS_4$ space become constant at $u=1$, while the scale factors of the two $S^1$ circles diverge. This outcome was anticipated, as setting $s_1=0$ recovers the exact $H_3 \times AdS_4 \times S^4$ solution previously identified.
	
	\item When $s_1>0$, a singular end-point emerges at $u<1$, characterized by the shrinkage of the $AdS_4$ subspace to zero size. An illustrative example of this solution is presented in figure \ref{fad3}.
\end{itemize}

\subsection{AdS$_7^{IR}$ end-point} \label{flows7}

The final end-point to be analyzed is the AdS$_7^{IR}$ case in the flat slicing. This configuration involves three primary free parameters: $a_0$ and $c_0$, along with a sub-leading parameter $s_1$. We fix the leading parameters and vary $s_1$ across negative and positive values to examine the solutions:

\begin{itemize}
	\item For $s_1<0$, a singular end-point develops at $u<1$, where the internal $S^4$ shrinks to zero size.
	
	\item At $s_1=0$, the UV boundary transitions to AdS$_7^{UV}$ with $\k=0$. This result is consistent with expectations, as setting $s=0$ recovers the exact $AdS_7 \times S^4$ solution.
	
	\item For $s_1>0$, the asymptotic solution shifts to F$^{UV}$. At $u=1$, all scale factors except that of the internal $S^4$ approach a constant value, while the internal $S^4$ diverges.
\end{itemize}

\begin{figure}[t]
	\centering
	\begin{subfigure}{0.48\textwidth}
		\centering
		\includegraphics[width=\textwidth]{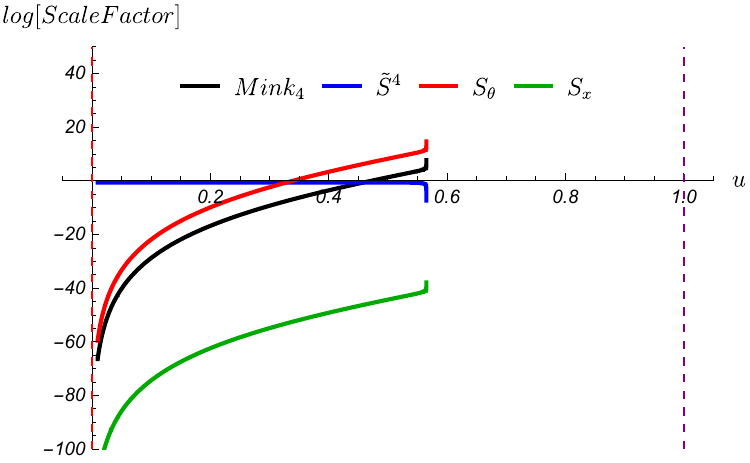}
		\caption{$s_1=-10$}
		\label{ax7}
	\end{subfigure}
	\hfill
	\begin{subfigure}{0.48\textwidth}
		\centering
		\includegraphics[width=\textwidth]{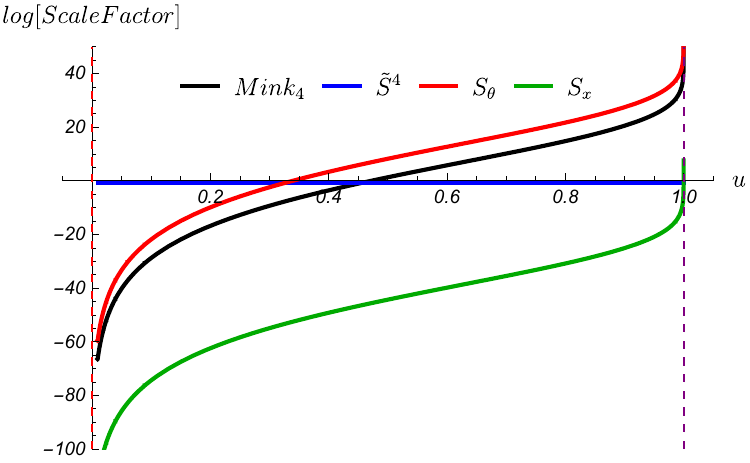}
		\caption{$s_1=0$}
		\label{ax8}
	\end{subfigure}
	\begin{subfigure}{0.48\textwidth}
		\centering
		\includegraphics[width=\textwidth]{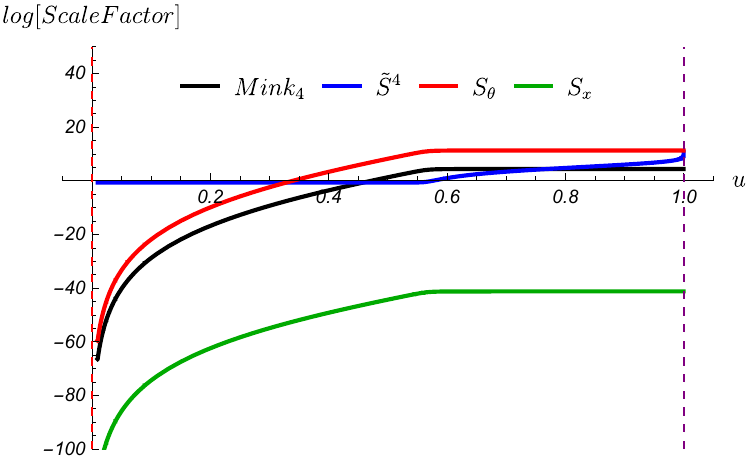}
		\caption{$s_1=10$}
		\label{ax9}
	\end{subfigure}
	\hfill
	\begin{subfigure}{0.48\textwidth}
		\centering
		\includegraphics[width=\textwidth]{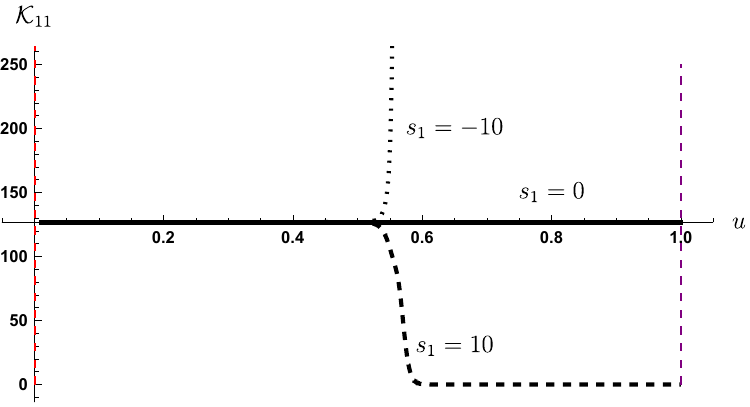}
		\caption{}
		\label{k11}
	\end{subfigure}
	\caption{\footnotesize{Solutions with a regular AdS$_7^{IR}$ end-point, with all free parameters fixed except $s$.
			(a) For $s_1<0$, a singularity emerges where the internal $S^4$ shrinks to zero.
			(b) At $s_1=0$, the UV boundary becomes AdS$_7^{UV}$ with $\k=0$.
			(c) For $s_1>0$, the asymptotic solution is F$^{UV}$. (d) Shows the Kretschmann scalar for figures (a)--(c).}}
	\label{fax3}
\end{figure}

\section{Vacuum solutions in 7D}\label{Ans}

In order to investigate analytical solutions within the 7D effective theory, we examine a simplified background configuration where the scalar field takes a constant vacuum expectation value, $\o_1 = \phi_0$. Applying this constant constraint to the scalar equation of motion \eqref{eqsc7} uniquely determines the charge parameter $Q$ as a function of $\phi_0$ and the length scale $\tilde{r}_4$, yielding
\be \label{Ans1}
Q^2 = 9 \tilde{r}_4^6 e^{\sqrt{\frac{5}{2}} \phi_0} \,.
\ee
Additionally, we impose an isotropy condition on the internal extra dimensions by choosing
\be\label{Ans2}
q(y) = p(y)\,.
\ee
By inserting \eqref{Ans1} and the constant scalar field back into the equations of motion \eqref{eqA}--\eqref{eqp}, we obtain a reduced system governing the warp factors $A(y)$ and $p(y)$
\begin{gather}
	A'' - \frac{1}{4} (p')^2 + \frac{5}{2} (A')^2 - \frac{3\kappa}{2 r_4^2} e^{-2A} - \frac{9}{16 \tilde{r}_4^2} e^{-\frac{3}{\sqrt{10}}\phi_0} = 0 \,, \label{Ans3} \\
	p'' + \frac{3}{2} (p')^2 - 3 (A')^2 + \frac{3\kappa}{r_4^2} e^{-2A} + \frac{3}{8 \tilde{r}_4^2} e^{-\frac{3}{\sqrt{10}}\phi_0} = 0 \,. \label{Ans4}
\end{gather}
Based on the relationship between the 4D space-time warp factor $A(y)$ and the internal warp factor $p(y)$, it is possible to find exact analytical solutions that are categorized by the spatial curvature index $\kappa$.

\subsection{$AdS_7$ geometry}\label{AnsAdS7}

We  examine the completely isotropic scenario, in which all spatial dimensions exhibit an identical warp factor, $p(y) = A(y)$. Under this assumption, the system of equations \eqref{Ans3}--\eqref{Ans4} simplifies to two differential equations depending solely on $A$
\begin{gather}
	A'' + \frac{9}{4} (A')^2 - \frac{3\kappa}{2 r_4^2} e^{-2A} - \frac{9}{16 \tilde{r}_4^2} e^{-\frac{3}{\sqrt{10}}\phi_0} = 0 \,, \label{Ans5} \\
	A'' - \frac{3}{2} (A')^2 + \frac{3\kappa}{r_4^2} e^{-2A} + \frac{3}{8 \tilde{r}_4^2} e^{-\frac{3}{\sqrt{10}}\phi_0} = 0 \,. \label{Ans6}
\end{gather}
By defining the parameter
\be \label{Ans7}
\ell = 2 \tilde r_4 e^{\frac{3 \phi_0}{2 \sqrt{10}}}\,,
\ee
the solutions to these equations can be expressed as
\be \label{Ans8}
e^{2A(y)}=
\begin{cases}
	\frac{6\ell^2}{5 r_4^2} \sinh^2\left(\frac{y-y_0}{\ell}\right)\sp & \k=1\,,\\[2mm]
	c_0^2 e^{2\left(\frac{y-y_0}{\ell}\right)}\sp & \k=0\,,\\[2mm]
	\frac{6\ell^2}{5 r_4^2} \cosh^2\left(\frac{y-y_0}{\ell}\right)\sp & \k=-1\,,
\end{cases}
\ee
in which $c_0$ represents an arbitrary integration constant. Consequently, the complete metric takes the form
\be \label{Ans9}
ds_7^2 = dy^2 + e^{2A(y)}\left(ds_4^2 +r_\theta^2 d\theta^2 +  \ell_s^2 dx_{11}^2\right)\,,
\ee
where $ds_4^2$ was previously defined in \eqref{1}. This metric corresponds to an AdS$_7$ geometry characterized by different possible slicings.

\subsection{$H_3 \times AdS_4$ geometry} \label{AnsAdS34}

We now drop the full isotropy requirement to look for configurations in which the 4D space-time remains unwarped in the radial direction, taking $A(y) = A_0 = \text{const}$, while the internal extra dimensions experience warping governed by $p(y)$.

Inserting $A(y) = A_0$ into the simplified equations \eqref{Ans3} and \eqref{Ans4} leads to an algebraic consistency requirement for the constant $A_0$
\be \label{Ans10}
e^{2A_0} = -2\kappa \frac{\tilde{r}_4^2}{r_4^2} e^{\frac{3}{\sqrt{10}}\phi_0} \,.
\ee
To ensure that the conformal factor $e^{2A_0}$ remains real and strictly positive, we are compelled to set $\kappa = -1$.

When applying $\kappa = -1$ together with the constant $A_0$, significant cancellations occur within the differential equations for the internal warp factor $p(y)$. These equations subsequently constrain $p(y)$ to be a strictly linear function of the radial coordinate, giving
\be \label{Ans11}
p(y) = c_1 (y-y_0) \,,
\ee
where $y_0$ denotes an arbitrary integration constant, and the slope $c_1$ is restricted by the equations of motion to
\be \label{Ans12}
c_1 = \pm \frac{\sqrt{3}}{2 \tilde{r}_4} e^{-\frac{3}{2\sqrt{10}}\phi_0} =\pm \frac{1}{\ell} \,.
\ee
As a result, the complete metric reads
\be \label{Ans13}
ds^2 = dy^2 +e^{\pm 2\frac{y-y_0}{\ell}}\left(r_\theta^2 d\theta^2 + \ell_s^2 d x_{11}^2 \right)+  \frac{3\ell^2}{2} dH_4^2\,,
\ee
which describes an $H_3 \times AdS_4$ space-time geometry.

\section{Black holes in 7D }\label{7Duvir}

To generalize our setup, we reparameterize the radial coordinate $y$ from the original metric \eqref{ansatz7D}. By introducing a lapse function $e^{Z(r)}$ such that $dy = e^{Z(r)} dr$, the generalized ansatz takes the form
\be
\label{gan}
ds_7^2 = e^{2Z(r)} dr^2 + e^{2A(r)} ds_4^2 + e^{2p(r)} r_{\theta}^2 d\theta^2 + e^{2q(r)} \ell_s^2 dx_{11}^2 \,.
\ee
Applying the chain rule $d/dy \to e^{-Z(r)} d/dr$ to the previously derived equations of motion \eqref{eqsc7} and \eqref{eqA}--\eqref{eqq}, we can rewrite the system in terms of the new coordinate $r$. For convenience, we define the effective volume factor of the transverse space as $Y(r) \equiv 4A(r) + p(r) + q(r)$. The equations of motion then become
\begin{gather}
	\left( e^{Y-Z} \o_1' \right)' = e^{Y+Z} \frac{\partial V}{\partial \o_1} \,, \label{Eqsc} \\
	\left( e^{Y-Z} A' \right)' = e^{Y+Z} \left( \frac{3\kappa}{r_4^2} e^{-2A} - \frac{1}{5} V(\o_1) \right) \,, \label{EqA} \\
	\left( e^{Y-Z} p' \right)' = - \frac{1}{5} e^{Y+Z} V(\o_1) \,, \label{Eqp} \\
	\left( e^{Y-Z} q' \right)' = - \frac{1}{5} e^{Y+Z} V(\o_1) \,, \label{Eqq}
\end{gather}
where primes denote derivatives with respect to $r$ ($'\,\equiv \frac{d}{dr}$). The first-order constraint \eqref{const7} transforms analogously into
\be
(Y')^2 - \left( 4A'^2 + p'^2 + q'^2 \right)  = \frac{1}{2}\o_1'^2+ \frac{12\kappa}{r_4^2} e^{2(Z-A)} - e^{2Z} V(\o_1) \,. \label{conr}
\ee

\subsection{Black holes with constant scalar field}\label{BHs}

For a constant scalar field, equation \eqref{Eqsc} fixes the value of the scalar to
\be \label{fB1}
\o_1 = \sqrt{\frac25} \log\frac{Q^2}{9 \tilde r_4^6}\,,
\ee
which is the value of $\o_1$ at the minimum of the potential \eqref{red78}.
Solving equations of motion we find two black hole geometries:

\begin{itemize}
	\item Schwarzschild--black--brane  ($\k=0$):
\end{itemize}
\be
ds^2 = 9\frac{\ell^2}{r^2}\left(1-\frac{r_h^6}{r^6}\right)^{-1} dr^2 + r^2 \left[\left(1-\frac{r_h^6}{r^6}\right) \frac{r_\theta^2 }{p_0^2}d\theta^2 + \frac{r_4^2}{a_0^2} dR_4^2 + \frac{\ell_s^2}{q_0^2}  dx_{11}^2\right],\label{SCHADS7}
\ee
where $p_0, a_0$ and $q_0$ are constants of integration and $r_h$ is another constant which gives the location of the horizon and
\be \label{LB1}
\ell =\frac{2Q^\frac35}{3^\frac35 \tilde r_4^\frac45}\,.
\ee
By the following change of variable
\be \label{cB1}
r = r_h \cosh^{\frac{1}{3}}\left(\frac{3(y-y_0)}{\ell}\right) \,,
\ee
we find the following metric
\begin{gather} 
ds^2 = dy^2 + r_h^2 {\sinh^2\left(\frac{3(y-y_0)}{\ell}\right)}{\cosh^{-\frac{4}{3}}\left(\frac{3(y-y_0)}{\ell}\right)} \frac{r_\theta^2}{p_0^2} d\theta^2 \nn \\
+ r_h^2 \cosh^{\frac{2}{3}}\left(\frac{3(y-y_0)}{\ell}\right) \left[ \frac{r_4^2}{a_0^2} dR_4^2 + \frac{\ell_s^2}{q_0^2} dx_{11}^2 \right]\,.\label{mB1}
\end{gather}

In the $y$-coordinate, the near-horizon limit ($y \to y_0$) explicitly manifests a flat Rindler origin in the $y$-$\theta$ plane, yielding
\be \label{hB1}
ds^2 = dy^2 + (y-y_0)^2 d\theta^2 + r_h^2 \left( \frac{r_4^2}{a_0^2} dR_4^2 + \frac{\ell_s^2}{q_0^2} dx_{11}^2 \right)+\cdots\,,
\ee
where we have set $3 {r_h r_\theta}={p_0 \ell}$ to avoid conical singularity at the center.
Comparing this result with the expansion of W$^{IR}$ end-point given in \eqref{Exp71g} one can match their similar IR parameters as
\be \label{mtc1}
w_1 = \frac{r_h}{a_0} \sp w_3 = \frac{r_h}{q_0}\,.
\ee
The asymptotic limit ($y/\ell \to \infty$) becomes
\begin{gather}
	ds^2 = dy^2 + \frac{r_h^2}{2^{2/3}} e^{\frac{2(y-y_0)}{\ell}} \Big(\frac{r_4^2}{a_0^2} \left(1+\frac23 e^{-\frac{6(y-y_0)}{\ell}}+\cdots\right) dR_4^2  \nn \\+ \frac{\ell^2}{9 r_h^2} \left(1-\frac{10}{3} e^{-\frac{6(y-y_0)}{\ell}}+\cdots\right) d\theta^2
	+  \frac{\ell_s^2}{q_0^2} \left(1+\frac23 e^{-\frac{6(y-y_0)}{\ell}}+\cdots\right) dx_{11}^2 \Big)\,,\label{uB1}
\end{gather}
which represents an asymptotic locally AdS$_7$ space-time.
Matching the parameters in the expansion above with those in the AdS$_7^{UV}$ boundary expansion in \eqref{Exp77g} one finds
\begin{gather}
	u_1 = \frac{r_h}{2^{1/3} a_0} e^{-\frac{y_0}{\ell}} = \frac{w_1}{2^{1/3}}e^{-\frac{y_0}{\ell}}\,, \quad u_2 =  \frac{\ell}{3\times 2^{1/3} }e^{-\frac{y_0}{\ell}}\,, \quad u_3 =  \frac{r_h}{2^{1/3} q_0}e^{-\frac{y_0}{\ell}}  = \frac{w_3}{2^{1/3}}e^{-\frac{y_0}{\ell}}  \,,\nn \\
	C_1 = \frac23 \sp C_2=-\frac{10}{3}\,. \label{mtc2}
\end{gather}
The dimensionless physical parameters are
\be\label{L1L2BH}
\mathcal{L}_1 = \frac{u_2}{u_1} \frac{r_\theta}{r_4} = \frac{\ell}{3 w_1}  \frac{r_\theta}{r_4}
\sp  \mathcal{L}_2 = \frac{u_3}{u_1} \frac{\ell_s}{r_4} = \frac{w_3}{w_1}   \frac{\ell_s}{r_4}\,.
\ee

\begin{itemize}
	\item EBTZ$_\theta\times AdS_4$ black hole ($\k=-1$):
\end{itemize}
\be
ds^2 = \frac{\ell^2}{r^2-r_h^2} dr^2 + \frac{r^2-r_h^2}{\ell^2} r_\theta^2 d\theta^2 +r^2 \frac{\ell_s^2}{q_0^2} dx_{11}^2+\frac{3\ell^2}{2} dH_4^2\,,\label{BTZ}
\ee
where $q_0$ and $r_h$ are constants of integration and
\be
\ell = \frac{2 Q^{\frac35}}{3^\frac{11}{10} \tilde r_4^{\frac45}}\,.\label{lBTZ}
\ee
By a change of variable as
\be \label{rBTZ}
r = r_h \cosh\left(\frac{y-y_0}{\ell}\right)\,,
\ee
the metric \eqref{BTZ} becomes
\be
ds^2 = dy^2 + \frac{r_h^2 r_\theta^2}{\ell^2} \sinh^2\left(\frac{y-y_0}{\ell}\right) d\theta^2 + \frac{r_h^2 \ell_s^2}{q_0^2} \cosh^2\left(\frac{y-y_0}{\ell}\right) dx_{11}^2 + \frac{3\ell^2}{2} dH_4^2\,.\label{BTZy}
\ee

In the $y$-coordinate, the near-horizon geometry ($y \to y_0$) reduces to
\be  \label{hBTZ}
ds^2 = dy^2 +  (y-y_0)^2 d\theta^2 + r_h^2 \frac{\ell_s^2}{q_0^2} dx_{11}^2 + \frac{3\ell^2}{2} dH_4^2+\cdots\,,
\ee
where we have fixed $\frac{r_h^2 r_\theta^2}{\ell^4}=1$ to avoid the conical singularity at the center. The near horizon geometry above is
$D_2\times S^1\times AdS_4$ so we can compare it with the W$^{IR}$ expansion in \eqref{Exp71g}. We find
\be \label{mtc3}
w_1 = \sqrt{\frac32}\frac{\ell}{r_4}  \sp  w_3 = \frac{r_h}{q_0}\,.
\ee
Asymptotically as $y \to \infty$, the metric expansion will be
\be  \label{uBTZ}
ds^2 \simeq dy^2 + \frac{r_h^2}{4} e^{\frac{2(y-y_0)}{\ell}} \left( \frac{r_\theta^2}{\ell^2} d\theta^2 + \frac{\ell_s^2}{q_0^2} dx_{11}^2 \right) + \frac{3\ell^2}{2} dH_4^2+\cdots \,,
\ee
which is locally $H_3 \times AdS_4$, where the $H_3$ radius is $\ell$.
Comparing the result above with the expansion of AdS$_{3,4}^{UV}$ boundary solution in \eqref{Exp76g} one finds
\begin{gather} \label{mtc4}
	u_2 = \frac{r_h}{2\ell}e^{-\frac{y_0}{\ell}} = \frac{\ell}{2 r_\theta}e^{-\frac{y_0}{\ell}} \sp u_3 =  \frac{r_h}{2q_0}e^{-\frac{y_0}{\ell}} =\frac12 e^{-\frac{y_0}{\ell}} w_3 \sp
	C_1 = 0 \sp C_2 = -2\,.
\end{gather}
The dimensionless physical parameters then would be ($u_1=\sqrt\frac32\frac{\ell}{r_4}$)
\be\label{L1L2B}
\mathcal{L}_1 = \frac{u_2}{u_1} \frac{r_\theta}{r_4} = \frac{1}{\sqrt{6}} e^{-\frac{y_0}{\ell}}
\sp  \mathcal{L}_2 = \frac{u_3}{u_1} \frac{\ell_s}{r_4} = \frac{1}{\sqrt{6}} e^{-\frac{y_0}{\ell}} \frac{\ell_s}{\ell} w_3\,.
\ee

We should note, that there is another solution with the same geometry but the $\theta$--cycle is replaced with the $x_{11}$--cycle which we called EBTZ$_x\times AdS_4$
\be
ds^2 = \frac{\ell^2}{r^2-r_h^2} dr^2 +r^2  \frac{r_\theta^2}{{p_0^2}} d\theta^2 +\frac{r^2-r_h^2}{\ell^2} \ell_s^2 dx_{11}^2+\frac{3\ell^2}{2} dH_4^2\,.\label{BTZM}
\ee

\subsection{Black holes with non-constant scalar field}
To decouple the equations of motion and better isolate the physical features of the geometry (such as the horizon and warp factors), it is highly convenient to redefine the scale factors. We introduce the new metric functions $K(r)$, $f(r)$, and $H(r)$ via the following parameterization:
\begin{gather}
	e^{2A(r)} = e^{2q(r)} K(r)   \sp
	e^{2p(r)} = e^{2q(r)} f(r)  \sp
	e^{2Z(r)} = e^{2q(r)} H(r) f(r)^{-1}\,, \nn \\
	e^{2q(r)} = \left(\frac{r}{\tilde r_4}\right)^{\frac{8}{5}}H(r)^{\frac{1}{5}} \,, \label{csc}
\end{gather}
so that the 7-dimensional metric \eqref{gan} is recast as
\be
\label{can}
ds_7^2 = \left(\frac{r}{\tilde r_4}\right)^{\frac{8}{5}}H(r)^{\frac{1}{5}}\left( H(r) f(r)^{-1} dr^2 + K(r) ds_4^2 + f(r) r_{\theta}^2 d\theta^2 +  \ell_s^2 dx_{11}^2 \right)\,.
\ee

This parameterization significantly simplifies the underlying differential equations. By taking appropriate linear combinations of the equations of motion, we can eliminate the scalar potential $V(\o_1)$ and yield total derivatives. Specifically, subtracting \eqref{Eqq} from \eqref{Eqp} yields a simple equation for the function $f(r)$
\be
\left( r^4 K(r)^2 f'(r) \right)' = 0 \,. \label{rq1}
\ee
Likewise, subtracting \eqref{Eqq} from \eqref{EqA} provides an equation governing $K(r)$
\be
\left( r^4 f(r) K(r) K'(r) \right)' = \frac{6\kappa}{r_4^2} r^4 H(r) K(r) \,. \label{rq2}
\ee
By expressing the scalar field equation \eqref{Eqsc} in terms of the new variables, we obtain
\be
\left( r^4 f(r) K(r)^2 \o_1'(r) \right)' = r^4 e^{2q(r)} H(r) K(r)^2 \frac{\partial V}{\partial \o_1} \,. \label{rq3}
\ee
Finally, the remaining geometric equation \eqref{Eqq} takes the form
\be
\left( r^4 f(r) K(r)^2 q'(r) \right)' = - \frac{1}{5} r^4 e^{2q(r)} H(r) K(r)^2 V(\o_1) \,. \label{rq4}
\ee
For flat space ($\kappa = 0$), to ensure our setup is consistent with known 11-dimensional results, we observe that setting $\kappa = 0$ in equation \eqref{rq2} naturally allows for the trivial solution $K(r) = 1$. Consequently, all factors of $K^2$ drop out of the remaining equations. Under this assumption, equation \eqref{rq1} can be immediately integrated to yield the standard blackening factor $f(r) = 1 - r_h^3/r^3$, where $r_h$ is the horizon radius. With these simplifications, the coupled system of equations \eqref{rq3} and \eqref{rq4} becomes highly tractable, cleanly admitting exact analytical solutions for $\o_1(r)$ and $q(r)$.

This resulting geometry is exactly equivalent to the metric obtained by performing a dimensionally reducing over the internal 4-sphere ($S^4$) of radius $\tilde r_4$ on the 11-dimensional Witten solution introduced in \eqref{SF11D}
\begin{gather}
	ds_7^2 = \left(\frac{r}{\tilde r_4}\right)^{\frac{8}{5}} \left(1+\frac{a^3}{r^3}\right)^{\frac15}
	\left[ r_{\theta}^2\! \left(1-\frac{r_h^3}{r^3}\right) d\theta^2  +  r_4^2 dR_4^2 +  \ell_s^2 dx_{11}^2\right]
	\nn \\
	+ \left(\frac{r}{\tilde r_4}\right)^{\frac{8}{5}} \left(1+\frac{a^3}{r^3}\right)^{\!\!\frac65} \!
	\left(1-\frac{r_h^3}{r^3}\right)^{\!\!-1} \! \!\! dr^2 \,, \label{7DW}
\end{gather}
along with the corresponding scalar field profile
\be \label{7DD}
e^{\phi} = \left(\frac{r}{\tilde r_4}\right)^2 \left(1+\frac{a^3}{r^3}\right)^{\frac23}\,.
\ee

To consistently trace the RG flow from the UV down to the IR, we restrict our attention to the decoupling throat limit, characterized by $\frac{a^3}{r^3} \gg 1$ which gives
\begin{gather}
	ds_7^2 = \left(\frac{r}{\tilde r_4}\right)^{\frac{8}{5}} \left(\frac{a}{r}\right)^{\frac35}
	\left[ r_{\theta}^2\! \left(1-\frac{r_h^3}{r^3}\right) d\theta^2  +  r_4^2 dR_4^2 +  \ell_s^2 dx_{11}^2\right]
	\nn \\
	+ \left(\frac{r}{\tilde r_4}\right)^{\frac{8}{5}} \left(\frac{a}{r}\right)^{\frac{18}{5}}
	\left(1-\frac{r_h^3}{r^3}\right)^{\!\!-1}  dr^2 \,, \nn \\
	e^{\phi} \equiv e^{\phi_0} = \left(\frac{a}{\tilde r_4}\right)^2\,.  \label{7DDCL}
\end{gather}
Furthermore, applying the decoupling limit on the relation of magnetic charge gives
\be \label{Qa}
Q^2=9a^3(a^3+r_h^3) \approx 9a^6\,.
\ee
In addition, to reveal the underlying physical geometry, it is convenient to introduce a new proper radial coordinate $y$, representing the true physical distance along the radial direction
\begin{gather}
	dy =\frac{a}{r} \left(\frac{a}{\tilde r_4}\right)^\frac45
	\left(1-\frac{r_h^3}{r^3}\right)^{-\frac12} dr \,. \label{7DWDL}
\end{gather}

\paragraph{The UV limit:}
In the far UV regime, the influence of the thermal horizon becomes negligible, meaning $r \gg r_h$. By employing the throat limit on \eqref{7DW} alongside \eqref{7DWDL}, we obtain
\be \label{ya}
y \approx a^\frac95 \tilde r_4^{-\frac45}\log\frac{r}{r_0}\,,
\ee
with $r_0$ representing an integration constant. Consequently, the full UV metric is explicitly given by
\begin{gather}
	ds_{UV}^2 = dy^2 + \left(\frac{\ell r_0^3}{2 \tilde r_4^4}\right)^\frac13  e^{\frac{2y}{\ell}} \left[ r_4^2 dR_4^2+ r_{\theta}^2 d\theta^2   +  \ell_s^2 dx_{11}^2 \right] \nn \\
	= dy^2 + e^{\frac{2(y-y_0)}{\ell}} \left[ r_4^2 dR_4^2+ r_{\theta}^2 d\theta^2   +  \ell_s^2 dx_{11}^2 \right]
	\,,\label{7DWUV}
\end{gather}
where in the second line we have defined $y_0$ in terms of the other constants. Due to the shift symmetry in $y$-direction one can always set $y_0=0$.
The geometry above, describes exactly an $AdS_7$ space-time expressed in Poincar\'e coordinates, possessing a curvature radius of
\be \label{7DWl}
\ell= 2 \tilde r_4^{-\frac45} a^{\frac95}  =  2 \tilde r_4^{-\frac45} \left(\frac{Q^2}{9}\right)^{\frac{3}{10}}  \,.
\ee
Therefore, the dual field theory's high-energy UV behavior is dictated by the underlying conformal field theory corresponding to this $AdS_7$ background.

\paragraph{The IR limit:}
In contrast, as we dive deep into the IR, we near the non-extremal horizon where $r \to r_h$. Defining $r = r_h + \delta r$, the near-horizon proper distance takes the form
\be \label{yd}
y \approx \frac{2 a^{\frac95}}{(3 r_h)^\frac12 \tilde r_4^\frac45} {\delta r}^\frac12\,.
\ee
Inserting this back into our near-horizon approximation yields the full 7D metric in the deep IR limit
\be \label{7DWIR0}
ds_{IR}^2 = dy^2 + \left( \frac{9 r_h r_{\theta}^2}{4 a^3} \right) y^2 d\theta^2 + a^{\frac35} r_h \tilde r_4^{-\frac85} \left[ r_4^2 dR_4^2 + \ell_s^2 dx_{11}^2 \right] \,.
\ee
The initial two terms describe a two-dimensional disk geometry. To ensure the absence of a conical singularity at the horizon location ($y=0$) in this IR geometry, we require
\be \label{7DWCS}
\frac{9 r_h r_{\theta}^2}{4 a^3} = 1 \quad \implies \quad r_h = \frac{4 a^3}{9 r_\theta^2} = \frac{4}{27 r_\theta^2} Q\,.
\ee
This indicates that the effective IR thermal or confinement mass scale (dictated by $r_h$) is completely fixed by the magnetic charge $Q$ in conjunction with the precise moduli of the internal compactified spaces.
The final form of the metric in IR limit then becomes
\be  \label{7DWIR}
ds_{IR}^2 = dy^2 + y^2 d\theta^2 +\frac{4\tilde r_4^{-\frac85}}{9 r_\theta^2}  \left(\frac{Q^2}{9}\right)^\frac35  \left[ r_4^2 dR_4^2 + \ell_s^2 dx_{11}^2 \right]\,.
\ee

\paragraph{Free energy:}
On the IR end, comparing our metric to the leading-order terms of the W$^{IR}$ or MD$_2^{IR}$ expansions from \eqref{Exp71g} reveals
\be \label{wsq}
w_1^2 = w_3^2 = a^{\frac35} r_h \tilde r_4^{-\frac85} =
\frac{4 a^\frac{18}{5}}{9 r_\theta^2  \tilde r_4^\frac85}\,.
\ee
On the other hand, from the UV perspective, matching the metric against the asymptotic expansion provided in \eqref{Exp77g} for AdS$_7^{UV}$ yields
\be \label{usq}
u_1^2 = u_2^2 = u_3^2 = \left(\frac{\ell r_0^3}{2 \tilde r_4^4}\right)^\frac13 = \left(\frac{a^3}{\tilde r_4^8}\right)^\frac15 r_0\,.
\ee
For the current scenario where $\k=0$, the renormalized free energy is computed using \eqref{freg2}
\begin{gather} \label{Fren0W}
	F_{ren}
	=  -\frac13 M_p^5 \ell_s r_4^4 V_6  w_1^4 w_3 =-\frac{2^5}{3^6} M_p^5  V_6  \frac{ \ell_s r_4^4}{r_\theta^5 \tilde r_4^4} a^9 \nn \\
	= -
	\frac{2^5}{3^9} M_p^5 V_6  \frac{ \ell_s r_4^4}{r_\theta^5 \tilde r_4^4} Q^3
	= -
	\frac{2^5\pi^3}{3^6} M_p^5  V_6 \frac{ \ell_s^{10} r_4^4}{r_\theta^5 \tilde r_4^4}  g_s^3 N^3\,.  \label{chk1}
\end{gather}
Since the original background is sourced by M$_5$-branes, the corresponding dual field theory is the 6D $\mathcal{N}=(2,0)$ super-conformal theory, where the free energy of $N$ coincident M$_5$-branes is known to scale proportionally to $N^3$. To confirm that our calculated renormalized free energy exactly matches the established results for this strongly-coupled 6D theory, we proceed with the following steps:

To successfully translate our geometric findings into physical field theory quantities, we need to set up the exact holographic dictionary linking the supergravity moduli with the thermodynamic parameters of the M$_5$-brane theory.

The dual theory's temperature is strictly derived from the surface gravity of the bulk black hole. By making the identification $\tau = r_\theta \theta$ for the physical Euclidean time, the Hawking temperature evaluated at the non-extremal horizon $r=r_h$ is given by
\begin{equation} \label{chkT}
	T = \frac{\kappa}{2\pi} = \frac{1}{4\pi} \lim_{r \to r_h} \sqrt{ \frac{(\partial_r g_{\tau\tau})^2}{g_{\tau\tau} g_{rr}} } = \frac{f'(r_h)}{4\pi} \left(\frac{a^3}{r_h^3}\right)^{-\frac{1}{2}} = \frac{3}{4\pi} \sqrt{\frac{r_h}{a^3}} \,,
\end{equation}
Plugging in the horizon condition from \eqref{7DWCS} leads to
\begin{equation} \label{chk2}
	T = \frac{1}{2\pi r_\theta} \,.
\end{equation}
In addition, the physical 5-dimensional spatial volume of the dual CFT, denoted as $V_5$, is assembled from the internal non-compact coordinates utilizing the UV scale factors. After integrating over the Euclidean time circle, we are left with the relation
\begin{equation} \label{chk3}
	2\pi V_5 = V_6 \ell_s r_4^4 \,.
\end{equation}
Lastly, we need to evaluate the 7-dimensional reduced Planck mass, defined as $M_p^5 \equiv (16\pi G_7)^{-1}$. The 11-dimensional Newton's constant is determined by the 11D Planck length $\ell_p$ via $16\pi G_{11} = (2\pi)^8 \ell_p^9$. By incorporating the standard string theory identity $\ell_p^9 = g_s^3 \ell_s^9$, we obtain $G_{11} = 16\pi^7 g_s^3 \ell_s^9$. Performing the Kaluza-Klein reduction over the internal 4-sphere, whose volume is $\text{Vol}(S^4) = \frac{8\pi^2}{3} \tilde r_4^4$, gives
\begin{equation}
	G_7 = \frac{G_{11}}{\text{Vol}(S^4)} = \frac{6\pi^5 g_s^3 \ell_s^9}{\tilde r_4^4} \quad \implies \quad M_p^5 = \frac{\tilde r_4^4}{96 \pi^6 g_s^3 \ell_s^9} \,. \label{chk4}
\end{equation}

Having constructed the holographic dictionary, we can now insert equations \eqref{chk2}, \eqref{chk3}, \eqref{chk4}, and \eqref{ch6} into the formula for the Euclidean action \eqref{chk1}
\begin{gather}
	S_E = \frac{2^6}{3^7} \pi^3 N^3 T^5 V_5 \,. \label{chk5}
\end{gather}

Applying the conventional thermodynamic identity that connects the thermal free energy with the Euclidean on-shell action, $F = -T S_E$, our calculation finally produces
\begin{equation} \label{chk6}
	F =- \frac{2^6 \pi^3}{3^7} N^3 T^6 V_5 \,.
\end{equation}
This result is in perfect agreement with the well-known large-$N$ limit of the free energy for the 6D $\mathcal{N}=(2,0)$ theory found in the literature \cite{Klebanov:1996un}. This exact match validates both our choice of proper coordinates and the applied holographic renormalization scheme.

\section{IR expansions in 7D}\label{7DIR}

In this section, we present the local asymptotic expansions of the background fields near the various IR end-points of the geometry. We express the scalar field $\o_1(y)$, the line element $ds^2$, and the scalar potential $V(y)$ in terms of the proper radial distance $y$. These expansions are essential for understanding the low-energy physics of the dual field theories, as they determine whether the geometry caps off (indicating a mass gap or confinement) or flows to an Anti-de Sitter region (indicating an IR conformal fixed point).

\paragraph{$\bullet\,$ W$^{IR}$ and MD$_2^{IR}$:} In these backgrounds, the geometry smoothly closes off at the origin $y=0$, where a specific internal cycle shrinks to zero size. The expansions of the scalar field $\o_1$, metric and potential are given below for the W$^{IR}$ end-point. The finite value of the scalar field at the origin is parameterized by $\phi_{ir}$. For the MD$_2^{IR}$ end-point one should replace $x_{11}\leftrightarrow\theta$ and $w_3\rightarrow w_2$
\begin{gather}
	\o_1(y) = \phi_{ir}  + \frac{1}{2} \l y^2 +\cdots\,,\label{Exp71f}
\end{gather}
\begin{gather}
	ds^2 = dy^2 + y^2 \left( 1 + \left( \frac{1}{10} V_{ir} - \frac{2 \k}{w_1^2 r_4^2} \right) y^2\right)d\theta^2
	\nn \\
	+ w_1^2 \left( 1 - \left(\frac{1}{10} V_{ir} - \frac{3\k}{2 w_1^2 r_4^2} \right) y^2\right) ds_4^2
	+ w_3^2 \ell_s^2 \left( 1 - \frac{1}{10} V_{ir} y^2 \right)dx_{11}^2+\cdots\,,\label{Exp71g}
\end{gather}
\begin{gather}
	V(y) = V_{ir} + \l^2 y^2 +\cdots \,,
	\nn \\
	V_{ir} = -\frac{1}{2} e^{-4 \sqrt{\frac{2}{5}} \phi_{ir}} \left( \frac{24}{\tilde r_4^2} e^{\sqrt{\frac{5}{2}} \phi_{ir}} - \frac{Q^2}{\tilde r_4^8} \right)\sp
	\l = \sqrt{\frac{2}{5}} e^{-4 \sqrt{\frac{2}{5}} \phi_{ir}} \left( \frac{9}{\tilde r_4^2} e^{\sqrt{\frac{5}{2}} \phi_{ir}} - \frac{Q^2}{\tilde r_4^8} \right)\,.
	\label{Exp71V}
\end{gather}
Here, the vanishing of the $d\theta^2$ component defines the smooth capping-off mechanism that naturally truncates the deep IR region.

\paragraph{$\bullet\,$ D$_5^{IR}$:} Similarly, for the D$_5^{IR}$ configuration, the space smoothly ends at $y=0$. However, in this case, the internal four-dimensional cycle $d\Omega_4^2$ (this solution exists only for $\k=1$) shrinks to zero size.
The local expansions take the form:
\begin{gather}
	\o_1(y) = \phi_{ir} + \sqrt{\frac{1}{10}} \l y^2 +\cdots \,,\label{Exp73f}
\end{gather}
\begin{gather}
	ds^2 = dy^2 + y^2 \left( 1 - \frac{1}{100} V_{ir} y^2 \right) d\Omega_4^2 \nn \\
	+ w_2^2 \left( 1 - \frac{1}{25} V_{ir} y^2 \right) r_\theta^2 d\theta^2
	+ w_3^2 \left( 1 - \frac{1}{25} V_{ir} y^2 \right) \ell_s^2 dx_{11}^2 +\cdots\,, \label{Exp73g}
\end{gather}
\begin{gather}
	V(y) = V_{ir} + \l^2 y^2 +\cdots \,,
	\nn \\
	V_{ir} = -\frac{1}{2} e^{-4 \sqrt{\frac{2}{5}} \phi_{ir}} \left( \frac{24}{\tilde r_4^2} e^{\sqrt{\frac{5}{2}} \phi_{ir}} - \frac{Q^2}{\tilde r_4^8} \right)\sp
	\lambda = \frac{2}{5} e^{-4 \sqrt{\frac{2}{5}} \phi_{ir}} \left( \frac{9}{\tilde r_4^2} e^{\sqrt{\frac{5}{2}} \phi_{ir}} - \frac{Q^2}{\tilde r_4^8} \right)\,.\label{Exp73V}
\end{gather}

\paragraph{$\bullet\,$ AdS$_{3,4}^{IR}$:} Unlike the capping-off cases above, this end-point corresponds to a true conformal fixed point in the deep infrared ($y \to -\infty$). This is a solution to the equations of motion when $\k=-1$. The leading pieces of the metric precisely form an Anti-de Sitter geometry with characteristic radius $\ell$. The sub-leading exponential terms act as perturbations driven by the integration constants $S_1$ and $S_2$, which dynamically map to irrelevant operator deformations in the dual holographic RG flow.
\begin{gather}
	\o_1(y) = \phi_{ir} + S_2 e^{\frac{4 y}{\ell}} +\cdots \,,\label{Exp74f}
\end{gather}
\begin{gather}
	ds^2 = dy^2+ e^{\frac{2 y}{\ell}} \left( 1 + \frac{\delta_1-16}{8}  S_1 e^{\frac{ \delta_1 y}{8 \ell}}\right) \left(w_2^2 r_\theta^2 d\theta^2+ w_3^2 \ell_s^2 dx_{11}^2\right)\nn \\
	+\frac{3 \ell^2}{2} \left( 1 + S_1 e^{\frac{ \delta_1 y}{8 \ell}}  \right) dH_4^2  +\cdots\,, \label{Exp74g}
\end{gather}
\begin{gather}
	V(y) = -\frac{10}{\ell^2} +\cdots = V_{min}+\cdots \,,\label{Exp74V}
\end{gather}
where $V_{min}$ is the global minimum of the potential stabilizing the vacuum, as given in \eqref{vmin}. The background parameters relate to the AdS radius $\ell$ and the scaling dimension $ \delta_1$ via
\be\label{del1}
\phi_{ir} = \frac{2}{3} \sqrt{10} \log \frac{\sqrt{3} \ell}{2\tilde r_4} =\sqrt{\frac25}\log\frac{Q^2}{9\tilde r_4^6} \sp
\delta_1=8(\sqrt{5}-1)\,.
\ee

\paragraph{$\bullet\,$ AdS$_7^{IR}$:} This case also manifests as a geometric fixed point, giving rise to an AdS$_7$ background that is dual to a six-dimensional IR conformal field theory.  This is a solution to the equations of motion when the four dimensional slice is flat $\k=0$. The perturbation parameterized by $S_1$ governs the departure from the exact AdS geometry as one moves towards the UV, encoding the dynamics of the scalar operators evaluated on the vacuum. The respective fields expand as
\begin{gather}
	\o_1(y) = \phi_{ir} +  S_1 e^{\frac{6 y}{\ell}} -\frac{11}{4\sqrt{10}} S_1^2 e^{\frac{12 y}{\ell}} +\cdots \,,\label{Exp75f}
\end{gather}
\begin{gather}
	ds^2 = dy^2 +e^{\frac{2 y}{\ell}} \left( 1 - \frac{1}{20} S_1^2 e^{\frac{12 y}{\ell}}  \right) \left(w_1^2 r_4^2 dR_4^2 + w_2^2 r_\theta^2 d\theta^2
	+ w_3^2 \ell_s^2 dx_{11}^2 \right) +\cdots\,, \label{Exp75g}
\end{gather}
\begin{gather}
	V(y) = -\frac{30}{\ell^2} +\cdots = V_{min}+\cdots\,,\label{Exp75V}
\end{gather}
where $V_{min}$ is again the extremum of the potential given in \eqref{vmin}. The relation between the dilaton zero-mode $\phi_{ir}$, the charge $Q$, and the AdS length scale $\ell$ takes the constrained form
\be\label{f75}
\phi_{ir} = \frac{2}{3} \sqrt{10} \log \frac{\ell}{2\tilde r_4} =\sqrt{\frac25}\log\frac{Q^2}{9\tilde r_4^6}\,.
\ee
These distinct IR behaviors confirm that the system possesses a rich phase structure at low energies, characterized by the interplay between smoothly gapped confining backgrounds and scale-invariant AdS vacua.

\section{UV expansions in 7D}\label{7DUV}

In this section, we present the local asymptotic expansions of the background fields near the various UV boundaries of the geometry. We again express the scalar field $\o_1(y)$, the line element $ds^2$, the scalar potential $V(y)$, in terms of the proper radial distance $y$. These expansions are essential for understanding the high-energy physics of the dual field theories, characterizing the UV completions of the holographic RG flows.

\paragraph{$\bullet\,$ AdS$_7^{UV}$:} This case manifests as an asymptotic geometric fixed point, giving rise to an AdS$_7$ background that is dual to a six-dimensional UV conformal field theory. The departure from the exact AdS geometry as one moves towards the IR is parameterized by a set of constants $C_1$, $C_2$, and $C_3$, which are fully determined by the 10-dimensional parameters. The respective fields expand as
\begin{gather}
	\o_1(y) = \phi_{uv} + C_3 e^{-\frac{12 y}{\ell}} +\cdots \,,\label{Exp77f}
\end{gather}

\begin{gather}
	ds^2 = dy^2 + u_1^2 e^{\frac{2y}{\ell}}\Bigg(1 - \frac{9}{20} \omega e^{-\frac{2 y}{\ell}} + \frac{9}{400} \omega^2 e^{-\frac{4 y}{\ell}} + \left( C_1 + \frac{9}{800}\omega^3 \, \frac{y}{\ell} \right)e^{-\frac{6 y}{\ell}} \Bigg) ds_{4}^2 \nn \\
	+ u_2^2 e^{\frac{2y}{\ell}} \Bigg( 1 + \frac{3}{10} \omega e^{-\frac{2 y}{\ell}}+ \frac{63}{800} \omega^2 e^{-\frac{4 y}{\ell}} + \left( C_2 - \frac{9}{400}\omega^3 \, \frac{y}{\ell}\right) e^{-\frac{6 y}{\ell}} \Bigg) r_\theta^2 d\theta^2 \nn \\
	+ u_3^2 e^{\frac{2y}{\ell}}\Bigg( 1 + \frac{3}{10} \omega e^{-\frac{2 y}{\ell}}+ \frac{63}{800} \omega^2 e^{-\frac{4 y}{\ell}}
	-\left( 4 C_1 + C_2 - \frac{9}{160}\omega^3 + \frac{9}{400}\omega^3 \, \frac{y}{\ell} \right) e^{-\frac{6 y}{\ell}} \Bigg) \ell_s^2 dx_{11}^2\nn \\
	+\cdots\,,\label{Exp77g}
\end{gather}
where
\be\label{om}
\omega = \frac{\k\ell^2}{u_1^2 r_4^2}\,.
\ee

The physical volumes of the pieces of the boundary 6 dimensional manifold $S_{\theta}\times S_{11}\times M_4$ are
\be \label{PV}
R_{\theta}=r_{\theta}{u_2}
\sp
R_{11}={u_3}\ell_s
\sp
R_4 ={u_1} r_4\,.
\ee

The potential to leading term is
\begin{gather}
	V(y) = -\frac{30}{\ell^2} +\cdots = V_{min}+\cdots \,,\label{Exp77V}
\end{gather}
where $V_{min}$ is again the extremum of the potential, and the dilaton zero-mode $\phi_{uv}$ takes the constrained form
\be\label{f77}
\phi_{uv} = \frac{2}{3} \sqrt{10} \log \frac{\ell}{2\tilde r_4} =\sqrt{\frac25}\log\frac{Q^2}{9 \tilde r_4^6}\,.
\ee
From this we obtain that
\be\label{l77}
\frac{\ell}{2}=\left(\frac{Q^2}{9\tilde r_4^\frac83}\right)^{\frac{3} {10}}\,.
\ee

\paragraph{$\bullet\,$ AdS$_{3,4}^{UV}$:} Here, the geometry asymptotically approaches a true conformal boundary in the deep ultraviolet ($y \to \infty$).  This is a solution to the equations of motion when $\k=-1$. The leading pieces of the metric form an AdS geometry with characteristic radius $\ell$. The sub-leading exponential terms act as perturbations driven by the integration constants $C_1, C_2$, and $C_3$, which dynamically map to (ir)relevant operator deformations in the dual holographic RG flow
\begin{gather}
	\o_1(y) = \phi_{uv} + C_3 e^{-\frac{6 y}{\ell}} +\cdots \,,\label{Exp76f}
\end{gather}
\begin{gather}
	ds^2 = dy^2 + u_2^2 e^{\frac{2y}{\ell}} \Bigg(1+C_2 e^{-\frac{2 y}{\ell}}+\frac{1}{4} C_2^2 e^{-\frac{4 y}{\ell}}-\frac{1}{8} ( \delta_2 +16) C_1 e^{-\frac{\delta_2  y}{8 \ell}}\nn \\
	+\frac{1}{352} (39 \delta_2 +640) C_1^2 e^{-\frac{\delta_2  y}{4 \ell}}-4 C_1 C_2 e^{-\frac{( \delta_2 +16) y}{8 \ell}}\Bigg) r_\theta^2 d\theta^2
	\nn \\
	+ u_3^2 e^{\frac{2y}{\ell}} \Bigg(1-C_2 e^{-\frac{2 y}{\ell}}-\frac{1}{8} ( \delta_2 +16) C_1 e^{-\frac{ \delta_2  y}{8 \ell}}+\frac{1}{4} C_2^2 e^{-\frac{4 y}{\ell}}
	\nn \\
	+\frac{1}{352} (39  \delta_2 +640) C_1^2 e^{-\frac{ \delta_2  y}{4 \ell}}+4 C_1 C_2 e^{-\frac{( \delta_2 +16) y}{8 \ell}}\Bigg) \ell_s^2 dx_{11}^2
	\nn \\
	+\frac{3\ell^2}{2}\left(1+ C_1 e^{-\frac{ \delta_2 y}{8 \ell}} + \frac{1}{176} (80+9 \delta_2)C_1^2 e^{-\frac{\delta_2 y}{4 \ell}}\right) dH_4^2+\cdots\,. \label{Exp76g}
\end{gather}
\begin{gather}
	V(y) = -\frac{10}{\ell^2} +\cdots = V_{min}+\cdots \,,\label{Exp76V}
\end{gather}
where the background parameters relate to the AdS radius $\ell$ or charge $Q$  via
\be\label{f76}
\phi_{uv} = \frac{2}{3} \sqrt{10} \log \frac{\sqrt{3} \ell}{2\tilde r_4} =\sqrt{\frac25}\log\frac{Q^2}{9\tilde r_4^6} \sp \delta_2=8(\sqrt{5}+1)\,.
\ee

\paragraph{$\bullet\,$ MF$^{UV}$:} Unlike the conformal asymptotic cases above, this ultraviolet boundary exhibits a distinct power-law scaling behavior instead of an exponential profile. This corresponds to a non-conformal UV completion, where the running of the scalar field heavily modifies the asymptotics. The expansions for the fields take the form
\begin{gather}
	e^{2\o_1(y)} = \left(\frac{y}{\ell}\right)^{\frac{4\sqrt{10}}{3}}\left(1-\frac{5}{18}\sqrt{\frac52}\frac{Q^2}{\tilde r_4^6} \left(\frac{y}{\ell}\right)^{-\frac{10}{3}}+\cdots\right) \,, \label{Exp76a}
\end{gather}
\begin{gather}
	ds^2 = dy^2 + \left(\frac{y}{\ell}\right)^2 \left(1+\frac{1}{12}\frac{Q^2}{\tilde r_4^6} \left(\frac{y}{\ell}\right)^{-\frac{10}{3}}+\cdots\right) \tilde r_4^2 d\Omega_4^2
	\nn \\
	+ \left(\frac{y}{\ell}\right)^{\frac89}\left(1-\frac{2}{9}\frac{Q^2}{\tilde r_4^6} \left(\frac{y}{\ell}\right)^{-\frac{10}{3}}+\cdots\right)\left( u_2^2 r_\theta^2  d\theta^2 + u_3^2 \ell_s^2 dx_{11}^2 \right)\,, \label{Exp76b}
\end{gather}
\begin{gather}
	V(y) = -\frac{12\z^2}{ y^{2}}+\cdots\,,\label{Exp76c}
\end{gather}
where
\be\label{Exp76d}
\ell = \z \tilde r_4 \sp \z = \frac{5}{9}\sqrt{\frac{7}{3}}\,.
\ee

\paragraph{$\bullet\,$ F$^{UV}$:} The F$^{UV}$ configuration represents another variant of a non-conformal geometry at large $y$.  This is solution exists just when $\k=0$. The fields and geometry diverge with related power laws. The local expansions read
\begin{gather}
	e^{2\o_1(y)} = \left(\frac{y}{\ell}\right)^{\frac{4\sqrt{10}}{3}}\left(1-\frac{13}{126}\sqrt{\frac52}\frac{Q^2}{\tilde r_4^6} \left(\frac{y}{\ell}\right)^{-\frac{10}{3}}+\cdots\right) \,,\label{Exp77a}
\end{gather}
\begin{gather}
	ds^2 =dy^2 + \left(\frac{y}{\ell}\right)^{\frac89} \left(1-\frac{1}{63}\frac{Q^2}{\tilde r_4^6} \left(\frac{y}{\ell}\right)^{-\frac{10}{3}}+\cdots\right)\left( u_1^2 r_4^2 dR_4^2+u_2^2 r_\theta^2 d\theta^2 + u_3^2 \ell_s^2 dx_{11}^2\right)\,, \label{Exp77b}
\end{gather}
\begin{gather}
	V(y) = -\frac{12\z^2}{ y^{2}}+\cdots\,,\label{Exp77c}
\end{gather}
where
\be\label{Exp77d}
\ell = \z \tilde r_4 \sp \z = \frac{5}{9}\,.
\ee

These diverse UV behaviors illustrate the rich set of possible high-energy completions for the system, ranging from scale-invariant conformal boundaries to highly non-trivial flat geometries.

\section{On-shell action and free energy: General case}
\label{onshG}

We consider a $(d+1)$-dimensional geometry supported by a scalar field $\varphi(u)$, where the metric is written as a warped product of $n$ Einstein manifolds. The radial coordinate $u$ parameterizes the holographic direction, while each factor space is characterized by its own scale factor $A_i(y)$ and dimension $d_i$. The ansatz takes the form
\begin{equation}
	\varphi=\varphi(y) \sp
	ds^2=g_{\mu\nu}dx^\mu dx^\nu =dy^2+\sum_{i=1}^{n}e^{2A_i(y)}
	\zeta^{(i)}_{\alpha_i\beta_i} dx^{\alpha_i}dx^{\beta_i}\,.
	\label{gen1}
\end{equation}

The hyper-surfaces at constant $u$ are therefore direct products of $n$ Einstein manifolds. The $i$-th factor is endowed with the metric
$\zeta^{(i)}_{\alpha_i\beta_i}$,
has dimension $d_i$, and is described by coordinates
$x^{\alpha_i}$ with $\alpha_i=1,\ldots,d_i$.

For each Einstein manifold, the Ricci tensor is proportional to the metric,
\begin{equation}	
	R^{(\zeta_i)}_{\mu\nu} = \kappa_i\,\zeta^{(i)}_{\mu\nu}
	\sp
	R^{(\zeta_i)}=d_i\,\kappa_i\,,	\label{gen2}
\end{equation}
where $\kappa_i$ denotes the constant curvature scale of the $i$-th manifold (no sum over $i$). The dimensions satisfy
\begin{equation}
	\sum_{i=1}^{n} d_i=d\,.
	\label{gen3}
\end{equation}

In the case of maximally symmetric factor spaces, the curvature scale is given by
\begin{equation}
	\kappa_i=
	\begin{cases}
		\dfrac{d_i-1}{\alpha_i^{\,2}}\sp & dS_{d_i}\ \text{or}\ S^{d_i},\\[3pt]
		\quad 0 \sp & \mathcal{M}_{d_i}\,, \\[3pt]
		-\dfrac{d_i-1}{\alpha_i^{\,2}} \sp & AdS_{d_i}\,,
	\end{cases}
	\label{gen4}
\end{equation}
where $\alpha_i$ denotes the curvature radius of the corresponding maximally symmetric space.

In this section, we evaluate the on-shell action and the free energy for this product of Einstein manifolds model. Building upon the geometric setup above, the bulk constitutes a $(d+1)$-dimensional theory.

The non-trivial components of Einstein's equations are
\begin{gather}
	\left(\sum_{k=1}^n d_k A'_k\right)^2 - \sum_{k=1}^n d_k {A'_k}^2 - \sum_{k=1}^n e^{-2A_k} R^{(\zeta_k)} - \frac{1}{2}{\varphi'}^2 + V = 0\,,\label{eqg1} \\
	2\left(1 - \frac{1}{d}\right) \sum_{k=1}^n d_k A''_k + \frac{1}{d} \sum_{i,j=1}^n d_i d_j (A'_i - A'_j)^2 + \frac{2}{d} \sum_{k=1}^n e^{-2A_k}  R^{(\zeta_k)}  + {\varphi'}^2 = 0\,,\label{eqg2} \\
	A''_i + A'_i \sum_{k=1}^n d_k A'_k - \frac{1}{d_i} e^{-2A_i}  R^{(\zeta_i)}  = A''_j + A'_j \sum_{k=1}^n d_k A'_k - \frac{1}{d_j} e^{-2A_j}  R^{(\zeta_j)} \,.  \,\, i \neq j\,. \label{eqg3}
\end{gather}
The Klein-Gordon equation reads
\begin{equation}
	\varphi'' + \left(\sum_{k=1}^n d_k A'_k\right) \varphi' - \partial_\f V = 0 \,. \label{eqg4}
\end{equation}

We begin with the $(d+1)$-dimensional bulk action in the presence of the Gibbons-Hawking-York (GHY) boundary term,
\begin{equation}
	S_{d+1} = M_p^{d-1}\int dy \, d^dx \sqrt{g} \left( R - \frac{1}{2} {\varphi'}^2 - V(\varphi) \right) + S_{\text{GHY}} \,.
	\label{gen5}
\end{equation}
To evaluate the on-shell action analytically, we first find an expression for the on-shell Ricci scalar $R$. By taking the trace of the $(d+1)$-dimensional Einstein equations, the Ricci scalar simplifies exactly to
\begin{equation}\label{gen6}
	R = \frac{1}{2} {\varphi'}^2 + \frac{d+1}{d-1} V(\varphi) \,.
\end{equation}
Substituting this back into the action \eqref{gen5}, we observe that the kinetic term for the scalar field precisely cancels out, leaving the bulk on-shell action proportional solely to the potential
\begin{equation}
	S_{\text{on-shell}} = \frac{2}{d-1}  M_p^{d-1} V_d  \int_{y_{\text{IR}}}^{y_{\text{UV}}} dy \,  e^{Y(y)} V(\varphi) + S_{\text{GHY}} \,,	
	\label{gen7}
\end{equation}
where
\be \label{gen8}
V_d = \int d^d x \prod_{i=1}^n \sqrt{\zeta^{(i)}}\,,
\ee
is the volume of the $d$-dimensional transverse slices, and the volume function is defined as
\be \label{gen9}
Y(y) = \sum_{i=1}^n d_i A_i(y)\,.
\ee

Next, we express the scalar potential $V(\varphi)$ entirely in terms of the metric scale factors by combining the Einstein equations \eqref{eqg1} and \eqref{eqg2}. We start by expanding the cross-term in \eqref{eqg2} i.e.,
\begin{equation}  \label{gen10}
	\frac{1}{d} \sum_{i,j=1}^n d_i d_j (A'_i - A'_j)^2 = 2 \sum_{k=1}^n d_k {A'_k}^2 - \frac{2}{d} {Y'}^2 \,.
\end{equation}
Substituting this back into \eqref{eqg2} yields
\begin{equation}  \label{gen11}
	2 \left(\frac{d-1}{d}\right) {Y''} + 2 \sum_{k=1}^n d_k {A'_k}^2 - \frac{2}{d} {Y'}^2 + \frac{2}{d} \sum_{k=1}^n e^{-2A_k}  R^{(\zeta_k)}  + {\varphi'}^2 = 0 \,.
\end{equation}
Now, we add twice the \eqref{eqg1} to the equation above to find
\begin{equation}  \label{gen12}
	2 \left(\frac{d-1}{d}\right) \left( {Y''} + {Y'}^2 \right) - 2 \left(\frac{d-1}{d}\right) \sum_{k=1}^n e^{-2A_k}  R^{(\zeta_k)}  + 2V(\varphi) = 0 \,.
\end{equation}
Consequently,
\begin{equation}  \label{gen13}
	e^Y V(\varphi) =\frac{d-1}{d}\left( - \left(e^Y Y'\right)'+ e^{Y}  \sum_{k=1}^n e^{-2A_k}  R^{(\zeta_k)} \right)\,.
\end{equation}
Inserting \eqref{gen13} into the on-shell action \eqref{gen7}, the action splits into a bulk curvature integral and a total derivative boundary term
\begin{equation}  \label{gen14}
	S_{\text{on-shell}} = \frac{2}{d} M_p^{d-1} V_d \int_{y_{\text{IR}}}^{y_{\text{UV}}} dy \, e^Y \left( \sum_{k=1}^n e^{-2A_k}  R^{(\zeta_k)}  \right) - \frac{2}{d} M_p^{d-1} V_d \left[ e^Y Y' \right]_{y_{\text{IR}}}^{y_{\text{UV}}} + S_{\text{GHY}} \,.
\end{equation}
The Gibbons-Hawking-York term at the UV boundary is given by the trace of the extrinsic curvature $K = Y'$
\begin{equation}  \label{gen15}
	S_{\text{GHY}} = 2 M_p^{d-1} \int d^dx \sqrt{g_d} \, K = 2 M_p^{d-1} V_d \left[ e^Y Y' \right]^{y_{\text{UV}}} \,.
\end{equation}
We add $S_{\text{GHY}}$ to the bulk action to obtain
\begin{equation}
	S_{\text{on-shell}} = M_p^{d-1} V_d \left( \frac{2}{d} \int_{y_{\text{IR}}}^{y_{\text{UV}}}\!\!\!\! dy e^Y \sum_{k=1}^n e^{-2A_k}  R^{(\zeta_k)} \! + \! \frac{2(d-1)}{d} \left[ e^Y Y' \right]^{y_{\text{UV}}} \!- \! \frac{2}{d} \left[ e^Y Y' \right]_{y_{\text{IR}}} \right).
	\label{gen16}
\end{equation}

To evaluate the remaining bulk curvature integral analytically, we introduce an auxiliary potential function $U_k(y)$ for each Einstein manifold that has non-zero curvature. Each $U_k$ is defined as the solution to the following first-order differential equation
\begin{equation}  \label{gen17}
	\left( Y' - 2 A'_k \right) U_k + U'_k = -1 \,.
\end{equation}
The equation above, allows us to evaluate the integral directly as a pure boundary term
\begin{equation} \label{gen18}
	\int_{y_{\text{IR}}}^{y_{\text{UV}}} dy \, e^{Y-2A_k}  R^{(\zeta_k)}  = - \left[  R^{(\zeta_k)}  e^{Y-2A_k} U_k \right]_{y_{\text{IR}}}^{y_{\text{UV}}} \,.
\end{equation}

The free energy of the boundary QFT is defined as $F = -S_{\text{on-shell}}$. Substituting our evaluated integral into \eqref{gen16}, we obtain the exact unregularized free energy expressed purely in terms of the boundary values of the metric and the auxiliary fields $U_k$
\begin{equation} \label{Freeg}
	F = M_p^{d-1} V_d \left( \frac{2}{d} \sum_{k=1}^n  R^{(\zeta_k)}  e^{Y-2A_k} U_k \Big|_{y_{\text{IR}}}^{y_{\text{UV}}} - \frac{2(d-1)}{d} e^Y Y' \Big|^{y_{\text{UV}}} + \frac{2}{d} e^Y Y' \Big|_{y_{\text{IR}}} \right) \,.
\end{equation}

\section{IR contribution to free energy}\label{IRFE}

The total free energy \eqref{FE1} contains contributions evaluated at the UV and IR boundaries,
\begin{equation}\label{Fsum}
	F = F_{\text{UV}} + F_{\text{IR}} \,,
\end{equation}
where the IR contribution is given by the terms evaluated at the lower boundary $y = y_{\text{IR}}$,
\begin{equation}
	F_{\text{IR}} = M_p^5\, r_\theta \ell_s r_4^4 V_6 \left( - \frac{4\kappa}{r_4^2} e^{Y-2A} U - \frac{1}{3} e^Y Y' \right)_{y = y_{\text{IR}}} \,.\label{FIR1}
\end{equation}
We analyze this contribution for five distinct classes of IR boundary conditions by expanding the auxiliary function $U(y)$ determined by \eqref{Ueq} and evaluating the terms explicitly.

\subsubsection*{$\bullet$  (W$^{IR}$, MD$_2^{IR}$)}
For regular IR end-points of the Witten type, located at the origin $y \to 0$, the metric functions near the origin is given in \eqref{Exp71g}. The solution to the differential equation for $U(y)$ in \eqref{Ueq} admits a series expansion of the form
\begin{equation}\label{UW}
	U(y) = \frac{u_{ir}}{y} - \frac{1}{10} \left( 5 + \frac{5\kappa u_{ir}}{w_1^2 r_4^2} - 3 u_{ir} V_{ir} \right) y + \mathcal{O}(y^2) \,,
\end{equation}
where $u_{ir}$ is an integration constant and $V_{ir}$ is defined in \eqref{Exp71V}. Evaluating the boundary terms in \eqref{FIR1} as $y \to 0$, we find non-vanishing limits
\begin{equation}\label{ey1}
	e^Y Y' \Big|_{y \to 0} = \frac{w_1^4 w_3}{r_\theta} \sp e^{Y-2A} U \Big|_{y \to 0} = \frac{w_1^2 w_3}{r_\theta} u_{ir} \,.
\end{equation}
Substituting these into the free energy expression \eqref{FIR1} yields
\begin{equation}\label{FIRW}
	F_{\text{IR}} = - M_p^5\, r_\theta \ell_s r_4^4 V_6  \left(  \frac{4\kappa}{r_4^2} \frac{w_1^2 w_3}{r_\theta} u_{ir} +\frac13  \frac{w_1^4 w_3}{r_\theta}  \right) \,.
\end{equation}
By choosing the integration constant associated with the auxiliary potential such that $u_{ir} = 0$, the first term above vanishes; however, an IR contribution remains
\be \label{Fir0}
F^{W}_{\text{IR}} =  - \frac13 M_p^5 \ell_s r_4^4 V_6  w_1^4 w_3  \,.
\ee
A similar expression is obtained for solutions with MD$_2^{IR}$ IR end-points
\be \label{Fir0MD}
F^{\text{MD}}_{\text{IR}} =  - \frac13 M_p^5 r_\theta r_4^4 V_6  w_1^4 w_2  \,.
\ee
We use the expressions above, to compute the free energy numerically for solutions with W$^{IR}$ or MD$_2^{IR}$ end-points.

It is worth noting that, for $\k \neq 0$, one can instead choose the boundary condition $u_{ir}=-\frac{1}{12\kappa} r_4^2 w_1^2$, in which case the IR contribution to the free energy vanishes. We adopt this boundary condition when using the free energy for analytical computations. The physical properties of the solutions are independent of this choice of boundary condition.

\subsubsection*{$\bullet$ D$_5^{IR}$}
For geometries with D$_5^{IR}$ end-point, the origin is again at $y \to 0$, and the metric is given in \eqref{Exp73f}. The expansion for $U(y)$ takes the form
\begin{equation}\label{UyD}
	U(y) = \frac{u_{ir}}{y^2} + \frac{V_{ir} u_{ir}}{20} - \frac{1}{3}y + \mathcal{O}(y^2) \,.
\end{equation}
In this case, the derivative of the volume term vanishes at the origin, whereas the other term gives a finite contribution proportional to $u_{ir}$
\begin{equation}\label{eyD}
	e^Y Y' \Big|_{y \to 0} = 0 \sp  e^{Y-2A} U \Big|_{y \to 0} = \frac{1}{r_4^2}  w_2 w_3  u_{ir} \,.
\end{equation}
The IR contribution to the free energy evaluates to
\begin{equation}\label{FirD}
	F_{\text{IR}} = - M_p^5\, r_\theta \ell_s r_4^4 V_6 \frac{4}{r_4^4} w_2 w_3  u_{ir} \,.
\end{equation}
We can again set $F_{\text{IR}} = 0$ by simply imposing the regular boundary condition $u_{ir} = 0$.

\subsubsection*{$\bullet$ AdS$_{3,4}^{IR}$}
For solution with the AdS$_{3,4}^{IR}$ end-point, the IR coordinate extends to $y \to -\infty$. The fields approach their fixed point values exponentially, \eqref{Exp74f}. The solution for $U(y)$ behaves as
\begin{equation}\label{UyA34}
	U(y) = -\frac{\ell}{2} + \frac{S_1 (\delta_1 -8) \delta_1  \ell}{16 (\delta_1 +16)}e^{\frac{\delta_1 y}{8\ell}}+\mathcal{O}\left(e^{\frac{\delta_1 y}{4\ell}}\right) \,.
\end{equation}
Evaluating terms in \eqref{FIR1}, we observe that both decay exponentially in the deep IR
\begin{equation}\label{eyA34}
	e^Y Y' \sim  e^{2y/\ell} \to 0 \,, \qquad e^{Y-2A} U \sim  e^{2y/\ell} \to 0 \,.
\end{equation}
Therefore, there is no contribution to free energy from the IR side, i.e.  $F_{\text{IR}} = 0$.

\subsubsection*{$\bullet$ AdS$_7^{IR}$}
Lastly, when one has an AdS$_7^{IR}$ end-point, the coordinate similarly goes to $y \to -\infty$ and the geometric factors are given by  \eqref{Exp75f}. The expansion for $U(y)$ is given by
\begin{equation}\label{Uy7}
	U(y) = -\frac{\ell}{4} + \mathcal{O}\left(e^{\frac{12y}{\ell}}\right) \,.
\end{equation}
Once again, evaluating the free energy terms yields purely exponential decay,
\begin{equation} \label{f7ir}
	e^Y Y' \sim  e^{6y/\ell} \to 0 \sp e^{Y-2A} U \sim e^{4y/\ell} \to 0 \,.
\end{equation}
Since all relevant terms vanish as $y \to -\infty$, the IR contribution naturally evaluates to zero, $F_{\text{IR}} = 0$.

\section{The holographic energy-momentum tensor: \\  AdS$_7^{UV}$  boundary}\label{HEMT}

To compute the boundary energy-momentum tensor $\langle T_{ij} \rangle$ for the 6-dimensional boundary CFT, we utilize the framework of Holographic Renormalization developed in \cite{deHaro:2000vlm}.

The standard Fefferman-Graham (FG) metric for a $(6+1)$-dimensional bulk is expanded near the conformal boundary ($\rho \to 0$) as
\begin{equation}\label{FGM1}
	d\bar{s}_7^2 = \frac{\ell^2}{4\rho^2} d\rho^2 + \frac{1}{\rho} g_{ij}(x, \rho) dx^i dx^j \,,
\end{equation}
where the boundary metric expansion takes the form
\begin{equation} \label{FGM2}
	g_{ij}(x, \rho) = g_{(0)ij} + \rho g_{(2)ij} + \rho^2 g_{(4)ij} + \rho^3 g_{(6)ij} + \rho^3 \log(\rho) h_{(6)ij} + \mathcal{O}(\rho^4) \,.
\end{equation}
Comparing the radial line element to our ansatz \eqref{ansatz7D}, we find the exact coordinate transformation
\begin{equation}\label{rho}
	e^{-\frac{2y}{\ell}} = \rho \,.
\end{equation}
Before proceeding with the metric, we note the scalar field expansion \eqref{Exp77f} in the Fefferman-Graham radial coordinate becomes $\o_1(\rho) = \phi_0 + C_3 \rho^6$. Because Fefferman-Graham terms governing the stress tensor appear at order $\mathcal{O}(\rho^3)$, the scalar field falloff ($\Delta = 12$) is too rapid to back-react on the leading boundary energy-momentum tensor. We may therefore evaluate the stress tensor using the pure metric equations, see more details in next subsection.

Substituting $\rho$ into the metric expansion \eqref{Exp77g}, we can systematically read off the Fefferman-Graham tensors. The background boundary metric takes a block-diagonal product form,
\begin{equation}
	ds_{(0)}^2 = g_{(0)ij} dx^i dx^j = u_1^2 ds_4^2 + u_2^2 r_\theta^2 d\theta^2 + u_3^2 \ell_s^2 dx_{11}^2 \,.\label{BKG}
\end{equation}
By matching order by order in $\rho$, the sub-leading coefficients $g_{(2)ij}$, $g_{(4)ij}$, and $g_{(6)ij}$ are also found to be diagonal in this basis. We obtain
\begin{equation}
	\begin{gathered}
		g_{(2)ij}=
		\begin{pmatrix}
			-\frac{9 \kappa \ell^2}{20 r_4^2}\zeta_{\mu\nu} & 0 & 0\\
			0 & \frac{3\kappa \ell^2 u_2^2 }{10 u_1^2}\frac{ r_\theta^2}{ r_4^2} & 0\\
			0 & 0 & \frac{3\kappa \ell^2  u_3^2}{10 u_1^2}\frac{ \ell_s^2}{ r_4^2}
		\end{pmatrix}
		\\[3mm]
		g_{(4)ij}=
		\begin{pmatrix}
			\frac{9\kappa^2 \ell^4}{400 u_1^2 }\frac{1}{r_4^2}\zeta_{\mu\nu} & 0 & 0\\
			0 & \frac{63\kappa^2 \ell^4 u_2^2}{800 u_1^4}  \frac{r_\theta^2}{r_4^4}& 0\\
			0 & 0 & \frac{63\kappa^2 \ell^4 u_3^2}{800 u_1^4}  \frac{\ell_s^2}{ r_4^4}
		\end{pmatrix},
		\\[3mm]
		g_{(6)ij}=
		\begin{pmatrix}
			C_1 u_1^2 \zeta_{\mu\nu} & 0 & 0\\
			0 & C_2 u_2^2 r_\theta^2 & 0\\
			0 & 0 & \left(-4C_1-C_2+\frac{9\kappa^3\ell^6 }{160 u_1^6 }\frac{R_{11}^3}{R_4^6}\right) u_3^2 \ell_s^2
		\end{pmatrix}.
	\end{gathered}\label{gTen}
\end{equation}

With the Fefferman-Graham expansion determined up to $\mathcal{O}(\rho^3)$, we can compute the boundary stress tensor. According to the holographic renormalization prescription, the regularized holographic energy-momentum tensor for an even-dimensional boundary ($d=6$) is governed by the $g_{(6)ij}$ coefficient, accompanied by specific anomaly and counter-term contributions constructed from the lower-order metric terms. It is given by
\begin{equation} \label{ExpT1}
	\langle T_{ij} \rangle = \frac{6}{\ell} M_p^5 \left( g_{(6)ij} - A_{(6)ij} + \frac{1}{24} S_{ij} \right) \,,
\end{equation}
where the term $A_{(6)ij}$ is a purely algebraic combination of matrix products and traces of $g_{(2)}$ and $g_{(4)}$ (with indices raised and traces computed using the background metric $g_{(0)}$), defined as
\begin{gather}
	A_{(6)ij}=\frac{1}{3}\bigg(2\bigl(g_{(2)}g_{(4)}\bigr)_{ij}
	+\bigl(g_{(4)}g_{(2)}\bigr)_{ij}-\bigl(g_{(2)}^{3}\bigr)_{ij}
	+\frac{1}{8}\Bigl[{\rm Tr}\, g_{(2)}^{2}-\bigl({\rm Tr}\, g_{(2)}\bigr)^2
	\Bigr]g_{(2)ij}	
	\nn\\
	-{\rm Tr}\, g_{(2)}	\left[	g_{(4)ij}	-\frac{1}{2}(g_{(2)}^{2})_{ij}\right]
	-\bigg[	\frac{1}{8}\,{\rm Tr}\, g_{(2)}^{2}\,{\rm Tr}\, g_{(2)}
	-\frac{1}{24}\bigl({\rm Tr}\, g_{(2)}\bigr)^3
	\nn \\
	-\frac{1}{6}\,{\rm Tr}\, g_{(2)}^{3}	+\frac{1}{2}\,{\rm Tr}\bigl(g_{(2)}g_{(4)}\bigr)
	\bigg]	g_{(0)ij}	\bigg)\,,\label{A6ij}
\end{gather}
and the tensor $S_{ij}$ captures the differential properties and curvature couplings of the boundary metric, alongside additional algebraic terms
\begin{gather}
	S_{ij}	= \nabla^2 C_{ij}-2 R^k{}_{i}{}^l{}_{j} \,C_{kl}
	+4\left(g_{(2)}g_{(4)}-g_{(4)}g_{(2)}\right)_{ij}
	+\frac{1}{10}\left(\nabla_i\nabla_j B-g_{(0)ij}\nabla^2 B\right)
	\nn \\
	+\frac{2}{5}g_{(2)ij}B	+g_{(0)ij}	\left(	-\frac{2}{3}{\rm Tr}\, g_{(2)}^{3}	-\frac{4}{15}\bigl({\rm Tr}\, g_{(2)}\bigr)^3
	+\frac{3}{5}({\rm Tr}\, g_{(2)})({\rm Tr}\, g_{(2)}^{2})
	\right),	
	\nn \\
	C_{ij}	=	\left(	g_{(4)}	-\frac{1}{2}g_{(2)}^{2}	+\frac{1}{4}g_{(2)}\,{\rm Tr}\, g_{(2)}	\right)_{ij}
	+\frac{1}{8}g_{(0)ij}B,	
	\nn \\
	B	=	{\rm Tr}\, g_{(2)}^{2}	-\bigl({\rm Tr}\, g_{(2)}\bigr)^2\,.\label{Sij}
\end{gather}

To evaluate these formidable expressions, it is highly convenient to raise one index using $g_{(0)}^{il}$ to form the endomorphism matrices $g_{(2)j}^i$ and $g_{(4)j}^i$, which are perfectly diagonal and constant. Since these matrices are constant in our chosen coordinates, their scalar invariants are also uniform. Specifically, we easily find the scalar $B = -\frac{9\kappa^2 \ell^4}{20 u_1^4 r_4^4}$. Because $B$ and $C_{ij}$ are constant, all covariant derivatives in $S_{ij}$, such as $\nabla_i \nabla_j B$ and $\nabla^2 B$, strictly vanish. Furthermore, substituting the matrices into $C_{ij}$ reveals that its non-vanishing components are restricted purely to the flat internal directions, meaning its components along the curved four-dimensional subspace are exactly zero ($C_{\mu\nu} = 0$). Since the remaining internal dimensions are either one-dimensional or flat, the curvature contraction $-2 R^k{}_{i}{}^l{}_{j} \,C_{kl}$ identically vanishes.

Thus, $S_{ij}$ dramatically simplifies to purely algebraic combinations. Evaluating the remaining traces and matrix products in both $A_{(6)ij}$ and $S_{ij}$, and combining their anomaly contribution $-A_{(6)ij} + \frac{1}{24} S_{ij}$ with the order-$\rho^3$ metric coefficient $g_{(6)ij}$, the off-diagonal terms remain zero and the diagonal anomalies resolve into highly compact expressions. Finally, we find
\begin{gather}
\resizebox{\hsize}{!}{$
	\displaystyle
	\langle T_{ij} \rangle = \frac{6}{\ell} M_p^5
	\begin{pmatrix}
		u_1^2 \left(C_1  -\frac{9\k^3\ell^6}{3200 u_1^6 r_4^6}\right)\zeta_{\mu\nu} & 0 & 0\\
		0 & u_2^2 r_\theta^2 \left(C_2   -\frac{27\k^3\ell^6}{800 u_1^6 r_4^6}\right) & 0\\
		0 & 0 & -u_3^2 \ell_s^2\left(4C_1+C_2-\frac{9\k^3\ell^6}{400 u_1^6 r_4^6}\right)
	\end{pmatrix}\,.
	$} \label{ExpT2}
\end{gather}

Tracing this tensor with respect to the inverse background metric $g_{(0)}^{ij}$ isolates the holographic trace anomaly of the six-dimensional boundary theory. Performing the contraction, the dependency on the undetermined constants $C_1$ and $C_2$ gracefully drops out, and we arrive at
\be \label{ExpTr}
\langle {T^i}_{i} \rangle =  -\frac{27\k^3\ell^5 M_p^5 }{200 u_1^6 r_4^6} =  - \frac{\ell^5 M_p^5}{12800} R_{\g_{(0)}}^3 \,.
\ee

Based on the structure of the Fefferman-Graham expansion and the resulting boundary energy-momentum tensor, we can precisely identify the holographic roles of the integration constants $C_1$ and $C_2$. In the $AdS_7$ bulk, the boundary theory is six-dimensional ($d=6$), meaning the holographic stress tensor is governed by the $\mathcal{O}(\rho^{d/2}) = \mathcal{O}(\rho^3)$ metric coefficient $g_{(6)ij}$. The constants $C_1$ and $C_2$ appear exactly at this order, identifying them as the normalizable modes of the gravitational field. Holographically, they parameterize the dynamical, state-dependent vacuum expectation value of the boundary energy-momentum tensor.

\subsection{The conformal anomaly in 6D}\label{6Danom}

In six dimensions, the trace of the energy-momentum tensor can be universally parameterized in terms of conformal anomalies \cite{Bastianelli:2000hi},
\begin{equation} \label{6DA}
	\langle {T^i}_i \rangle = a E_6 + \sum_{n=1}^3 c_n I_n + \nabla_i J^i \,,
\end{equation}
where $E_6$ is the 6D Euler density (A-type anomaly), $I_n$ are the three independent Weyl invariants (B-type anomalies), and $\nabla_i J^i$ represents trivial, scheme-dependent total derivatives:

\begin{equation}\label{E6}
	E_6 = \epsilon_{i_1 j_1 i_2 j_2 i_3 j_3} \epsilon^{k_1 l_1 k_2 l_2 k_3 l_3} R^{i_1 j_1}_{\phantom{i_1 j_1}k_1 l_1} R^{i_2 j_2}_{\phantom{i_2 j_2}k_2 l_2} R^{i_3 j_3}_{\phantom{i_3 j_3}k_3 l_3}\,,
\end{equation}

\begin{equation}\label{I1}
	I_1 = W_{i j k l} W^{i m n l} W_{m}{}^{j k}{}_{n}\,,
\end{equation}

\begin{equation}\label{I2}
	I_2 = W_{i j k l} W^{k l m n} W_{m n}{}^{i j}\,,
\end{equation}

\begin{equation}\label{I3}
	I_3 = W_{i k l m} \Box W^{i k l m} + 4 R_{i j} W^{i k l m} W^j_{\phantom{j}k l m} - \frac{6}{5} R W_{i k l m} W^{i k l m}\,,
\end{equation}

\begin{gather}\label{J}
	\nabla_i J^i =\;  d_1 \Box^2 R
	+ d_2 \big( \nabla_i R \nabla^i R + R \Box R \big)
	+ d_3 \big( \nabla_i R_{j k} \nabla^i R^{j k} + R_{j k} \Box R^{j k} \big) \nonumber \\
	+ d_4 \big( \nabla_i R_{j k l m} \nabla^i R^{j k l m} + R_{j k l m} \Box R^{j k l m} \big)
	+ d_5 \big( \nabla_i R^{i j} \nabla_j R + R^{i j} \nabla_i \nabla_j R \big) \nonumber \\
	+ d_6 \big( \nabla_i R^{j k} \nabla_j R^i_{\phantom{i}k} + R^{j k} \nabla_i \nabla_j R^i_{\phantom{i}k} \big)
	+ d_7 \big( \nabla_i R^{i j k l} \nabla_j R_{k l} + R^{i j k l} \nabla_i \nabla_j R_{k l} \big)\,.
\end{gather}

For holographic CFTs dual to two-derivative Einstein gravity, the central charges are universally constrained by the AdS/CFT dictionary. Specifically, the total derivative terms strictly vanish on constant curvature backgrounds ($\nabla_i J^i = 0$), and the coefficient of the derivative-dependent Weyl invariant vanishes ($c_3 = 0$). Furthermore, the remaining B-type central charges are fixed to the strict ratio $c_1 = -4 c_2$, see \cite{Henningson:1998gx} for details. To match our overall gravitational normalization $M_p^5 \ell^5$, these central charges evaluate to
\begin{equation} \label{c1c2}
	c_1 = -4 c_2 = -\frac{5}{4} M_p^5 \ell^5 \,.
\end{equation}
Explicitly for our background \eqref{BKG} we find
\begin{equation}\label{I1I2}
	I_1 = \frac{249}{500} \left(\frac{\k}{u_1^2 r_4^2}\right)^3 \sp 	I_2  = \frac{39}{25} \left(\frac{\k}{u_1^2 r_4^2}\right)^3
\end{equation}
Finally, we assemble the complete trace anomaly by substituting $I_1$ and $I_2$ into the exact central charge relation \eqref{c1c2}. Combining the fractional invariant traces yields
\begin{equation} \label{WeyAn}
	\langle {T^i}_i \rangle = -\frac{27\k^3\ell^5 M_p^5 }{200 u_1^6 r_4^6}  \,.
\end{equation}
Thus, explicitly calculating the fundamental 6-dimensional B-type Weyl conformal invariants exactly reproduces the total holographic anomaly derived from the algebraic Fefferman-Graham traces.

\subsection{Scalar field back-reaction and the dual operator}
\label{scbk}

In this subsection, we explicitly demonstrate why the constant $C_3$, which appears in the asymptotic expansion of the scalar field $\o_1$, does not back-react on the holographic energy-momentum tensor $\langle T_{ij} \rangle$ evaluated in the previous section.

The dynamics of the scalar field are governed by the bulk action \eqref{S7} with the potential \eqref{red78}. The background configuration corresponds to the extremum of this potential, $V'(\phi_0) = 0$. Expanding the potential around this minimum, the effective mass of the scalar field is given by
\begin{equation}\label{m2vz}
	m^2 = V''(\phi_0) = \frac{72}{\ell^2} \,.
\end{equation}
Using the standard AdS/CFT mass-dimension relation $m^2 \ell^2 = \Delta(\Delta - d)$ for a $d=6$ boundary, this mass dictates that the dual boundary scalar operator $\mathcal{O}_{\o}$ has a conformal dimension of $\Delta = 12$.

By transitioning to the Fefferman-Graham radial coordinate $\rho = e^{-\frac{2y}{\ell}}$, the asymptotic expansion of the scalar field \eqref{Exp77f} takes the form
\begin{equation}\label{fb}
	\o_1(\rho) = \phi_0 + C_3 \rho^6 +\cdots \,.
\end{equation}
In the context of Holographic Renormalization, the constant background $\phi_0 \equiv \phi_{(0)}$ acts as the non-normalizable mode (the external source for the dual operator), while $C_3$ represents the normalizable mode.

In the Fefferman-Graham framework, the boundary energy-momentum tensor $\langle T_{ij} \rangle$ is completely determined by the metric expansion up to the $g_{(6)ij}$ term, which corresponds to order $\mathcal{O}(\rho^3)$ in the line element \eqref{FGM1}. Because the scalar back-reaction enters the bulk Einstein equations at $\mathcal{O}(\rho^{12})$, it is far too subleading to affect the metric at $\mathcal{O}(\rho^3)$. Therefore, the algebraic contribution of $C_3$ to the holographic energy-momentum tensor is exactly zero.

Instead of sourcing the energy-momentum tensor, the constant $C_3$ determines the vev of the dimension-12 operator. According to the holographic dictionary, varying the renormalized on-shell action with respect to the source yields
\begin{equation}\label{xO}
	\langle \mathcal{O}_{\o} \rangle = \frac{1}{\sqrt{g_{(0)}}} \frac{\delta S_{\text{ren}}}{\delta \phi_{(0)}} \propto C_3 \,.
\end{equation}
This decoupling is fully consistent with boundary diffeomorphisms invariance. The holographic Ward identity dictates that the divergence of the stress tensor must satisfy
\begin{equation}\label{NT}
	\nabla^i \langle T_{ij} \rangle = \langle \mathcal{O}_{\o} \rangle \partial_j \phi_{(0)} \,.
\end{equation}
Because the source $\phi_{(0)} = \phi_0$ is a constant, we have $\partial_j \phi_{(0)} = 0$. This ensures that the boundary stress tensor remains perfectly conserved ($\nabla^i \langle T_{ij} \rangle = 0$), completely independent of the value of $C_3$.

\section{Free energy and boundary energy-momentum tensor:\\  AdS$_{3,4}^{UV}$ boundary }\label{UVFE1}

In this section, we evaluate the free energy corresponding to the solutions featuring an AdS$_{3,4}^{UV}$ boundary limit as $y \to \infty$. Once again, we introduce a dimensionless UV cutoff via
$\epsilon = e^{-2 y_{\text{uv}}/\ell}$.
Subsequently, we determine the auxiliary function $U(y)$ governed by \eqref{Ueq}. Utilizing the UV metric expansion given in \eqref{Exp76g}, we find
\begin{equation}\label{Uep}
	U(\e) = -\frac{\ell}{2}	-\frac23 \frac{r_4^4}{\ell^3} \mathcal{B} \epsilon
	-\frac{\ell\,\delta_2 (\delta_2+8)}
	{16(\delta_2-16)} C_1 	\epsilon^{\frac{\delta_2}{16}}+ \cdots \,,
\end{equation}
where $\mathcal{B} $ represents a dimensionless integration constant. Substituting this asymptotic behavior alongside the metric into the UV free energy
\eqref{FUV}, we obtain the unregularized expansion
\begin{gather}
	F_{\text{UV}} = -4 \ell^3 M_p^5\, V_6 u_2 u_3 r_\theta \ell_s \left(\frac{9}{8\epsilon}-\frac{r_4^4}{\ell^4}\mathcal{B}+\cdots\right) \,, \label{FUV34}
\end{gather}
where the dots denote terms that vanish in the limit $\epsilon\rightarrow 0$. The total boundary volume $V_6$ is defined in \eqref{V61} and \eqref{V62} and we write it
as follows
\be \label{V24}
V_6 =
\left(\int d\theta dx_{11}\right) \left(\int d\xi d^{3}x \frac{1}{\xi^4}\right)
=V_2 V_4 \,,
\ee
where $V_2$ and $V_4$ represent the volumes of the flat $S^1\times S^1$ subspace and the $AdS_4$ space (here evaluated in Poincar\'e coordinates), respectively.

To extract the physical free energy, we must renormalize the theory by adding a covariant local counter-term action $S_{\text{ct}}$ defined on the 6-dimensional cutoff slice. The effective counterterm action required to cancel the divergences takes the form
\begin{equation}\label{Sc34}
	S_{\text{ct}} = M_p^5\,\int d^6x \sqrt{\gamma} \left( -\frac{2}{\ell}  \right) \,.
\end{equation}
Here, $\gamma_{ij}$ denotes the 6-dimensional induced boundary metric evaluated at the cutoff surface. By substituting the asymptotic limits of the boundary metric, the volume element expands as
\begin{gather}
	\sqrt{\gamma} = e^Y =
	\frac{9}{4}\ell^4 u_2 u_3 \frac{1}{r_4^4} \frac{1}{\epsilon}+\cdots\,,\label{vol34}
\end{gather}
which upon substitution precisely cancels the divergent component of \eqref{FUV34}.

The finite, renormalized free energy is therefore given by
\begin{equation}
	F_{ren} = \frac{4}{\ell} (M_p^5\, r_4^4 V_4) (V_2 u_2 u_3)r_\theta \ell_s\mathcal{B}  = \frac{4}{\ell} \tilde M_p (V_2 u_2 u_3)r_\theta \ell_s\mathcal{B}  \,,\label{freg34}
\end{equation}
where $\tilde{M}_p \equiv M_p^5 r_4^4 V_4$ effectively serves as the finite three-dimensional Planck mass.

We again define two dimensionless curvatures in terms of the three UV sources $u_2, u_3$ and $u_1^2=\frac{3\ell^2}{2 r_4^2}$ as
\be\label{R1R2q}
\mathcal{L}_1 = \left(\frac{u_2}{u_1}\right) \frac{r_\theta}{r_4}\sp  \mathcal{L}_2 = \left(\frac{u_3}{u_1}\right) \frac{\ell_s}{r_4}\,,
\ee
then free energy becomes
\begin{gather}
	F_{ren} =\frac{4}{\ell} \tilde{M}_p (4\pi^2 r_\theta \ell_s u_2 u_3)\mathcal{B} = 24\pi^2 \ell \tilde{M}_p   \mathcal{L}_1  \mathcal{L}_2 \mathcal{B}
	\,.\label{freg34x}
\end{gather}

\subsection{Boundary energy-momentum tensor}\label{BEMT34}

For the AdS$_{3,4}^{UV}$ asymptotic solution, the dynamical non-compact boundary effectively reduces to a flat two-dimensional space with the metric
\be \label{2dm}
ds^2 = \g_{(0)ij} dx^i dx^j = u_2^2 r_\theta^2 d\theta^2 + u_3^2 \ell_s^2 dx_{11}^2\,.
\ee
The renormalized free energy introduced in \eqref{freg34} can be naturally recast into the covariant geometric form
\be
F_{ren} =\frac{4}{\ell} \tilde{M}_p\, \sqrt{\g_{(0)}} \,  \mathcal{B} \,.\label{freg341}
\ee
The boundary energy-momentum tensor is defined via the standard metric variation
\begin{gather} \label{tij34}
	\langle T_{ij}^{(ren)} \rangle= \frac{2}{\sqrt{\g_{(0)}}} \frac{\delta F_{ren}}{\delta \g_{(0)}^{ij}}\,.
\end{gather}
Applying this operational definition to the free energy \eqref{freg341}, we extract the stress tensor components as
\be
\langle T_{ij}^{(ren)} \rangle =\frac{8}{\ell}  \tilde{M}_p \left(-\frac12 \mathcal{B} \g_{(0)ij}+\frac{\pa \mathcal{B}}{\pa \g_{(0)}^{ij}}\right)\,.\label{tij341}
\ee

Contracting these components with the inverse background metric to evaluate the trace of the energy-momentum tensor yields
\begin{gather} \label{ExpTr34}
	\langle {T^{(ren)i}}_{i} \rangle
	= \frac{8}{\ell}\tilde{M}_p \left(- \mathcal{B} +\g_{(0)}^{ij}\frac{\pa \mathcal{B}}{\pa \g_{(0)}^{ij}}\right)
	=0\,,
\end{gather}
where the final equality is a direct physical consequence of the fact that the trace of the boundary energy-momentum tensor must vanish identically for a flat boundary geometry like the one defined in \eqref{2dm}. This consistency will be independently verified holographically in the next subsection.

\subsection{Holographic energy-momentum tensor}\label{HEMT34}

To holographically compute the boundary energy-momentum tensor $\langle T_{ij} \rangle$ for the effective 2-dimensional boundary CFT, we must cast the full metric into the standard Fefferman-Graham (FG) form for a $(2+1)$-dimensional bulk. To achieve the required $1/\rho$ scaling for the boundary geometry seen in \eqref{Exp76g}, we apply the exact coordinate transformation
\begin{equation}\label{rho1}
	e^{-\frac{2y}{\ell}} = \rho \,.
\end{equation}
Starting from the asymptotic expansion in \eqref{Exp76g}, the leading terms of the metric in FG coordinates become
\be\label{ds7}
ds_7^2 = \frac{\ell^2}{4\rho^2} d\rho^2 + \frac{1}{\rho} g_{ij}(\rho) dx^i dx^j \,,
\ee
where the boundary metric components expand as
\begin{gather}
	g_{\m\n}(\rho) = \frac{3\ell^2}{2 r_4^2} \left(\rho + C_1 \rho^{1+\frac{\delta_2}{16}}+\cdots\right) \zeta_{\m\n} \,,\label{gmunu}
	\\
	g_{\theta\theta}(\rho) = u_2^2 \left(1+  C_2 \rho -\frac18 C_1 \left(16+\delta_2\right) \rho^\frac{\delta_2}{16}+\cdots\right)\,,\label{gthth}
	\\
	g_{x_{11}x_{11}}(\rho) = u_3^2 \left(1 -  C_2 \rho -\frac18 C_1 \left(16+\delta_2\right) \rho^\frac{\delta_2}{16}+\cdots\right)\,.\label{g1111}
\end{gather}
According to the holographic renormalization dictionary for a $d=2$ boundary, the sub-leading metric coefficient $g_{(2)ij}$ is parameterized as
\begin{gather}
	g_{(2)ij}=\frac12\left(R g_{(0)ij}+t_{ij}\right)\,,\label{g2t}
	\\
	\nabla^i t_{ij} = 0 \sp Tr\, t = -R\,.\label{Nt}
\end{gather}
In our specific case, since the two-dimensional boundary is flat, the scalar curvature vanishes ($R=0$). Therefore, the physical stress tensor is entirely captured by
\be\label{tt}
t_{ij} = 2 g_{(2)ij} =
\begin{pmatrix}
	2 u_2^2 C_2 & 0 \\
	0 & -2 u_3^2 C_2
\end{pmatrix}
\quad \rightarrow \quad Tr\, t = 2 g_{(0)}^{ij} g_{(2)ij}= 0\,.
\ee
For a 2-dimensional boundary theory, the holographic energy-momentum tensor takes the form
\be\label{XT}
\langle T_{ij} \rangle = \frac{\ell}{16\pi G_N^{(3)}} t_{ij}
= \ell \tilde{M}_p
\begin{pmatrix}
	2 u_2^2 C_2 & 0 \\
	0 & -2 u_3^2 C_2
\end{pmatrix} \,.
\ee
Since the trace is cleanly isolated as
\be\label{TT}
\langle {T_i}^i \rangle = 0\,,
\ee
by comparing this result to the trace computed from the free energy variation in \eqref{ExpTr34}, we rigorously deduce the underlying constraint on the integration constant $\mathcal{B}$
\be\label{Bc}
- \mathcal{B} +\g_{(0)}^{ij}\frac{\pa \mathcal{B}}{\pa \g_{(0)}^{ij}}
=0\,.
\ee

Based on the Fefferman-Graham expansion and the resulting structure of the boundary energy-momentum tensor, we can precisely identify the holographic roles of the integration constants $S_1, S_2,$ and $S_3$ within the dual field theory:
\begin{itemize}
	\item
	The constant $C_2$ emerges exactly at order $\mathcal{O}(\rho) = \mathcal{O}(\rho^{d/2})$ (for our $d=2$ boundary) in the metric components $g_{ij}(\rho)$. According to the standard holographic dictionary, this scaling corresponds to the normalizable mode of the metric; thus, $C_2$ directly determines the vev of the boundary energy-momentum tensor.
	\item
	Conversely, the constant $C_1$ governs the fractional power terms in the metric, scaling as $\mathcal{O}(\rho^{\frac{\delta_2}{16}})$. Given $\delta_2 = 8(\sqrt{5}+1)$, this exponent is strictly greater than $d/2=1$ (evaluating to the golden ratio $\approx 1.618$). Because it decays too rapidly as it approaches the UV boundary, it naturally drops out of the finite stress tensor. Instead, $C_1$ purely captures the gravitational back-reaction of the relevant operator deformations driving the holographic RG flow deep in the bulk.
	\item
	Finally, the constant $C_3$ governs the leading exponential correction to the scalar field profile in \eqref{Exp76f}. Scaling as $\mathcal{O}(e^{-6y/\ell}) = \mathcal{O}(\rho^3)$, this rapidly decaying mode represents the normalizable fall-off of the bulk scalar field. Holographically, $C_3$ maps directly to the vev of the corresponding relevant scalar operator in the dual boundary theory.
	
\end{itemize}

\section{Geometries with AdS$_{3,4}^{UV}$ boundary}
\label{X7D}

In this section, we analyze geometries featuring an AdS$_{3,4}^{UV}$ boundary. As noted previously in \eqref{Exp76f}--\eqref{Exp76V}, this asymptotic boundary is a valid solution to the equations of motion specifically when the slice geometry is fixed to negative curvature, $\k=-1$. As we discussed earlier, the holographic RG flow analysis restricts to (W$^{IR}$, MD$_2^{IR}$,
AdS$_{3,4}^{IR})\rightarrow$  AdS$_{3,4}^{UV}$ channels.
For our numerical analysis, we use the same coordinate used in \eqref{Defu}.

\subsection*{Solutions with a W$^{IR}$ end-point}
For a geometry to smoothly close off at the origin as described by the W$^{IR}$ expansion in \eqref{Exp71gc} and successfully reach the AdS$_{3,4}^{UV}$ boundary, the IR parameters must be highly tuned. As established in the parameter space discussion, these regular non-singular flows require the spatial scale to sit exactly at the critical value \eqref{w1c} (for $Q=10$, $\tilde r_4=1$ and $r_4=0.01$)
\be \label{wc34}
w_1 = w_1^c = \sqrt{\frac{3}{2}}\frac{\ell}{r_4}\approx 291.23\,.
\ee
In fact we have found the exact analytical solution for this type of solution in section \ref{BHs} called EBTZ$_\theta\times AdS_4$ black hole and the UV parameters are given in \eqref{mtc4}. We have check that our numerical results exactly reproduce the relations in \eqref{mtc4}. The UV source $u_2$ is a constant, while $u_3$ scales linearly with the free IR parameter $w_3$ (see, \eqref{mtc4})
\be \label{u23}
u_2 =\frac{\ell}{2 r_\theta} e^{-\frac{y_0}{\ell}} \approx 1.19 e^{-\frac{y_0}{\ell}}  \sp u_3 = \frac12 e^{-\frac{y_0}{\ell}} w_3 \,.
\ee
Also we confirmed numerically that the vacuum expectation values are constant (see \eqref{mtc4})
\be \label{CBW1}
C_1 \approx 0 \sp C_2 \approx -2.00\,.
\ee
Moreover we find the parameter $\mathcal{B}$
\be \label{CBW2}
\mathcal{B} \approx -4.8 \times 10^{9}\,.
\ee
The UV sources in terms of the dimensionless curvatures $ \mathcal{L}_1$ and $ \mathcal{L}_2$, as we obtained in \eqref{L1L2B}, are given by
\be \label{R12W}
\mathcal{L}_1 =\frac{u_2}{u_1}\frac{r_\theta}{r_4} = \frac{1}{\sqrt{6}} e^{-\frac{y_0}{\ell}} \sp  \mathcal{L}_2 =\frac{u_3}{u_1}\frac{\ell_s}{r_4} =  \frac{1}{\sqrt{6}} \frac{\ell_s}{\ell} e^{-\frac{y_0}{\ell}} w_3  \approx 0.17 e^{-\frac{y_0}{\ell}} w_3\,.
\ee
It is crucial to note that the total finite free energy $F_{ren}$ for this flow receives two distinct physical contributions: one from the UV boundary (parameterized by $\mathcal{B}$) and one from the geometric capping at the IR end-point. As established in \eqref{FIRW}, evaluating the bulk action at $y \to 0$ yields a non-vanishing boundary term. Even when the integration constant associated with the auxiliary potential is chosen such that $u_{ir}=0$, the smooth capping-off mechanism leaves a finite, non-zero IR free energy contribution \eqref{Fir0}.

By numerically evaluating the combined UV holographic contribution \eqref{freg34x} and the IR boundary term \eqref{Fir0}, the total renormalized free energy would be
\be \label{FW}
F_{ren} \approx -1027  \mathcal{L}_1 \mathcal{L}_2\,.
\ee

\subsection*{Solutions with AdS$_{3,4}^{IR}$ end-point}
Unlike the capping-off cases above, the AdS$_{3,4}^{IR}$ end-point corresponds to a true conformal fixed point in the deep infrared, meaning the radial coordinate extends to infinity ($y \to -\infty$). As we discussed, the solution with AdS$_{3,4}^{IR}$ end-point exists only when $S_1=S_2=0$ in the expansions \eqref{Exp74f} and \eqref{Exp74g}

Evaluating the free energy boundary terms in the deep IR, we observed that the IR contribution is zero.
Therefore, unlike the W$^{IR}$ case, there is no geometric capping mechanism, and the conformal horizon provides exactly zero contribution to the free energy from the IR side: $F_{\text{IR}} = 0$.

Moving to the UV, this background corresponds to an unbroken conformal phase globally. In the absence of an RG flow triggered by a physical scale in the IR, the UV sources map trivially to the boundary scale parameters
\be \label{GA1}
u_2 =  w_2  \sp u_3 = w_3 \,.
\ee
The physical triviality of this purely conformal background requires all operator VEV perturbations in the UV metric \eqref{Exp76g} to vanish. Consequently, the UV integration constants and the boundary free energy density parameter are strictly zero
\be \label{GA2}
C_1 = C_2 = 0 \sp \mathcal{B} = 0\,.
\ee
The two dimensionless curvatures, written in terms of the three UV sources $u_2, u_3$ and $u_1^2=\frac{3\ell^2}{2 r_4^2}$, are
\be \label{GA3}
\mathcal{L}_1 = \left(\frac{u_2}{u_1}\right) \frac{r_\theta}{r_4} = \sqrt{\frac{2}{3}} \frac{r_\theta}{\ell} e^{-\frac{y_0}{\ell}} w_2\sp  \mathcal{L}_2 = \left(\frac{u_3}{u_1}\right) \frac{\ell_s}{r_4} = \sqrt{\frac{2}{3}} \frac{r_\theta}{\ell} e^{-\frac{y_0}{\ell}} w_3\,.
\ee
Because both the IR boundary term and the UV holographic free energy density ($\mathcal{B}=0$) independently vanish, the total finite renormalized free energy for the AdS$_{3,4}^{IR}$ phase is strictly zero
\be \label{GA4}
F_{ren} = 0\,.
\ee

\section{5D dimensional reduction} \label{reduc}

In this section, we derive an effective five-dimensional theory by performing a dimensional reduction of the ten-dimensional action given in \eqref{st1}. This is achieved by compactifying the geometry on the internal manifold $S^4\times S^1$.

Alternatively, one can start from eleven dimensions and perform the compactification on $S^4\times S^1\times S^1$. In either approach, the resulting five-dimensional theory contains three scalar fields.

The ten-dimensional metric \eqref{stanz1} can be decomposed as follows (for simplicity, we set $f(r)=0$)
\be
ds^2 = e^{-\frac{2}{3} B(r)} d\bar{s}_5^2
+ e^{2\phi_1(r)} \tilde r_4^2 d\tilde\Omega_4^2
+ e^{2\phi_2(r)}  r_\theta^2 d\theta^2 \sp
B(r) = 4\phi_1(r) + \phi_2(r)\,,
\label{red1}
\ee
where $d\bar{s}_5^2$ is the five-dimensional metric in the Einstein frame. In addition to the two scalars $\phi_1(r)$ and $\phi_2(r)$ associated with the internal dimensions, we also have the ten-dimensional dilaton $\phi=\phi(r)$, as defined in \eqref{phi}.

Explicitly, the five-dimensional line element is written as
\be
d\bar{s}_5^2 = e^{\frac{2}{3} B(r)} dr^2
+ e^{\frac{2}{3} B(r)+2h(r)} ds_4^2 \,.
\label{red2a}
\ee
It is convenient to introduce a new radial coordinate $y$, defined by
\be
dy = e^{\frac{1}{3} B(r)} dr\,,\label{red2b}
\ee
which brings the metric into the form
\be
d\bar{s}_5^2 \equiv dy^2 + e^{2A(y)} ds_4^2= dy^2 + e^{\frac{8}{3} \phi_1(y)+\frac{2}{3} \phi_2(y)+2h(y)} ds_4^2 \,.
\label{red2}
\ee

Substituting the ansatz \eqref{red1}--\eqref{red2} into the ten-dimensional action \eqref{st1}, and integrating over the internal manifold, we obtain the effective five-dimensional Lagrangian density\footnote{Notice that this Lagrangian will reproduce the equations of motion \eqref{steq1}--\eqref{steq4} by imposing the first order constraint \eqref{steq6}, if it is written in the $r$ coordinate.}
\begin{gather}
	\mathcal{L}^{(5)}_{\text{red}} = \sqrt{-\bar{g}} \bigg(
	\bar{R}
	- \frac{1}{2} (\partial\phi)^2
	- \frac{4}{3} (\partial( 4\phi_1 + \phi_2))^2
	+ 12 (\partial \phi_1)^2
	+ 8 \, \partial \phi_1 \, \partial \phi_2 \nn \\
	+ \frac{12}{\tilde r_4^2} e^{-\frac{2}{3} (7\phi_1 + \phi_2)}
	- \frac{1}{2} \frac{Q^2}{\tilde r_4^8} \, e^{-\frac{2}{3} (16\phi_1 + \phi_2)  + \frac{1}{2} \phi}
	\bigg)\,,
	\label{red3}
\end{gather}
where $\bar{R}$ is the curvature of the 5-dimensional metric in \eqref{red2}.
The kinetic terms are not yet in canonical form due to mixing between the scalar fields. To diagonalize them, we introduce new scalar fields $(\chi_1,\chi_2)$ through the linear redefinition
\be
\phi_1 =\frac{1}{4} {\chi _1} \sp
\phi_2 = -\frac{1}{4} {\chi _1}+\frac{\sqrt{6}}{4} \chi_2 \,.
\label{red4}
\ee
In terms of these new fields, the Lagrangian takes the canonical Einstein-scalar form
\be
\mathcal{L}^{(5)}_{\text{red}}
= \sqrt{-\bar{g}} \left(
\bar{R}
- \frac{1}{2} (\partial \phi)^2
- \frac{1}{2} (\partial \chi_1)^2
- \frac{1}{2} (\partial \chi_2)^2
- V(\chi_1,\chi_2,\phi)
\right)\,,
\label{red5}
\ee
where the scalar potential is given by
\be
V(\chi_1,\chi_2,\phi)
= -\frac{12}{\tilde r_4^2} \, e^{-\chi_1-\frac{1}{\sqrt{6}}{\chi_2}}
+ \frac{Q^2}{2{\tilde r_4^8}} \, e^{-\frac{5}{2} {\chi_1}-\frac{1}{\sqrt{6}}{\chi_2} + \frac{\phi}{2}}
\,.
\label{red6}
\ee

This form makes the physical content transparent: the five-dimensional theory consists of Einstein gravity coupled to three scalar fields with canonical kinetic terms and a non-trivial potential induced by the curvature of $S^4$ and the flux.

From the 5-dimensional effective Lagrangian in equation \eqref{red5}, the equations of motion for the scalar fields take the form
\begin{gather}
	\square \chi_1 = \frac{12}{\tilde r_4^2} \, e^{-\chi_1-\frac{1}{\sqrt{6}}{\chi_2}} - \frac{5Q^2}{4{\tilde r_4^8}} \, e^{-\frac{5}{2} {\chi_1}-\frac{1}{\sqrt{6}}{\chi_2} + \frac{\phi}{2}}\,, \nn \\
	\square \chi_2 = \frac{12}{\sqrt{6}\tilde r_4^2} \, e^{-\chi_1-\frac{1}{\sqrt{6}}{\chi_2}} - \frac{Q^2}{2\sqrt{6}{\tilde r_4^8}} \, e^{-\frac{5}{2} {\chi_1}-\frac{1}{\sqrt{6}}{\chi_2} + \frac{\phi}{2}}\,, \nn \\
	\square \phi = \frac{Q^2}{4{\tilde r_4^8}} \, e^{-\frac{5}{2} {\chi_1}-\frac{1}{\sqrt{6}}{\chi_2} + \frac{\phi}{2}}\,.
	\label{eom5D}
\end{gather}
By taking a linear combination of these equations of motion, we can completely eliminate the exponential terms from the right-hand side
\begin{equation}\label{flat1}
	\square \left(\chi_1 - \sqrt{6} \chi_2 + 3 \phi\right) = 0\,,
\end{equation}
which coincides with equation \eqref{extm} from 10 dimensions.
This implies the existence of a free, massless scalar field combination $\hat\Phi$
\begin{equation}\label{flat2}
	\square \hat\Phi = 0 \sp \text{where} \quad \hat\Phi \equiv \chi_1 - \sqrt{6}\chi_2 + 3\phi\,.
\end{equation}
We can express this flat direction in terms of the original fields $\phi_1$ and $\phi_2$ using the redefinitions provided in \eqref{red4}
\begin{equation} \label{flat3}
	\hat\Phi =  3\phi - 4\phi_2\,.
\end{equation}



By considering one of the directions along the flat direction, we can choose the following orthogonal basis
\begin{gather}
\Phi_3 = \frac{\hat{\Phi}}{4} = \frac{1}{4} \chi_1 - \frac{\sqrt{6}}{4} \chi_2 + \frac{3}{4} \phi \,, \nn \\
\Phi_1 = \sqrt{\frac{6}{7}} \chi_1 + \frac{1}{\sqrt{7}} \chi_2 \,, \nn \\
\Phi_2 = -\frac{3}{4\sqrt{7}} \chi_1 + \frac{3\sqrt{6}}{4\sqrt{7}} \chi_2 + \frac{\sqrt{7}}{4} \phi \,.\label{comb}
\end{gather}
Since this transformation is an orthogonal rotation in field space, the kinetic terms remain in canonical form.
The effective 5D Lagrangian in this new basis takes the following form
\begin{equation}\label{nL5}
	\mathcal{L}^{(5)}_{\text{red}} = \sqrt{-\bar{g}} \left( \bar{R} - \frac{1}{2} (\partial \Phi_1)^2 - \frac{1}{2} (\partial \Phi_2)^2 - \frac{1}{2} (\partial \Phi_3)^2 - V(\Phi_1, \Phi_2) \right)\,,
\end{equation}
where the potential is now given by
\begin{equation}\label{nV5}
	V(\Phi_1, \Phi_2) = -\frac{12}{\tilde r_4^2} \, e^{-\sqrt{\frac{7}{6}} \Phi_1} + \frac{Q^2}{2{\tilde r_4^8}} \, e^{-\frac{8}{3}\sqrt{\frac{6}{7}} \Phi_1 + \frac{2}{\sqrt{7}} \Phi_2} \,.
\end{equation}
As expected, $\Phi_3$ completely drops out of the potential, explicitly confirming it as a massless flat direction.

Next, we minimize the potential $V(\Phi_1, \Phi_2)$. Setting the partial derivatives to zero yields
\begin{gather}
	\partial V / \partial \Phi_1 = 0 \to  e^{-\sqrt{\frac{7}{6}} \Phi_1} - \frac{2Q^2}{{21\tilde r_4^6}}\, e^{-\frac{8}{3}\sqrt{\frac{6}{7}} \Phi_1 + \frac{2}{\sqrt{7}} \Phi_2} = 0 \,,
	\nn \\
	\partial V / \partial \Phi_2 = 0 \to   e^{-\frac{8}{3}\sqrt{\frac{6}{7}} \Phi_1 + \frac{2}{\sqrt{7}} \Phi_2}=0\,.\label{nEx}
\end{gather}
Substituting the second condition into the first gives
\be \label{nEx1}
e^{-\sqrt{\frac{7}{6}} \Phi_1} = e^{-\frac{8}{3}\sqrt{\frac{6}{7}} \Phi_1 + \frac{2}{\sqrt{7}} \Phi_2}=0\,.
\ee
This indicates that both terms in the potential vanish. Consequently, the extremum is achieved asymptotically, with $V(\Phi_1, \Phi_2)\to 0$ in the limit $\Phi_1 \to +\infty$.

\subsection{The 5D effective theory at the 7D minimum of potential} \label{cons}

In this subsection, we investigate how solutions that reside at the minimum of the 7D potential are expected to manifest from the perspective of the 5D effective theory. Crucially, we want to test whether the assumption that the fields settle into this minimum yields a configuration that is dynamically consistent when lifted back to the full 7D equations of motion.

To systematically doing this, we introduce a new basis of fields $(\omega_1, \omega_2, \omega_3)$ defined as
\be \label{obas}
\omega_1 =\frac{1}{\sqrt{10}} \left( - \phi + 12\phi_1\right)\sp
\omega_2 = \frac{1}{\sqrt{15}}\left(\frac94 \phi +8 \phi_1+5 \phi_2\right) \sp
\omega_3 =\frac34\phi - \phi_2 \,.
\ee
Therefore, demanding that the 7D potential \eqref{red78} sits exactly at its minimum, as found in \eqref{red79}, amounts to freezing this first orthogonal direction to a constant
\be \label{comega1}
\omega_1 = \sqrt{\frac25} \ln \left( \frac{Q^2}{9\tilde{r}_4^6} \right) \,.
\ee
The 7D Lagrangian \eqref{red77} then reduces to
\be
\mathcal{L}_7
=
\sqrt{-\bar{g}_7} \left(\bar{R}_7 - \frac{1}{2}\left(\pa \omega_1\right)^2
+
\frac{12}{\tilde r_4^2} \, e^{- \frac{3}{\sqrt{10}} {\omega_1} }
- \frac{Q^2}{2\tilde r_4^8} \, e^{-\frac{8}{\sqrt{10}} {\omega_1}}
\right)
=\sqrt{-\bar{g}_7} \left(\bar{R}_7-2\Lambda \right)\,,
\label{red77n}
\ee
where
\be \label{Lambda}
\Lambda = -\frac{5\times 3^{\frac{11}{5}} {\tilde r_4}^{\frac85}}{4 Q^{\frac65}}\,.
\ee
Having imposed the 7D minimum condition, we now examine the residual dynamics in the 5D theory. We rewrite the 5D effective scalar potential in terms of our new basis $(\omega_1, \omega_2, \omega_3)$
\begin{gather}
\mathcal{L}_5=\sqrt{-g_5}\Bigg(R_5-\frac{1}{2}(\pa\omega_1)^2
-\frac{1}{2}(\pa\omega_2)^2-\frac{1}{2}(\pa\omega_3)^2
\nn \\
-\left(\frac{Q^2}{2\tilde r_4^8}e^{-\frac{8}{\sqrt{10}}\omega_1}-\frac{12}{\tilde r_4^2}e^{-\frac{3}{\sqrt{10}}\omega_1}\right)e^{-\frac{2}{\sqrt{15}}\omega_2}\Bigg)
\nn \\
=\sqrt{-g_5}\left(R_5-\frac{1}{2}(\pa\omega_2)^2-\frac{1}{2}(\pa\omega_3)^2-2\Lambda  e^{-\frac{2}{\sqrt{15}}\omega_2}\right)\,,	\label{V5omega}
\end{gather}
 where the last equality comes by substituting the fixed value of $\omega_1$ from \eqref{comega1}.
Notice that the field $\omega_3$ does not appear in the potential. It represents a flat direction (a massless scalar mode).
In terms of the original flat direction \eqref{flat3} we have
\be \label{w45o}
\omega_3 = \frac14 \hat{\Phi}\,.
\ee

\subsubsection{11D geometric interpretation}

In terms of the 11D metric,
\be \label{ds11n}
ds_{11}^2=\ell_s^2 e^{\frac{4\phi}{3}}\left(dx_{11}\right)^2+ e^{-\frac{\phi}{6}} dr^2+e^{2h-\frac{\phi}{6}}ds^2_{4}
+e^{2\phi_1-\frac{\phi}{6}} \tilde r_4^2d\tilde \Omega_4^2 +e^{2\phi_2-\frac{\phi}{6}} r_\theta^2 d\theta^2\,,
\ee
we denote the scale factors of $S^{1}_{11}$, $S^1_{\theta}$, and $\tilde S^{4}$ by $e^{L_{11}}$, $e^{L_{\theta}}$, and $e^{L_{\tilde S^4}}$, respectively, so that
\be
L_{11}=\frac23\phi\sp L_{\theta}=\phi_2-\frac{\phi}{12}\sp L_{\tilde S^4}=\phi_1-\frac{\phi}{12}\,,
\ee
or, equivalently,
\be
\phi=\frac32 L_{11}\sp \phi_1=L_{\tilde S^4}+\frac{L_{11}}{8}\sp \phi_2=L_{\theta}+\frac{L_{11}}{8}\,.
\ee
In terms of these scale factors, the fields in (\ref{obas}) take the form
\be
\omega_1=\frac{12}{\sqrt{10}}L_{\tilde S^4}\sp \omega_2=\frac{1}{\sqrt{5}}\left(\frac{9L_{11}}{2}+8L_{\tilde S^4}+5L_{\theta}\right)\sp \omega_3=L_{11}-L_{\theta}\,.
\ee
Consequently, the ratio of the physical radii of $S^1_{11}$ and $S^1_\theta$, together with the volume of the internal 4-sphere $\tilde{S}^4$, are given by
\begin{gather}
	\frac{R_{11}}{R_\theta} \sim \frac{e^{L_{11}}}{e^{L_\theta}} = e^{\omega_3}\,, \label{mod1}\\
	\mathrm{Vol}(\tilde S^4) \sim e^{4L_{\tilde S^4}} = e^{\frac{\sqrt{10}}{3}\omega_1}\,. \label{mod2}
\end{gather}
Therefore, sitting at the minimum of the potential in 7D is equivalent to having a constant volume for the internal 4-sphere in 11D, while the flat direction corresponds to the shape of $T^2 = S^1_{11}\ltimes S^1_\theta$.

\subsection{Comparison with a single-scalar 5D theory}

We parameterize the 5D metric in the domain-wall form
\be \label{5wa}
ds_5^2 = dy^2 + e^{2A(y)} ds_4^2 \,,
\ee
and assume that the scalar fields $\omega_2 = \omega_2(y)$ and $\omega_3 = \omega_3(y)$ depend exclusively on the radial coordinate $y$. This ansatz leads to the following equations of motion
\begin{gather}
	12 {A'}^2 = \frac{1}{2} (\omega_2')^2 + \frac{1}{2} (\omega_3')^2 -2\Lambda \, e^{-\frac{2\omega_2}{\sqrt{15}}} +  \frac{12\k}{\tilde r_4^2} \, e^{-2A} \,, \label{eom1} \\
	A'' = - \frac{1}{6} (\omega_2')^2 - \frac{1}{6} (\omega_3')^2 -  \frac{\k}{\tilde r_4^2} \, e^{-2A} \,, \label{eom2} \\
	\omega_2'' + 4 A' \omega_2' = -\frac{4}{\sqrt{15}} \Lambda \, e^{-\frac{2\omega_2}{\sqrt{15}}} \,, \label{eom3} \\
	\omega_3'' + 4 A' \omega_3' = 0 \,, \label{eom4}
\end{gather}
where primes denote derivatives with respect to $y$.

We wish to compare this two-scalar system with a 5D theory containing a single scalar field $\f(y)$ and a potential $V(\f)$ in the same domain-wall ansatz whose equations of motion are
\begin{gather}
	12 {A'}^2 = \frac{1}{2} {\f'}^2 - V + \frac{12\k}{\tilde r_4^2} e^{-2A}  \,, \label{EOM1} \\
	{A''} = -\frac{1}{6} {\f'}^2 - \frac{\k}{\tilde r_4^2} e^{-2A}  \,, \label{EOM2} \\
	{\f''} + 4 {A'} {\f'} = \partial_\f V \,. \label{EOM3}
\end{gather}
To relate the two descriptions, define the effective kinetic term and potential via
\be \label{new}
{\f'}^2 = (\omega_2')^2 + (\omega_3')^2 \sp V(\f) = 2\Lambda \, e^{-\frac{2\omega_2}{\sqrt{15}}} \,.
\ee
Under (\ref{new}), the Einstein equations (\ref{eom1}) and (\ref{eom2}) immediately map to (\ref{EOM1}) and (\ref{EOM2}). To verify the scalar equation (\ref{EOM3}), we multiply it by $\f'$ to rewrite it as
\be
\frac{d}{dy}\left(\frac{1}{2}{\f'}^2 - V\right) = -4 A' {\f'}^2 \,.
\ee
Substituting the definitions (\ref{new}) and using (\ref{eom3})--(\ref{eom4}), the left-hand side becomes
\begin{gather}
	\frac{d}{dy}\left[\frac{1}{2}\big((\omega_2')^2 + (\omega_3')^2\big) - 2\Lambda \, e^{-\frac{2\omega_2}{\sqrt{15}}}\right]
	= \omega_2'\omega_2'' + \omega_3'\omega_3'' + \frac{4\Lambda}{\sqrt{15}} \omega_2' \, e^{-\frac{2\omega_2}{\sqrt{15}}} \nonumber\\
	= \omega_2'(-4 A' \omega_2') + \omega_3'(-4 A' \omega_3')
	= -4 A'\big((\omega_2')^2 + (\omega_3')^2\big) \,,
\end{gather}
which matches $-4 A' {\f'}^2$. Consequently, any solution to the two-scalar system (\ref{eom1})--(\ref{eom4}) (with non-vanishing $\f'$) is also a solution to the single-scalar equations (\ref{EOM1})--(\ref{EOM3}) under the identifications (\ref{new}).

\subsubsection{5D single scalar theory}
Table \ref{f5D} summarizes how the known regular 7D solutions translate into our 5D setup, showing the leading-order asymptotic behaviors for each branch (satisfy the equations of motion \eqref{eom1}--\eqref{eom4}). We deliberately excluded the MF$^{UV}$ and F$^{UV}$ boundaries here. Because those asymptotic solutions do not sit at the minimum of the 7D potential, their dynamics simply cannot be captured by this restricted 5D truncation.
\begin{table}[ht]
	\centering
	\setlength{\tabcolsep}{8pt}
	\small
	\renewcommand{\arraystretch}{1.5}
	\begin{tabular}{|c|c|c|c|c|}
		\hline
		\textbf{$d=5$}
		& $\k$
		& \(\boldsymbol{e^{2A}}\)
		& \(\boldsymbol{e^{2\omega_2}}\)
		& \(\boldsymbol{e^{2\omega_3}}\)
		\\ \hline\hline
		
		\multicolumn{5}{|c|}{\(\boldsymbol{y \to 0}\)} \\ \hline
		
		W$^{IR}$
		& $\pm 1,0$
		& $\sim y^{\frac{1}{2}}$
		& $\sim y^{\frac{\sqrt{15}}{2}}$
		& $\sim y^{-\frac{3}{2}}$
		\\ \hline
		
		MD$_2^{IR}$
		& $\pm 1,0$
		& $\sim y^{\frac{1}{2}}$
		& $\sim y^{\frac{\sqrt{15}}{2}}$
		& $\sim y^{\frac{3}{2}}$
		\\ \hline
		
		D$_5^{IR}$
		& $+1$
		& $\sim y^2$
		& finite
		& finite
		\\ \hline
		
		AdS$_{3,4}^{IR}$
		& $-1$
		& $\sim y^2$
		& $\sim y^{2\sqrt{15}}$
		& finite
		\\ \hline
		
		AdS$_7^{IR}$
		& 0
		& $\sim y^5$
		& $\sim y^{2\sqrt{15}}$
		& finite
		\\ \hline\hline
		
		\multicolumn{5}{|c|}{\(\boldsymbol{y \to \infty}\)} \\ \hline
		
		AdS$_{3,4}^{UV}$
		& $-1$
		& $\sim y^2$
		& $\sim y^{2\sqrt{15}}$
		& finite
		\\ \hline
		
		AdS$_7^{UV}$
		& $\pm 1,0$
		& $\sim y^5$
		& $\sim y^{2\sqrt{15}}$
		& finite
		\\ \hline
		
	\end{tabular}
	\caption{\footnotesize{Asymptotic behavior of the 5-dimensional warp factor $e^{2A}$ and the scalar fields $\omega_2$ and $\omega_3$ for known 7D regular asymptotic solutions.}}
	\label{f5D}
\end{table}

Using the map \eqref{new}, we can extract the leading asymptotic behavior of the effective scalar $\f(y)$ and reconstruct the corresponding potential $V(\f)$ for each branch listed in table \ref{f5D}:

\begin{itemize}
	\item \textbf{W$^{IR}$ ($y \to 0$):}
	From the asymptotic relations \eqref{obas}, we have $e^{2\omega_2} \sim y^{\frac{\sqrt{15}}{2}}$ and $e^{2\omega_3} \sim y^{-\frac{3}{2}}$. Substituting these into \eqref{new} yields
	\be
	\dot\f^2 \simeq \frac{3}{2y^2} \quad \implies \quad \f(y) \simeq  \sqrt{\frac{3}{2}}\ln y + \f_0\,.
	\ee
	Inverting this relation for $y(\f)$, the leading potential takes the exponential form
	\be
	V(\f) \sim \Lambda e^{- \frac{1}{\sqrt{6}}(\f-\f_0)}\,.
	\ee
	
	\item \textbf{MD$_2^{IR}$ ($y \to 0$):}
	In this branch, $e^{2\omega_2} \sim y^{\frac{\sqrt{15}}{2}}$ and $e^{2\omega_3} \sim y^{\frac{3}{2}}$. Since $\dot\f^2$ is sensitive only to the squares of the derivatives $\dot\omega_2$ and $\dot\omega_3$, it leads to the same scalar profile and potential as in the W$^{IR}$ branch
	\be
	\dot\f^2 \simeq \frac{3}{2y^2} \quad \implies \quad \f(y) \simeq  \sqrt{\frac{3}{2}}\ln y + \f_0\,,
	\ee
	and consequently
	\be
	V(\f) \sim \Lambda e^{- \frac{1}{\sqrt{6}}(\f-\f_0)}\,.
	\ee
	
	\item \textbf{D$_5^{IR}$ ($y \to 0$):}
	Since both $\omega_2$ and $\omega_3$ approach finite constants as $y \to 0$, the effective scalar and potential remain constant at leading order
	\be
	\f(y) \simeq \f_0 \quad (\text{finite}) \sp V(\f) \simeq \text{const}\,.
	\ee
	
	\item \textbf{AdS$_{3,4}^{IR}$ and AdS$_7^{IR}$ ($y \to 0$):}
	In both of these IR branches, $e^{2\omega_2} \sim y^{2\sqrt{15}}$ while $e^{2\omega_3}$ approaches a finite constant. Thus,
	\be
	\dot\f^2 \simeq \frac{15}{y^2} \quad \implies \quad \f(y) \simeq  \sqrt{15}\ln y + \f_0\,,
	\ee
	which gives the potential
	\be
	V(\f) \sim \Lambda e^{- \frac{2}{\sqrt{15}}(\f-\f_0)}\,.
	\ee
	
	\item \textbf{AdS$_{3,4}^{UV}$ and AdS$_7^{UV}$ ($y \to \infty$):}
	Similarly, in both UV branches we find $e^{2\omega_2} \sim y^{2\sqrt{15}}$ with finite $e^{2\omega_3}$ at leading order. Therefore,
	\be
	\dot\f^2 \simeq \frac{15}{y^2} \quad \implies \quad \f(y) \simeq - \sqrt{15}\ln y + \f_0\,,
	\ee
	leading to
	\be\label{pots}
	V(\f) \sim \Lambda e^{+ \frac{2}{\sqrt{15}}(\f-\f_0)}\,.
	\ee
\end{itemize}

In holographic QCD and 5D Einstein--dilaton models dual to $d=4$ gauge theories, an asymptotic exponential potential of the form $V(\f) \sim e^{2a\f}$ (for instance, as $\f \to +\infty$ in the deep IR) yields a physically acceptable, confining dual theory provided the exponent $a$ lies within the window
\be
\frac{1}{\sqrt{6}} < a < \frac{2}{\sqrt{6}}\,.
\ee
Both bounds carry distinct physical meanings:
\begin{itemize}
	\item \textbf{Lower bound ($a > \frac{1}{\sqrt{6}}$) --- Confinement:} This condition places the IR singularity at a finite conformal radial distance, acting as an effective IR wall that produces a discrete, gapped spectrum, while generating a non-zero minimum in the string-frame warp factor that leads to an area law for the Wilson loop.
	
	\item \textbf{Upper bound ($a < \frac{2}{\sqrt{6}}$) --- Gubser's criterion:} For $a \geq \frac{2}{\sqrt{6}}$, the potential grows too steeply in the IR and violates Gubser's criterion, rendering the IR curvature singularity physically unacceptable (``bad'') as it cannot be resolved by uplifting to higher dimensions.
\end{itemize}

However, diagnosing confinement via this criterion relies on the presence of a
standard UV boundary. Because such a UV boundary is absent in our 5D models, the
above analysis cannot be directly applied to distinguish between confining and
non-confining regimes. For this reason, in the next section we turn directly to
the graviton mass spectrum and analyze its asymptotic potential to determine
whether these backgrounds yield discrete or continuous spectra.

\subsection{Asymptotic graviton potential and mass spectrum}

To examine whether the 4D graviton mass spectrum is discrete or continuous in these 5D models, we consider transverse-traceless tensor perturbations around the domain-wall metric \eqref{5wa},
\begin{equation}
	ds_5^2 = dy^2 + e^{2A(y)}\big(\hat{g}_{\mu\nu} + h_{\mu\nu}\big)dx^\mu dx^\nu \,,
\end{equation}
where $\hat{g}_{\mu\nu}$ is a maximally symmetric 4D metric with Ricci tensor $\hat{R}_{\mu\nu} = \frac{3\kappa}{\tilde{r}_4^2}\hat{g}_{\mu\nu}$, and $h_{\mu\nu}$ satisfies $\hat{\nabla}^\mu h_{\mu\nu} = 0$ and $\hat{g}^{\mu\nu} h_{\mu\nu} = 0$. In this scalar--tensor background, the tensor perturbations decouple from the scalar fluctuations \cite{Ahmad-theta}.

Introducing the conformal radial coordinate $z$ defined by $dz = e^{-A(y)}\,dy$ and separating variables via $h_{\mu\nu}(x,z) = \psi(z)\,\epsilon_{\mu\nu}(x)$ with $\big(\hat{\nabla}^2 - \frac{2\kappa}{\tilde{r}_4^2}\big)\epsilon_{\mu\nu} = m^2 \epsilon_{\mu\nu}$, the linearized Einstein equation yields
\begin{equation}
	\ddot{\psi}(z) + 3\dot{A}(z)\dot{\psi}(z) + m^2 \psi(z) = 0 \,,
\end{equation}
where dots denote derivatives with respect to $z$. Performing the wave function redefinition $\psi(z) = e^{-\frac{3}{2}A(z)}\Psi(z)$ brings this equation into the 1D Schr\"odinger form
\begin{equation} \label{schro_grav}
	-\ddot{\Psi}(z) + V_{\text{grav}}(z)\Psi(z) = m^2 \Psi(z) \,,
\end{equation}
where the effective graviton potential is given by
\begin{equation} \label{Vgrav}
	V_{\text{grav}}(z) = \frac{3}{2}\ddot{A} + \frac{9}{4}\dot{A}^2
	= e^{-\frac{3}{2}A(z)}\frac{d^2}{dz^2}\!\left(e^{\frac{3}{2}A(z)}\right)
	= e^{2A(y)}\left(\frac{3}{2}A''(y) + \frac{15}{4}A'(y)^2\right).
\end{equation}
For a generic power-law asymptotic warp factor $e^{2A(y)} \simeq c^2 y^p$, equation \eqref{Vgrav} evaluates to
\begin{equation}
	V_{\text{grav}}(y) \simeq \frac{3p(5p-4)}{16}\,c^2 y^{p-2} \,.
\end{equation}
Using the asymptotic solutions in table \ref{f5D}, together with the equations of motion \eqref{eom1}--\eqref{eom2}, we obtain the conformal coordinate range and the asymptotic graviton potential $V_{\text{grav}}(z)$ for each branch:

\begin{itemize}
	\item \textbf{W$^{IR}$ and MD$_2^{IR}$ ($y \to 0$, $\kappa = \pm 1, 0$):}
	Here $e^{2A} \simeq c^2 y^{1/2}$ ($p = 1/2$). Integrating $dz = c^{-1}y^{-1/4}dy$ yields $z - z_{\text{IR}} = \frac{4}{3c}y^{3/4}$, so $y \to 0^+$ corresponds to a finite endpoint $z \to z_{\text{IR}}^+$. Then the potential becomes
	\begin{equation}
		V_{\text{grav}}(z) \simeq -\frac{1}{4(z - z_{\text{IR}})^2} \qquad (z \to z_{\text{IR}}^+) \,.
	\end{equation}
	
	\item \textbf{D$_5^{IR}$ ($y \to 0$, $\kappa = +1$):}
	Here $e^{2A} \simeq c^2 y^2$ ($p = 2$) with finite scalars $\omega_2,\omega_3$. From \eqref{eom1}--\eqref{eom2}, $A'' = -\frac{1}{y^2} = -\frac{1}{\tilde{r}_4^2 c^2 y^2}$ fixes $c^2 = \frac{1}{\tilde{r}_4^2}$. The conformal coordinate is $z \simeq \tilde{r}_4 \ln y \to -\infty$ as $y \to 0^+$. In this case, the potential approaches a positive constant
	\begin{equation}
		V_{\text{grav}}(z) \to \frac{9}{4\tilde{r}_4^2} \qquad (z \to -\infty) \,.
	\end{equation}
	This infinite tail produces a continuous spectrum for $m^2 \ge \frac{9}{4\tilde{r}_4^2}$.
	
	\item \textbf{AdS$_{3,4}^{IR}$ ($y \to 0$, $\kappa = -1$) and AdS$_{3,4}^{UV}$ ($y \to \infty$, $\kappa = -1$):}
	In both branches $e^{2A} \simeq c^2 y^2$ ($p = 2$) and $\omega_2 \simeq \sqrt{15}\ln y$. Substituting these into equation \eqref{eom2} fixes $c^2 = \frac{2}{3\tilde{r}_4^2}$. Thus $z \simeq \frac{1}{c}\ln y \to -\infty$ for AdS$_{3,4}^{IR}$ ($y \to 0^+$) and $z \to +\infty$ for AdS$_{3,4}^{UV}$ ($y \to \infty$). In both limits,
	\begin{equation}
		V_{\text{grav}}(z) \to \frac{9}{4}c^2 = \frac{3}{2\tilde{r}_4^2} \qquad (z \to \mp\infty) \,.
	\end{equation}
	Because $|z| \to \infty$ with a finite asymptotic potential, both branches give rise to a continuous spectrum for $m^2 \ge \frac{3}{2\tilde{r}_4^2}$.
	
	\item \textbf{AdS$_7^{IR}$ ($y \to 0$, $\kappa = 0$):}
	Here $e^{2A} \simeq c^2 y^5$ ($p = 5$). Integrating $dz = c^{-1}y^{-5/2}dy$ yields $z - z_0 = -\frac{2}{3c}y^{-3/2} \to -\infty$ as $y \to 0^+$. We find
	\begin{equation}
		V_{\text{grav}}(z) \simeq \frac{35}{4z^2} \to 0^+ \qquad (z \to -\infty) \,.
	\end{equation}
Therefore, this branch yields a gapless continuous spectrum for $m^2 \ge 0$.
	
	\item \textbf{AdS$_7^{UV}$ ($y \to \infty$, $\kappa = \pm 1, 0$):}
	Again $e^{2A} \simeq c^2 y^5$ ($p = 5$), so $z - z_{\text{UV}} = -\frac{2}{3c}y^{-3/2} \to 0^-$ reaches a finite coordinate $z_{\text{UV}}$ as $y \to \infty$. Therefore, the potential diverges as
	\begin{equation}
		V_{\text{grav}}(z) \simeq \frac{35}{4(z_{\text{UV}} - z)^2} \to +\infty \qquad (z \to z_{\text{UV}}^-) \,.
	\end{equation}
\end{itemize}

It is worth clarifying why the $\text{AdS}_7^{UV} \to \text{W}^{IR}$ and $\text{AdS}_7^{UV} \to \text{MD}_2^{IR}$ flows yield a discrete spectrum even though $V_{\text{grav}}(z) \to -\infty$ (rather than $+\infty$) at the IR endpoint $z_{\text{IR}}$. The requirement that $V_{\text{grav}}(z) \to +\infty$ at both ends applies when $z$ spans an \emph{infinite} interval $(-\infty, +\infty)$; on a \emph{finite} interval $(z_{\text{IR}}, z_{\text{UV}})$, discreteness follows from the finite conformal length once proper boundary conditions hold at the endpoints (much like a particle in a finite box). More generally, if a warp factor shrinks near a finite IR endpoint as $e^{A(z)} \sim (z - z_{\text{IR}})^\alpha$ ($\alpha > 0$), then $e^{\frac{3}{2}A(z)} \sim (z - z_{\text{IR}})^\beta$ with $\beta = \frac{3}{2}\alpha$ and
\begin{equation}
	V_{\text{grav}}(z) \simeq \frac{\beta(\beta - 1)}{(z - z_{\text{IR}})^2} \,.
\end{equation}
Consequently, whenever $0 < \alpha < 2/3$ ($0 < \beta < 1$), the potential near a shrinking 5D singularity is negative rather than positively divergent, as in $\text{W}^{IR}$ and $\text{MD}_2^{IR}$. For a general inverse-square potential $V(z) = \frac{c}{z^2} = \frac{\nu^2 - 1/4}{z^2}$ near $z = 0$, the spectral behavior falls into three regimes:
\begin{enumerate}
	\item $c \ge \frac{3}{4}$ ($\nu \ge 1$, limit-point): $V(z) \to +\infty$ strongly enough that one solution ($z^{1/2-\nu}$) is non-normalizable. No boundary condition is needed, and the endpoint acts as an impenetrable wall (this is the case at $\text{AdS}_7^{UV}$, where $c = \frac{35}{4}$ and $\nu = 3$).
	\item $-\frac{1}{4} \leq c < \frac{3}{4}$ ($0 \leq \nu < 1$): here both independent solutions near $z_{\text{IR}}$ are square-integrable, so normalizability alone does not uniquely select a solution in 5D. Specifically, at the critical value $c = -\frac{1}{4}$ ($\nu = 0$, as in $\text{W}^{IR}$ and $\text{MD}_2^{IR}$), the two solutions behave as $\Psi \sim (z - z_{\text{IR}})^{1/2}$ and $(z - z_{\text{IR}})^{1/2}\ln(z - z_{\text{IR}})$, which correspond to $\psi \sim \text{const}$ and $\psi \sim \ln(z - z_{\text{IR}})$ for the original graviton wave function $\psi = e^{-\frac{3}{2}A}\Psi$. Because $c \ge -\frac{1}{4}$, the solutions are non-oscillatory, and Hardy's inequality ($\int_0^\infty |\Psi'|^2 dz \ge \frac{1}{4}\int_0^\infty \frac{|\Psi|^2}{z^2}dz$) guarantees that the kinetic energy balances the attractive potential so that $m^2$ remains bounded from below. While the 5D theory requires an IR boundary condition to distinguish between the two branches at the singularity $z_{\text{IR}}$, regularity of the 11D lift uniquely selects the finite branch $\psi \sim \text{const}$ (the Friedrichs extension $\Psi \sim (z - z_{\text{IR}})^{1/2}$, giving $m^2 > 0$). Together with the finite conformal length $z_{\text{UV}} - z_{\text{IR}} < \infty$, this yields a purely discrete mass spectrum.
	\item $c < -\frac{1}{4}$ ($\nu$ imaginary): the solutions oscillate infinitely fast as $z \to 0$, leading to a spectrum unbounded from below.
\end{enumerate}

Table \ref{gspec} combines the IR and UV asymptotics for all twelve allowed flows. For each choice of the 4D curvature $\kappa=0,\pm 1$, the table lists the full conformal domain $(z_{\text{IR}}, z_{\text{UV}})$, the leading behavior of $V_{\text{grav}}(z)$ at both ends, and the resulting structure of the 4D graviton mass spectrum, which splits into three distinct classes:
\begin{itemize}
	\item \textbf{Purely discrete spectra ($\text{AdS}_7^{UV} \to \text{W}^{IR}$ and $\text{AdS}_7^{UV} \to \text{MD}_2^{IR}$, for $\kappa = 0, \pm 1$):} In these six flows, both $z_{\text{IR}}$ and $z_{\text{UV}}$ are finite, confining the graviton wave function to a finite conformal box. The UV barrier $+\frac{35}{4(z_{\text{UV}}-z)^2}$ acts as a limit-point wall, while the IR singularity $-\frac{1}{4(z-z_{\text{IR}})^2}$ is regularized by the boundary condition fixed by 11D regularity, producing an infinite discrete tower of massive spin-2 states.
	\item \textbf{Gapless continuous spectrum ($\text{AdS}_7^{UV} \to \text{AdS}_7^{IR}$, $\kappa = 0$):} While the UV boundary sits at finite $z_{\text{UV}}$, the IR extends to $z \to -\infty$ where $V_{\text{grav}}(z) \simeq \frac{35}{4z^2} \to 0^+$. Because the potential decays to zero at infinity, graviton modes of any $m^2 > 0$ propagate freely into the IR region, resulting in a gapless continuum $m^2 \ge 0$ (analogous to the Poincar\'e patch of $\text{AdS}_7$).
	\item \textbf{Gapped continuous spectra ($\text{AdS}_7^{UV} \to \text{D}_5^{IR}$, $\text{AdS}_7^{UV} \to \text{AdS}_{3,4}^{IR}$, and all $\text{AdS}_{3,4}^{UV}$ flows):} In the remaining five models, at least one endpoint runs to $|z| \to \infty$ where $V_{\text{grav}}(z)$ approaches a positive constant $V_\infty = \frac{9}{4\tilde{r}_4^2}$ (for $\text{D}_5^{IR}$) or $V_\infty = \frac{3}{2\tilde{r}_4^2}$ (for $\text{AdS}_{3,4}^{IR/UV}$). Consequently, the essential spectrum is continuous above the mass gap $m^2 \ge V_\infty$. Note in particular that for $\text{AdS}_{3,4}^{UV} \to \text{W}^{IR}/\text{MD}_2^{IR}$, even though the IR lies at finite $z_{\text{IR}}$, the UV extends to $z \to +\infty$ with $V_{\text{grav}} \to \frac{3}{2\tilde{r}_4^2}$, preventing the spectrum from being purely discrete.
\end{itemize}

\begin{table}[t]
	\centering
	\setlength{\tabcolsep}{6pt}
	\small
	\renewcommand{\arraystretch}{1.45}
	\begin{tabular}{|c|c|c|c|c|l|}
		\hline
		\textbf{$\kappa$}
		& \textbf{solution}
		& \textbf{range of $z$}
		& \textbf{IR}
		& \textbf{UV}
		& \textbf{mass spectrum}
		\\ \hline\hline
		
		\multirow{3}{*}{$0$}
		& $\text{AdS}_7^{UV} \to \text{W}^{IR}$
		& $(z_{\text{IR}}, z_{\text{UV}})$
		& $-\frac{1}{4(z-z_{\text{IR}})^2}$
		& $\frac{35}{4(z_{\text{UV}}-z)^2}$
		& Discrete (with IR BC)
		\\ \cline{2-6}
		
		& $\text{AdS}_7^{UV} \to \text{MD}_2^{IR}$
		& $(z_{\text{IR}}, z_{\text{UV}})$
		& $-\frac{1}{4(z-z_{\text{IR}})^2}$
		& $\frac{35}{4(z_{\text{UV}}-z)^2}$
		& Discrete (with IR BC)
		\\ \cline{2-6}
		
		& $\text{AdS}_7^{UV} \to \text{AdS}_7^{IR}$
		& $(-\infty, z_{\text{UV}})$
		& $\frac{35}{4z^2} \to 0^+$
		& $\frac{35}{4(z_{\text{UV}}-z)^2}$
		& Continuous, $m^2 \ge 0$
		\\ \hline
		
		\multirow{3}{*}{$+1$}
		& $\text{AdS}_7^{UV} \to \text{W}^{IR}$
		& $(z_{\text{IR}}, z_{\text{UV}})$
		& $-\frac{1}{4(z-z_{\text{IR}})^2}$
		& $\frac{35}{4(z_{\text{UV}}-z)^2}$
		& Discrete (with IR BC)
		\\ \cline{2-6}
		
		& $\text{AdS}_7^{UV} \to \text{MD}_2^{IR}$
		& $(z_{\text{IR}}, z_{\text{UV}})$
		& $-\frac{1}{4(z-z_{\text{IR}})^2}$
		& $\frac{35}{4(z_{\text{UV}}-z)^2}$
		& Discrete (with IR BC)
		\\ \cline{2-6}
		
		& $\text{AdS}_7^{UV} \to \text{D}_5^{IR}$
		& $(-\infty, z_{\text{UV}})$
		& $\to \frac{9}{4\tilde{r}_4^2}$
		& $\frac{35}{4(z_{\text{UV}}-z)^2}$
		& Continuous, $m^2 \ge \frac{9}{4\tilde{r}_4^2}$
		\\ \hline
		
		\multirow{6}{*}{$-1$}
		& $\text{AdS}_7^{UV} \to \text{W}^{IR}$
		& $(z_{\text{IR}}, z_{\text{UV}})$
		& $-\frac{1}{4(z-z_{\text{IR}})^2}$
		& $\frac{35}{4(z_{\text{UV}}-z)^2}$
		& Discrete (with IR BC)
		\\ \cline{2-6}
		
		& $\text{AdS}_7^{UV} \to \text{MD}_2^{IR}$
		& $(z_{\text{IR}}, z_{\text{UV}})$
		& $-\frac{1}{4(z-z_{\text{IR}})^2}$
		& $\frac{35}{4(z_{\text{UV}}-z)^2}$
		& Discrete (with IR BC)
		\\ \cline{2-6}
		
		& $\text{AdS}_7^{UV} \to \text{AdS}_{3,4}^{IR}$
		& $(-\infty, z_{\text{UV}})$
		& $\to \frac{3}{2\tilde{r}_4^2}$
		& $\frac{35}{4(z_{\text{UV}}-z)^2}$
		& Continuous, $m^2 \ge \frac{3}{2\tilde{r}_4^2}$
		\\ \cline{2-6}
		
		& $\text{AdS}_{3,4}^{UV} \to \text{W}^{IR}$
		& $(z_{\text{IR}}, +\infty)$
		& $-\frac{1}{4(z-z_{\text{IR}})^2}$
		& $\to \frac{3}{2\tilde{r}_4^2}$
		& Continuous, $m^2 \ge \frac{3}{2\tilde{r}_4^2}$
		\\ \cline{2-6}
		
		& $\text{AdS}_{3,4}^{UV} \to \text{MD}_2^{IR}$
		& $(z_{\text{IR}}, +\infty)$
		& $-\frac{1}{4(z-z_{\text{IR}})^2}$
		& $\to \frac{3}{2\tilde{r}_4^2}$
		& Continuous, $m^2 \ge \frac{3}{2\tilde{r}_4^2}$
		\\ \cline{2-6}
		
		& $\text{AdS}_{3,4}^{UV} \to \text{AdS}_{3,4}^{IR}$
		& $(-\infty, +\infty)$
		& $\to \frac{3}{2\tilde{r}_4^2}$
		& $\to \frac{3}{2\tilde{r}_4^2}$
		& Continuous, $m^2 \ge \frac{3}{2\tilde{r}_4^2}$
		\\ \hline
	\end{tabular}
\caption{\footnotesize{For each allowed regular solution listed in the second column, the third through sixth columns summarize the conformal coordinate range, the asymptotic graviton potential $V_{\text{grav}}(z)$ in the IR and UV limits, and the nature of the 4D graviton mass spectrum, respectively. Here, ``with IR BC'' indicates that a boundary condition is imposed at the 5D singular endpoint $z_{\text{IR}}$ ($\text{W}^{IR}$ or $\text{MD}_2^{IR}$) to select the regular branch, as uniquely determined by the smooth 11D uplift.}}
	\label{gspec}
\end{table}

\subsubsection{5D two scalars theory}

 Since the 5D potential of \eqref{V5omega} is purely exponential, it has no finite extrema (its gradient vanishes only in the asymptotic limit $\omega_2 \to +\infty$). Therefore, the scalar field $\omega_2$ cannot settle at a constant value, meaning this 5D theory does not admit an AdS vacuum.

From the perspective of the 5D effective theory, the shrinking end-points and asymptotic solutions of 7D describe as follows:

\begin{enumerate}
	\item \textbf{Regular shrinking end-point (D$_5^{IR}$):} Here, the 5D metric locally behaves as $ds_5^2 \approx dy^2 + y^2 d\Omega_4^2$, while both $\omega_2$ and $\omega_3$ freeze at finite constants. Physically, this means the D$_5^{IR}$ branch represents a perfectly regular, smooth capping off of the 5D geometry with no scalar singularities.
	
	\item \textbf{Singular shrinking end-points (W$^{IR}$ and MD$_2^{IR}$):} In these branches, the warp factor scales as $e^{2A} \sim y^{1/2}$. This creates a naked curvature singularity at $y=0$, which is clearly visible in the 5D Ricci scalar since $A'' \sim -y^{-2}$. At the same time, in the W$^{IR}$ branch $\omega_2 \to -\infty$  while $\omega_3 \to +\infty$, whereas in the MD$_2^{IR}$ branch both $\omega_2$ and $\omega_3$ run off to $-\infty$.
	
	\item \textbf{Regular shrinking end-points (AdS$_{3,4}^{IR}$ and AdS$_7^{IR}$):} For these solutions, $\omega_3$ stays finite, while $\omega_2 \to -\infty$. Despite this divergent behavior, the solution avoids a singularity because the kinetic term perfectly balances against the exponential potential in \eqref{V5omega}.
	
	\item \textbf{Asymptotic solutions (AdS$_{3,4}^{UV}$ and AdS$_7^{UV}$):} As $y \to \infty$, $\omega_3$ remains finite while $\omega_2 \to +\infty$. This pushes the potential toward its global minimum, and the kinetic term simultaneously vanishes.
\end{enumerate}
It should be stressed that, despite the singularities in these asymptotics, the associated eleven-dimensional solutions are all regular!.

Table \ref{sols5} summarizes the trajectories of the 5D scalar fields $\omega_2$ and $\omega_3$ along the regular 7D solutions. In every branch, the flow originates in the UV ($AdS_7$ or $AdS_{3,4}$) with $\omega_2 \to +\infty$ while $\omega_3$ is fixed at a finite constant, and branches out according to the nature of the IR end-point.
\begin{table}[t]
	\centering
	\renewcommand{\arraystretch}{1.4}
	\small
	\begin{tabular}{|c|c|c|c|}
		\hline
		\textbf{$\kappa$} & \textbf{7D solutions} & $\boldsymbol{\omega_2}$ & $\boldsymbol{\omega_3}$ \\
		\hline
		\multirow{3}{*}{$0$}
		& $AdS_7^{UV} \to W^{IR}$      & $+\infty \to -\infty$ & finite $\to +\infty$ \\
		& $AdS_7^{UV} \to MD_2^{IR}$   & $+\infty \to -\infty$ & finite $\to -\infty$ \\
		& $AdS_7^{UV} \to AdS_7^{IR}$  & $+\infty \to -\infty$ & finite $\to$ finite \\
		\hline
		\multirow{3}{*}{$1$}
		& $AdS_7^{UV} \to W^{IR}$      & $+\infty \to -\infty$ & finite $\to +\infty$ \\
		& $AdS_7^{UV} \to MD_2^{IR}$   & $+\infty \to -\infty$ & finite $\to -\infty$ \\
		& $AdS_7^{UV} \to D_5^{IR}$    & $+\infty \to$ finite  & finite $\to$ finite \\
		\hline
		\multirow{6}{*}{$-1$}
		& $AdS_7^{UV} \to W^{IR}$         & $+\infty \to -\infty$ & finite $\to +\infty$ \\
		& $AdS_7^{UV} \to MD_2^{IR}$      & $+\infty \to -\infty$ & finite $\to -\infty$ \\
		& $AdS_7^{UV} \to AdS_{3,4}^{IR}$ & $+\infty \to -\infty$ & finite $\to$ finite \\
		\cline{2-4}
		& $AdS_{3,4}^{UV} \to W^{IR}$         & $+\infty \to -\infty$ & finite $\to +\infty$ \\
		& $AdS_{3,4}^{UV} \to MD_2^{IR}$      & $+\infty \to -\infty$ & finite $\to -\infty$ \\
		& $AdS_{3,4}^{UV} \to AdS_{3,4}^{IR}$ & $+\infty \to -\infty$ & finite $\to$ finite \\
		\hline
	\end{tabular}
	\caption{Summary of all allowed solutions and the corresponding behavior of the 5D scalar fields.}
	\label{sols5}
\end{table}



\begin{thebibliography}{100}

\bibitem{Malda}
J.~M.~Maldacena,
{\em ``The Large $N$ limit of superconformal field theories and supergravity,''}
\hrj{10.4310/ATMP.1998.v2.n2.a1}{Adv. Theor. Math. Phys. \textbf{2} (1998), 231-252};
\hre{hep-th}{9711200}.

\bibitem{Witten-1}
E.~Witten,
{\em ``Anti-de Sitter space, thermal phase transition, and confinement in gauge theories,''}
\hrj{10.4310/ATMP.1998.v2.n3.a3}{Adv. Theor. Math. Phys. \textbf{2} (1998), 505-532};
\hre{hep-th}{9803131}.

\bibitem{book}
E.~Kiritsis,
\href{https://press.princeton.edu/books/hardcover/9780691155791/string-theory-in-a-nutshell}{\em ``String Theory in a Nutshell: Second Edition,''}
Princeton University Press, 2019,
ISBN 978-0-691-15579-1, 978-0-691-18896-6.

\bibitem{Oz}
C.~Csaki, H.~Ooguri, Y.~Oz and J.~Terning,
{\em ``Glueball mass spectrum from supergravity,''}
\hrj{10.1088/1126-6708/1999/01/017}{JHEP \textbf{01} (1999), 017};
\hre{hep-th}{9806021}.

\bibitem{Cobi}
Y.~Kinar, E.~Schreiber and J.~Sonnenschein,
{\em ``Q anti-Q potential from strings in curved space-time: Classical results,''}
\hrj{10.1016/S0550-3213(99)00652-5}{Nucl. Phys. B \textbf{566} (2000), 103-125};
\hre{hep-th}{9811192}.

\bibitem{Aharony}
O.~Aharony, J.~Sonnenschein and S.~Yankielowicz,
{\em ``A Holographic model of deconfinement and chiral symmetry restoration,''}
\hrj{10.1016/j.aop.2006.11.002}{Annals Phys. \textbf{322} (2007), 1420-1443};
\hre{hep-th}{0604161}.

\bibitem{Witten-2}
E.~Witten,
{\em ``$\theta$-dependence in the large N limit of four-dimensional gauge theories,''}
\hrj{10.1103/PhysRevLett.81.2862}{Phys. Rev. Lett. \textbf{81} (1998), 2862-2865};
\hre{hep-th}{9807109}.

\bibitem{Biga1}
F.~Bigazzi, A.~L.~Cotrone and R.~Sisca,
{\em ``Notes on $\theta$-Dependence in Holographic Yang-Mills,''}
\hrj{10.1007/JHEP08(2015)090}{JHEP \textbf{08} (2015), 090};
\hri{1506.03826}{ [hep-th]}.

\bibitem{Biga2}
L.~Bartolini, F.~Bigazzi, S.~Bolognesi, A.~L.~Cotrone and A.~Manenti,
{\em ``Theta dependence in Holographic QCD,''}
\hrj{10.1007/JHEP02(2017)029}{JHEP \textbf{02} (2017), 029};
\hri{1611.00048}{ [hep-th]}.

\bibitem{SS}
T.~Sakai and S.~Sugimoto,
{\em ``Low energy hadron physics in holographic QCD,''}
\hrj{10.1143/PTP.113.843}{Prog. Theor. Phys. \textbf{113} (2005), 843-882};
\hre{hep-th}{0412141};\\
{\em ``More on a holographic dual of QCD,''}
\hrj{10.1143/PTP.114.1083}{Prog. Theor. Phys. \textbf{114} (2005), 1083-1118};
\hre{hep-th}{0507073}.

\bibitem{SS2}
H.~Hata, T.~Sakai, S.~Sugimoto and S.~Yamato,
{\em ``Baryons from instantons in holographic QCD,''}
\hrj{10.1143/PTP.117.1157}{Prog. Theor. Phys. \textbf{117} (2007), 1157};
\hre{hep-th}{0701280}.

\bibitem{iQCD}
U.~Gursoy and E.~Kiritsis,
{\em ``Exploring improved holographic theories for QCD: Part I,''}
\hrj{10.1088/1126-6708/2008/02/032}{JHEP \textbf{02} (2008), 032};
\hri{0707.1324}{ [hep-th]};\\
U.~Gursoy, E.~Kiritsis and F.~Nitti,
{\em ``Exploring improved holographic theories for QCD: Part II,''}
\hrj{10.1088/1126-6708/2008/02/019}{JHEP \textbf{02} (2008), 019};
\hri{0707.1349}{ [hep-th]};\\
U.~Gursoy, E.~Kiritsis, L.~Mazzanti and F.~Nitti,
{\em ``Improved Holographic Yang-Mills at Finite Temperature: Comparison with Data,''}
\hrj{10.1016/j.nuclphysb.2009.05.017}{Nucl. Phys. B \textbf{820} (2009), 148-177};
\hri{0903.2859}{ [hep-th]};\\
U.~Gursoy, E.~Kiritsis, L.~Mazzanti, G.~Michalogiorgakis and F.~Nitti,
{\em ``Improved Holographic QCD,''}
\hrj{10.1007/978-3-642-04864-7_4}{Lect. Notes Phys. \textbf{828} (2011), 79};
\hri{1006.5461}{ [hep-th]}.

\bibitem{GN}
S.~S.~Gubser and A.~Nellore,
{\em ``Mimicking the QCD equation of state with a dual black hole,''}
\hrj{10.1103/PhysRevD.78.086007}{Phys. Rev. D \textbf{78} (2008), 086007};
\hri{0804.0434}{ [hep-th]}.

\bibitem{thermo}
U.~Gursoy, E.~Kiritsis, L.~Mazzanti and F.~Nitti,
{\em ``Holography and Thermodynamics of 5D Dilaton-gravity,''}
JHEP \textbf{05} (2009), 033;
\hri{0812.0792}{ [hep-th]}.

\bibitem{VQCD}
M.~Jarvinen and E.~Kiritsis,
{\em ``Holographic Models for QCD in the Veneziano Limit,''}
\hrj{10.1007/JHEP03(2012)002}{JHEP \textbf{03} (2012), 002};
\hri{1112.1261}{ [hep-ph]};\\
T.~Alho, M.~J{\"a}rvinen, K.~Kajantie, E.~Kiritsis and K.~Tuominen,
{\em ``On finite-temperature holographic QCD in the Veneziano limit,''}
\hrj{10.1007/JHEP01(2013)093}{JHEP \textbf{01} (2013), 093};
\hri{1210.4516}{ [hep-ph]};\\
T.~Alho, M.~J{\"a}rvinen, K.~Kajantie, E.~Kiritsis, C.~Rosen and K.~Tuominen,
{\em ``A holographic model for QCD in the Veneziano limit at finite temperature and density,''}
\hrj{10.1007/JHEP04(2014)124}{JHEP \textbf{04} (2014), 124} [erratum: JHEP \textbf{02} (2015), 033];
\hri{1312.5199}{ [hep-ph]}.

\bibitem{VQCD2}
D.~Arean, I.~Iatrakis, M.~J{\"a}rvinen and E.~Kiritsis,
{\em ``V-QCD: Spectra, the dilaton and the S-parameter,''}
\hrj{10.1016/j.physletb.2013.01.070}{Phys. Lett. B \textbf{720} (2013), 219-223};
\hri{1211.6125}{ [hep-ph]};\\
D.~Are{\'a}n, I.~Iatrakis, M.~J{\"a}rvinen and E.~Kiritsis,
{\em ``The discontinuities of conformal transitions and mass spectra of V-QCD,''}
\hrj{10.1007/JHEP11(2013)068}{JHEP \textbf{11} (2013), 068};
\hri{1309.2286}{ [hep-ph]};\\
M.~Jarvinen,
{\em ``Massive holographic QCD in the Veneziano limit,''}
\hrj{10.1007/JHEP07(2015)033}{JHEP \textbf{07} (2015), 033};
\hri{1501.07272}{ [hep-ph]};\\
D.~Arean, I.~Iatrakis, M.~Jarvinen and E.~Kiritsis,
{\em ``CP-odd sector and $\theta$ dynamics in holographic QCD,''}
\hrj{10.1103/PhysRevD.96.026001}{Phys. Rev. D \textbf{96} (2017) no.2, 026001};
\hri{1609.08922}{ [hep-ph]}.

\bibitem{VQCD3}
T.~Ishii, M.~J{\"a}rvinen and G.~Nijs,
{\em ``Cool baryon and quark matter in holographic QCD,''}
\hrj{10.1007/JHEP07(2019)003}{JHEP \textbf{07} (2019), 003};
\hri{1903.06169}{ [hep-ph]};\\
M.~J{\"a}rvinen, E.~Kiritsis, F.~Nitti and E.~Pr{\'e}au,
{\em ``Tachyon-dependent Chern-Simons terms and the V-QCD baryon,''}
\hrj{10.1007/JHEP12(2022)160}{JHEP \textbf{12} (2022), 160};
\hri{2209.05868}{ [hep-th]};\\
M.~J{\"a}rvinen, E.~Kiritsis, F.~Nitti and E.~Pr{\'e}au,
{\em ``The V-QCD baryon: numerical solution and baryon spectrum,''}
\hrj{10.1007/JHEP05(2023)081}{JHEP \textbf{05} (2023), 081};
\hri{2212.06747}{ [hep-th]}.

\bibitem{dissect}
E.~Kiritsis,
{\em ``Dissecting the string theory dual of QCD,''}
\hrj{10.1002/prop.200900011}{Fortsch. Phys. \textbf{57} (2009), 396-417};
\hri{0901.1772}{ [hep-th]}.

\bibitem{axion}
Y.~Hamada, E.~Kiritsis, F.~Nitti and L.~T.~Witkowski,
{\em ``Axion RG flows and the holographic dynamics of instanton densities,''}
\hrj{10.1088/1751-8121/ab4712}{J. Phys. A \textbf{52} (2019) no.45, 454003};
\hri{1905.03663}{ [hep-th]};\\
Y.~Hamada, E.~Kiritsis and F.~Nitti,
{\em ``Holographic Theories at Finite {\ensuremath{\theta}}-Angle, CP-Violation, Glueball Spectra and Strong-Coupling Instabilities,''}
\hrj{10.1002/prop.202000111}{Fortsch. Phys. \textbf{69} (2021) no.2, 2000111};
\hri{2007.13535}{ [hep-th]}.

\bibitem{Gubser}
S.~S.~Gubser,
{\em ``Curvature singularities: The Good, the bad, and the naked,''}
Adv. Theor. Math. Phys. \textbf{4} (2000), 679;
\hre{hep-th}{0002160}.

\bibitem{GK}
B.~Gouteraux and E.~Kiritsis,
{\em ``Generalized Holographic Quantum Criticality at Finite Density,''}
\hrj{10.1007/JHEP12(2011)036}{JHEP \textbf{12} (2011), 036};
\hri{1107.2116}{ [hep-th]}.

\bibitem{GK2}
B.~Gouteraux, J.~Smolic, M.~Smolic, K.~Skenderis and M.~Taylor,
{\em ``Holography for Einstein-Maxwell-dilaton theories from generalized dimensional reduction,''}
\hrj{10.1007/JHEP01(2012)089}{JHEP \textbf{01} (2012), 089};
\hri{1110.2320}{ [hep-th]}.

\bibitem{exotic}
E.~Kiritsis, F.~Nitti and L.~Silva Pimenta,
{\em ``Exotic RG Flows from Holography,''}
\hrj{10.1002/prop.201600120}{Fortsch. Phys. \textbf{65} (2017) no.2, 1600120};
\hri{1611.05493}{ [hep-th]};\\
F.~Nitti, L.~Silva Pimenta and D.~A.~Steer,
{\em ``On multi-field flows in gravity and holography,''}
\hrj{10.1007/JHEP07(2018)022}{JHEP \textbf{07} (2018), 022};
\hri{1711.10969}{ [hep-th]}.

\bibitem{T}
U.~G{\"u}rsoy, E.~Kiritsis, F.~Nitti and L.~Silva Pimenta,
{\em ``Exotic holographic RG flows at finite temperature,''}
\hrj{10.1007/JHEP10(2018)173}{JHEP \textbf{10} (2018), 173};
\hri{1805.01769}{ [hep-th]}.

\bibitem{Mateos}
Y.~Bea and D.~Mateos,
{\em ``Heating up Exotic RG Flows with Holography,''}
\hrj{10.1007/JHEP08(2018)034}{JHEP \textbf{08} (2018), 034};
\hri{1805.01806}{ [hep-th]}.

\bibitem{C}
J.~K.~Ghosh, E.~Kiritsis, F.~Nitti and L.~T.~Witkowski,
{\em ``Holographic RG flows on curved manifolds and quantum phase transitions,''}
\hrj{10.1007/JHEP05(2018)034}{JHEP \textbf{05} (2018), 034};
\hri{1711.08462}{ [hep-th]}.

\bibitem{F}
J.~K.~Ghosh, E.~Kiritsis, F.~Nitti and L.~T.~Witkowski,
{\em ``Holographic RG flows on curved manifolds and the $F$-theorem,''}
\hrj{10.1007/JHEP02(2019)055}{JHEP \textbf{02} (2019), 055};
\hri{1810.12318}{ [hep-th]}.

\bibitem{Tsouros}
E.~Kiritsis and A.~Tsouros,
{\em ``De Sitter versus Anti de Sitter flows and the (super)gravity landscape,''}
\hrj{10.1007/JHEP08(2023)126}{JHEP \textbf{08} (2023), 126};
\hri{1901.04546}{ [hep-th]}.

\bibitem{Aharony2}
O.~Aharony, E.~Y.~Urbach and M.~Weiss,
{\em ``Generalized Hawking-Page transitions,''}
\hrj{10.1007/JHEP08(2019)018}{JHEP \textbf{08} (2019), 018};
\hri{1904.07502}{ [hep-th]}.

\bibitem{s2s2}
E.~Kiritsis, F.~Nitti and E.~Pr\'eau,
{\em ``Holographic QFTs on S$^{2}$\texttimes{}S$^{2}$, spontaneous symmetry breaking and Efimov saddle points,''}
\hrj{10.1007/JHEP08(2020)138}{JHEP \textbf{08} (2020), 138};
\hri{2005.09054}{ [hep-th]}.

\bibitem{Litos}
E.~Kiritsis and C.~Litos,
{\em ``Holographic RG flows on Squashed S$^{3}$,''}
\hrj{10.1007/JHEP12(2022)161}{JHEP \textbf{12} (2022), 161};
\hri{2209.14342}{ [hep-th]}.

\bibitem{Kasti}
J.~Kastikainen, E.~Kiritsis and F.~Nitti,
{\em ``Holographic confining theories on space-times with constant positive curvature,''}
\hrj{10.1007/JHEP09(2025)139}{JHEP \textbf{09} (2025), 139};
\hri{2502.04036}{ [hep-th]}.

\bibitem{Sergio}
E.~Kiritsis, S.~Morales-Tejera and C.~Rosen,
{\em ``de Sitter versus Anti de Sitter flows and the (super)gravity landscape. Part II,''}
\hrj{10.1007/JHEP04(2026)111}{JHEP \textbf{04} (2026), 111};
\hri{2510.12373}{ [hep-th]}.

\bibitem{Raymond}
E.~Kiritsis, F.~Nitti and J.~L.~Raymond,
{\em ``Improved Holographic QCD on a Curved Background: An Application of Dynamical System Theory in Holography,''}
\hrj{10.1002/prop.70046}{Fortsch. Phys. \textbf{73} (2025) no.12, e70046};
\hri{2505.10703}{ [hep-th]}.

\bibitem{Ahmad-S}
A.~Ghodsi, J.~K.~Ghosh, E.~Kiritsis, F.~Nitti and V.~Nourry,
{\em ``Holographic QFTs on AdS$_{d}$, wormholes and holographic interfaces,''}
\hrj{10.1007/JHEP01(2023)121}{JHEP \textbf{01} (2023), 121};
\hri{2209.12094}{ [hep-th]}.

\bibitem{Ahmad-defect}
A.~Ghodsi, E.~Kiritsis and F.~Nitti,
{\em ``Holographic CFTs on $AdS_d\times S^n$ and conformal defects,''}
\hrj{10.1007/JHEP10(2023)188}{JHEP \textbf{10} (2023), 188};
\hri{2309.04880}{ [hep-th]}.

\bibitem{Ahmad-conf}
A.~Ghodsi, E.~Kiritsis and F.~Nitti,
{\em ``On holographic confining QFTs on AdS,''}
\hrj{10.1007/JHEP04(2025)154}{JHEP \textbf{04} (2025), 154};
\hri{2409.02879}{ [hep-th]}.

\bibitem{Ahmad-theta}
A.~Ghodsi, E.~Kiritsis and F.~Nitti,
{\em ``The phase diagram of confining holographic theories on constant curvature manifolds in the presence of a $\theta$-angle,''}
\hrj{10.1007/JHEP07(2026)163}{JHEP \textbf{07} (2026), 163};
\hri{2604.20418}{ [hep-th]}.

\bibitem{Witten-M}
E.~Witten,
{\em ``String theory dynamics in various dimensions,''}
\hrj{10.1016/0550-3213(95)00158-O}{Nucl. Phys. B \textbf{443} (1995), 85-126};
\hre{hep-th}{9503124}.

\bibitem{MN}
J.~M.~Maldacena and C.~Nunez,
{\em ``Supergravity description of field theories on curved manifolds and a no go theorem,''}
\hrj{10.1142/S0217751X01003937}{Int. J. Mod. Phys. A \textbf{16} (2001), 822-855};
\hre{hep-th}{0007018}.

\bibitem{MN2}
J.~M.~Maldacena and C.~Nunez,
{\em ``Towards the large N limit of pure N=1 superYang-Mills,''}
\hrj{10.1103/PhysRevLett.86.588}{Phys. Rev. Lett. \textbf{86} (2001), 588-591};
\hre{hep-th}{0008001}.

\bibitem{Gaunt}
J.~P.~Gauntlett, N.~Kim, S.~Pakis and D.~Waldram,
{\em ``M theory solutions with AdS factors,''}
\hrj{10.1088/0264-9381/19/15/305}{Class. Quant. Grav. \textbf{19} (2002), 3927-3946};
\hre{hep-th}{0202184}.

\bibitem{Gaiotto}
D.~Gaiotto,
{\em ``N=2 dualities,''}
\hrj{10.1007/JHEP08(2012)034}{JHEP \textbf{08} (2012), 034};
\hri{0904.2715}{ [hep-th]}.

\bibitem{AGT}
L.~F.~Alday, D.~Gaiotto and Y.~Tachikawa,
{\em ``Liouville Correlation Functions from Four-dimensional Gauge Theories,''}
\hrj{10.1007/s11005-010-0369-5}{Lett. Math. Phys. \textbf{91} (2010), 167-197};
\hri{0906.3219}{ [hep-th]}.

\bibitem{Gaunt1}
J.~P.~Gauntlett, D.~Martelli, S.~Pakis and D.~Waldram,
{\em ``G structures and wrapped NS5-branes,''}
\hrj{10.1007/s00220-004-1066-y}{Commun. Math. Phys. \textbf{247} (2004), 421-445};
\hre{hep-th}{0205050}.

\bibitem{Donos}
A.~Donos, J.~P.~Gauntlett, N.~Kim and O.~Varela,
{\em ``Wrapped M5-branes, consistent truncations and AdS/CMT,''}
\hrj{10.1007/JHEP12(2010)003}{JHEP \textbf{12} (2010), 003};
\hri{1009.3805}{ [hep-th]}.

\bibitem{Bah}
I.~Bah, C.~Beem, N.~Bobev and B.~Wecht,
{\em ``Four-Dimensional SCFTs from M5-Branes,''}
\hrj{10.1007/JHEP06(2012)005}{JHEP \textbf{06} (2012), 005};
\hri{1203.0303}{ [hep-th]}.

\bibitem{7d}
P.~K.~Townsend and P.~van Nieuwenhuizen,
{\em ``Gauged seven-dimensional supergravity,''}
\hrj{10.1016/0370-2693(83)91230-3}{Phys. Lett. B \textbf{125} (1983), 41-46}.

\bibitem{FR}
P.~G.~O.~Freund and M.~A.~Rubin,
{\em ``Dynamics of Dimensional Reduction,''}
\hrj{10.1016/0370-2693(80)90590-0}{Phys. Lett. B \textbf{97} (1980), 233-235}.

\bibitem{baryon}
O.~Aharony,
{\em ``Remarks on nonAbelian duality in N=1 supersymmetric gauge theories,''}
\hrj{10.1016/0370-2693(95)00371-Q}{Phys. Lett. B \textbf{351} (1995), 220-229};
\hre{hep-th}{9502013}.

\bibitem{CdL}
J.~K.~Ghosh, E.~Kiritsis, F.~Nitti and L.~T.~Witkowski,
{\em ``Revisiting Coleman-de Luccia transitions in the AdS regime using holography,''}
\hrj{10.1007/JHEP09(2021)065}{JHEP \textbf{09} (2021), 065};
\hri{2102.11881}{ [hep-th]}.

\bibitem{MM}
G.~Mandal and T.~Morita,
{\em ``Gregory-Laflamme as the confinement/deconfinement transition in holographic QCD,''}
\hrj{10.1007/JHEP09(2011)073}{JHEP \textbf{09} (2011), 073};
\hri{1107.4048}{ [hep-th]}.

\bibitem{Polchinski:1995mt}
J.~Polchinski,
{\em ``Dirichlet Branes and Ramond-Ramond charges,''}
\hrj{10.1103/PhysRevLett.75.4724}{Phys. Rev. Lett. \textbf{75} (1995), 4724-4727};
\hre{hep-th}{9510017}.

\bibitem{Polchinski:1998rr}
J.~Polchinski,
{\em ``String theory. Vol. 2: Superstring theory and beyond,''}
\hrj{10.1017/CBO9780511618123}{Cambridge University Press, 1998, ISBN 978-0-521-63304-8}.

\bibitem{Klebanov:1996un}
I.~R.~Klebanov and A.~A.~Tseytlin,
{\em ``Entropy of near extremal black p-branes,''}
\hrj{10.1016/0550-3213(96)00295-7}{Nucl. Phys. B \textbf{475} (1996), 164-178};
\hre{hep-th}{9604089}.

\bibitem{deHaro:2000vlm}
S.~de Haro, S.~N.~Solodukhin and K.~Skenderis,
{\em ``Holographic reconstruction of space-time and renormalization in the AdS / CFT correspondence,''}
\hrj{10.1007/s002200100381}{Commun. Math. Phys. \textbf{217} (2001), 595-622};
\hre{hep-th}{0002230}.

\bibitem{Bastianelli:2000hi}
F.~Bastianelli, S.~Frolov and A.~A.~Tseytlin,
{\em ``Conformal anomaly of (2,0) tensor multiplet in six-dimensions and AdS / CFT correspondence,''}
\hrj{10.1088/1126-6708/2000/02/013}{JHEP \textbf{02} (2000), 013};
\hre{hep-th}{0001041}.

\bibitem{Henningson:1998gx}
M.~Henningson and K.~Skenderis,
{\em ``The Holographic Weyl anomaly,''}
\hrj{10.1088/1126-6708/1998/07/023}{JHEP \textbf{07} (1998), 023};
\hre{hep-th}{9806087}.

\bibitem{Johnson:2000ch}
C.~V.~Johnson,
{\em ``D-brane primer,''}
\hrj{10.1142/9789812799630_0002}{Strings, Branes and Gravity (2001), 129-350};
\hre{hep-th}{0007170}.


\end{thebibliography}
\end{document}